\pdfoutput=1
\let\kernelLabel\label
\documentclass[
    reprint,
    onecolumn,
    superscriptaddress,
    nofootinbib,
    aps,
    pra
]{revtex4-2}
\let\label\kernelLabel

\usepackage[utf8]{inputenc}
\usepackage{CJKutf8}
\usepackage{amsmath}
\usepackage{mathtools,braket,xspace}
\usepackage{amssymb}
\usepackage{amsthm}
\usepackage{mathrsfs}
\usepackage{bbm}
\usepackage{bm}
\usepackage{graphicx}
\usepackage{tikz}
\usepackage{amsmath,amssymb}
\usepackage{etoolbox}
\makeatletter
\patchcmd{\@bibdataout@rev}
    {\eprint@enable@sw{}{,eprint="1"}}
    {\eprint@enable@sw{,}{,eprint="1"}}{}{}
\patchcmd{\@bibdataout@aps}{author="08"}{author="48"}{}{}
\patchcmd{\@bibdataout@aps}{author="08"}{author="48"}{}{}
\makeatother

\usepackage[
    colorlinks=true,
    linkcolor=blue,
    citecolor=red,
    urlcolor=blue,
    breaklinks=true,
    linktoc=page,
    bookmarksdepth=2
]{hyperref}

\usepackage[nameinlink, capitalise]{cleveref}

\newtheorem{theorem}{Theorem}
\newtheorem{lemma}[theorem]{Lemma}
\newtheorem{proposition}[theorem]{Proposition}
\newtheorem{corollary}[theorem]{Corollary}
\newtheorem{definition}[theorem]{Definition}
\newtheorem{assumption}{Assumption}
\crefname{assumption}{Assumption}{Assumptions}
\newtheorem*{remark}{Remark}
\newtheorem{fact}[theorem]{Fact}
\crefname{fact}{Fact}{Facts}
\newtheorem{prepremark}[theorem]{Remark}
\crefname{prepremark}{Remark}{Remarks}
\newcommand{\qac}{\mathsf{QAC}}

\newcommand{\bthe}{{\boldsymbol{\theta}}}
\newcommand{\dist}{\mathsf{d}}
\newcommand{\RR}{\mathbb{R}}
\newcommand{\CC}{\mathbb{C}}

\newcommand{\cF}{\mathcal{F}}
\newcommand{\id}{\mathbbm{1}}
\renewcommand{\epsilon}{\varepsilon}
\newcommand{\negl}{\mathrm{negl}}
\newcommand{\parity}{\mathsf{PARITY}}

\newcommand{\ps}[1]{\ket{#1} \! \bra{#1} }
\newcommand{\U}{\mathrm{U}}
\newcommand{\Hil}{\mathcal{H}}
\newcommand{\Loc}{\mathbf{Loc}}
\newcommand{\supp}{\operatorname{supp}}
\newcommand{\bigo}{\mathcal{O}}
\renewcommand{\Pr}{\mathop{\bf Pr\/}}
\newcommand{\E}{\mathop{\bf E\/}}
\newcommand{\Var}{\mathop{\bf Var\/}}

\newcommand{\N}{\mathbb{N}}
\newcommand{\toffoli}{\mathsf{Toffoli}}
\newcommand{\C}{\mathbb{C}}
\renewcommand{\I}{\mathrm{i}}
\newcommand{\dd}{  \mathrm{d}}
\newcommand{\Tr}{\mathrm{tr}\/}
\newcommand{\LWE}{\mathtt{LWE}}
\DeclareMathOperator{\Unif}{Unif}
\newcommand{\dcode}{d_{\mathrm{code}}}

\newcommand{\spec}{\mathsf{spec}}

\definecolor{GrayInk}{HTML}{383838} 
\definecolor{GrayDark}{HTML}{606060}
\definecolor{GrayGuide}{HTML}{A6A6A6}

\newcommand{\NotationGroup}[1]{%
  \hbox to\linewidth{\strut\textcolor{GrayInk}{\textsc{#1}}\enspace
  \textcolor{GrayGuide}{\leaders\hrule height 2.6pt depth -2.2pt\hfill}}}
\newcommand{\NotationRow}[3]{%
  \hbox to\linewidth{%
    \parbox[t]{.19\linewidth}{\raggedright\strut#1\strut}\hspace{12pt}%
    \parbox[t]{\dimexpr.81\linewidth-24pt-\notationwidth\relax}{\raggedright\strut#2\strut}%
    \hfil\strut#3}\vskip 3pt}
\newlength{\notationwidth}

\begin{document}

\let\originaladdtocontents\addtocontents
\renewcommand{\addtocontents}[2]{%
    \ifstrequal{#1}{toc}{}{\originaladdtocontents{#1}{#2}}%
}

\title{The computational cost of learning quantum processes}

\author{Zi-Shen Li$^{\star}$}
\email{zishen@connect.hku.hk}
\author{Entong He$^{\star}$}
\email{ethe@cs.hku.hk}
\author{Yuxiang Yang}
\email{yuxiang@cs.hku.hk}
\affiliation{QICI Quantum Information and Computation Initiative, School of Computing and Data Science, The University of Hong Kong, Pokfulam Road, Hong Kong, China}

\begin{abstract}
Query complexity in quantum learning and metrology tells us how many times an unknown process must be accessed, but says little about the computation required to learn from these accesses. We study the circuit complexity of preparing a probe, controlling its evolution between queries, and performing the final measurement and post-processing. Some of these costs can be amortized over the entire query budget, while others must be paid with every query. For phase estimation with local Hamiltonians, we show that constant-depth, polynomial-size quantum circuits with single-qubit and unbounded-fan-in Toffoli gates ($\mathsf{QAC}^0$) cannot prepare probes that yield a polynomial quantum enhancement. At the readout stage, we show that learning can be no easier than breaking codes. Even when an instantaneous quantum polynomial-time (IQP) experiment admits an information-theoretically optimal measurement, estimating the phase from its outcomes can be at least as hard as Learning with Errors (LWE). An unamortizable cost arises in the control between queries, for which we derive a gate--query trade-off. For families of unitaries satisfying a structural condition we call signal cleaning, beating the standard quantum limit requires a nontrivial number of inter-query control gates. This trade-off applies to both Hamiltonian learning and the learning of encoded logical unitaries. Taken together, our results point toward a unified complexity-theoretic framework for quantum learning and metrology that accounts for both the statistical and computational costs of acquiring information.
\end{abstract}
\maketitle

\begingroup
\renewcommand{\thefootnote}{\ensuremath{\star}}
\footnotetext{These authors contributed equally to this work.}
\endgroup

\section{Introduction}

Quantum learning, sensing, and metrology seek to infer properties of unknown systems from limited experimental access.
A central question has long been how many uses of an unknown quantum process are needed to estimate a property of interest to a given accuracy, with the smallest such number defining the \emph{query complexity} of the task~\cite{lee2011QuantumQueryStateConversion,giovannetti2006QuantumMetrology,haah2023unitary,he2026queryoptimalunitarychanneltomography}.
Determining this number is therefore a fundamental problem, as it sets the ultimate cost of extracting information from a quantum process.

A common approach to characterizing query complexity is to derive limits on precision from the statistical properties of an experiment~\cite{braunstein1994StatisticalDistanceGeometryQuantumStates,giovannetti2006QuantumMetrology,fujiwara2008FibreBundleManifoldsQuantumChannelsIts,escher2011GeneralFrameworkEstimatingUltimatePrecisionLimit,yuan2017FidelityFisherInformationQuantumChannels,regula2024PostselectedQuantumHypothesisTesting}.
This approach has proved remarkably fruitful in quantum information theory.
It places physically different protocols on a common footing~\cite{liu2023OptimalStrategiesQuantumMetrologyStrictHierarchy} and yields limits on precision that hold even for a learner with unrestricted computational power.
These limits, however, say little about the computation needed to attain them.
There is thus a tension between the information a learner can access, which may already suffice for an accurate estimate, and the potentially high computational cost of obtaining that estimate.
This mismatch already surfaced when classical learning theory was established.
A secure encryption function~\cite{goldwasser1984ProbabilisticEncryption,regev2009LatticesLearningErrors} cannot be efficiently inferred even from its values on many chosen inputs.
Some easy-to-compute functions are therefore not efficiently learnable~\cite{valiant1984TheoryLearnable,kearns1994CryptographicLimitationsLearningBooleanFormulae}, although polynomially many samples already contain enough information to identify them approximately~\cite{blumer1989LearnabilityVCDimension}.
In the study of quantum learning and metrology, where the unknown object is a physical process, and the learner is itself a quantum circuit, this tension remains much less understood~\cite{zhao2024LearningQuantumStatesUnitariesBoundedGate,huang2024LearningShallowQuantumCircuits,chen2025MetrologicallyAdvantageousStates,meyer2026ComputationalRelativeEntropy,Yanguez2026efficientquantummeasurements}.
While the required computation is tractable for small quantum systems, its cost can grow rapidly with system size.
Even a protocol that uses the optimal number of queries may require a prohibitively large circuit.
It is unclear whether this computational cost is inherent to the estimation task or arises from insisting on query optimality.
More generally, we ask:
\begin{quote}
    \centering\itshape
    Given a query budget, how much computation is needed to estimate a property of an unknown quantum process to a prescribed accuracy?
\end{quote}

We count both the number $Q$ of queries and the circuit complexity of the entire protocol.
This raises a question that the query model never faces: how does the computational cost scale as we increase $Q$?
Some computations need only be performed once.
For instance, constructing a hash table for a massive dataset may be computationally expensive, but the initial investment can be spread over arbitrarily many subsequent searches~\cite{fredman1984SparseTable,tarjan1985AmortizedComputationalComplexity}.
A similar question arises in quantum learning, namely whether a computational cost is incurred once or recurs with every query.
More generally, we call a cost \emph{amortizable} if, at the prescribed query scaling, we can make its average per query tend to zero as we demand higher precision.
If that average stays bounded away from zero for every family of successful protocols at the same query scaling, the cost is \emph{unamortizable}.

\begin{figure}[t]
    \centering
    \includegraphics[width=\textwidth]{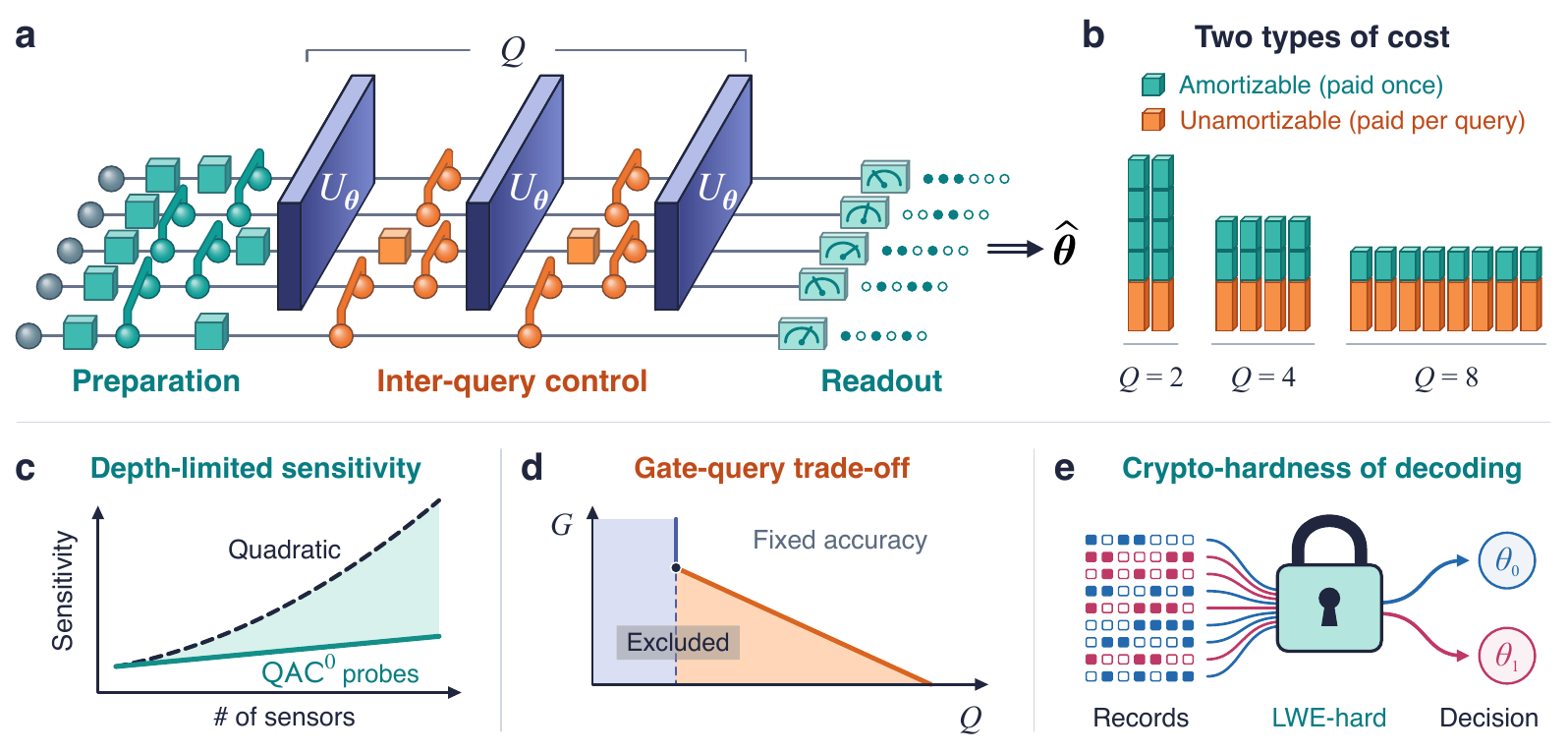}
    \caption{\textbf{The computational cost of learning unitary channels.}
    \textbf{a.} A general learning protocol consists of probe preparation,
    $Q$ queries to an unknown unitary $U_\bthe$ interleaved with control
    operations, and a final measurement consisting of data acquisition followed by classical or quantum
    post-processing to produce an estimate $\widehat{\bthe}$~\cite{chiribella2012OptimalNetworksQuantumMetrologySemidefinitePrograms}.
    \textbf{b.} Computational costs can be classified according to how
    they scale with the query budget. An amortizable cost (teal) is
    incurred once and can be spread over an increasing number of queries,
    whereas an unamortizable cost (orange) recurs throughout the protocol.
    Each column represents the average computational cost per query.
    \textbf{c.} The depth of the preparation circuit can limit how much
    a probe's sensitivity improves as the number of sensors increases.
    \textbf{d.} Gate--query trade-off at a fixed target accuracy,
    shown in the plane of the number of queries $Q$ and the number of
    inter-query control gates $G$. Shaded pairs $(Q,G)$ cannot reach
    the target accuracy.
    \textbf{e.} Even when the data contain sufficient
    information to distinguish two parameter values, $\bthe_0$ (blue)
    and $\bthe_1$ (red), post-processing the acquired data can be computationally
    hard. The colours indicate the underlying parameter values and are
    unknown to the learner.}
    \label{fig:overview}
\end{figure}

For a unitary channel, the cost of control depends in part on whether sensitivity to the unknown parameter can build up over successive queries without any intervention.
Our first two results concern amortizable costs in probe preparation and measurement. The third establishes an unamortizable cost of control between queries.
\Cref{fig:overview} shows where these costs arise in the learning protocol.

\begin{itemize}
\item \textbf{Preparing a sensitive probe.}
For a phase signal generated by a local Hamiltonian $H$ with bounded total interaction strength per sensor, the quantum Fisher information (QFI) of a product probe scales as $\bigo(n)$ in the number $n$ of sensors~\cite{Kuwahara_2016}.
We show that no polynomial-size circuit of constant depth can improve on this linear scaling by a polynomial factor, even with unbounded-fan-in Toffoli gates.
Let $\mathtt{StatePrep}_{\alpha,H}$ denote the task of preparing a probe state with output QFI at least $\Omega(n^{1+\alpha})$.
Then for every $\alpha>0$,
\begin{equation}
  \mathtt{StatePrep}_{\alpha,H} \notin \qac^0
\end{equation}
Here $\mathsf{QAC}^k$ denotes any $\mathcal{O}(\log^k(n))$-depth, polynomial-size quantum circuit (on $n$ qubits) with single-qubit and unbounded-fan-in Toffoli gates~\cite{moore1999QuantumCircuitsFanoutParityCounting, 10.1145/3717823.3718189, OAI:Product-projection-localization-and-the-QAC0-parity-lower-bound-September-24-2026}. Here we adopt the notation of \cite{grier2026mathsfqac0containsmathsftc0with} and consider the coherent versions of these shallow-circuit classes, namely the sets of unitaries implementable by the corresponding circuits.

\item \textbf{The complexity of measurement.}
In our IQP experiment, let $\mathtt{EstIQP}$ denote the task of estimating the phase using data acquired from polynomially many shots in the $X$-basis measurement up to a constant error.
A randomized polynomial-time reduction from Learning with Errors (LWE)~\cite{regev2009LatticesLearningErrors} gives
\begin{equation}
  \LWE \leq_{\mathrm{poly}} \mathtt{EstIQP}.
\end{equation}
The measurement in the IQP circuit preserves the full information at regular parameter values, and for typical instances data from a single shot suffice, information-theoretically, to distinguish them.
The cryptographic structure that emerges naturally from these problems suggests that the ability of quantum computing to break codes, usually seen as a security risk, could also help establish a quantum advantage in certain learning tasks.

\item \textbf{A gate--query trade-off for inter-query control.}
The intuition comes from the structure of a sequence of uncontrolled queries where parameter-dependent eigenbasis rotations cancel except at the two ends~\cite{dutkiewicz2023AdvantageQuantumControlManybodyHamiltonianLearning,hu2025AnsatzFreeHamiltonianLearningHeisenbergLimitedScaling}.
Under suitable physical conditions set by a spatial parameter $r$ and regularity constants $(\kappa,\beta)$, this yields a trade-off even with unrestricted preparation and measurement.
Estimating $p$ parameters to sufficiently small error $\epsilon$ requires $Q$ queries and $G$ intermediate two-qubit gates satisfying
\begin{equation}
  \kappa\epsilon\,\min\left\{Q,1+\frac{G}{r}\right\}+\beta Q\epsilon^2\gtrsim p.
\end{equation}
We discuss how this trade-off applies to logical unitary tomography and Hamiltonian learning.
\end{itemize}

Our results show that, for a broad family of learning tasks, a substantial computational cost is inherent in attaining optimal query scaling, no matter how the protocol is designed.
We must therefore revisit what it means to solve a quantum learning or metrology task efficiently.
Even when the optimal query complexity is known, the computational cost of the entire protocol still needs to be carefully characterized.

\section{Results}

Quantum learning and metrology tasks share a common structure.
An unknown quantum process depends on parameters \(\bthe\) that the learner wishes to estimate.
Each query applies the process to a sensing register. The learner may also use an auxiliary memory on which the process does not act~\cite{chiribella2009TheoreticalFrameworkQuantumNetworks,yang2019MemoryEffectsQuantumMetrology}.
After \(Q\) queries, the learner performs a final measurement to obtain an estimate \(\widehat{\bthe}\).
The protocol succeeds at accuracy \(\epsilon\) if \(\Pr_{\bthe}[\dist(\widehat{\bthe},\bthe)\leq\epsilon]\geq 2/3\) for every \(\bthe\in\Theta\).
Here \(\dist\) is the task-specific metric that measures the error between the estimate \(\widehat{\bthe}\) and the true parameter vector \(\bthe\).
The condition holds over the parameter space \(\Theta\) and is the \textit{probably approximately correct} (PAC) criterion~\cite{valiant1984TheoryLearnable,blumer1989LearnabilityVCDimension,meyer2025QuantumMetrologyFiniteSampleRegime}.

Quantum learning and metrology address both what can be achieved with limited experimental access~\cite{huang2020PredictingManyPropertiesQuantumSystemVery,meyer2025QuantumMetrologyFiniteSampleRegime} and how performance scales in the limit of many queries~\cite{zhou2021AsymptoticTheoryQuantumChannelEstimation}.
We therefore classify costs by how their average per query, \(C/Q\), behaves as the target error decreases.

\begin{definition}[Amortizable and unamortizable costs]
\label{def:amortizable-costs}
Consider families of successful protocols at the prescribed query scaling, with \(Q\to\infty\) as \(\epsilon\to0\). Let \(C\) denote the computational cost under consideration.
\begin{enumerate}
  \item The cost is \textbf{amortizable} if some such family achieves \(C/Q\to0\) as \(\epsilon\to0\).
  \item The cost is \textbf{unamortizable} if every such family satisfies \(\liminf_{\epsilon\to0} C/Q>0\).
\end{enumerate}
\end{definition}

The large-query limit in this definition serves to classify costs, while our primary interest lies in how computationally expensive these protocols become for large quantum systems\footnote{
Just as a conventional complexity-theoretic argument may only work for ``sufficiently large'' inputs.
}.
There are practical reasons to consider both kinds of costs.
In applications, the regime of interest to the learner varies with the requirements of the task and may be the few-query, finite-query, or asymptotic regime~\cite{zhou2021AsymptoticTheoryQuantumChannelEstimation}.
Unamortizable costs matter since the asymptotic regime is often the most relevant for theoretical studies and is also less tedious to analyze.
An amortizable cost may seem less important since it can be spread over an increasing number of queries, thereby reducing the average cost per query.
Yet experimental and application constraints may limit the very number of queries over which that cost can be spread.
A transient signal may be accessible only during a short time window~\cite{gleyzes2007QuantumJumpsLightRecordingBirthDeathPhotonCavity}, while real-time feedback requires an estimate soon enough to apply a correction within the same circuit~\cite{singh2023MidCircuitCorrectionCorrelatedPhaseErrorsSpectatorQubits}.
These constraints motivate assessing protocols at the available resource budget, a perspective also central to finite-sample quantum metrology~\cite{meyer2025QuantumMetrologyFiniteSampleRegime}.
At this budget, even a cost incurred only once can dominate the total computational cost.
Amortizable costs are therefore just as essential as unamortizable costs to understanding the computational resources needed to attain a prescribed accuracy in practice.

The physical origin of these two kinds of cost lies in how the unknown parameter enters the unitary. Write \(U=W^\dagger e^{-\I D_{\bthe}}W\), with \(D_{\bthe}=\operatorname{diag}(\bthe)=\operatorname{diag}(\theta_1,\ldots,\theta_d)\). For example, if \(U=e^{-\I tH(\mathbf{u})}\) for a Hamiltonian \(H(\mathbf{u})=\sum_a u_a P_a\) with fixed Pauli operators \(P_a\), then \(\theta_j=tE_j(\mathbf{u})\) for each energy eigenvalue \(E_j(\mathbf{u})\).
Along a parameter direction \(\mathbf{v}\) in which this decomposition is differentiable, let \(h_{\mathbf{v}}=-\I W^\dagger\partial_{\mathbf{v}} W\). With no intervening control, adjacent factors \(WW^\dagger\) cancel, so \(Q\) queries implement \(U^Q=W^\dagger e^{-\I QD_{\bthe}}W\). Differentiating the three factors gives
\begin{equation}
  \partial_{\mathbf{v}}(U^Q)=-\underbrace{\I Q\,W^\dagger e^{-\I QD_{\bthe}}(\partial_{\mathbf{v}}D_{\bthe})W}_{\text{eigen-phase}}-\I\underbrace{[h_{\mathbf{v}},U^Q]}_{\text{eigen-basis}}.
\end{equation}
The first term comes from differentiating the diagonal phase factor. If the parameter changes the gap \(\theta_j-\theta_k\), the relative phase between the two components of a superposition changes at a rate \(-Q\,\partial_{\mathbf{v}}(\theta_j-\theta_k)\). The commutator comes from differentiating the two outer basis transformations. When only the eigen-basis changes, this is the entire response, and its operator norm is at most \(2\|h_{\mathbf{v}}\|_\infty\) for every \(Q\).
We show which computations remain essential even when their cost can be amortized across queries, and which impose an unavoidable average cost per query when control is needed to build up the signal.

\subsection{The amortizable cost and the hardness of phase estimation}

There is a considerable amount of amortizable cost that we will cover in two parts: state preparation and measurement.
As discussed above, amortizable costs are associated with signals that accumulate freely across queries, the typical example being Hamiltonian phases.
More specifically, let \(U(\mathbf u)\) be the unknown unitary family, and fix a direction \(\mathbf v\) at a point \(\mathbf u_0\) in parameter space. A displacement \(s\) along this direction changes the query to \(U(\mathbf u_0+s\mathbf v)\), with Hermitian generator \(K_{\mathbf v}=\I U(\mathbf u_0)^\dagger\partial_{\mathbf v}U(\mathbf u_0)\).
If the signal along this direction is accumulable, that is, if $K_{\mathbf v}$ commutes with $U(\mathbf u_0)$, then successive queries simply add their generators.
The amortizable costs considered here are then paid once for the whole protocol and do not grow linearly with the number of queries.

Because such a signal accumulates without any control between queries, the queries can be applied back to back, and the costs of preparing the probe and of reading it out do not depend on \(Q\).
We can therefore study these costs in a single-query model without loss of generality.
In this model, \(n\) denotes the number of sensing qubits on which a single query acts, not the number of queries, and the limits we derive on the scaling with \(n\) apply equally for every \(Q\).
In particular, we do not identify the \(n\) sensors with \(n\) parallel queries to a single-sensor unitary; parallel strategies, in which preparation and measurement costs can grow with \(Q\), are discussed in~\cref{app:parallelization}.
Let $\theta$ denote a scalar displacement along the chosen direction $\mathbf v$, so that the parameter moves from $\mathbf u_0$ to $\mathbf u_0+\theta\mathbf v$. Writing $U_0=U(\mathbf u_0)$, the definition of the directional generator gives $U_0^\dagger U(\mathbf u_0+\theta\mathbf v)=e^{-\I\theta K_{\mathbf v}}+o(\theta)$. Since the fixed unitary $U_0$ preserves QFI, a probe has the same single-query sensitivity at $\mathbf u_0$ along $\mathbf v$ as it has at $\theta=0$ under the phase encoding generated by $K_{\mathbf v}$.
This becomes a general phase estimation problem. 
In this section, we assume the locality nature of the generator.
For simplicity, we consider a canonical local Hamiltonian
\begin{equation}
  U_\theta=e^{-\I\theta H}, \quad H=\sum_a h_a,
\end{equation}
where each interaction term of $H$ acts on a bounded number of sensing qubits~\cite{degen2017QuantumSensing,chen2025MetrologicallyAdvantageousStates,shikano2011SpinSpinInteraction}. Notably, this class already covers the local signal generators of common (quantum) sensing platforms \cite{Degen2017,Pezze2018}.

\medskip
\textbf{State preparation.} We begin with state preparation. Consider a probe $\rho$ on $n$ sensing qubits, prepared once before the first query. After $Q$ successive queries the accumulated phase is $Q\theta$, so the QFI with respect to $\theta$ is $\cF_Q(\rho,QH)=Q^2 \cF_Q(\rho,H)$.
Here QFI can be understood as the sensitivity of the quantum state $\rho$ with respect to the phase generated by the Hamiltoinan $H$ (see \cref{app:fisher} for more details).
Every probe acquires the same factor of $Q^2$ from repetition. The effect of preparation is therefore already visible in how the sensitivity $\cF_Q(\rho,H)$ scales with the number of sensors. To compare probes at a fixed interaction-strength budget per sensor, we assume that $\sum_{a:\,i\in\mathrm{supp}(h_a)}\|h_a\|_\infty\leq g$ at every sensor $i$, with $g$ and the maximum interaction size $k$ independent of $n$. For the original unitary family, these conditions need only hold for the directional generator $K_{\mathbf v}$ at $\mathbf u_0$. Under these assumptions, we ask how deep a circuit must be to prepare a probe whose single-query QFI exceeds linear scaling in $n$ by a fixed power.

Specifically, we consider \(\mathsf{QAC}\) preparation model. 
Earlier work bounds the sensitivity attainable with constant-depth circuits of one- and two-qubit gates (\(\mathsf{QNC}^0\))~\cite{chen2025MetrologicallyAdvantageousStates}.
In addition, OpenAI announced the $\mathsf{QAC}^0$ lower bound for the parity function~\cite{OAI:Product-projection-localization-and-the-QAC0-parity-lower-bound-September-24-2026}.
We combine these results and develop a stronger hardness result for the preparation of metrologically advantageous states using \(\mathsf{QAC}^0\) circuit.
$\mathsf{QAC}^0$ circuit is a quantum circuit complexity class consisting of problems computable with constant-depth, polynomial-size quantum circuits built from arbitrary single-qubit gates and multi-qubit generalized Toffoli gates~\cite{moore1999QuantumCircuitsFanoutParityCounting}, which is strictly more powerful than \(\mathsf{QNC}^0\) circuits.
This gate set can implement any two-qubit gate in constant depth and can couple arbitrarily many sensors in one layer.
Direct multiqubit conditional gates have been demonstrated using Rydberg blockade, and schemes with a pulse count independent of the number of controls have been proposed~\cite{levine2019parallel,isenhower2011multibit}. The $\mathsf{QAC}$ model captures this form of multiqubit control, allowing us to investigate whether increasing gate arity can overcome the limitations of shallow probe preparation.

\begin{theorem}[Limits of \(\mathsf{QAC}^0\) probe preparation, informal version of \cref{corollary:no_large_QFI_state_on_QAC}]
\label{thm:main-qfi}
For a $k$-local Hamiltonian $H = \sum_a h_a$ whose total interaction strength at each sensor \(i\) satisfies \(\sum_{a:\,i\in\mathrm{supp}(h_a)}\|h_a\|_\infty\leq J\), with some constants \(k\) and \(J\) independent of \(n\), \(\mathsf{QAC}^0\) circuits cannot prepare probes whose quantum Fisher information is better than that of any product initial state by a fixed power of \(n\).
Specifically, for every family of probes prepared from product states by such circuits, even with polynomially many ancillary qubits, \(\cF_Q(\rho_n,H_n)=o(n^{1+\alpha})\) for every fixed \(0<\alpha\leq1\).
\end{theorem}
Further technical details about the proof can be found in the Methods section and~\cref
{app:state-preparation}.

Regarding the tightness of the above result, we further find a construction that can achieve the desired quantum sensitivity of the probe state under a slightly stronger circuit model $\qac_f^0$.
Here the subscripted version $\mathsf{QAC}_f^k$ denotes $\qac^k$ augmented with unbounded fan-out gates \cite{moore1999QuantumCircuitsFanoutParityCounting, Takahashi2016Collapse}. 

\begin{corollary}[Tightness of the circuit lower bound, informal version of \cref{thm:fanout_spectral_width}]
Let $H$ satisfy the locality and interaction strength bounds of~\cref{thm:main-qfi}.
For any fixed $0<\alpha\leq1$,
\begin{equation}
    \mathtt{StatePrep}_{\alpha,H}
    \in\mathsf{QAC}^0_f\setminus\mathsf{QAC}^0
\end{equation}
if and only if the spectral width of $H$ satisfies
$
    \lambda_{\max}(H)-\lambda_{\min}(H)
    =\Omega(n^{(1+\alpha)/2}).
$
$\mathtt{StatePrep}_{\alpha,H}$ denote the task of preparing a probe state $\rho$ such that $\mathcal{F}_Q(\rho,H)=\Omega(n^{1+\alpha})$.
\end{corollary}

In quantum learning and metrology, the choice of initial state determines which differences in the underlying dynamics become visible to the learner, and entanglement is widely regarded as a powerful resource for enhancing sensitivity~\cite{giovannetti2006QuantumMetrology}.
Although $\mathsf{QAC}^0$ circuits can prepare entangled probes, our impossibility result shows that these entangled states cannot outperform product states in terms of quantum Fisher information by a non-trivial power of $n$.
The metrological value of these correlations depends on how the unknown parameter acts on the probe~\cite{hyllus2010subShotNoise,hyllus2012fisher}. 
Our impossibility result shows that, even when entanglement is available at constant depth, achieving a prescribed scaling of sensitivity places a further requirement on the probe. 
For a learning task, this suggests that a probe with a nontrivial advantage must be adapted to the structure of the unknown dynamics.
Their action on the probe determines which correlations carry information about the parameter directions of interest~\cite{eldredge2018sensorNetworks}. 
A target precision can therefore impose a computational cost before the first query, through the preparation of a state on which the dynamics of interest can be resolved at that precision.

\medskip
\textbf{Measurement.} We now turn to the cost of estimating the parameters $\bthe$ from the output state $\rho_{\bthe}$.
Any procedure with a quantum input and a classical output can be described by a positive operator-valued measure (POVM).
From a high-level perspective, the classical output could be directly the desired estimate $\widehat{\bthe}$, so we write this POVM as $\{E_{\widehat{\bthe}}\}_{\widehat{\bthe}}$, that is, the label of the measurement directly tells the values of the parameters.

To make sure the formalism is practically relevant, we need to decompose the implementation into two separate steps: data acquisition and post-processing, namely
\begin{equation}
    \{E_{\widehat{\bthe}}\}_{\widehat{\bthe}}:~\rho_\theta~
    \xrightarrow{\text{data acquisition}}
    {\text{data}}
    \xrightarrow{\text{post-processing}}
    {\widehat{\bthe}}
\end{equation}
We call the measurement that produces these data the \emph{data acquisition measurement} and denote its POVM by \(\{M_{\mathbf{x}}\}_{\mathbf{x}}\).
The data \(\mathbf{x}\) can be a bit string from a single shot or a tuple \((x_1,\ldots,x_T)\) from \(T\) shots.
Given \(\mathbf{x}\), a classical or quantum post-processing algorithm returns \(\widehat{\bthe}\) with conditional probability \(p(\widehat{\bthe}\mid \mathbf{x})\).
Since the probability of acquiring \(\mathbf{x}\) is \(\mathrm{Tr}(\rho_{\bthe}M_{\mathbf{x}})\), summing over \(\mathbf{x}\) gives the probability of the estimate as \(\sum_{\mathbf{x}} p(\widehat{\bthe}\mid \mathbf{x})\mathrm{Tr}(\rho_{\bthe}M_{\mathbf{x}})\).
By linearity of the trace, the two stages together implement the POVM with elements \(E_{\widehat{\bthe}}=\sum_{\mathbf{x}} p(\widehat{\bthe}\mid \mathbf{x})M_{\mathbf{x}}\). 

One may ask why we need to treat data acquisition and post-processing separately at all. Any post-processing, whether quantum or classical, can in principle be incorporated into a larger unitary circuit, with the measurement deferred to the end.
Indeed, Naimark's dilation theorem ensures that any POVM
admits such a realization.
While this gives a more unified theoretical treatment,
it obscures a distinction that matters in practice.
There are two distinct tasks involved in a measurement,
namely, collecting statistical data and extracting useful
information from them.
The two tasks may impose quite different physical requirements,
and it is therefore natural to assess their costs separately.
The acquisition of classical data provides a natural boundary.
Although the deferred measurement principle allows us to move
this boundary to a later stage, doing so may change the
requirements on coherence and quantum memory.
Once acquired, the data can be copied, stored, and processed
later, jointly across many shots and on a separate classical
or quantum device, without maintaining coherence with the probe.
Similar considerations have motivated efforts to reduce
the need for coherent quantum operations, such as the
quantum-classical hybrid realization of
POVMs~\cite{oszmaniec2017SimulatingPOVMs,
singal2022ImplementationQuantumMeasurements}
and the classical deployment of quantum machine learning
models~\cite{Schreiber2023ClassicalSurrogates,
Jerbi2024ShadowsQML}.
A closely related idea underlies the ``measure then ask''
paradigm exemplified by classical
shadows~\cite{huang2020PredictingManyPropertiesQuantumSystemVery,
Elben2023RandomizedMeasurementToolbox}
and, more broadly, the study of shadow
tomography~\cite{Aaronson2018ShadowTomography}.

Accordingly, we decompose the measurement cost as $C_{\mathrm{meas}} = C_{\mathrm{acq}} + C_{\text{p-p}}$, where $C_{\mathrm{acq}}$ is the cost of the quantum circuit that implements the measurement and produces the classical record, and $C_{\text{p-p}}$ is the cost of post-processing this record into an estimate, which may be carried out by a classical or a quantum circuit.

We now examine the data acquisition and post-processing costs in turn. 
Regarding the data acquisition cost, a recurring observation in the information-theoretic study of quantum state estimation is that relatively simple quantum operations can already extract substantial information~\cite{Hayashi1998AsymptoticEstimationTheoryFiniteDimensional,Nolan2017optimalRobustQuantumMetrologyInteraction,Li2016FisherSymmetricInformationallyComplete}, with recent evidence from randomized measurements~\cite{zhou2026randomizedmeasurementsmultiparameterquantummetrology,du2026complexitydriventransitionsquantumobservation}.
These results suggest that the quantum implementation of an information-theoretically efficient measurement can be relatively simple.
Nevertheless, the computational cost of extracting the relevant information from the resulting classical data remains a separate question.
Several recent works have begun to investigate computational constraints on quantum measurement.
Ref.~\cite{meyer2026ComputationalRelativeEntropy} introduced computational relative entropy to characterize quantum hypothesis testing under computational constraints, particularly in relation to the achievable type-II error.
Meanwhile, Ref.~\cite{Yanguez2026efficientquantummeasurements} introduced complexity-bounded distinguishability measures, including trace distance and R\'enyi divergences.
These developments highlight the importance of distinguishing information-theoretic accessibility from computationally efficient information extraction.

Building on this distinction, we show that information-theoretic accessibility and computationally efficient information extraction can be separated as strongly as cryptography allows: there is a measurement that loses no local information, whose records statistically identify the parameter from a single shot, and yet from which no efficient algorithm can recover it.

We establish
this separation for a bipartite instantaneous-quantum-polynomial-time (IQP) experiment. 
The same record preserves the probe's quantum Fisher information and distinguishes two promised parameter
values from one shot, yet decoding polynomially many shots is hard under
the Learning with Errors (LWE) assumption.
Let \(S\) and \(D\) contain \(k\) and \(m=\Theta(k)\) qubits, and let
\(A\in\mathbb F_q^{m\times k}\) be a public uniformly random matrix.
Starting from a product input, the probe evolves as
\begin{equation}
  |\psi_{A,\theta}\rangle=e^{-\I\theta H_A}|+\rangle^{\otimes(k+m)},
  \qquad
  H_A=\frac{\pi}{q}\sum_{i=1}^{m}\sum_{j=1}^{k}
  \bar A_{ij}Z_{D_i}Z_{S_j},
\end{equation}
where \(\bar A_{ij}\) is the centered integer representative of \(A_{ij}\)
and \(\theta\in[1,2]\) is unknown. These commuting two-qubit interactions
encode the parameter in correlations between the registers. Each shot uses
a fresh probe and, as in the standard IQP model~\cite{bremner2011ClassicalSimulationCommutingQuantumComputationsImplies}, measures every qubit in the \(X\) basis, producing the complete
record \((\mathbf{y},\mathbf{z})\); the same public \(A\) is used across shots. The register
sizes and modulus follow the fixed sequence in~\cref{app:iqp-parameters}.
We assume quantum hardness of decisional LWE~\cite{regev2009LatticesLearningErrors}
as specified in~\cref{ass:app-lwe}.

\begin{theorem}[Hardness of IQP estimation; informal version of~\cref{thm:app-iqp-noiseless}]
\label{thm:iqp-informal}
There exists an ensemble of IQP experiments such that, for any $\epsilon \in (0,1/2)$, no polynomial-time classical or quantum estimator
achieves additive error at most $\epsilon$ uniformly over the parameter range with success probability at least \(2/3\), even given the public experiment description and polynomially many measurement outputs.
\end{theorem}

The hardness already holds for distinguishing two parameter values separated by \(\Omega(1)\).
Under this promise and with equal priors, unrestricted computation identifies the parameter from a single measurement record for all but an exponentially small fraction of instances.
Moreover, this hardness persists even when the measurement preserves all local information about the parameter.
Specifically, for our ensemble of IQP experiments, the same readout preserves the QFI: the classical Fisher information (CFI) equals the QFI at almost every parameter value (see~\cref{app:iqp-information}).
This raises a further question about what it means, in practice, to achieve the quantum Cram\'er-Rao bound in quantum metrology~\cite{braunstein1994StatisticalDistanceGeometryQuantumStates,barndorff-nielsen2000FisherInformationQuantumStatistics}.
In single-parameter estimation, locally optimal measurements and estimators can be constructed explicitly from the symmetric logarithmic derivative (SLD)~\cite{paris2009QuantumEstimationQuantumTechnology}.
For multiparameter pure-state models, Zhou and Chen further combine randomized $3$-design measurements with SLD-based constructions to obtain explicit, locally unbiased estimators that are optimal up to a constant factor~\cite{zhou2026randomizedmeasurementsmultiparameterquantummetrology}.
However, these formal constructions do not guarantee practical feasibility or computational efficiency.

More importantly, there is also an efficiently implementable measurement basis whose outcomes can be efficiently decoded (see the remark in~\cref{app:iqp-parameters} for more details).
This change of measurement basis takes the experiment outside the IQP model, whose readout is fixed to the $X$ basis.
The two readouts are indistinguishable by standard information-theoretic benchmarks: both preserve the quantum Fisher information at almost every parameter value, and both identify the two promised parameter values from a single shot.
Yet only one of them admits efficient decoding.
These benchmarks therefore cannot separate measurements whose information is computationally accessible from those whose information is not, and characterizing the former remains an open problem.

\subsection{The unamortizable cost: inter-query operations}

The computational costs discussed so far share a common feature.
In principle, a protocol need only prepare the initial probe once and perform a single final measurement, regardless of how many times it queries the unknown process.
The costs of preparation and measurement can therefore be amortized over the entire query budget.

This raises a natural question.
Can a protocol maintain Heisenberg-limited precision while driving the average computational cost per query to zero as the number of queries grows?
We show that, for a broad class of quantum processes, the answer is negative.
The coherent control that allows the sensitivity on a probe state to accumulate across queries~\cite{li2025RecoveringOptimalPrecisionQuantumSensingTime} can itself require substantial computation between queries.

To quantify this cost, we consider a protocol that must estimate all \(p\) parameters simultaneously. For every true parameter vector \(\bthe\) in the parameter space, the estimate \(\widehat{\bthe}\) must have maximum-coordinate error \(\max_{1\leq j\leq p}|\widehat{\theta}_j-\theta_j|\leq\epsilon\) with probability at least \(2/3\).
For this estimation task, \cref{thm:tradeoff-informal} gives a trade-off between the query count \(Q\) and the inter-query gate count \(G\) in terms of a spatial parameter \(r\) and two regularity parameters \(\kappa\) and \(\beta\), which will be introduced in~\cref{def:cleaning-informal}.

\begin{theorem}[Gate--query trade-off; informal version of~\cref{thm:app-multi-tradeoff}]
\label{thm:tradeoff-informal}
Suppose the parameter space contains a hypercube of fixed radius and the \(p\)-parameter unitary family is \((r,\kappa,\beta)\)-cleanable (as defined below) at its center \(\bthe_0\). Then estimation to sufficiently small error \(\epsilon\) requires
\begin{equation}
\label{eq:tradeoff-informal}
    \kappa\epsilon\,\min\left\{Q,1+\frac{G}{r}\right\}
    +\beta Q\epsilon^2\gtrsim p.
\end{equation}
\end{theorem}

To see what this implies, fix $\kappa>0$ and $\beta>0$.
If intermediate control is limited to $G=o(rp/\epsilon)$ gates, the second term in~\cref{eq:tradeoff-informal} must dominate, forcing $Q=\Omega(p/\epsilon^2)$: the protocol can do no better than the standard quantum limit in its dependence on precision.
Conversely, achieving Heisenberg-limited query scaling, $Q=\Theta(p/\epsilon)$, requires $G=\Omega(rp/\epsilon)$, that is, $\Omega(r)$ intermediate gates per query on average.
For exact cleaning, $\beta=0$, no query budget can make up for a lack of control: $Q=\Omega(p/\epsilon)$ and $G=\Omega(rp/\epsilon)$ are both necessary.

These two requirements are jointly tight, even when both the number of parameters $p$ and the cleaning scale $r$ grow.
For every $p$ and $r$, we construct a family of encoded reflections with exact cleaning and $\kappa=1/2$ for which $\bigo(p/\epsilon)$ queries and $\bigo(rp/\epsilon)$ intermediate gates suffice.
The protocol coherently distributes a common query budget among the parameters.
A joint measurement then estimates all $p$ parameters to maximum-coordinate error $\epsilon$ with constant success probability.
The construction and proof are given in~\cref{app:joint-tightness}.

The structural property underlying this trade-off is \emph{signal cleaning}: a parameter change can be represented to first order by a basis rotation that avoids any sufficiently small region of the sensing register.
\begin{definition}[Signal cleaning, informal version of~\cref{def:app-multi-cleaning}]
\label{def:cleaning-informal}
A $p$-parameter unitary family $U_{\bthe}$ is $(r,\kappa,\beta)$-cleanable at $\bthe_0$ if, for every set $A$ of fewer than $r$ sensing qubits, there are Hermitian operators $h_{A,1},\ldots,h_{A,p}$ supported outside $A$ such that every small displacement $t\mathbf{v}$ along a sign direction $\mathbf{v}\in\{-1,1\}^p$ is undone, up to second order in $t$, by the basis rotation generated by $h_A(\mathbf{v})=\sum_{j=1}^{p}v_j h_{A,j}$:
\begin{equation}
    \|h_A(\mathbf{v})\|_\infty\leq\kappa,
    \qquad
    \bigl\|
    e^{\I th_A(\mathbf{v})}
    U_{\bthe_0+t\mathbf{v}}
    e^{-\I th_A(\mathbf{v})}
    -U_{\bthe_0}
    \bigr\|_\infty
    \leq\beta t^2
\end{equation}
for every $\mathbf{v}\in\{-1,1\}^p$ and all sufficiently small $t$.
\end{definition}

Here $\|\cdot\|_\infty$ denotes the operator norm, $\kappa$ bounds the joint rotation strength, and $\beta$ bounds the quadratic remainder.
To first order, the condition states that $\partial_jU_{\bthe_0}=-\I[h_{A,j},U_{\bthe_0}]$ for each $j$: every parameter change acts on the query as a basis rotation that avoids $A$.
The formal definition in~\cref{def:app-multi-cleaning} additionally requires the family to be jointly analytic and the remainder bound to hold for complex $t$ near zero; these regularity conditions control the higher-order terms in the multiparameter argument.
A control supported on $A$ commutes with the cleaning rotation.
Across successive queries, the rotations therefore cancel internally and contribute only at the endpoints.
The spatial parameter $r$ determines how many sensing qubits the controls must collectively touch to escape this cancellation.
A sketch of the proof is given in the Methods section.

In parallel protocols, computational cost can shift between state preparation and readout, while signal cleaning bounds their combined gate budget (see the~\cref{sec:discussion} and~\cref{app:parallelization}).

To illustrate how this condition naturally arises in quantum learning, we present two applications below.

\medskip
\textbf{Application 1: Hamiltonian learning.} In some Hamiltonian learning tasks,
the first-order signal along certain directions in parameter space remains bounded
as the free evolution time increases. Varying the parameters along such a direction
rotates the eigenbasis while preserving the energy levels, and hence the rates of
phase accumulation, to first order. Signal cleaning naturally arises when, for any
given set of fewer than \(r\) sensing qubits, an operator acting only on the remaining
qubits can generate the same first-order change in the Hamiltonian.
For such families, this rotation cleans the free evolution in the sense of~\cref{def:cleaning-informal}, which yields the following lower bound.

\begin{corollary}[Control cost in Hamiltonian learning, informal]
\label{cor:hamiltonian-informal}
For this family, estimation to accuracy \(\epsilon\) using total evolution
time \(T\) and at most \(G\) intermediate gates \emph{per experiment} requires
\begin{equation}
  \left(1+\frac{G}{r}\right)T=\Omega\left(\frac{1}{\varepsilon^2}\right).
\end{equation}
\end{corollary}

An eigenbasis rotation contributes only a bounded endpoint response during
free evolution. Combining this bound with the short-time response bounds
each experiment's Fisher information by its duration times its number of
cleanable blocks. Summing over experiments gives a record Fisher information
of order at most \((1+G/r)T\); uniform estimation at error \(\epsilon\)
requires this budget to be \(\Omega(\epsilon^{-2})\)~(\cref{cor:app-hamiltonian-control} and the gate-level extension in~\cref{app:hamiltonian-control}). Thus \(G=0\) enforces the standard quantum
limit. If \(T=\bigo(\epsilon^{-1})\), the bound instead requires
\(G=\Omega(r/\epsilon)\), and hence \(G=\Omega(rT)\). At \(r=1\) this recovers
the control lower bound of
Ref.~\cite{dutkiewicz2023AdvantageQuantumControlManybodyHamiltonianLearning};
larger \(r\) quantifies the additional cost imposed by spatially distributed signal information.

\medskip
\textbf{Application 2: Encoded unitary learning.} Quantum error-correcting codes provide a
natural realization of a large cleaning scale. Consider a stabilizer code
encoding \(k\geq2\) logical qubits with distance \(\dcode\geq3\). The oracle
applies an unknown \(M\in \mathsf{U}(2^k)\) on the code space and the identity on its
orthogonal complement. Logical operators can be represented outside any
set of fewer than \(\dcode\) physical qubits~\cite{bravyi2009cleaning}, giving the cleaning scale \(r=\dcode\).
Here the code serves only as a structure that spreads the unknown logical action over many physical qubits: the protocol performs no error correction, and \(G\) counts only the intermediate gates used for learning.

\begin{corollary}[Encoded unitary learning; informal version of~\cref{thm:app-logical-learning}]
\label{cor:logical-informal}
Learning a classical description of the unitary channel
\(\rho\mapsto U_L\rho U_L^\dagger\) to sufficiently small diamond-norm error
\(\epsilon\) requires
\begin{equation}
  Q=\Omega\left(\frac{4^k}{\epsilon}\right), \quad G=\Omega\left(\frac{\dcode\,4^k}{\epsilon}\right).
\end{equation}
\end{corollary}

The factor \(4^k\) reflects the number of logical channel parameters; the
factor \(\dcode\) is the additional cost of intermediate control. The proof
restricts the unknown unitary to logical reflections. Cleaning makes every
inexpensive query block simulable with two controlled logical queries, so
the unitary-tomography lower bound~\cite{haah2023unitary} forces
\(\Omega(4^k/\epsilon)\) blocks. Counting their control gates yields the
factor \(\dcode\). Since \(\Theta(4^k/\epsilon)\) queries also suffice~\cite{haah2023unitary}, a protocol
with optimal query scaling must spend \(\Omega(\dcode)\) intermediate gates per
query on average. Code distance therefore sets a computational cost for
learning the protected logical dynamics.

\section{Discussion}
\label{sec:discussion}

We begin by classifying the two types of costs according to their intrinsic amortizability.
We then discuss typical families of tasks associated with both types.
First, through the study of state preparation and measurement, we characterize the hardness of learning phases generated by local Hamiltonians.
Second, we explore unamortizable costs through the signal cleaning condition, which yields a gate--query trade-off with instances that attain the bound.

Several tricky questions arise from our results that could be further explored in the future.
As we analyzed before, post-processing is just as important as data acquisition.
Even information-theoretically optimal data acquisition can yield encrypted data from which the unknown parameters cannot be efficiently inferred, even with quantum computation.
This calls for a unified treatment of the entire measurement process, that is, the joint complexity of data acquisition and post-processing.
How computational costs can be shifted between the two is already a non-trivial question.

One can ask a more ambitious question following similar logic.
Ideally, a unified complexity framework would account for the costs of all stages of the protocol.
It is therefore important to explore to what extent we can shift computational complexity among state preparation, intermediate control, and measurement.
As a first step, we derive a joint lower bound on the cost of preparation and readout for parallel strategies in \cref{app:parallelization}.
A more ambitious goal is to characterize the optimal trade-offs among all these costs for general learning protocols.

Another important direction is to extend this analysis to noisy quantum process learning~\cite{flammia2020EfficientEstimationPauliChannels} and metrology~\cite{demkowicz-dobrzanski2017AdaptiveQuantumMetrologyGeneralMarkovianNoise}.
Noise changes the relation between query resources, achievable accuracy, and computational cost, and error correction or mitigation adds operations of its own that must be counted~\cite{bravyi2021MitigatingMeasurementErrors}.
It would also be useful to know which of our control lower bounds, and which separations between statistical information and efficient decoding, persist under noise, and how their strength depends on the noise model and rate.

Ultimately, addressing these questions would bring us closer to understanding how much information is needed to learn a quantum process and, just as importantly, how much computation it takes to turn that information into knowledge.
\section{Methods}

We outline the main ideas behind the state preparation results, gate--query trade-off, and the separation between statistical information and efficient decoding in the IQP experiment; complete proofs are given in the Supplementary Information.

\subsection{Resource state preparation depth and metrological sensitivity}

The proof of~\cref{thm:main-qfi} rests on a concentration property of shallow \(\mathsf{QAC}\) circuits. If we measure a subset of the \(n\) sensors and count the ones, two independent runs are unlikely to give counts separated by much more than \(\sqrt n\). We first explain why this constrains the quantum Fisher information even when the terms of the generator \(H\) do not commute.

Keeping all ancillas gives a pure state \(\lvert\psi\rangle\) and hence the upper bound \(\cF_Q(\rho_n,H)\leq 4\Var_{\ket{\psi}}(H)\).
Following Ref.~\cite{Kuwahara_2016}, we group the Pauli terms of \(H\) into sums of disjointly supported signed Pauli strings (\cref{fig:hamiltonian_grouping}). Up to a multiple of the identity, \(H/(k4^k g)\) is a convex combination of such sums. By the triangle inequality for standard deviations, it suffices to bound the variance of any one sum.
Since the supports are disjoint, we can rotate each string to a single Pauli \(Z\) in parallel, using single-qubit rotations and at most \(k-1\) additional layers of controlled-NOT gates.
Let \(O\) be the observable that counts the ones on the qubits carrying these \(Z\) operators. The rotated sum then equals a constant minus twice \(O\). Appending these layers to the preparation circuit gives a state \(\lvert\phi\rangle\) of depth at most \(D=d+k-1\) with
$$
  \cF_Q(\rho_n,H)\leq 16(k4^k g)^2\Var_{\ket{\phi}}(O).
$$

The main step is to extend the coupling bound of Ref.~\cite{OAI:Product-projection-localization-and-the-QAC0-parity-lower-bound-September-24-2026} from the zero-count sector to arbitrary spectral thresholds. Informally, a shallow \(\mathsf{QAC}\) circuit cannot coherently move amplitude between widely separated values of a count.
For every product projection \(P\), depth-\(D\) \(\mathsf{QAC}\) circuit \(U\), and threshold \(r\), we prove
\begin{equation}
  \label{eq:prep-window-localization}
  \bigl\|[O\geq r+n^\gamma]\,UPU^\dagger\,[O\leq r]\bigr\|_\infty
  \leq e^{-n^s},
\end{equation}
where \(1/2<\gamma\leq1\), \(0<s<2\gamma-1\), and \(n\) is sufficiently large. Here brackets denote spectral projectors. The estimate also holds for weighted counts~(\cref{thm:fat_localization_lemma}).

The proof is by induction on the depth: at depth zero the bound is a Chernoff-type estimate, and each inductive step removes the first layer of gates. Two polynomial approximations make this step possible. First, we write \(P\) as the zero eigenspace projector of another count and approximate it on the relevant part of the spectrum by a low-degree polynomial~\cite{anshu2023nlts}. Its expansion involves only product projections of small support. Each meets few gates in the first layer, so expanding these gates as reflections \(\id-2A\), with \(A\) being a product projection, reduces the problem to circuits of depth \(D-1\).

The new difficulty relative to the original far-from-zero spectrum setting is that \([O\leq r]\) can be a sum of exponentially many product projections. Bounding each contribution separately would overwhelm the decay. We therefore use a second polynomial to filter a window around \(r\). Within this window, the filter is close to one below \(r\) and exponentially small above \(r+n^\gamma\). Its expansion has sufficiently small total coefficient weight for the decay to survive summation. A bound at a larger spectral separation controls leakage outside the window. Iterating from separations of order \(n\), where the bound is trivial, gives~\cref{eq:prep-window-localization} at successively smaller separations.

Finally, take \(P\) to be the projection onto the initial product state, so that \(UPU^\dagger=\lvert\phi\rangle\langle\phi\rvert\), and let \(X,Y\) be the outcomes of measuring \(O\) on two independent copies of \(\lvert\phi\rangle\). The squared norm in~\cref{eq:prep-window-localization} is exactly \(\Pr(X\leq r)\Pr(Y\geq r+n^\gamma)\), so the two outcomes rarely differ by much more than \(n^\gamma\).
Integrating over \(r\) and using symmetry bounds \(\E[(|X-Y|-n^\gamma)_+]\), as \(0\leq X,Y\leq n\), this gives
$$
  \Var_{\ket{\phi}}(O)=\frac{1}{2}\E\left[(X-Y)^2 \right]
  \leq \frac{1}{2} n^{2\gamma}+2n^2e^{-2n^s}.
$$
For fixed \(0<\alpha\leq1\), taking \(\gamma=1/2+\alpha/4\) and \(s=\alpha/4\) yields \(\cF_Q=o(n^{1+\alpha})\) at fixed depth.
For polynomially many ancillas, this upper bound holds once \(n\geq\exp(A^{2^{D+4}})\), with \(A>1\) fixed by \(\alpha\) and the polynomial bound. Inverting this threshold shows that \(\cF_Q=\Omega(n^{1+\alpha})\) therefore requires preparation depth
\begin{equation}
  \label{eq:cor-explicit-depth}
  d=\Omega(\log\log\log n).
\end{equation}
The full proof with extra parameterization is deferred to~\cref{app:state-preparation}.

\subsection{Signal cleaning and the gate-query trade-off}

We first sketch the proof for a single parameter. The key observation is that, to first order, signal cleaning turns a parameter change into a basis rotation, and these rotations cancel between successive queries whenever their generators avoid the sensing qubits touched by the controls.
Consider a block of \(q\) queries whose internal controls collectively touch
fewer than \(r\) sensing qubits. A single cleaning rotation then commutes
with every control in the block, including those coupled to ancillary memory.
Up to a quadratic remainder, each shifted query equals the reference query
conjugated by this rotation, so the rotations cancel between consecutive
queries and only the two endpoint rotations survive~(\cref{fig:app-signal-cleaning}). Consequently, a parameter shift \(t\) changes the block by at most
\(\bigo(\kappa t+\beta qt^2)\) in operator norm. The first-order contribution is
independent of the number of queries within the block.

To control how many such contributions can accumulate, we partition the
circuit greedily into cleanable blocks. A boundary is introduced when the
next inter-query control circuit would enlarge the combined sensing support
to at least \(r\) qubits~(\cref{fig:app-query-blocks}). The internal gates of the completed block and the
following boundary must therefore touch at least \(r\) sensing qubits, and hence contain at least \(r/2\) two-qubit gates.
These collections are disjoint for different boundaries, so \(G\) gates
permit at most \(\min\{Q,1+2G/r\}\) blocks. Replacing the blocks one at a
time bounds the output trace distance by
\(\bigo(\kappa t\min\{Q,1+G/r\}+\beta Qt^2)\), for any common input state
and final measurement.

We then reduce estimation to distinguishing two nearby parameters. An
estimator accurate to \(\epsilon\) with probability at least \(2/3\)
distinguishes \(\theta_0\) from \(\theta_0+3\epsilon\) by thresholding its
output at their midpoint, provided both values lie in the cleaning interval.
Their output trace distance must therefore be at least \(1/3\). Substituting
\(t=3\epsilon\) into the circuit bound gives~\cref{eq:tradeoff-informal} with \(p=1\). For fixed \(\kappa>0\) and \(\beta\), beating
the standard quantum limit makes the quadratic term vanish, so the
surviving endpoint contributions require \(G=\Omega(r/\epsilon)\).
We give the precise block bounds, counting argument, and finite-error inequality in~\cref{app:single-parameter-cleaning}. The multiparameter proof in~\cref{app:multiparameter-cleaning} replaces the two-point test with an adversary argument over the \(2^p\) sign patterns of a displacement, where the same cancellation yields the factor \(p\).

\medskip
\textbf{{Application 1: Hamiltonian learning.}}
For~\cref{cor:hamiltonian-informal}, a parameter change that rotates the
Hamiltonian eigenbasis without changing its spectrum gives the tangent
\(H'_\theta=-\I [h_A,H_\theta]\), with \(h_A\) supported outside the
control region. The derivative of the evolution is then a commutator with
\(h_A\) at the two ends of each cleanable block, so the block's response
stays bounded however long it lasts. For an experiment of duration \(t_x\) with \(B_x\) blocks,
combining this endpoint bound with the short-time bound gives derivative
norm at most \(\min\{Jt_x,2\kappa B_x\}\), where
\(J\) bounds \(\|H'_\theta\|_\infty\). Squaring and using
\(\min\{a^2,b^2\}\leq ab\) bounds its quantum Fisher information by
\(\bigo(\kappa J B_x t_x)\). With at most \(G\) intermediate gates
\emph{per experiment}, block counting gives \(B_x=\bigo(1+G/r)\).
The conditional Fisher informations add even when experiments are chosen
adaptively, because their conditional scores have zero mean. Thus the
complete record has Fisher information at most
\(\bigo(\kappa J(1+G/r)T)\). Requiring two parameters separated by
\(3\epsilon\) to be distinguishable with constant probability yields
\((1+G/r)T=\Omega(\epsilon^{-2})\) for fixed positive \(\kappa,J\)
and uniform tangent bounds. The argument allows fresh
preparation and readout in each experiment~(\cref{app:hamiltonian-control}).

\medskip
\textbf{{Application 2: Encoded unitary learning.}}
For~\cref{cor:logical-informal}, the stabilizer cleaning lemma~\cite{bravyi2009cleaning} represents
every logical operator outside any set of fewer than \(\dcode\) physical
qubits, supplying the cleaning scale \(r=\dcode\). To retain the full logical
parameter count, we restrict the oracle to logical reflections whose
eigenspaces encode an arbitrary unitary on \(2^{k-1}\) dimensions.
Within a cleanable block, every control commutes with the cleaned
reflection, so its two eigenspaces evolve under known operations.
Recording the eigenspace label, applying the corresponding known operation,
and uncomputing the label simulates the entire block with two controlled
logical-reflection queries. This simulation holds on the full physical
space, and known operations are free in this auxiliary query model.
Each reflection query uses only a constant number of queries to the
embedded unitary, and an estimate of the reflection channel also estimates
that unitary channel with the same accuracy. The unitary-tomography lower
bound~\cite{haah2023unitary} therefore requires \(\Omega(4^k/\epsilon)\) blocks. Partitioning the
circuit into blocks with fewer than \(\dcode/2\) intermediate gates gives
\(\bigo(1+G/\dcode)\) such blocks, yielding \(G=\Omega(\dcode\,4^k/\epsilon)\).
Directly simulating each physical query gives
\(Q=\Omega(4^k/\epsilon)\) by the same reduction. The algebra construction and query reductions are proved in~\cref{app:logical-learning}.

\subsection{Reduction from LWE to IQP parameter estimation}

We prove hardness of distinguishing two constant-separated parameter values by converting an efficient decoder of the complete measurement records into a decisional LWE distinguisher~(\cref{fig:iqp-lwe-roadmap}).
For our construction, the two values are \(\theta_1=1\) and \(\theta_2=2\). Expanding the \(S\) register in the computational basis gives a uniform sign vector \(\boldsymbol{\sigma}\in\{\pm1\}^k\); conditional on this vector, the data bits are independent with probabilities \(\Pr(z_i=1\mid\boldsymbol{\sigma})=\sin^2(\theta h_i(\boldsymbol{\sigma}))\), where \(h_i(\boldsymbol{\sigma})=(\pi/q)\sum_j\bar A_{ij}\sigma_j\).
At these two values, the data bits thus depend on the hidden signs only through linear combinations modulo \(q\), which is exactly the structure of LWE with a binary secret.

The reduction must also reproduce the outcomes on \(S\). We complete each
data record \(\mathbf{z}\) by drawing \(\mathbf{y}\) uniformly subject to
\(\parity(\mathbf{y})=\parity(\mathbf{z})\), the exact constraint imposed by the bipartite
interactions. This gives an efficiently sampled distribution
\(Q_{A,\theta}\). The discrepancy from the true measurement law consists
of interference between distinct sign pairs \(\{\boldsymbol{\sigma},-\boldsymbol{\sigma}\}\).
At the two promised parameter values, independent rows of the random matrix
\(A\) suppress the overlaps between the corresponding conditional data
distributions exponentially in \(m\). With \(m=128k\), this suppression
dominates the number of sign pairs, giving an exponentially small
completion error averaged over \(A\). A polynomial number of completed
records therefore approximates the true records with negligible error.
The construction and overlap estimates are given in~\cref{app:iqp-part-I-lwe-map}.

Given a signed-binary LWE challenge \(\mathbf{b}=A\boldsymbol{\Sigma}+\mathbf{e}\bmod q\)~\cite{micciancio2018HardnessLearningErrorsBinarySecrets}, we sample
data bits using probabilities \(\sin^2(\pi r b_i/q)\), for a chosen
\(r\in\{1,2\}\). If \(\mathbf{b}\) is a genuine LWE sample, this imitates the
data at \(\theta=r\); if \(\mathbf{b}\) is uniform, the bits carry no information
about \(r\). Averaging over the LWE errors attenuates the conditional
bit biases. Additional random flips calibrate this attenuation to a common
factor \(\rho=1-2p\) for both parameter values. After parity completion,
the resulting distribution is \(\mathcal E_pQ_{A,r}\), where
\(\mathcal E_p\) flips each data bit together with a designated bit of
\(\mathbf{y}\) with probability \(p\). Pairing the flips preserves parity and
the uniform conditional distribution of \(\mathbf{y}\). On the uniform branch of
the LWE challenge, the same procedure produces the uniform even-parity
distribution \(V\), which is invariant under \(\mathcal E_p\).

To recover the decoder's noiseless decision expectation, we apply another
random pattern of paired flips at the same rate \(p\) and multiply the decoder's \(\pm1\) output by
\(-1\) for each applied flip~\cite{bravyi2021MitigatingMeasurementErrors}. Averaging this signed transformation cancels
the auxiliary noise up to a factor \(\rho^m\), for both the completed
record and the reference distribution. The associated loss
\(\Gamma=\rho^{-m}\) is polynomially bounded for the fixed LWE parameter
sequence in~\cref{app:iqp-parameters}.

A decoder may use \(T\) records, whereas one challenge yields a single
record, so we apply this cancellation within a
hybrid argument. For each parameter value, replace reference records by
completed records one at a time, conditional on the same public \(A\).
Only one position contains the LWE-generated challenge; the reduction
samples all other records itself. Averaging over the challenged position telescopes
the adjacent decision-probability differences, and subtracting the two
parameter branches cancels their common reference endpoint. The resulting
LWE distinguisher loses a factor \(T\Gamma\) in advantage, with negligible
error from parity completion and finite-precision sampling. Since only the
challenged record requires noise cancellation, this loss remains polynomial
for every polynomial shot budget. An efficient decoder with non-negligible
advantage would therefore contradict LWE hardness. The full reduction is
proved in~\cref{app:iqp-part-II-noiseless-reduction}.

For the information-theoretic claims, the overlap estimates also
separate the two parameter labels, allowing maximum-likelihood decoding
from one shot with exponentially small error for all but an exponentially
small fraction of matrices \(A\). Meanwhile, each all-\(X\) amplitude is
a real function of \(\theta\) multiplied by a parameter-independent phase.
Normalization makes the pure-state overlap with its derivative vanish, so
the classical and quantum Fisher-information formulas coincide at regular
parameter values~\cite{miyazaki2022ImaginarityFree}. These arguments are detailed in~\cref{app:iqp-information}.

\medskip
\textbf{Note added. } Anthropic recently reported quasi-polynomial-time quantum algorithms for certain instances of search Module-LWE, including Ring-LWE as a special case~\cite{anthropic2026lattices}. We emphasize that~\cref{thm:iqp-informal} relies on the quantum hardness of standard (unstructured) LWE, which is not invalidated by these results. Even if standard LWE turns out to be efficiently solvable by quantum computers, our reduction still establishes the hardness of classical decoding as long as standard LWE remains classically hard. An interesting open question is whether efficient quantum algorithms for LWE could be leveraged to demonstrate a computational quantum advantage in quantum learning tasks, particularly in decoding information from IQP experiments.

\section*{Acknowledgments}
We thank Qiushi Liu and Yutaka Shikano for insightful discussions, Richard Jozsa for his inspiring talk on the IQP problem at the Donghu Workshop on Quantum Computing and Quantum Information Theory, and Fengning Ou for explaining the key ideas behind OpenAI's proof that $\mathtt{PARITY} \notin \qac^0$ \cite{OAI:Product-projection-localization-and-the-QAC0-parity-lower-bound-September-24-2026}.

This work is supported by the Guangdong Provincial Quantum Science Strategic Initiative via Project GDZX2605003, the National Natural Science Foundation of China via the Excellent Young Scientists Fund (Hong Kong and Macau) Project 12322516, the Research Grants Council (RGC) of Hong Kong SAR via the NSFC/RGC Joint Research Scheme N\_HKU7107/24 and the General Research Fund (GRF) grant 17305625, and Ministry of Science and Technology, China via Quantum Science and Technology-National Science and Technology Major Project (Grant No. 2023200300600).

\textbf{AI Disclosure. }We use OpenAI's GPT-5.6 to derive the reduction from LWE to the noisy IQP estimation problem. The reduction in the noiseless IQP setting was derived by GPT-6 Astra, guided by a key insight provided by the authors. GPT-6 Astra helped us derive the gate complexity lower bound for logical unitary learning and was used interactively to establish the signal-cleaning conditions. GPT-6.3 Astra helped us construct the state preparation protocol in $\mathsf{QAC}^0_f$. 
We initially established the circuit lower bound for preparing metrologically good resource states against $\mathsf{QNC}$ circuits. After the release of OpenAI's work, we extended this result to $\qac$ circuits through interactions with GPT-6.
Anthropic's Claude Opus 5.5 and OpenAI's GPT-6.1 Sol and Astra were used to create illustrative figures. 
The authors have reviewed and verified all the proofs and take full responsibility for the entire content of this manuscript.

\clearpage
\bibliography{ref_autoupdate}
\clearpage
\let\addtocontents\originaladdtocontents

\setcounter{section}{0}
\renewcommand{\thesection}{S\arabic{section}}
\renewcommand{\theHsection}{S\arabic{section}}
\renewcommand{\thesubsection}{\thesection.\arabic{subsection}}
\renewcommand{\thesubsubsection}{\thesubsection.\arabic{subsubsection}}
\makeatletter
\let\@sectioncntformat\@seccntformat
\def\@hangfrom@section#1#2#3{\@hangfrom{#1#2}\MakeTextUppercase{#3}}
\renewcommand{\p@subsection}{}
\renewcommand{\p@subsubsection}{}
\@removefromreset{equation}{section}
\makeatother
\setcounter{equation}{0}
\renewcommand{\theequation}{S\arabic{equation}}
\renewcommand{\theHequation}{S\arabic{equation}}
\setcounter{theorem}{0}
\renewcommand{\thetheorem}{S\arabic{theorem}}
\renewcommand{\theHtheorem}{S\arabic{theorem}}
\setcounter{figure}{0}
\renewcommand{\theHfigure}{S\arabic{figure}}
\renewcommand{\thefigure}{S\arabic{figure}}
\begin{center}
    \resizebox{\linewidth}{!}{\large{\bf Supplementary Information for ``The computational cost of learning quantum processes''}}
\end{center}

\makeatother
\tableofcontents

\renewcommand{\thetable}{S\arabic{table}}
\begin{table}[htbp]
\caption{Frequently used notation.}
\label{tab:notation}
\centering
\small
\settowidth{\notationwidth}{\textbf{Section}}
\par\vbox{\hrule height .8pt\vskip 3pt
\NotationRow{\textbf{Symbol}}{\textbf{Meaning}}{\textbf{Section}}
\hrule height .5pt\vskip 4pt
\NotationGroup{Learning task and its costs} \vskip 2pt
\NotationRow{\(\bthe,\widehat{\bthe},\Theta\)}{Unknown parameter vector, its estimate, and the parameter space.}{\ref{app:protocol-cost}}
\NotationRow{\(p,\epsilon,\dist\)}{Number of parameters, target accuracy, and task metric used to assess the error \(\dist(\widehat{\bthe},\bthe)\).}{\ref{app:protocol-cost}}
\NotationRow{\(Q,C\)}{Number of oracle queries and computational cost of the protocol or of a specified stage.}{\ref{app:protocol-cost}}
\NotationRow{\(C_{\mathrm{prep}},C_{\mathrm{ctrl}},C_{\mathrm{meas}}\)}{Preparation, inter-query control, and measurement costs, with \(C_{\mathrm{meas}}=C_{\mathrm{acq}}+C_{\text{p-p}}\) for data acquisition and post-processing.}{\ref{app:protocol-cost}}
\vskip 4pt
\NotationGroup{Quantum distance metrics and Fisher information} \vskip 2pt
\NotationRow{\(\dist_{\mathrm{tr}},\dist_{\mathrm{TV}},\dist_\diamond\), \(\|\cdot\|_\infty\)}{Trace, total variation, and normalized diamond distances. The infinity norm gives the operator norm for matrices and the maximum absolute coordinate for vectors.}{\ref{app:distances}}
\NotationRow{\(\cF_C,\cF_Q,\Var_\rho(H)\)}{Classical and quantum Fisher information, and variance of \(H\) in state \(\rho\). For pure states, we write them as kets in the variance subscript.}{\ref{app:fisher}}
\vskip 4pt
\NotationGroup{State preparation} \vskip 2pt
\NotationRow{\(n,m,k,g\)}{In the preparation proof, \(n\) counts all circuit qubits and \(m\) bounds the number of sensing qubits supporting the generator. Each term acts on at most \(k\) qubits, with total interaction strength at most \(g\) per sensor. The main preparation theorem uses \(n\) for the sensor count.}{\ref{app:state-preparation}}
\NotationRow{\(\U_d(n)\)}{Unitaries on \(n\) qubits realizable with at most \(d\) layers of product-state reflections interleaved with one-qubit gates.}{\ref{app:prep-notation}}
\NotationRow{\(\Loc_d(s,t),\ \mathbf H_d\)}{For \(U\in\U_d(n)\), the coupling of \(U[D=0]U^\dagger\) from \(M=0\) to \(M\geq n^t\) is at most \(e^{-n^s}\). \(\mathbf H_d\) asserts this for every fixed \(0\leq s<t\) and sufficiently large \(n\).}{\ref{sec:coupling_decaying_lemma}}
\NotationRow{\(W_n(f)\)}{Weighted coefficient norm \(\sum_k |c_k|n^k\) for \(f(x)=\sum_k c_kx^k\).}{\ref{app:zero-projector}}
\NotationRow{\(O,[O\leq a]\)}{Weighted count operator and its spectral projector onto eigenvalues at most \(a\).}{\ref{app:weighted-localization}}
\NotationRow{\(\mathbf{Thick}_d(\gamma,s),\ \mathbf T_d\)}{For a product projector \(A\), the coupling of \(UAU^\dagger\) from \(O\leq r\) to \(O\geq r+m^\gamma\) is at most \(e^{-m^s}\). \(\mathbf T_d\) asserts this for every fixed \(\tfrac12<\gamma\leq1\) and \(0<s<2\gamma-1\) at sufficiently large \(m\).}{\ref{app:weighted-localization}}
\vskip 4pt
\NotationGroup{The IQP experiments} \vskip 2pt
\NotationRow{\(k,m,q,A\)}{Secret- and data-register sizes, modulus, and public matrix \(A\in\mathbb F_q^{m\times k}\) in the IQP experiment.}{\ref{app:iqp-model}}
\NotationRow{\(H_A,P_{A,\theta}\)}{Hamiltonian specified by \(A\) and distribution of the complete measurement record at phase \(\theta\).}{\ref{app:iqp-model}}
\vskip 4pt
\NotationGroup{Signal cleaning and learning} \vskip 2pt
\NotationRow{\(G,r,\kappa,\beta\)}{Inter-query gate count and signal-cleaning parameters. A set of fewer than \(r\) sensing qubits admits a cleaning generator supported outside it, with norm at most \(\kappa\) and quadratic remainder at most \(\beta |t|^2\).}{\ref{app:single-parameter-cleaning}, \ref{app:multiparameter-cleaning}}
\NotationRow{\(T\)}{Total interrogation time across the Hamiltonian-learning experiments.}{\ref{app:hamiltonian-control}}
\NotationRow{\(E,P,\dcode\)}{Encoding isometry, code-space projector \(P=EE^\dagger\), and code distance. The logical cleaning bound uses \(r=\dcode\).}{\ref{app:logical-learning}}
\hrule height .8pt}
\end{table}

\clearpage

\section{Preliminaries}
\label{app:preliminaries}

The computational cost of learning is the cost of turning access to an unknown process into a usable estimate.
We follow that transformation through probe preparation, intermediate control, and measurement.
We write \(C\) for the chosen measure of non-oracle circuit complexity, either for an individual stage or for the full protocol. Table~\ref{tab:notation} collects the notation in appendix order.

\subsection{Circuit complexity of a learning protocol}
\label{app:protocol-cost}

Let \(\mathcal E_\bthe\) be a specified family of quantum processes acting on a designated sensing register \(S\), with $p$ unknown parameters \(\bthe\in\Theta \subseteq \RR^p\).
A memory register $M$ is also available for the protocol.
Depending on the context, \(\mathcal E_\bthe\) may be a unitary, a channel, or an evolution generated by a Hamiltonian. 
Accordingly, the learning task could be unitary tomography, channel learning, Hamiltonian learning or quantum metrology.
The task specifies the available oracle interface, a metric \(\dist\), and an accuracy \(\epsilon\).
For a unitary oracle \(U_\bthe\), a quantum circuit with $Q$ queries takes the form
\begin{equation}
\label{eq:app-protocol}
\text{The whole circuit}=U_{\mathrm{dila}}(\mathcal E_\bthe\otimes \id_M)C_{Q-1}\cdots C_1(\mathcal E_\bthe\otimes \id_M)U_{\mathrm{prep}}.
\end{equation}
Here \(M\) is an arbitrary memory and every \(C_j\) is parameter independent.
The first circuit prepares the probe; the last includes the measurement dilation and the computation of the final answer.
For channel oracles, the same operational description uses their prescribed input and output registers, with the environment inaccessible unless the interface explicitly includes it.

\begin{definition}[Circuit size and depth]
\label{def:app-gate-complexity}
For a specified set of elementary gates, the \emph{size} of a circuit is its number of gates.
Its \emph{depth} is the minimum number of layers needed to schedule its gates subject to their dependencies, with pairwise disjoint supports in each layer.
The gate complexity of a unitary in this model is the minimum number of such gates needed to realize it exactly.
\end{definition}
The gates may act on any pair of circuit qubits, and their matrix entries may be chosen freely, independently of the unknown parameters \(\bthe\).
Within an oracle-free segment, consecutive known gates whose combined support lies in one pair may be replaced by their product and counted as one gate.
This includes absorbing one-qubit rotations into a neighboring two-qubit gate.
Gate costs refer to the resulting circuit implementation; optimization over implementations includes all such exact simplifications while preserving the prescribed oracle slots.
All circuit registers begin in standard zero states, apart from specified problem inputs and oracle outputs.
Randomness generation, routing, workspace operations, measurement dilation, feedback, and post-processing are included through their circuit implementations.
When \(C\) is an additive measure such as gate count, the stage costs in a given execution sum to
\begin{equation}
\label{eq:app-total-cost}
C_{\rightarrow}=C_{\text{prep}}+C_{\text{ctrl}}+C_{\text{meas}},
\qquad
C_{\text{meas}}=C_{\text{dila}}+C_{\text{p-p}}.
\end{equation}
A parallel strategy applies all queries in a single layer, so its total cost is
\begin{equation}
\label{eq:app-total-cost-parallel}
C_{\parallel} = C_{\text{prep}}+C_{\text{meas}}.
\end{equation}
This accounting assigns a cost to both producing measurement records and converting them into an estimate.
We denote the number of oracle calls by \(Q\). For protocols that branch, \(Q\) and \(C\) are worst-case budgets.
For Hamiltonian access \(U_\theta(\tau)=e^{-\I\tau H_\theta}\), total interrogation time is \(T=\sum_j|\tau_j|\).
When coherent deferral requires controlled oracle access, we specify that access or enlarge the lower-bound model to include it.
Known circuit inverses can be implemented at their ordinary gate cost; access to the inverse of an unknown process is an additional oracle resource.
Instances are given by the classical descriptions specified in each construction, and no quantum advice is supplied.

An operationally successful protocol should output $\widehat{\bthe}$ satisfying
\begin{equation}
\label{eq:app-success}
\Pr_\bthe\!\left[\dist(\widehat\bthe,\bthe)\leq\epsilon\right]\geq\frac{2}{3}
\qquad\text{for every }\bthe\in\Theta.
\end{equation}
This is a probably approximately correct (PAC) success criterion, following the accuracy-and-confidence framework introduced by Valiant~\cite{valiant1984TheoryLearnable} and developed by Blumer et al.~\cite{blumer1989LearnabilityVCDimension}.
Here the accuracy is \(\epsilon\) and the failure probability is fixed \(\delta=1/3\), uniformly over \(\bthe\in\Theta\).
For quantum parameter estimation, this operational formulation is studied as PAC metrology by Meyer et al.~\cite{meyer2025QuantumMetrologyFiniteSampleRegime}.
A successful protocol has near-optimal query complexity if its query count is within a constant factor of the minimum needed for this accuracy with unrestricted non-oracle computation.

Different circuit resources can limit different stages of learning.
For preparation, we study how the depth of a \(\mathsf{QAC}\) circuit limits probe sensitivity, allowing arbitrary product inputs and unbounded-fan-in Toffoli gates~(\cref{app:state-preparation}).
For readout, we study the circuit size needed to decode the measurement record~(\cref{app:readout}).
Our cryptographic circuit lower bounds use hardness assumptions against nonuniform circuit families, while their uniform-time versions use the corresponding uniform assumptions.
For control between queries, \(C_{\mathrm{ctrl}}\) counts two-qubit gates, with arbitrary preparation and final measurement available for free~(\cref{app:intermediate-control}).
The resulting lower bounds also apply to the total gate count in~\cref{eq:app-total-cost}.
Each control result states whether it concerns one coherent experiment or a sequence of fresh experiments.

\subsection{Matrix distances and distinguishability}
\label{app:distances}

\begin{definition}[Trace distance]
\label{def:app-trace-distance}
For density operators \(\rho\) and \(\sigma\) on the same Hilbert space, the trace distance is
\begin{equation}
\dist_{\mathrm{tr}}(\rho,\sigma):=\frac{1}{2}\|\rho-\sigma\|_1.
\end{equation}
Here \(\|X\|_1:=\Tr\sqrt{X^\dagger X}\) is the trace norm; the factor \(1/2\) normalizes the distance to lie in \([0,1]\).
\end{definition}

\begin{definition}[Total variation distance]
\label{def:app-total-variation-distance}
For probability distributions \(p\) and \(q\) on the same finite or countable outcome space \(\mathcal X\), the total variation distance is
\begin{equation}
\dist_{\mathrm{TV}}(p,q):=\frac{1}{2}\sum_{x\in\mathcal X}|p(x)-q(x)|.
\end{equation}
This is the classical counterpart of trace distance, obtained by representing the distributions as density operators diagonal in the same basis.
\end{definition}

\begin{definition}[Diamond distance]
\label{def:app-diamond-distance}
For quantum channels \(\mathcal E_1\) and \(\mathcal E_2\) with the same input space \(A\) and output space \(B\), fix a reference system \(R\) with \(\dim R=\dim A\).
The normalized diamond distance is
\begin{equation}
\dist_\diamond(\mathcal E_1,\mathcal E_2)
:=\frac{1}{2}\|\mathcal E_1-\mathcal E_2\|_\diamond
=\sup_{\substack{\rho_{AR}\in\mathcal L(A\otimes R)\\
\rho_{AR}\succeq0,\ \Tr\rho_{AR}=1}}\frac{1}{2}
\left\|\bigl[(\mathcal E_1-\mathcal E_2)\otimes\id_R\bigr](\rho_{AR})\right\|_1.
\end{equation}
Here \(\mathcal L(A\otimes R)\) denotes the linear operators on \(A\otimes R\), and the positivity and unit-trace constraints restrict the supremum to joint density operators.
The map \(\id_R\) is the identity channel on \(R\); a reference of the stated dimension suffices to attain the diamond norm of the channel difference.
Thus this distance is the largest trace distance between the channel outputs when the input may be entangled with a retained reference system.
\end{definition}

We write $\spec(X)$ for the set of eigenvalues of a square matrix $X$, and \(\|X\|_\infty:=\sup_{\|v\|_2=1}\|Xv\|_2 = \sqrt{\max(\spec(X^\dagger X))} \) for the operator norm.
Quantum operations and classical processing contract the corresponding distinguishability measures.
The next two lemmas connect the success requirement to circuit bounds.

\begin{lemma}[Estimation implies two-point discrimination]
\label{lem:app-two-point}
If an estimator satisfies~\cref{eq:app-success} at \(\theta_0,\theta_1\) with \(\dist(\theta_0,\theta_1)>2\epsilon\), then its output distributions have total variation distance at least \(1/3\).
The premeasurement quantum outputs consequently have trace distance at least \(1/3\).
\end{lemma}
\begin{proof}
Let \(E=\{\dist(\widehat\theta,\theta_0)\leq\epsilon\}\).
Its probability is at least \(2/3\) under \(\theta_0\).
The triangle inequality makes the two success balls disjoint, so its probability under \(\theta_1\) is at most \(1/3\).
Their difference bounds the total variation distance below, and measurement contraction gives the quantum statement.
\end{proof}

\begin{lemma}[Unitary hybrid bound]
\label{lem:app-hybrid}
For unitaries \(V,W\), every joint input \(\rho\), including a reference system, satisfies
\begin{equation}
\dist_{\mathrm{tr}}(V\rho V^\dagger,W\rho W^\dagger)\leq\|V-W\|_\infty.
\end{equation}
This bounds output distinguishability by the operator-norm distance between the unitaries.
For products, \(\|V_m\cdots V_1-W_m\cdots W_1\|_\infty\leq\sum_{j=1}^m\|V_j-W_j\|_\infty\).
\end{lemma}
\begin{proof}
Purify \(\rho\) to \(|\Psi\rangle\).
The output pure-state trace distance is at most \(\|(V-W)\otimes \id|\Psi\rangle\|\), which is at most the stated operator norm.
Partial trace preserves the upper bound.
For the product statement, replace one factor at a time; unitary invariance bounds each replacement by the norm of the changed factor, and the triangle inequality adds these costs.
\end{proof}

These inequalities also specify implementation precision.
Approximating each of \(L\) known gates to operator-norm error \(\delta/L\) changes the output distribution by at most \(\delta\).
When a finite gate alphabet is needed for a computational reduction, synthesis over a fixed finite inverse-closed universal gate set approximates each arbitrary two-qubit gate with \(\operatorname{polylog}(L/\delta)\) gates, up to an irrelevant global phase~\cite{dawson2005SolovayKitaevAlgorithm}.
The resulting circuit size includes this synthesis overhead; reversible arithmetic and auxiliary-state generation are also included in the reduction cost.
Heralded procedures count every rejected outcome as a failure, or explicitly charge the repetitions needed to obtain a successful outcome.

\subsection{Classical and quantum Fisher information}
\label{app:fisher}

Classical and quantum Fisher information quantify local sensitivity to changes in an unknown parameter and bound the precision of locally unbiased estimators~\cite{vantree2001DetectionEstimationModulationTheory,braunstein1994StatisticalDistanceGeometryQuantumStates,paris2009QuantumEstimationQuantumTechnology}.
They are central tools in quantum metrology, including multiparameter estimation~\cite{giovannetti2011AdvancesQuantumMetrology,liu2020QuantumFisherInformationMatrixMultiparameterEstimation}.
We introduce the single-parameter version here.
For a differentiable distribution \(p_\theta(x)\), its classical Fisher information is \(\cF_C(\theta)=\sum_{x:p_\theta(x)>0}(\partial_\theta p_\theta(x))^2/p_\theta(x)\).
For a quantum model \(\rho_\theta\), the symmetric logarithmic derivative solves \(\partial_\theta\rho_\theta=(L_\theta\rho_\theta+\rho_\theta L_\theta)/2\), and \(\cF_Q(\theta)=\Tr(\rho_\theta L_\theta^2)\).
At regular parameter values, locally unbiased estimation from \(\nu\) independent records obeys
\begin{equation}
\label{eq:app-cramer-rao}
\Var_\theta(\widehat\theta)\geq\frac{1}{\nu \cF_C(\theta)}\geq\frac{1}{\nu \cF_Q(\theta)}.
\end{equation}
The first inequality follows by applying Cauchy-Schwarz to the estimator error and the score, whose covariance equals one by local unbiasedness; independent scores have zero cross covariance and total information \(\nu \cF_C(\theta)\).
The second follows from monotonicity of Fisher information under measurement.
We establish global recovery and decoding cost separately for the constructions that attain an information bound.

For a normalized pure state, the logarithmic-derivative equation gives
\begin{equation}
\label{eq:app-pure-qfi}
\cF_Q(\theta)=4\left(\langle\partial_\theta\psi_\theta|\partial_\theta\psi_\theta\rangle-
|\langle\psi_\theta|\partial_\theta\psi_\theta\rangle|^2\right),
\qquad
\cF_Q(e^{-\I\theta H}|\psi\rangle)=4\Var_{\ket{\psi}}(H).
\end{equation}
To obtain the first identity, differentiate \(\rho_\theta=|\psi_\theta\rangle\langle\psi_\theta|\), use \(L_\theta=2\partial_\theta\rho_\theta\) on its support, and expand \(\langle\psi_\theta|L_\theta^2|\psi_\theta\rangle\).
Normalization makes \(\langle\psi_\theta|\partial_\theta\psi_\theta\rangle\) imaginary, yielding the subtracted phase component.
Substituting \(\partial_\theta|\psi_\theta\rangle=-\I H|\psi_\theta\rangle\) then gives the variance identity.

For a mixed input \(\rho=\sum_a\lambda_a|a\rangle\langle a|\), the derivative is \(-\I[H,\rho]\).
Solving the logarithmic-derivative equation entrywise gives \(L_{ab}=-2\I(\lambda_b-\lambda_a)H_{ab}/(\lambda_a+\lambda_b)\) when the denominator is positive.
Substitution into \(\Tr(\rho L^2)\), followed by symmetrization in \(a,b\), gives
\begin{equation}
\label{eq:app-mixed-qfi}
\cF_Q(\rho,H)=2\sum_{a,b:\lambda_a+\lambda_b>0}
\frac{(\lambda_a-\lambda_b)^2}{\lambda_a+\lambda_b}|H_{ab}|^2
\leq4\Var_\rho(H).
\end{equation}
For the inequality, replace \(H\) by \(H-\Tr(\rho H)\id\), which preserves the commutator.
The bound \((\lambda_a-\lambda_b)^2\leq(\lambda_a+\lambda_b)^2\) then turns the sum into at most four times the second moment of this centered operator.
This estimate is the link between circuit-generated correlations and the sensitivity available to any later readout.

\subsection{Computational indistinguishability}

Computational indistinguishability describes whether an efficient algorithm can tell two sources of random data apart.
The problem size is controlled by a security parameter \(k\).
A distribution ensemble is a family of distributions indexed by \(k\), and an efficient algorithm has running time bounded by a polynomial in \(k\).
The algorithm class is randomized classical or quantum, according to the security assumption being used.

\begin{definition}[Negligible function]
\label{def:negligible}
A function \(\varepsilon:\mathbb N\to[0,\infty)\) is negligible if, for every constant \(c>0\), there exists a threshold beyond which \(\varepsilon(k)<k^{-c}\).
\end{definition}

\begin{definition}[Computational indistinguishability]
\label{def:computational-indistinguishability}
Two distribution ensembles \(P_k\) and \(Q_k\) are computationally indistinguishable, written $$P_k\simeq_{\mathrm{comp}}Q_k,$$ if, for every polynomial-time algorithm in the specified class that outputs a bit, the absolute difference between its probabilities of outputting \(1\) on inputs drawn from \(P_k\) and \(Q_k\) is $\negl(k)$.
\end{definition}

To interpret this definition as source identification, choose either source with equal probability and let the output bit specify the algorithm's guess.
Its success probability differs from \(1/2\) by half the signed difference between the two acceptance probabilities.
Thus computational indistinguishability is equivalent to every efficient algorithm having at most a negligible advantage over random guessing.

The input to the algorithm includes all public information and all observed records.
In the measurement setting below, one shot produces one complete measurement record, and a polynomially bounded shot count \(T=T(k)\) allows the algorithm to process \(T\) records jointly.
Repeated records are independent conditional on the same public instance and unknown parameter.
Computational indistinguishability of these joint inputs can coexist with large total variation distance: the latter allows arbitrary decision rules, whereas the former restricts their computational cost.
This distinction lets measurement data identify a parameter information-theoretically while keeping its recovery computationally hard.

\subsection{Learning with errors}
\label{app:lwe}

We begin with the search version of learning with errors (LWE) as it is easier to understand.
The task is to solve noisy linear equations, i.e., finding a secret vector \(\mathbf{s}\) from
$$
\mathbf{b} \equiv A\mathbf{s}+\mathbf{e} \pmod q
$$
with public $(A,\mathbf{b})$, unknown random errors denoted by $\mathbf{e}$ and a prime number $q$.
When \(\mathbf{e}=\mathbf{0}\), the task is simply the linear equation problem, which certainly can be solved in polynomial time.
The hardness of this problem, which makes it impossible to be efficiently solved by either quantum or classical computers, basically comes from the noise.

For prime moduli bounded by a polynomial in the secret dimension, search LWE is polynomial-time equivalent to decisional LWE, which asks whether the right-hand sides come from noisy equations with a shared secret or are independently uniform modulo \(q\)~\cite{regev2009LatticesLearningErrors}.
Its conjectured quantum hardness also supplies computational obstructions to quantum resource manipulation~\cite{leone2025EntanglementLimitedComputationalResources}.
We state more formally the decision problem and the hardness assumption used in the measurement construction below.

Let \(d,m\geq1\) be the secret dimension and the number of samples, respectively, and let \(q\geq2\) be the modulus.
For a finite set \(S\), let \(\Unif(S)\) denote the uniform distribution on \(S\).
For \(\sigma>0\), let \(\mathcal N_{q,\sigma}\) be the distribution obtained by drawing an integer \(x\) with probability proportional to \(\exp(-\pi x^2/\sigma^2)\) and reducing it modulo \(q\).
Thus \(\sigma\) is the discrete-Gaussian width parameter, in the convention used in~\cref{app:iqp-parameters}; the product distribution \(\mathcal N_{q,\sigma}^{\otimes m}\) has independent coordinates.

\begin{definition}[Learning with errors decision problem]
\label{def:app-lwe}
The \(\LWE_{d,m,q,\sigma}\) problem is to distinguish the following two distributions on \(\mathbb Z_q^{m\times d}\times\mathbb Z_q^m\):
\begin{enumerate}
\item \emph{Uniform samples:} \((A,\mathbf{u})\), where \(A\sim\Unif(\mathbb Z_q^{m\times d})\) and \(\mathbf{u}\sim\Unif(\mathbb Z_q^m)\).
\item \emph{Noisy linear samples:} \((A,A\mathbf{s}+\mathbf{e}\bmod q)\), where \(A\sim\Unif(\mathbb Z_q^{m\times d})\), \(\mathbf{s}\sim\Unif(\mathbb Z_q^d)\), and \(\mathbf{e}\sim\mathcal N_{q,\sigma}^{\otimes m}\).
\end{enumerate}
All random choices within each case are independent.
\end{definition}

The matrix \(A\) and the second component are public; the secret \(\mathbf{s}\) and the errors \(\mathbf{e}\) are hidden.
Each row \(\mathbf{a}_i\) of \(A\) gives one noisy inner product \(\langle \mathbf{a}_i,\mathbf{s}\rangle+e_i\bmod q\), with the same secret shared by all \(m\) rows.
We formulate hardness along a fixed parameter sequence indexed by \(d\), with \(m\) and \(\log q\) polynomially bounded in \(d\).

\begin{assumption}[Quantum hardness of decisional LWE]
\label{ass:app-lwe}
For the standard-LWE parameter sequence specified in~\cref{app:iqp-parameters}, every polynomial-time quantum algorithm \(\mathcal D\) that outputs a bit satisfies
\begin{equation}
\label{eq:app-lwe-advantage}
\left|
\Pr[\mathcal D(A,A\mathbf{s}+\mathbf{e}\bmod q)=1]
-\Pr[\mathcal D(A,\mathbf{u})=1]
\right|\leq\negl(d).
\end{equation}
The probabilities are over the distributions in~\cref{def:app-lwe} and the algorithm's internal randomness and measurements.
\end{assumption}

The left-hand side is the acceptance-probability gap between noisy linear samples and uniform samples; with equally likely sources, the corresponding identification advantage is half this gap.
For gate-complexity lower bounds, we assume the same inequality for nonuniform polynomial-size quantum circuit families, whose advice depends only on \(d\) and is independent of the sampled instance.
The IQP reduction uses the signed-binary-secret variant \(\mathbf{s}\in\{\pm1\}^k\), stated in~\cref{eq:app-iqp-lwe}.
Section~\ref{app:iqp-parameters} fixes the standard-LWE parameters and applies the binary-secret reduction of Micciancio~\cite{micciancio2018HardnessLearningErrorsBinarySecrets} to obtain that variant.

\section{Preparing metrologically sensitive quantum states}
\label{app:state-preparation}

\begingroup
\renewcommand{\paragraph}[1]{\par\medskip\noindent\textbf{#1}\enspace\ignorespaces}
\let\remark\prepremark
\let\endremark\endprepremark
\newcommand{\prepheading}[1]{\par\medskip\noindent\textbf{#1}\par\nobreak}

\newcommand{\R}{\mathbb{R}}
\renewcommand{\parity}{\textnormal{\texttt{PARITY}}\xspace}

\subsection{Notation and preliminaries}
\label{app:prep-notation}
\paragraph{Notational conventions.} We will use $\|X\|_{\infty}$ to denote the operator norm of a linear operator $X$ and $\|v\|_2$ the Euclidean norm of a vector $v$. We use $n$ to denote the total number of qubits on the circuit, and $\Hil_n = (\C^2)^{\otimes n}$, $[n] = \{1, \dots, n\}$. 
We frequently embed a local operator into the whole space by padding it with identity operators $\id$.
\begin{definition}[Spectral projections~{\cite[Section 1.2]{OAI:Product-projection-localization-and-the-QAC0-parity-lower-bound-September-24-2026}}, see also~\cite{Anshu2023concentrationbounds}]
    For a Hermitian operator $M$ with eigendecomposition $M = \sum_{\lambda} \lambda E_{\lambda}$, where $E_\lambda$ is the projection onto the $\lambda$-eigenspace, we use the following spectral projections for any real $r$:
    $$
    [M \geq r] = \sum_{\lambda \geq r} E_{\lambda}, \quad [M < r] = \sum_{\lambda < r} E_{\lambda}, \quad [M = r] = \sum_{\lambda = r} E_{\lambda}.
    $$
    And correspondingly, we can use the interval expression: for $r \leq r'$,
    $$
    [r \leq M \leq r'] \coloneqq [M \geq r] [M \leq r'].
    $$
\end{definition}

\begin{definition}[Support, product projection and count {\cite[Section 1.2]{OAI:Product-projection-localization-and-the-QAC0-parity-lower-bound-September-24-2026}}]
\label{def:operator_spectrum_truncation}
    The support of an operator is the set of qubits where it acts non-trivially. For every $S \subseteq [n]$ and unit vectors $\ket{v_i} \in \C^2$ on $i \in S$, the count with references $(v_i)_{i \in S}$ and the product projection with the same data are
    $$
    M := \sum_{i \in S} \left( \id - \ps{v_i}  \right)_i, \quad \bigotimes_{i \in S} \ps{v_i} = [M = 0],
    $$
    where the subscript $i$ indicates the qubit on which the summand acts. The second equality is due to the fact that the unique ground state of $M$ is the product state $\bigotimes_{i \in S} \ps{v_i}$.
    The support of the product projection is $S$. When $S = \varnothing$ we have $M = 0$ and $[M = 0] = \id$.
\end{definition}

\begin{proposition}[Pattern decomposition]
\label{prop:pattern_decomposition}
    For every $i \in S$ choose a unit vector $\ket{v_i^{\perp}} \perp \ket{v_i}$. For a subset $F \subseteq S$ let $M^F$ be the count with references $v_i^\perp$ for $i \in F$ and $v_i$ for $i \in S \setminus F$, that is,
    $$
    M^F = \sum_{i \in F } \left( \id - \ps{v_i^{\perp}} \right)_i + \sum_{i \in S \setminus F} \left( \id - \ps{v_i}  \right)_i,
    $$
    and define
    $$
    P_{F} \coloneqq [M^F = 0] = \bigotimes_{i \in F} \ps{v_i^{\perp}} \otimes \bigotimes_{j \in S \setminus F} \ps{v_j} \otimes \id_{S^c}.
    $$
    Then it is immediately a product projection, and the following properties hold:
    \begin{itemize}
        \item For any $F, G \subseteq S$, $P_{F} P_{G} = \delta_{F, G} P_{F}$.
        \item Since $\ps{v_j} + \ps{v_j^{\perp}} = \id$, We have the normalization
        $$
        \sum_{F \subseteq S} P_F = \left(\sum_{F \subseteq S}\bigotimes_{i \in F} \ps{v_i^{\perp}} \otimes \bigotimes_{j \in S \setminus F} \ps{v_j} \right) \otimes \id_{S^c} = \bigotimes_{j \in S} \left(\ps{v_j} + \ps{v_j^{\perp}}  \right) \otimes \id_{S^c} = \id.
        $$
        \item The count $M$ satisfies
        \begin{equation}
        \label{eqn:subset_eigendecomposition_of_count}
        M P_F = |F| P_F \quad \implies \quad M = \sum_{F \subseteq S} |F| P_F,
        \end{equation}
        since on each subset $F$, exactly $|F|$ local mismatch projections yield eigenvalue $1$ and others yield $0$.
    \end{itemize}
    From the third decomposition result we have $0 \preceq M \preceq |S| \id \preceq n \id$, and $\spec(M) \subseteq \{0, 1, \dots, |S|\}$. Moreover, in terms of the spectral projections of~\cref{def:operator_spectrum_truncation},
    $$
    [M = 0] = P_{\varnothing} = \bigotimes_{i \in S} \ps{v_i}, \quad [M < r] = \sum_{|F| < r} P_F, \quad [M \geq r] = \sum_{|F| \geq r} P_F.
    $$
    Finally, $M$ and $M^F$ commute, $M^F \succeq M - |F| \id$, and $[M \geq r] \preceq [M^F \geq r - |F|]$ for every real $r$, since in the basis $M$ is diagonal with eiganvalue $|G|$ on pattern $G$, and every $G \subseteq S$ satisfies 
    $$
    \left| G \Delta F \right| = |G| + |F| - 2 |G \cap F| \geq |G| - |F|.
    $$
\end{proposition}

\begin{definition}[Canonical $\qac^0$ circuit model]
    We consider a $\qac^0$ circuit with $d = \bigo(1)$ layers. Each layer consists of gates with pairwise disjoint supports, and each gate is either a $\mathsf{U}(2)$ unitary or a Toffoli gate with control qubits $i_1, \dots, i_k$ and target $j$, acting as
    \begin{equation}
    \label{eqn:toffoli_gate_action}
    \ket{x_{i_1}, \dots, x_{i_k}, b} \mapsto \ket{x_{i_1}, \dots, x_{i_k}, b \oplus x_{i_1} \cdots x_{i_k}}.
    \end{equation}
    A product-state reflection is $\id - 2A$ with $A$ a product projection, and $\U_d(n)$ denotes the set of unitaries on $\Hil_n$ of the form
    \begin{equation}
    \label{eqn:canonical_qac_circuit}
    U = (L_d R_d) (L_{d-1} R_{d-1}) \cdots (L_1 R_1) L_0,
    \end{equation}
    where each $L_j$ is a tensor product of one-qubit unitaries, and each $R_j$ is a product of product-state reflections with pairwise disjoint supports. Identity layers are allowed, so $\U_{d-1}(n) \subseteq \U_d(n)$, and $\U_0(n)$ consists of tensor products of one-qubit unitaries. We call $d$ the depth of the circuit by counting the reflection layers only.
\end{definition}

\begin{proposition}
\label{prop:toffoli_composite_reformulation}
    Every Toffoli gate can be written as a product-state reflection, i.e., $\id - 2A$ for $A$ being a product projection as per~\cref{def:operator_spectrum_truncation}. Consequently, a circuit with at most $d$ layers in the canonical model belongs to $\U_d(n)$.
\end{proposition}

\begin{proof}[Proof of~\cref{prop:toffoli_composite_reformulation}]
     According to~\cref{eqn:toffoli_gate_action}, write the control projection $C = \ps{1}_{i_1} \otimes \cdots \otimes \ps{1}_{i_k}$ and $X = \id - 2\ps{-}$ on the target, $\ket{-} = (\ket{0} - \ket{1})/\sqrt{2}$, then
    $$
    \toffoli = \left( \id - C \right) \otimes \id + C \otimes X = \id - C \otimes \id + C \otimes (\id - 2 \ps{-}) = \id - 2C \otimes \ps{-}.
    $$
    Then $A = \ps{1}_{i_1} \otimes \cdots \otimes \ps{1}_{i_k} \otimes \ps{-}$ as desired.
\end{proof}

\subsection{OpenAI's coupling decaying lemma for \texorpdfstring{$\qac$}{QAC} circuits: an exposition}
\label{sec:coupling_decaying_lemma}
\begin{theorem}[\cite{OAI:Product-projection-localization-and-the-QAC0-parity-lower-bound-September-24-2026}]
\label{thm:main_coupling_localization_theorem}
    For a depth $d \in \mathbb{Z}_{\geq 0}$ and $0 \leq s < t$, there exists a threshold $n_0 = n_0(d, s, t)$ such that for every $n \geq n_0$, every $U \in \U_d(n)$, and every pair of counts $M, D$ on $\Hil_n$,
    \begin{equation}
    \label{eqn:coupling_upper_bound_statement}
    \Loc_d(s, t) \colon \quad \left\| \left[ M \geq n^t \right] U \left[ D = 0 \right] U^\dagger [M = 0] \right\|_{\infty} \leq e^{-n^s}.
    \end{equation}
\end{theorem}
The coupling localization assertion $\Loc_d(s, t)$ suggested by~\cref{eqn:coupling_upper_bound_statement}  with parameters $d, s, t$ is uniform over $U, M, D$, and we write $(\mathbf{H}_d)$ for the statement that $\Loc_d(s, t)$ holds for every fixed pair $0 \leq s < t$. The proof of~\cref{thm:main_coupling_localization_theorem} relies on the induction on $d$, and we take steps to prove the base case $(\mathbf{H}_0)$ and the inductive step from $(\mathbf{H}_{d-1})$ to $(\mathbf{H}_d)$.

\subsubsection{Approximating the zero-eigenspace projector}
\label{app:zero-projector}
For each $D$, we now approximate the zero-eigenspace projector $[D = 0]$ by an operator-valued polynomial $p(D)$ for some $p$ with controlled degree and coefficients. Recall that $D$ is a sum of commuting local projectors, and $p(D)$ acts as a Chebyshev-type approximate ground-state projector (AGSP), in the spirit of~\cite{arad2013arealawsubexponentialalgorithm, Arad2017}. As in those works, what matters beyond the approximation error is how the polynomial expands into products of local terms, since this expansion governs the growth of entanglement. We borrow the total local norm by Anshu and Metger~\cite[Definition 2.3]{Anshu2023concentrationbounds} additionally for the weighted coefficient norm $W_n$ as a special type of weighted $\ell_1$ norm defined later.

\begin{definition}[Weighted coefficient norm (WCN)]
    For a polynomial $f(x) = \sum_{k=0}^L c_k x^k \in \C[x]$, the norm $W_n(f) = \sum_{k=0}^L |c_k| n^k$.
\end{definition}

\begin{lemma}[Properties of WCN]
\label{lemma:property_of_WCN}
    For $f, g \in \C[x]$, the following holds:
    \begin{itemize}
        \item Subadditivity: $W_n(f + g) \leq W_n(f) + W_n(g)$.
        \item For any $\lambda \in \C$, $W_n(\lambda f) = |\lambda| W_n(f)$.
        \item Submultiplicativity: $W_n(fg) \leq W_n(f) W_n(g)$.
        \item For any linear $C$ with $\|C\|_{\infty} \leq n$, $\|f(C)\|_{\infty} \leq W_n(f)$.
    \end{itemize}
\end{lemma}

\begin{proof}[Proof of~\cref{lemma:property_of_WCN}]
    All follow immediately from the triangle inequality except submultiplicativity. Note that with $f(x) = \sum_{k=0}^L c_k x^k$ and $g(x) = \sum_{j = 0}^{L'} d_j x^j$, we have
    $$
    W_n(fg) = W_n\left( \sum_{k=0}^{L + L'} \sum_{i, j: i + j = k} c_i d_j x^{k} \right) = \sum_{k=0}^{L + L'} \sum_{i, j: i + j = k} |c_i d_j| n^k \leq \sum_{i, j} |c_i| |d_j| n^{i + j} = W_n(f) W_n(g).
    $$
\end{proof}

\begin{fact}[Support of powers of a sum of rank-one projections]
\label{fact:support_of_sum_of_rank_1_proj_powers}
    For $D = \sum_{i \in S} q_i$ with $q_i = \id - \ps{v_i}$, then for every $k \in \N$, 
    $$
    D^k = \sum_{ (i_1, i_2, \dots, i_k) \in S^{\times k} } q_{i_1} q_{i_2} \cdots q_{i_k}
    $$
    is a sum of at most $n^k$ terms with $|\supp(q_{i_1} q_{i_2} \cdots q_{i_k})| \leq k$.
\end{fact}

\begin{lemma}[Chebyshev polynomial of the second type~{\cite[Section 2]{10.1561/0400000065}}]
\label{lemma:chebyshev_of_second_type}
    The Chebyshev polynomial $\{T_j\}_{j \geq 0} \subseteq \C[z]$ is defined recursively via $T_0(z) = 1$, $T_1(z) = z$, and $T_{j + 1}(z) = 2 z T_j(z) - T_{j- 1}(z)$. Then it holds that $\deg T_j \leq j$, and for $\theta \in \R$ and any $\delta > 0$, 
    $$
    T_{j}(\cos \theta) = \cos(j \theta), \quad T_j\left( \frac{\delta + \delta^{-1}}{2}\right) = \frac{\delta^j + \delta^{-j}}{2}.
    $$
    And therefore $\max_{x \in [-1, 1]} |T_j(x)| \leq 1$, and $T_j((\delta + \delta^{-1})/2) \geq \max\{1, \delta^j/2\}$ for $\delta > 1$.
\end{lemma}
\begin{proof}[Proof of~\cref{lemma:chebyshev_of_second_type}]
    The degree upper bound follows from $\deg T_{j + 1} \leq (\deg T_j + 1) + \deg T_{j-1}$ and $\deg T_0 = 0$, $\deg T_1 = 1$. The change-of-variable equality stems from induction as well:
    $$
    \begin{aligned}
    &T_{j}(\cos \theta) = 2 \cos \theta \cdot T_{j - 1}(\cos \theta) - T_{j-2}(\cos \theta) = 2 \cos \theta \cos(j \theta) - \cos((j - 1) \theta) = \cos (j + 1) \theta, \\
    &T_j\left( \frac{\delta + \delta^{-1}}{2}\right) = \left(\frac{\delta + \delta^{-1}}{2} \right)\left(\frac{\delta^{j-1} + \delta^{-(j-1)}}{2}  \right) - \frac{\delta^{j-2} + \delta^{-(j-2)}}{2} = \frac{\delta^{j} + \delta^{-j}}{2},
    \end{aligned}
    $$
    concluding the proof.
\end{proof}

\begin{lemma}[Approximation of the integer spectrum~{\cite[Lemma 3]{OAI:Product-projection-localization-and-the-QAC0-parity-lower-bound-September-24-2026}}]
\label{lemma:approximate_integer_spectrum}
    For any $a, b, u \in \R$ such that $0 < a < b$ and $u > \frac{1}{2}(a + b)$, for all sufficiently large $n$ there exists a polynomial $p \in \R[x]$ that satisfies
    $$
    p(0) = 1, \quad \deg p \leq n^u, \quad W_n(p) \leq e^{n^u}; \quad \forall x \in \{1, 2, \dots, \lceil n^b \rceil \}, \quad |p(x)| \leq e^{-n^a}.
    $$
\end{lemma}

\begin{figure}
    \centering
\includegraphics[width = 0.6\linewidth]{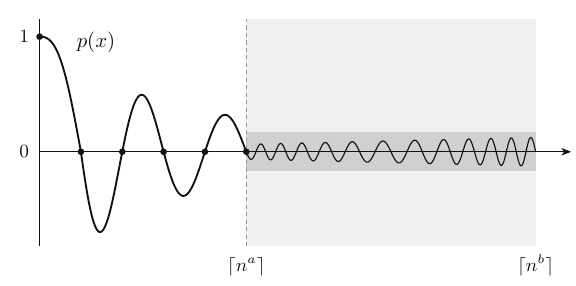}
    \caption{\textbf{Illustration of the zero-projection approximation polynomial $p$.}}
    \label{fig:approximation_polynomial}
\end{figure}

The main idea of~\cref{lemma:approximate_integer_spectrum} is that we are to find an appropriate $p$ such that $p(D)$ approximates the potentially large-support projection $[D = 0]$ on a controlled spectral range and expands into small-support product projections, so that we apply the localization arguments to them by terms. The construction combines the exact interpolation with approximation elsewhere, in a similar vein to the approximate inclusion-exclusion\footnote{
For the target $D = \sum_j q_j$ with commuting projections $\{q_j\}_j$, the zero-space projection $[D = 0] = \prod_{j} (\id - q_j) = \sum_{S} (-1)^{|S|} \prod_{i \in S}(\id - q_i)$ via the inclusion-exlusion principle.
}~\cite{Kahn1996}. The proof idea is as follows: to suppress the pointwise norm of $p$ at integer points $\{1, 2, \dots, R\}$ with $R \coloneqq \lceil n^b \rceil$, we set the intermediate point $r = \lceil n^a \rceil$ and choose a root factor that vanishes at $\{1, 2, \dots, r\}$, plus a Chebyshev factor that suppresses its growth on $[r, R]$.

\begin{proof}[Proof of~\cref{lemma:approximate_integer_spectrum}]
    We take steps to construct the polynomial.
    \paragraph{Setting up the parameters.} Here we put parameters
    $$
    r = \lceil n^a \rceil, \quad R = \lceil n^b \rceil, \quad \ell = \lceil 2 \sqrt{Rr} \log R \rceil.
    $$
    As $r \leq 2n^a$ and $R \geq n^b$ we may assume $R \geq 2r$ and $R \geq 2$ for sufficiently large $n$.

    \paragraph{The root factor.} We use the conventional interpolation $F(x) = \prod_{j=1}^r (1 - x/j)$ for the vanishing behavior at $\{1, 2, \dots, r\}$ with $\deg F   = r$. For each $x \in [r, R]$, we have 
    $$
    \left|F(x) \right| = \prod_{j=1}^r \left| 1 - \frac{x}{j}\right| = \prod_{j=1}^r \left(\frac{x}{j} - 1 \right) \leq \prod_{j=1}^r R = R^r.
    $$

    \paragraph{The Chebyshev factor.} Set $z(x) \coloneqq \frac{R + r - 2x}{R - r}$ subject to $z(r) = 1$ and $z(R) = -1$. $z(0) = \frac{R + r}{R - r} > 1$, and use the Chebyshev polynomial in~\cref{lemma:chebyshev_of_second_type}, we define the composite polynomial
    $$
    p(x) \coloneqq F(x) \cdot \frac{T_{\ell}(z(x))}{T_{\ell}(z(0))},
    $$
    which satisfies $|T_{\ell}(z(0))| \geq 1$ and $p(0) = 1$.

    \paragraph{Bounding the denominator from below.} Note that $z(0) = \frac{R + r}{R - r} = \frac{1 + r/R}{1 - r/R} $, and set $\delta = \frac{1 + \sqrt{r/R}}{1 - \sqrt{r/R}}$, then we have
    $$
    \begin{aligned}
    \frac{ \delta + \delta^{-1} }{2} &= \frac{\left(1 + \sqrt{\frac{r}{R}}\right)^2 + \left(1 - \sqrt{\frac{r}{R}}\right)^2}{2\left(1 - \frac{r}{R}\right)} = \frac{1 + \frac{r}{R}}{1 - \frac{r}{R}} = z(0), \\
    \log \left( \frac{1 + \sqrt{\frac{r}{R}}}{1 - \sqrt{\frac{r}{R}}}\right) &= \int^{\sqrt{\frac{r}{R}}}_0 \frac{2 \dd y}{1 - y^2} \geq 2 \sqrt{\frac{r}{R}}.
    \end{aligned}
    $$
    Therefore, by~\cref{lemma:chebyshev_of_second_type} and $\ell \geq 2 \sqrt{R r} \log R$ by our construction,
    $$
    T_{\ell}(z(x)) = T_{\ell} \left( \frac{ \delta + \delta^{-1} }{2}\right) \geq \frac{1}{2} \delta^{\ell} \geq \frac{1}{2} e^{2 \ell \sqrt{\frac{r}{R}}} \geq \frac{1}{2} \exp\left( 4 \sqrt{R r} \cdot \sqrt{\frac{r}{R}} \log R \right) = \frac{1}{2} R^{4r}.
    $$
    \paragraph{Approximation error.} By construction $p$ would vanish at $\{1, 2, \dots, r\}$, while for $x \in [r, R]$, we have $z(x) \in [-1, 1]$, so by~\cref{lemma:chebyshev_of_second_type}, $|T_{\ell}(z(x))| \leq 1$ there, and 
    $$
    \left|p(x) \right| = \left|F(x) \right| \cdot \frac{|T_{\ell}(z(x))|}{|T_{\ell}(z(0))|} \leq \frac{R^r}{\frac{1}{2} R^{4r}} = 2R^{-3r} \leq e^{\log 2 - 3 n^a \log R} \leq e^{-n^{a}}.
    $$
    \paragraph{Bounding the degree and WCN.} Note that $\deg p \leq \deg F + \deg T_{\ell} = r + \ell$, and by~\cref{lemma:property_of_WCN}, 
    $$
    W_n(F) \leq \prod_{j=1}^r W_n\left(1 - \frac{(\cdot)}{j} \right) = \prod_{j=1}^r \left( 1 + \frac{n}{j} \right) \leq (1 + n)^{r}.
    $$
    And for $W_n(T_{\ell}(z))$, note that $W_n(z) = \frac{R + r}{R - r} + \frac{2n}{R - r} \leq 2n + 3$, we claim that $W_n(T_j(z)) \leq (4n + 7)^j$ for all $j$, since for $j = 0, 1$ we have $W_n(T_0(z)) = 1$ and $W_n(T_1(z)) = W_n(z) \leq 2n + 3 < 4n + 7$, and inductively, by subadditivity,
    $$
    W_n(T_{j+1}(z)) \leq 2 W_n(z) W_n(T_{j}(z)) + W_n(T_{j-1}(z)) \leq 2 (2n + 3) (4n + 7)^{j} + (4n + 7)^{j-1} < (4n + 7)^{j + 1},
    $$
    since $(4n+7)^2 - 2(2n + 3)(4n + 7) = 2(2n + 3) > 0$, then we have again by~\cref{lemma:property_of_WCN},
    $$
    W_n(p) = W_n\left( F \cdot \frac{T_{\ell}(z)}{T_{\ell}(z(0))} \right) \leq W_n(F) W_n(T_{\ell}(z)) \leq (1 + n)^{r} (4n + 7)^{\ell}.
    $$
    \paragraph{Putting everything together.} The asymptotics read $\deg p \leq r + \ell = \bigo(n^a) + \bigo(\sqrt{n^{a + b}} \cdot b \log n)) = \bigo\left(n^{\frac{a + b}{2}} \log n\right)$, and the WCN
    $$
    \log W_n(p) \leq r \log (1 + n) + \ell \log (4 n+ 7) = \bigo\left(n^{\frac{a + b}{2}}  \log n\right).
    $$
    Taking the exponent on both sides concludes the proof.
\end{proof}

\subsubsection{The case of depth zero}
We now prove the base hypothesis $(\mathbf{H}_0)$ in~\cref{thm:main_coupling_localization_theorem}.
\begin{lemma}[{\cite[Lemma 4]{OAI:Product-projection-localization-and-the-QAC0-parity-lower-bound-September-24-2026}}]
\label{lemma:reduction_base_case}
    Let $M$ be a count, and $Q$ be a product projection with no circuit propagation. Then for every $r > 0$, it holds that
    $$
    \left\| [M \geq r] Q [M = 0] \right\|_{\infty}^2 \leq 2^{-r}.
    $$
\end{lemma}

\begin{proof}[Proof of~\cref{lemma:reduction_base_case}]
    We write explicitly the expression of $M = \sum_{i \in S} (\id - \ps{v_i})_i$, and $Q$ has expression $Q = \bigotimes_{i \in T} \ps{w_i} \otimes \id_{T^c}$. We start with computing $\| [M \geq r] Q \ket{\psi} \|_2^2$ for unit vectors for some $\ket{\psi} = \bigotimes_{i \in S} \ket{v_i} \otimes \ket{\eta}$ in the image of $[M = 0]$, that is, $\ket{\eta} \in \mathcal{H}_{S^c}$. Applying $Q$ to it yields
    $$
    \begin{aligned}
    Q \ket{\psi} &= \left(\bigotimes_{i \in T} \ps{w_i} \otimes \id_{T^c} \right) \bigotimes_{j \in S} \ket{v_j} \otimes \ket{\eta} \\
    &= \left( \bigotimes_{i \in S \cap T} \ps{w_i} \otimes \bigotimes_{k \in T \setminus S} \ps{w_k} \otimes \id_{T^c} \right) \left( \bigotimes_{j \in S \cap T} \ket{v_j} \otimes \bigotimes_{\ell \in S \setminus T} \ket{v_{\ell}} \otimes \ket{\eta} \right) \\
    & = \prod_{i \in S \cap T} \braket{w_i | v_i} \cdot \bigotimes_{i \in S \cap T } \ket{w_i} \otimes \bigotimes_{\ell \in S \setminus T} \ket{v_{\ell}} \otimes \underbrace{\left( \left( \bigotimes_{j \in T \setminus S} \ps{w_j} \otimes \id_{S^c \cap T^c} \right) \ket{\eta}  \right)}_{\mathbf{w}_{S, T}}
    \end{aligned}
    $$
    For each $i \in S \cap T$, choose $ \ket{v_i^\perp}$ so that $\id_i = \ps{v_i} + \ps{v_i^\perp}$. Then $\ket{w_i} = \braket{v_i | v_i} \ket{v_i} + \braket{v_i^\perp | w_i} \ket{v_i^\perp}$, and we can expand the terms to have
    $$
    \bigotimes_{i \in S \cap T } \ket{w_i} = \bigotimes_{i \in S \cap T } \left( \braket{v_i | v_i} \ket{v_i} + \braket{v_i^\perp | w_i} \ket{v_i^\perp} \right) = \sum_{F \subseteq S \cap T} \prod_{i \in F} \braket{v_i^\perp | w_i} \prod_{i \in (S \cap T) \setminus F } \braket{v_i | w_i} \cdot \bigotimes_{i \in F} \ket{v_i^\perp} \otimes \bigotimes_{i \in (S \cap T) \setminus F} \ket{v_i}.
    $$
    So they combine to yield
    $$
    Q \ket{\psi} = \prod_{i \in S \cap T} \braket{w_i | v_i} \cdot \sum_{F \subseteq S \cap T} \prod_{i \in F} \braket{v_i^\perp | w_i} \prod_{i \in (S \cap T) \setminus F } \braket{v_i | w_i} \cdot \bigotimes_{i \in F} \ket{v_i^\perp} \otimes \bigotimes_{i \in S  \setminus F} \ket{v_i} \otimes \mathbf{w}_{S, T}.
    $$
    As $(\id_i - \ps{v_i}) \ket{v_i} = 0$ and $(\id_i - \ps{v_i}) \ket{v_i^\perp} = \ket{v_i^\perp}$, the summand indexed by $F$ has count $|F|$, so $[M \geq r]$ keeps exactly the terms above the threshold, that is, $|F| \geq r$. Therefore,
    $$
    [M \geq r] Q \ket{\psi} = \prod_{i \in S \cap T} \braket{w_i | v_i} \cdot \sum_{F \subseteq S \cap T: |F| \geq r}\prod_{i \in F} \braket{v_i^\perp | w_i} \prod_{i \in (S \cap T) \setminus F } \braket{v_i | w_i} \cdot \bigotimes_{i \in F} \ket{v_i^\perp} \otimes \bigotimes_{i \in S  \setminus F} \ket{v_i} \otimes \mathbf{w}_{S, T}.
    $$
    Therefore, by orthogonality, we split $S \cap T = F \cup ((S \cap T) \setminus F)$ and then
    $$
    \begin{aligned}
    \left\| [M \geq r] Q \ket{\psi} \right\|_2^2 &= \left\| \mathbf{w}_{S, T} \right\|_2^2 \cdot \sum_{F \subseteq S \cap T: |F| \geq r} \prod_{i \in F} \left| \braket{w_i | v_i}  \right|^2 \left| \braket{v_i^\perp | w_i} \right|^2 \cdot \prod_{i \in (S \cap T) \setminus F} \left| \braket{w_i | v_i} \right|^4 \\
    &\leq \sum_{F \subseteq S \cap T: |F| \geq r} \prod_{i \in F} \left| \braket{w_i | v_i}  \right|^2 \left| \braket{v_i^\perp | w_i} \right|^2 \cdot \prod_{i \in (S \cap T) \setminus F} \left| \braket{w_i | v_i} \right|^4.
    \end{aligned}
    $$
    And since $|F| \geq r$, we count the multiplicities and use $\left| \braket{v_i^\perp | w_i} \right|^2 + \left| \braket{w_i | v_i}  \right|^2 = 1$ to obtain
    $$
    \begin{aligned}
        \left\| [M \geq r] Q \ket{\psi} \right\|_2^2 &\leq \sum_{F \subseteq S \cap T: |F| \geq r} \prod_{i \in F} \left| \braket{w_i | v_i}  \right|^2 \left| \braket{v_i^\perp | w_i} \right|^2 \cdot \prod_{i \in (S \cap T) \setminus F} \left| \braket{w_i | v_i} \right|^4 \\
        &\leq 2^{-r} \sum_{F \subseteq S \cap T} 2^{|F|} \prod_{i \in F} \left| \braket{w_i | v_i}  \right|^2 \left| \braket{v_i^\perp | w_i} \right|^2 \cdot \prod_{i \in (S \cap T) \setminus F} \left| \braket{w_i | v_i} \right|^4 \\
        &= 2^{-r} \prod_{i \in S \cap T} \left( \left| \braket{w_i | v_i} \right|^4 + \left| \braket{w_i | v_i}  \right|^2 \left| \braket{v_i^\perp | w_i} \right|^2 \right) \\
        &= 2^{-r} \prod_{i \in S \cap T} \left( 1 - \left| \braket{v_i^\perp | w_i} \right|^2 \right) \leq 2^{-r}.
    \end{aligned}
    $$
    Finally, the assertion follows from the definition:
    $$
    \left\| [M \geq r] Q [M = 0] \right\|_{\infty}^2 = \sup_{\substack{\ket{\psi} \in \mathrm{im}([M = 0]) \\ \|\ket{\psi}\|_2^2 = 1 }} \left\| [M \geq r] Q \ket{\psi} \right\|_2^2 \leq 2^{-r},
    $$
    as desired.
\end{proof}

\begin{corollary}
\label{corollary:base_case_localization}
    The base case $(\mathbf{H}_0)$ holds.
\end{corollary}

\begin{proof}[Proof of~\cref{corollary:base_case_localization}]
    Take the unitary $U \in \U_0(n)$, the operator $U [D = 0]U^\dagger$ is a product projection when $U$ consists of solely single-qubit unitaries, and $[D = 0] = \bigotimes_{i \in T} \ps{w_i}$. Therefore, we take $Q = U [D = 0] U^\dagger$ and $r = n^t$ in the bound of~\cref{lemma:reduction_base_case} gives
    $$
    \left\| [M \geq r] U [D = 0] U^\dagger [M = 0] \right\|_{\infty} \leq 2^{-\frac{n^t}{2}} = e^{ -\frac{\log 2}{2} n^t } \leq e^{-n^s}
    $$
    for every $t > s$. This finishes the proof.
\end{proof}

\subsubsection{Shifting from zero count to low count}
Now we relax the setting of~\cref{lemma:reduction_base_case} by lifting its spectrum cutoff a little bit. Instead of setting the boundary as the zero count, we instead consider the coupling between two spectra that are sufficiently separated for an intermediate state from $\qac$ circuit to be weak, as shown in the following lemma.

\begin{lemma}[Low-count propagation of $\qac$ circuit]
\label{lemma:low_count_propagation}
    For $d \geq 1$, assume that the hypothesis $(\mathbf{H}_{d - 1})$ holds. Then we fix $\alpha, s \geq 0$ and $\beta \geq \max\{\alpha, s\}$, for all sufficiently large $n$, take $U \in \U_{d - 1}(n)$, count $M$, and a product projection $A$, then
    $$
    \left\| \left[ M \geq n^{\beta} \right] U A U^\dagger \left[ M < n^{\alpha} \right] \right\|_{\infty} \leq e^{-n^s}.
    $$
\end{lemma}

\begin{proof}[Proof of~\cref{lemma:low_count_propagation}]
    Recall the subset decomposition of the count $M$. We can reformulate
    $$
    \left[ M \geq n^{\beta} \right] = \sum_{F \subseteq S: |F| \geq n^{\beta}} P_F, \quad \left[ M < n^{\alpha} \right] = \sum_{F \subseteq S: |F| < n^{\alpha}} P_F.
    $$
    Since $(\mathbf{H}_{d-1})$ implies $\Loc_{d-1}(s', \beta')$ holds for any pairs $s' < \beta'$, we take them to satisfy $\max\{\alpha, s\} < s' < \beta' < \beta$. Then can use~\cref{prop:pattern_decomposition} to obtain that for any $F$ where $|F| < n^{\alpha}$, 
    $$
    \left[ M \geq n^{\beta} \right] \preceq \left[ M^F \geq n^{\beta} - n^{\alpha} \right] \preceq \left[M^F \geq n^{\beta'}  \right].
    $$
    So that we have an $F$-independent threshold, and then by $\Loc_{d-1}(s', \beta')$, since $M^F$ is also a count,
    $$
    \begin{aligned}
    \left\| \left[ M \geq n^{\beta} \right]U A U ^\dagger \cdot P_F \right\|_{\infty} &= \left\| \left[ M \geq n^{\beta} \right]U A U ^\dagger \left[M^F = 0 \right] \right\|_{\infty} \\
    &\leq \left\| \left[ M^F \geq n^{\beta'} \right]U A U ^\dagger \left[M^F = 0 \right] \right\|_{\infty} \leq e^{-n^{s'}}.
    \end{aligned}
    $$
    Therefore, by the triangle inequality, we apply these to all components of $M$ to obtain
    $$
    \begin{aligned}
    \left\| \left[ M \geq n^{\beta} \right]U A U ^\dagger  \left[ M < n^{\alpha} \right] \right\|_{\infty} &= \left\| \left[ M \geq n^{\beta} \right]U A U ^\dagger \cdot \sum_{F \subseteq S: |F| < n^{\alpha} } P_F  \right\|_{\infty} \\
    &\leq \sum_{F \subseteq S: |F| < n^{\alpha}}\left\| \left[ M \geq n^{\beta} \right]U A U ^\dagger \cdot P_F \right\|_{\infty} \\
    &\leq \sum_{F \subseteq S: |F| < n^{\alpha}} e^{-n^{s'}} \leq (1 + n)^{\lceil n^{\alpha} \rceil} e^{-n^{s'}} \\
    &=\sum_{j = 0}^{\lceil n^{\alpha} \rceil} \binom{n}{j} e^{-n^{s'}} \leq (1 + n)^{\lceil n^{\alpha} \rceil} e^{-n^{s'}} = e^{ \lceil n^{\alpha} \rceil \log(n + 1) - n^{s'} } \leq e^{-n^{s}},
    \end{aligned}
    $$
    for sufficiently large $n$. This finishes the proof.
\end{proof}

\subsubsection{Removing a single layer}
\Cref{lemma:low_count_propagation} shows that the depth-$(d-1)$ coupling upper bound remains applicable to inputs lying in the intermediate low-count subspaces. We now use this fact to control the contribution of the terms arising from the additional reflection layer, thereby completing the inductive step from depth $d-1$ to depth $d$ for product projections with small support.

\begin{lemma}[Small-support depth reductions~{\cite[Lemma 6]{OAI:Product-projection-localization-and-the-QAC0-parity-lower-bound-September-24-2026}}]
\label{lemma:small_support_reduction}
    For any $d \geq 1$, assume that $(\mathbf{H}_{d - 1})$ holds. Then for $u, w \geq 0$ and $t \geq \max\{u, w\}$, when $n$ is sufficiently large, it holds that
    $$
    \left\| \left[ M \geq n^t \right] U AU^\dagger \left[  M = 0\right] \right\|_{\infty} \leq e^{-n^w}
    $$
    for every $U \in \U_d(n)$, every count $M$, and every product projection $A$ subject to $|\supp(A)| \leq n^{u}$.
\end{lemma}

\begin{proof}[Proof of~\cref{lemma:small_support_reduction}]
    We invoke the canonical expression of $\qac$ circuit actions in~\cref{eqn:canonical_qac_circuit}, that for each $U \in \U_d(n)$, there exists a $V \in \U_{d-1}(n)$ such that $U = V R_1 L_0$. Since the reflection layer satisfies $R_1^\dagger = R_1$ we have $UAU^\dagger = VR_1^\dagger (L_0 A L_0^\dagger) R_1 V^\dagger = VR_1 (L_0 A L_0^\dagger) R_1 V^\dagger$. Since $A$ is a product projection, so is $L_0 A L_0^\dagger$ with $\supp(L_0 A L_0^\dagger) = \supp(A)$. It suffices to consider those gates in reflection layer $R_1$ where $\supp(R) \cap \supp(A) \neq \varnothing$. Denote $k \coloneqq |\supp(A)| \leq n^{u}$. We write the reflections in $R_1$ that intersects with $A$ as $\id - 2P_1, \id - 2P_2, \dots, \id - 2P_{k'}$ (cf.~\cref{prop:toffoli_composite_reformulation}) subject to $k \leq k'$ (as $|\supp(A)| \leq k$). For a subset of them say $J \subseteq [k']$ we write the reflection product $P_J \coloneqq \prod_{j \in J} P_j$ with the convention that $P_{\varnothing} \coloneqq \id$, then we expand these reflections to obtain
    \begin{equation}
    \label{eqn:evolved_operator_reformulation}
    \begin{aligned}
        UAU^\dagger &= V \left( \prod_{j = 1}^{k'} \left(\id - 2 P_j\right) \right) L_0 A L_0^\dagger \left( \prod_{j = 1}^{k'} \left(\id - 2 P_j\right) \right) V^\dagger \\
        &= V \left( \sum_{J \subseteq [k']} (-2)^{|J|} P_J \right) L_0 A L_0^\dagger \left( \sum_{J' \subseteq [k']} (-2)^{|J'|} P_{J'} \right) V^\dagger \\
        &= \sum_{J, J' \subseteq [k']} (-2)^{|J| + |J'|} V P_J L_0 A L_0^\dagger P_{J'} V^\dagger \\
        &= \sum_{J, J' \subseteq [k']} (-2)^{|J| + |J'|} \underbrace{\left(V P_J V^\dagger \right)}_{Q_1(J)} \underbrace{\left(V L_0 A L_0^\dagger V^\dagger \right)}_{Q_2} \underbrace{\left(V P_{J'} V^\dagger \right)}_{Q_3(J')}.
    \end{aligned}
    \end{equation}
    And for a fixed pair of $J, J'$ we suppress the notations. Each of $Q_1, Q_2, Q_3$ are product projection conjugated by a $\U_{d-1}(n)$ $\qac$ unitary. We assume without loss of generality that $t \leq 1$ (else $\left[M \geq n^t \right] = 0$ since $M \preceq n \id$), and we choose some $w', \tau_1, \tau_2$ from $u, w, t$ such that
    $$
    \max\{u, w\} < w' < \tau_1 < \tau_2 < t.
    $$
    Then we can use the fact that for any $x$, $[M \geq x] + [M < x] = \id$ to reformulate 
    $$
    \begin{aligned}
    \left[M \geq n^t \right] Q_1 Q_2 Q_3 \left[ M = 0 \right] &= \left[M \geq n^t \right] Q_1  Q_2\left(  [M \geq n^{\tau_1}] + [M < n^{\tau_1}]\right)Q_3 \left[ M = 0 \right] \\
    &= \left[M \geq n^t \right] Q_1  Q_2 [M \geq n^{\tau_1}] Q_3 \left[ M = 0 \right] + \left[M \geq n^t \right] Q_1  Q_2[M < n^{\tau_1}]Q_3 \left[ M = 0 \right] \\
    &= \left[M \geq n^t \right] Q_1  Q_2 [M \geq n^{\tau_1}] Q_3 \left[ M = 0 \right] \\
    &\quad + \left[M \geq n^t \right] Q_1 \left( [M \geq n^{\tau_2}] + [M < n^{\tau_2}] \right) Q_2[M < n^{\tau_1}]Q_3 \left[ M = 0 \right] \\
    &= \left[M \geq n^t \right] Q_1  Q_2 [M \geq n^{\tau_1}] Q_3 \left[ M = 0 \right] \\
    &\qquad + \left[M \geq n^t \right] Q_1  [M \geq n^{\tau_2}] Q_2[M < n^{\tau_1}]Q_3 \left[ M = 0 \right] \\
    &\qquad + \left[M \geq n^t \right] Q_1[M < n^{\tau_2}]  Q_2[M < n^{\tau_1}]Q_3 \left[ M = 0 \right].
    \end{aligned}
    $$
    Therefore,
    \begin{equation}
    \begin{aligned}
    \left\| \left[M \geq n^t \right] Q_1 Q_2 Q_3 \left[ M = 0 \right] \right\|_{\infty} &\leq \left\|\left[M \geq n^t \right] Q_1  Q_2 [M \geq n^{\tau_1}] Q_3 \left[ M = 0 \right]  \right\|_{\infty} \\
    &\qquad + \left\| \left[M \geq n^t \right] Q_1  [M \geq n^{\tau_2}] Q_2[M < n^{\tau_1}]Q_3 \left[ M = 0 \right] \right\|_{\infty} \\
    &\qquad + \left\| \left[M \geq n^t \right] Q_1[M < n^{\tau_2}]  Q_2[M < n^{\tau_1}]Q_3 \left[ M = 0 \right] \right\|_{\infty} \\
    &\leq \left\| [M \geq n^{\tau_1}] Q_3 \left[ M = 0 \right]  \right\|_{\infty}  + \left\|  [M \geq n^{\tau_2}] Q_2[M < n^{\tau_1}] \right\|_{\infty} \\
    &\qquad + \left\| \left[M \geq n^t \right] Q_1[M < n^{\tau_2}] \right\|_{\infty} \leq e^{-n^{w'}} + e^{-n^{w'}} + e^{-n^{w'}} = 3e^{-n^{w'}}.
    \end{aligned}
    \end{equation}
    Here the bounds originates from $\Loc_{d-1}(w', \tau_1)$ and the others from~\cref{lemma:low_count_propagation} with parameters $(\alpha, s, \beta) = (\tau_1, w', \tau_2)$ and $(\tau_2, w', t)$, respectively. Apply this for all $J, J'$ in~\cref{eqn:evolved_operator_reformulation} then yields
    $$
    \begin{aligned}
    \left\| \left[M \geq n^t \right] UAU^\dagger [M = 0] \right\|_{\infty} &= \left\| \sum_{J, J' \subseteq [k']} (-2)^{|J| + |J'|} \left[M \geq n^t \right] Q_1(J) Q_2 Q_3(J')  [M = 0] \right\|_{\infty} \\
    &\leq \sum_{J, J' \subseteq [k']} 2^{|J| + |J'|} \left\|  \left[M \geq n^t \right] Q_1(J) Q_2 Q_3(J')  [M = 0] \right\|_{\infty} \\
    &\leq \sum_{J, J' \subseteq [k']} 2^{|J| + |J'|} \cdot 3 e^{-n^{w'}} = 3 \cdot 9^{k'} e^{-n^{w'}} \leq 3 \cdot 9^{k} e^{-n^{w'}} \\
    &\leq 3 \exp\left( \log 9 \cdot n^{u} - n^{w'} \right) \leq e^{-n^w},
    \end{aligned}
    $$
    for some sufficiently large $n$. This completes the proof.
\end{proof}

\subsubsection{Bootstrapping the parameters}
\label{sec:boostrapping_parameters}
Now we invoke the induction hypothesis $(\mathbf{H}_{d-1})$ to generalize the small-support argument in~\cref{lemma:small_support_reduction} to a larger-support one. Specifically, we approximate the globally supported projection $[D = 0]$ by an operator-valued polynomial $p(D)$ (see~\cref{lemma:approximate_integer_spectrum}), following the key idea of Anshu, Breuckmann, and Nirkhe~\cite{anshu2023nlts} for $\mathsf{QNC}$ circuits and of Anshu, Dong, Ou, and Yao~\cite{10.1145/3717823.3718189} for $\qac$ circuits. Each term in the expansion of $p(D)$ acts on at most $n^u$ qubits, so~\cref{lemma:small_support_reduction} applies term by term. The approximation is accurate only on the low-count subspace of $D$, and the high-count component is controlled by the same coupling bound at a larger scale. Consequently, $\Loc_d(t, b)$ implies $\Loc_d(s, t)$ for suitable $s < t < b$, so the parameter thresholds $(u, w, t)$ can be bootstrapped into ones with broader range of applicability.

\begin{fact}
\label{fact:intermediate_parameters}
    Suppose $(s, t, b)$ satisfies $0 \leq s < t < b < 2t - s$, then there exists $(a, u, w)$ that satisfies
    $$
    s < a < 2t - b, \quad \frac{a + b}{2} < u < w < t,
    $$
    and that $0 < a < b$, $u > \frac{1}{2}(a + b)$, $t > \max\{u, w\}$. The inequality chain finally gives $0 \leq s < a < u  <w < t < b$.
\end{fact}

\begin{figure}[tbp!]
    \centering
    \includegraphics[width=\linewidth]{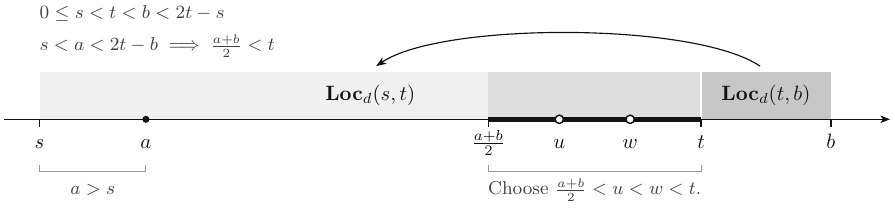}
    \caption{\textbf{Boostrapping the truncation-decay dependence via Chebyshev polynomials.}}
    \label{fig:boostrapping_parameters}
\end{figure}

\begin{lemma}[Removing small-support requirement~{\cite[Lemma 7]{OAI:Product-projection-localization-and-the-QAC0-parity-lower-bound-September-24-2026}}]
\label{lemma:removing_small_support_assumption}
    As illustrated in~\cref{fig:boostrapping_parameters}. Suppose $(s, t, b)$ satisfies $0 \leq s < t < b < 2t - s$, given that $(\mathbf{H}_{d-1})$ holds, then $\Loc_{d}(t, b)$ implies $\Loc_d(s, t)$.
\end{lemma}

\begin{proof}[Proof of~\cref{lemma:removing_small_support_assumption}]
    Recall from the definition that we are guaranteed from $\Loc_d(t, b)$ that for any counts $M, D$ and every $V \in \U_d(n)$, it holds that
    $$
    \left\| \left[M \geq n^b \right] V [D = 0] V^\dagger \left[ M = 0 \right] \right\|_{\infty} \leq e^{-n^t}.
    $$
    We now derive $\Loc_d(s,t)$. We choose the parameters as in~\cref{fact:intermediate_parameters}, that $s < a < 2t - b$ guarantees the pairs of $(u, w)$ that $\frac{a + b}{2} < u < w < t$. Take the Chebyshev polynomial $p$ we constructed in~\cref{lemma:approximate_integer_spectrum} that transforms the potentially large-support operator $[D = 0]$ into a series of small-support ones on the low-count subspace. The high-count components are correspondingly controlled by the high-count subspace. Recall that
    $$
    p(x) = \sum_{k} c_k x^k \colon \quad p(0) = 1, \quad \deg(p) \leq n^u, \quad W_n(p) \leq e^{n^u}, \quad \forall x \in \{1, 2, \dots, \lceil n^b \rceil \}, \quad |p(x)| \leq e^{-n^{a}}.
    $$
    Then it approximates $[D = 0]$ from $D$ well. For any $U \in \U_d(n)$, set $C = UDU^\dagger$ so that $p(C) = Up(D) U^\dagger$, so instead $p(C)$ approximates $[C = 0]$. Then for the operator norm involved in $\Loc_d(s, t)$, it can be upper bounded by
    $$
    \begin{aligned}
        \left\| \left[ M \geq n^{t} \right] U[D = 0] U^\dagger \left[ M = 0 \right] \right\|_{\infty}^2 &= \left\| \left[ M \geq n^{t} \right] [C = 0] \left[ M = 0 \right]  \right\|_{\infty}^2 \\
        &= \left\| \left[ M \geq n^{t} \right] [C = 0] \left[ M = 0 \right] [C = 0] [M \geq n^{t}]  \right\|_{\infty}
        \\
        &\leq \left\| \left[ M \geq n^{t} \right] p(C) \left[ M = 0 \right] [C = 0] \left[M \geq n^t \right]  \right\|_{\infty} \\
        &\quad + \left\| \left[ M \geq n^{t} \right]  (p(C) - [C = 0]) \left[ M = 0 \right] [C = 0] \left[M \geq n^t \right] \right\|_{\infty} \\
       &\leq \left\| \left[ M \geq n^{t} \right] p(C) \left[ M = 0 \right] \right\|_{\infty} \\
       &\quad + \left\|(p(C) - [C = 0])\left[ M = 0 \right] [C = 0]  \right\|_{\infty}.
    \end{aligned}
    $$
    Note that by~\cref{fact:support_of_sum_of_rank_1_proj_powers} the number of terms involved in the expansion of $D^k$ is at most $n^k$ and has support size bounded by $k$ for any $k$. Therefore, using~\cref{lemma:small_support_reduction} with $k \leq n^{u}$, we have
    $$
    \begin{aligned}
        \left\| \left[ M \geq n^{t} \right] p(C) \left[ M = 0 \right] \right\|_{\infty} &= \left\|\left[ M \geq n^{t} \right] p(D) \left[ M = 0 \right] \right\|_{\infty} \\
        &=\left\| \sum_{k} c_k  \left[ M \geq n^{t} \right] D^k \left[ M = 0 \right]\right\|_{\infty} \\
        &\leq \sum_{k} |c_k| \left\| \left[ M \geq n^{t} \right] D^k \left[ M = 0 \right] \right\|_{\infty} \\
        &\leq \sum_{k} |c_k| n^{k} e^{-n^w} \leq W_n(p) e^{-n^w} \leq e^{n^{u} - n^w}.
    \end{aligned}
    $$
    Using $[C \geq n^b] + [C < n^b] = \id$, we have 
    $$
    \begin{aligned}
        \left\|(p(C) - [C = 0])\left[ M = 0 \right] [C = 0]  \right\|_{\infty} &= \left\| (p(C) - [C = 0])\left( \left[C \geq n^b + [C < n^b] \right] \right)\left[ M = 0 \right] [C = 0] \right\|_{\infty} \\
        &\leq \left\| (p(C) - [C = 0]) [C < n^b]  \left[ M = 0 \right] [C = 0] \right\|_{\infty} \\
        &\quad + \left\| (p(C) - [C = 0])\left[C \geq n^b \right]\left[ M = 0 \right] [C = 0] \right\|_{\infty} \\
        &\leq \left\| (p(C) - [C = 0]) [C < n^b] \right\|_{\infty} \\
        &\quad + \left\| p(C) - [C = 0] \right\|_{\infty} \left\| \left[C \geq n^b \right]\left[ M = 0 \right] [C = 0] \right\|_{\infty} \\
        &\leq \left\| (p(C) - [C = 0]) [C < n^b] \right\|_{\infty} \\
        &\quad + \left(\left\| p(C)  \right\|_{\infty} + \left\|[C = 0]\right\|_{\infty}\right) \left\| \left[C \geq n^b \right]\left[ M = 0 \right] [C = 0] \right\|_{\infty}.
    \end{aligned}
    $$
    Note that by the performance guaranteee of $p$ over $\{1, 2, \dots, \lceil n^b \rceil \}$, since $\spec(C) = \spec(D)$ and $D$ is a count,
    $$
    \begin{aligned}
    \left\| (p(C) - [C = 0]) [C < n^b] \right\|_{\infty} &= \max_{\lambda \in \spec(C): \lambda < n^b } \left| \mathbf{1}\{\lambda = 0\} - p(\lambda) \right| \\
    &= \max\left\{ \left|p(0) - 1\right|, \max_{\lambda \in \spec(D): 0< \lambda < n^b}|p(\lambda)| \right\} \leq e^{-n^{a}}.
    \end{aligned}
    $$
    Besides, $\|p(C)\|_{\infty} = \|p(D)\|_{\infty} = \|\sum_k c_k D^k\|_{\infty} \leq \sum_k |c_k| \|D\|_{\infty}^k \leq \sum_k |c_k| n^k = W_n(p) \leq e^{n^u}$ and $\|[C = 0]\|_{\infty} = 1$. Finally, the last component by $\Loc_d(t, b)$ satisfies
    $$
    \begin{aligned}
    \left\| \left[C \geq n^b \right]\left[ M = 0 \right] [C = 0] \right\|_{\infty} &= \left\|U \left[D \geq n^b \right]U^\dagger\left[ M = 0 \right] U [D = 0] U^\dagger \right\|_{\infty} \\
    &=  \left\|\left[D \geq n^b \right]U^\dagger\left[ M = 0 \right] U [D = 0]  \right\|_{\infty} \leq e^{-n^t},
    \end{aligned}
    $$
    since $U^\dagger \in \U_d(n)$. Putting everything together, we have
    \begin{equation}
    \label{eqn:coupling_upper_bound_Loc_d_s_t}
    \begin{aligned}
        \left\| \left[ M \geq n^{t} \right] U[D = 0] U^\dagger \left[ M = 0 \right] \right\|_{\infty}^2 &\leq \left\| \left[ M \geq n^{t} \right] p(C) \left[ M = 0 \right] \right\|_{\infty} \\
       &\quad + \left\|(p(C) - [C = 0])\left[ M = 0 \right] [C = 0]  \right\|_{\infty} \\
       &\leq e^{n^u - n^w} + e^{-n^a} + (1 + e^{n^u}) e^{-n^t} \\
       &\leq \frac{1}{3}e^{-2n^s} + \frac{1}{3} e^{-2n^s} + \frac{1}{3} e^{-2n^s} < e^{-2n^s},
    \end{aligned}
    \end{equation}
    where the last inequality is due to
    $$
    \begin{aligned}
        &\frac{e^{n^u - n^w}}{\frac{e^{-2n^s}}{3}} = 3e^{n^u(-n^{w-u} + 1) + 2n^s} < 3e^{n^s(-n^{w-u} + 3)} \xrightarrow{n \uparrow \infty} 0, \quad \frac{e^{-n^a}}{\frac{e^{-2n^s}}{3}} = 3 e^{n^{s}(2 - n^{a-s})} \xrightarrow{n \uparrow \infty} 0, \\
        &\frac{(1 + e^{n^u})e^{-n^t}}{\frac{e^{-2n^s}}{3}} \leq 6e^{n^{s}(-n^{t-s} + n^{u-s} + 2)} \xrightarrow{n \uparrow \infty} 0.
    \end{aligned}
    $$
    Since $U, M, D$ are taken arbitrarily, $\Loc_d(s, t)$ follows directly from~\cref{eqn:coupling_upper_bound_Loc_d_s_t}.
\end{proof}

\subsubsection{Concluding the proof}
\label{sec:covering_all_parameters_via_boostrapped_params}
\cref{lemma:removing_small_support_assumption} has provided us an approach to push forward to $\Loc_d(s, t)$ from $\Loc_d(t, b)$ along the way, so we hope that we can iteratively apply this to cover all the choices of parameters.

\begin{figure}
    \centering
    \includegraphics[width=\linewidth]{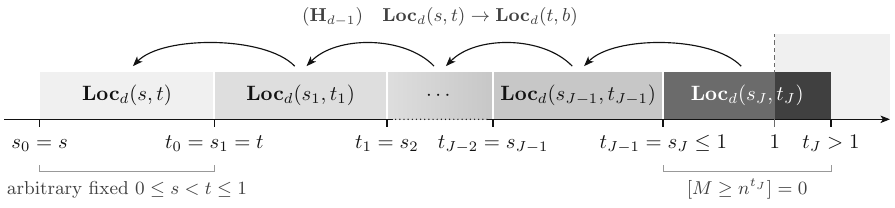}
    \caption{\textbf{Induction on the scale of applicability of $\Loc_d(\cdot, \cdot)$.}}
    \label{fig:qac0_scale_induction}
\end{figure}

\begin{remark}[Pushing up the range of applicability via an interval sequence]
\label{remark:pusing_up_the_range_of_applicability}
    As shown in~\cref{fig:qac0_scale_induction}. The $\Loc_d(t, b) \to \Loc_d(s, t)$ induction allows us to shift the interval of applicability all the way along the axis to apply it to arbitrarily chosen $(s, t)$ with $0 \leq s < t \leq 1$. 

    Now we demonstrate that there exists a sequence that applies such an interval covering. For any fixed $0 \leq s < t \leq 1$, set the parameter $\delta = (t - s)^2/100$, and define
    $$
    (s_0, t_0) = (s, t), \quad s_{i + 1} \coloneqq t_i, \quad t_{i + 1} = 2t_i - s_i - 3 \delta.
    $$
    For $K \coloneqq \lceil 2/(t - s) \rceil$ and any $i \in [K]$, this construction gives $t_i - s_i = 2t_{i-1} - s_{i-1} - 3 \delta - t_{i-1} = t_{i-1} - s_{i-1} - 3 \delta = \cdots = t_0 - s_0 - 3 \delta \cdot i = t - s - 3 \delta \cdot i \geq t - s - 6(t - s)/100 \geq (t - s) / 2$. Therefore, $t_i - s_i \geq (t- s)/2$ implies $t_K \geq s_K + (t-s)/2 \cdot K > 1$. Within the sequence let $J \leq K$ be the first index with $t_J > 1$ (cf.~\cref{fig:qac0_scale_induction}), for every $i \in [J - 1]$, it follows readily that $t_i > s_i$ and $t_{i+1} - t_i = t_i - s_i - 3 \delta > (t-s)/2 - 3(t-s)^2/100 \geq (t-s)(1/2 - 3/100) > 0$. Finally, $2t_i - s_i > t_{i + 1}$ by definition. Therefore, we have
    $$
    0 \leq s_i < t_i < t_{i + 1} < 2t_i - s_i,
    $$
    just as the parameter choices analogous to those in the inductions in~\cref{lemma:removing_small_support_assumption}.
\end{remark}

\begin{proof}[Proof of~\cref{thm:main_coupling_localization_theorem}]
    Recall the induction step $\Loc_d(t, b)$ with $s < t < b  <2t - b$ implies $\Loc_d(s, t)$. The induction step assuming $(\mathbf{H}_{d-1})$ goes as
    \begin{equation}
    \label{eqn:inducative_step}
\forall 0 \leq s < t \leq 1, \quad    \Loc_d(s, t) = \Loc_d(s_0, t_0) \Longleftarrow \Loc_d(s_0, t_0) \Longleftarrow \Loc_d(s_1, t_1) \Longleftarrow \cdots \Longleftarrow \Loc_d(s_J, t_J),
    \end{equation}
    where $\Loc_d(s_J, t_J)$ holds trivially since $[M \geq n^{t_J}] = 0$ so there is nothing to prove. So with the induction chain in~\cref{eqn:inducative_step}, we prove that $(\mathbf{H}_d)$ holds, so the hypothesis goes on and on to hold for every depth $d \in \N$ with corresponding depth threshold cutoff. This completes the proof.
\end{proof}

\subsection{A metrological lower bound for \texorpdfstring{$\qac$}{QAC} circuits}
\label{app:weighted-localization}
We start by defining an analogous coupling localization lemma to~\cref{thm:main_coupling_localization_theorem}, while we switch from controlling the transition out of the zero-subspace standalone rank-one tensor product projection $[M = 0]$ to that of an arbitrary sum-of-projections operator $[O \leq r]$ of a weighted count $O$. A direct consequence is that a $\qac^0$ circuit cannot achieve Heisenberg-limited scaling in its quantum Fisher information.

\begin{definition}[Weighted count]
\label{def:weighted_count}
    A weighted count on at most $m$ qubits is an operator
    \begin{equation}
    \label{eqn:weighted_count_canonical_form}
    O = \sum_{i \in S} \lambda_i q_i: \quad S \subseteq [n],~|S| \leq m, ~0 \leq \lambda_i \leq 1,~ q_i = (\id - \ps{v_i})_i.
    \end{equation}
    This count operator is diagonal in the pattern basis as per~\cref{prop:pattern_decomposition} with eigenvalue $\sum_{i \in F} \lambda_i$ for subset $F$. Therefore $0 \preceq O \preceq m\id$. For any $d \geq 0$, $1/2 < \gamma \leq 1$ and $0 < s \leq 2 \gamma - 1$, we denote
    $$
    \mathbf{Thick}_d(\gamma, s) \colon \quad \left\| [O \geq r + m^\gamma] U A U^\dagger [O \leq r] \right\|_{\infty} \leq e^{-m^s}
    $$
    for all sufficiently large $m$ and $n$ such that $m \leq n < m^c$ and $U$ generated by a depth-$d$ $\qac^0$ circuit, and product projection $A \in \C^{2^n \times 2^n}$ and weighted count $O$ and every $r \in \R$.

    We will write $(\mathbf{T}_d)$ for the statement that $\mathbf{Thick}_d(\gamma, s)$ holds for all $1/2 < \gamma \leq 1$ and $0 < s < 2 \gamma - 1$. Specifically, the threshold for $m = m(d, c, \gamma, s)$ reads
    \begin{equation}
    \label{eqn:threshold_of_qubit_num}
    m \geq \exp\left( \left( \frac{K_c}{\min\{s, 2 \gamma - 1 - s \} } \right)^{2^{d + 4}} \right).
    \end{equation}
\end{definition}

\begin{theorem}
\label{thm:fat_localization_lemma}
    $(\mathbf{T}_d)$ holds for every $d \in \N$.
\end{theorem}

\paragraph{Metrological state preparation on $\qac^0$ circuit, and the generator.} Suppose the probe state is prepared by the depth-$d$ unitary $\ket{\psi} = U \ket{0^n}$ with $U \in \U_d(n)$. The signal generation Hamiltonian is supported on $m$ qubits with the same condition as~\cref{def:weighted_count}, where there exists $c$ with $m \leq n < m^c$. The signal generator is given by the following local Hamiltonian
\begin{equation}
\label{eqn:local_Hamiltonian_expression}
H = \sum_{a} h_a, \quad \forall a, ~|\supp(h_a)| \leq k, \quad \max_i \sum_{a: i \in \supp(h_a)} \|h_a\|_{\infty} \leq g.
\end{equation}

\begin{corollary}
\label{corollary:no_large_QFI_state_on_QAC}
    For sufficiently large $m, n$ and every $c \geq 1$ such that $m \leq n < m^c$, there exists a constant $K_c$, where for a fixed $0 < \alpha \leq 1$, it holds that
    $$
    \cF_Q(\ket{\psi}, H ) \geq m^{1 + \alpha} \quad \implies \quad d \gtrsim \log \log \log m - \log \log \left( \frac{4K_c}{\alpha } \right) - \bigo(k).
    $$
\end{corollary}

\subsubsection{Small coupling among separated spectra}
\begin{figure}[tbp!]
    \centering
    \includegraphics[width=0.6\linewidth]{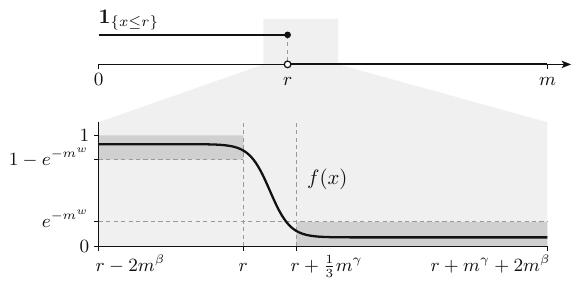}
    \caption{\textbf{Thresholding polynomial for spectrum suppression around $r$.}}
    \label{fig:threshold_polynomial_as_filter}
\end{figure}
The proof idea of the small-coupling lemma for largely separated spectra of a weighted count resembles OpenAI's bounded coupling lemma (recall~\cref{thm:main_coupling_localization_theorem}). Squaring as in OpenAI's low-coupling proof and then directly expanding the thick source band $[O \le r]$ can produce $2^{\Theta(m)}$ product projections, so summing the resulting term-wise bounds via the triangle inequality would overwhelm the stretched-exponential decay. Instead, we control the band on a spectral window by a filtering polynomial $f(O)^2$ (sketched in~\cref{fig:threshold_polynomial_as_filter}) whose total coefficient weight is small enough that the decay survives term-by-term application of the original lemma. We then bound the leakage outside the window using the induction hypothesis for larger band separations. We start by adapting the localization lemma and the polynomial construction from~\cref{sec:coupling_decaying_lemma} to a variant that also permits operations beyond the count operators.

\prepheading{The base case, and setting up the polynomials}

\begin{lemma}
\label{lemma:rescaling_bounds}
    Fix $d \geq 0$ and some $c \geq 1$, for each choice of parameters, the following bounds hold for sufficiently large $m$ and $m \leq n \leq m^c$:
    \begin{enumerate}
        \item For $0 < t < b$ and every $V \in \U_d(n)$, count $D$, and product projection $A$ would satisfy
        $$
        \left\| \left[ D \geq m^b\right] VAV^\dagger \left[ D = 0 \right] \right\|_{\infty} \leq e^{-m^t}.
        $$
        \item For $0 < a < b$ and some exponent $u > \frac{a + b}{2}$, there exists a polynomial $p \in \R[x]$ such that
        $$
        p(0) = 1, \quad \deg(p) \leq m^{u}, \quad W_n(p) \leq e^{m^u}, \quad \max_{k \in \{1, 2, \dots, \lceil m^b \rceil\} } |p(k)| \leq e^{-m^{a}}.
        $$
    \end{enumerate}
\end{lemma}

\begin{proof}[Proof of~\cref{lemma:rescaling_bounds}]
    It suffices to work out the scaling with the assumption that $m \leq n \leq m^c$. We pad the idle qubits with identity operators to $N \coloneqq \lceil m^c \rceil$ qubits so $n \leq N \leq 2m^c$. 

    For statement 1, we take $t/c < s' < t' < b/c$ with $N^{t'} \leq 2^{t'} m^{ct'} \leq m^{b}$. So the inequality via $\Loc_d(s', t')$ for padded $V \in \U_d(N)$ yields
    $$
    \left\| \left[D \geq m^b \right] VAV^\dagger \left[D \leq 0\right] \right\|_{\infty} \leq \left\| \left[D \geq N^{t'} \right] VAV^\dagger \left[D \leq 0\right] \right\|_{\infty} \leq e^{-N^{s'}} \leq e^{-m^t}.
    $$
    As for statement 2, we take some $u'$ with $(a+b)/(2c) < u' < u/c$ and take the polynomial same as that in~\cref{lemma:approximate_integer_spectrum} on $N$ qubits with exponents $(a, b, u)$ instead taken as $(a/c, b/c, u')$, then we have $p(0) = 1$ still, and 
    $$
    \deg(p) \leq N^{u'} \leq m^{u}, ~ W_n(p) \leq W_N(p) \leq e^{N^{u'}} \leq e^{m^u}, ~ \max_{x \in \{1, 2, \dots, \lceil m^n \rceil \} } |p(x)| \leq e^{-N^{\frac{a}{c}}} \leq e^{-(m^c)^{\frac{a}{c}}} = e^{-m^a},
    $$
    as desired.
\end{proof}

\begin{lemma}[A threshold polynomial]
\label{lemma:threshold_polynomial}
    For any $x_0 \in [-1, 1]$, $0 < \delta \leq 1$, $0 < \eta < 1/2$, there is a real polynomial of degree $\bigo(\delta^{-1 }\log(1/\eta))$ such that
    $$
    \forall x \in [-1, 1],~0 \leq f_0(x) \leq 1, \quad \forall x \in [-1, x_0 - \delta],~f_0(x) \geq 1 - \eta, \quad \forall x \in [x_0 + \delta, 1], ~f_0(x) \leq \eta.
    $$
\end{lemma}

\begin{proof}[Proof of~\cref{lemma:threshold_polynomial}]
    By~\cite[Lemma 25]{gilyen2019qsvt}, there exists a polynomial $P \in \R[x]$ of odd degree, such that it has degree $\deg(P) = \bigo(\delta^{-1}\log(1/\eta))$, and that
    $$
    \forall t \in [-2, 2], ~|P(t)| \leq 1, \quad \forall t \in [-2, 2] \setminus (-\delta, \delta),~\left| P(t) - \mathrm{sign}(t) \right| \leq \eta.
    $$
    Then we can define $f_0$ accordingly via
    $$
    f_0(x) \coloneqq \frac{1 - P(x - x_0)}{2}.
    $$
    Then for any $x \in [-1, 1]$ and $x_0 \in [-1, 1]$, $x - x_0 \in [-2, 2]$, then by construction $|P(x - x_0)| \leq 1$ so $|f_0(x)| \in [0, 1]$.

    For $x \leq x_0 - \delta$ we have $x - x_0 \leq -\delta$, so $P(x - x_0) \leq -1 + \eta$, and $f_0(x) \geq 1 - \eta / 2$. If $x \geq x_0 + \delta$, $P(x - x_0) \geq 1 - \eta$, so $f_0(x) \leq \eta / 2$. So the desired properties are satisfied. 
\end{proof}

\begin{lemma}[A window filter from the threshold polynomial]
\label{lemma:window_filter}
    Fix some choices of $1/2 < \gamma \leq \beta \leq 1$ and some $w > 0$ with $\ell \geq \beta - \gamma + w$. For sufficiently large $m$ and every $r \in [0, m]$, there exists a real polynomial $f$ such that with interval $I = [r - 2m^\beta, r + m^{\gamma} + 2 m^\beta]$, as shown in~\cref{fig:threshold_polynomial_as_filter}, it satisfies
    $$
    \forall x \in I,~0 \leq f(x) \leq 1, ~ \forall x \in I \cap (-\infty, r],~f(x) \geq 1 - e^{-m^w}, ~ \forall x \in I \cap \left[r + \frac{m^\gamma}{3}, \infty\right),~0 \leq f(x) \leq e^{-m^w},
    $$
    and the weighted local norm satisfies $W_m(f^2) \leq e^{m^{\ell}}$.
\end{lemma}

\begin{proof}[Proof of~\cref{lemma:window_filter}]
    We combine the construction of the thresholding polynomial and the canonical map from $I \to [-1, 1]$ via the stretching operation
    $$
    z(x) \coloneqq 2 \times \frac{x - \frac{r - 2m^{\beta} + r + m^{\gamma} + 2m^{\beta}}{2} }{|I|} = 2 \times \frac{x -r- \frac{1}{2} m^{\gamma} }{m^{\gamma} + 4 m^{\beta}} = \frac{x - \left(r + \frac{1}{2}m^{\gamma}\right)}{\frac{1}{2} m^{\gamma} + 2 m^{\beta}}.
    $$
    Then let $f_0$ be defined in~\cref{lemma:threshold_polynomial}, and we define the composite function $f(x) \coloneqq f_0 \circ z$ with midpoint $x_0 $ set as $x_0 = z\left(\frac{1}{2}(r + r + m^{\gamma}/3)\right) = z(r + m^{\gamma}/6)$. The half-width of the rescaled transition polynomial is given by
    $$
    \delta = x_0 - z(r) = z\left( r + \frac{1}{3} m^{\gamma} \right) - z(r) = \frac{ m^{\gamma}}{3m^{\gamma} + 12 m^{\beta}} \geq \frac{m^{\gamma}}{3m^{\beta} + 12m^{\beta}} = \frac{1}{15} m^{-(\beta - \gamma)}.
    $$
    Then by~\cref{lemma:threshold_polynomial} with these choices of $x_0$ and $\delta$, and with approximation error $\eta = e^{-m^w}$, the degree of $f$ satisfies
    $$
    \deg f_0 \leq \bigo\left(\frac{1}{\delta} \log\left( \frac{1}{\eta} \right)  \right) = \bigo\left( m^{\beta - \gamma} \cdot m^{w} \right) = \bigo\left( m^{w + \beta - \gamma} \right),
    $$
    and by the approximation assumption, as $z(x)$ maps $I$ to $[-1, 1]$, the value constraint of $f$ is satisfied. Therefore, if we expand $f_0$ on the Chebyshev polynomial basis (cf.~\cref{lemma:chebyshev_of_second_type}) with $f_0 = \sum_{j=0}^{\deg f_0} \alpha_j T_j$, and $f_0(\cos \theta) = \sum_{j=0}^{\deg f_0} \alpha_j T_j(\cos \theta) = \sum_{j=0}^{\deg f_0} \alpha_j \cos(j \theta)$, extracting the coefficient by orthogonality and using $f_0(\cos \theta) \in [-1, 1]$,
    $$
    \left| \alpha_k\right| = \left| \frac{2}{\pi} \int^{\pi}_0 f_0(\cos \theta) \cos(k \theta) \dd \theta \right| \leq \frac{2}{\pi} \int^{\pi}_0 |f_0(\cos \theta)| |\cos (k \theta)| \dd \theta \leq 2.
    $$
    Therefore, from the proof of~\cref{lemma:approximate_integer_spectrum} we know that $W_m(T_j \circ z) \leq (2W_m(z) + 1)^j$, and that 
    $$
    W_m(z) = W_m\left( \frac{x - \left(r + \frac{1}{2}m^{\gamma}\right)}{\frac{1}{2} m^{\gamma} + 2 m^{\beta}} \right) = \frac{m + r + \frac{1}{2}m^{\gamma}}{\frac{1}{2} m^{\gamma} + 2 m^{\beta}} \leq \frac{2m + \frac{1}{2} m^{\gamma}}{\frac{1}{2} m^{\gamma} + 2m^{\beta}} \leq \frac{2m + \frac{1}{2} m}{2m^{\beta}} = \frac{5}{4} m^{1 - \beta}.
    $$
    Therefore, combining with the coefficient bound, by subadditivity of WCN we have
    $$
    \begin{aligned}
        W_m(f^2) &\leq W_m(f)^2 \\
        &\leq \left( \sum_{j=0}^{\deg f_0} |\alpha_j| W_m(T_j \circ z) \right)^2 \\
        &\leq \left( \sum_{j=0}^{\deg f_0} |\alpha_j| \left( 2W_m(z) + 1 \right)^j \right)^2 \\
        &\leq \left( \sum_{j=0}^{\deg f_0} 2 \left( \frac{5}{4} m^{1 - \beta}\right)^j \right)^2 \\
        &\leq \left(2(\deg f_0 + 1)(4m)^{\deg f_0} \right)^2 = \bigo\left( m^{m^{w + \beta - \gamma}} \right) = \bigo\left( e^{  m^{w + \beta - \gamma} \log m} \right) = \bigo\left( e^{m^{\ell}} \right),
    \end{aligned}
    $$
    given that $\ell > w + \beta - \gamma$. This completes the proof.
\end{proof}

\prepheading{The base case and small-support concentration, revisited}
We now reproduce the concentration bound for the weighted count between separated spectra, similar to that of counts we have shown in the proof of~\cref{thm:main_coupling_localization_theorem}.

\begin{lemma}[The case of depth zero]
\label{lemma:based_case_for_weighted_count}
    Let $O$ be a weighted count as per~\cref{def:weighted_count} and $A$ be a product projection on at most $m$ qubits, for any real $r \in \mathbb{R}$ and any $y > 0$, it holds that
    $$
    \left\| \left[ O \geq r + y \right] A \left[ O \leq r \right] \right\|_{\infty} \leq e^{-\frac{y^2}{2m}}.
    $$
    Moreover, the hypothesis $(\mathbf{T}_0)$ holds.
\end{lemma}

\begin{proof}[Proof of~\cref{lemma:based_case_for_weighted_count}]
    We write explicitly $O = \sum_{i \in S} \lambda_i (\id - \ps{v_i})_i = \sum_{i \in S} \lambda_i q_i$, and $A = \bigotimes_{j \in T} \ps{w_j} \otimes \id_{T^c}$. For any $\tau > 0$ we have $e^{-\tau O} e^{\tau O} = \id$, therefore
    $$
    \begin{aligned}
        \left\| \left[ O \geq r + y \right] A \left[ O \leq r \right] \right\|_{\infty} &= \left\| \left[ O \geq r + y \right] e^{-\tau O} e^{\tau O} A e^{-\tau O} e^{\tau O} \left[ O \leq r \right] \right\|_{\infty} \\
        &\leq \left\| [O \geq r + y] e^{-\tau O} \right\|_{\infty}  \left\| e^{\tau O} [O \leq r] \right\|_{\infty} \left\| e^{\tau O} A  e^{-\tau O} \right\|_{\infty} \\
        &\leq e^{-\tau(r + y)} e^{\tau \cdot r} \left\| e^{\tau O} A  e^{-\tau O} \right\|_{\infty} = e^{-\tau y} \left\| e^{\tau O} A  e^{-\tau O} \right\|_{\infty}.
    \end{aligned}
    $$
    As for the pinched operator, since $e^{\pm \tau O}$ acts non-trivially only within $S$, we have
    $$
    \begin{aligned}
        \left\| e^{\tau O} A e^{-\tau O} \right\|_{\infty} &= \left\|e^{\tau \sum_{i \in S} \lambda_i q_i} \left( \bigotimes_{\ell \in T} \ps{w_\ell} \otimes \id_{T^c}\right) e^{-\tau \sum_{j \in S} \lambda_j q_j} \right\|_{\infty}\\
        &= \left\|\bigotimes_{i \in S \cap T} e^{\tau \lambda_i q_i} \ps{w_i} e^{-\tau \lambda_i q_i} \right\|_{\infty} = \prod_{i \in S \cap T} \left\|e^{\tau \lambda_i q_i} \ps{w_i} e^{-\tau \lambda_i q_i}  \right\|_{\infty} \\
        &= \prod_{i \in S \cap T} \left\| e^{\tau \lambda_i q_i} \ket{w_i}  \right\|_2 \left\| e^{-\tau \lambda_i q_i } \ket{w_i} \right\|_2.
    \end{aligned}
    $$
    Specifically, since $q_i^2 = q_i = q_i^\dagger$, expanding the norms give
    $$
    \begin{aligned}
    \left\| e^{x \lambda_i q_i} \ket{w_i} \right\|_2 &= \sqrt{\braket{w_i | e^{2x \lambda_i q_i} | w_i}} = \sqrt{\braket{w_i  | \sum_{j=0}^{\infty} (2x \lambda_i q_i)^j | w_i}} = \sqrt{(e^{2x \lambda_i} - 1)\braket{w_i | q_i | w_i} + 1}.
    \end{aligned}
    $$
    Therefore, we have 
    $$
    \begin{aligned}
    \left\| e^{\tau O} A e^{-\tau O} \right\|_{\infty} &= \prod_{i \in S \cap T} \sqrt{(e^{2 \tau \lambda_i} - 1)\braket{w_i | q_i | w_i} + 1} \sqrt{(e^{-2\tau \lambda_i} - 1)\braket{w_i | q_i | w_i} + 1} \\
    &= \prod_{i \in S \cap T} \sqrt{1 + 4 \braket{w_i | q_i | w_i}(1 - \braket{w_i | q_i | w_i}) \cdot \sinh^2(\tau \lambda_i)} \leq \prod_{i \in S \cap T} \cosh(\tau) \leq e^{\frac{1}{2}\tau^2 |S \cap T|} \leq e^{\frac{1}{2} m \tau^2}.
    \end{aligned}
    $$
    Then the coupling bound reads
    $$
    \begin{aligned}
        \left\| \left[ O \geq r + y \right] A \left[ O \leq r \right] \right\|_{\infty} &\leq e^{-\tau y + \frac{1}{2} m \tau^2} \leq e^{-\frac{y^2}{2m}}.
    \end{aligned}
    $$
    Finally, for any $U \in \U_0(n)$, $U A U^\dagger$ is a product projection again. To recover $(\mathbf{T}_0)$ we take $y = m^{\gamma}$, as it holds that
    $$
    \left\| \left[ O \geq r + m^{\gamma} \right] UA U^\dagger \left[ O \leq r \right] \right\|_{\infty} \leq e^{-\frac{m^{2\gamma}}{2m}} = e^{-\frac{1}{2} m^{2 \gamma - 1}} \leq e^{-m^s},
    $$
    for sufficiently large $m$ when $1/2 < \gamma \leq 1$ and $0 \leq s < 2\gamma - 1$. This proves $(\mathbf{T}_0)$.
\end{proof}

With this base case, we discuss the separated-spectra concentration result as an extension of~\cref{lemma:small_support_reduction} where the product projection takes a small support. 

\begin{lemma}[Concentration over small-support product projection]
\label{lemma:concentration_over_small_support}
    Fix $d \geq 1$, assume that $(\mathbf{T}_{d-1})$ holds. Then for any $u, w \geq 0$ with $\max\{u, w\} < 2 \gamma - 1$, when $n$ is sufficiently large, it holds that
    $$
    \left\| \left[ O \geq r + \frac{2}{3} m^{\gamma} \right] UAU^\dagger \left[ O \leq r\right] \right\|_{\infty} \leq e^{-m^{w}}
    $$
    for every $n$ with $m \leq n \leq m^c$, $U \in \U_{d}(n)$ and weighted count $O$ on at most $m$ qubits and $r \in \R$, $A$ is a product projection subject to $|\supp(A)| \leq m^u$.
\end{lemma}

\begin{proof}[Proof of~\cref{lemma:concentration_over_small_support}]
    Similar to the proof of~\cref{lemma:small_support_reduction}, we inherit the notation (specifically, from~\cref{eqn:evolved_operator_reformulation}) and have
    $$
    UAU^\dagger = \sum_{J, J' \subseteq [k']} (-2)^{|J| + |J'|} Q_1(J) Q_2 Q_3(J') =: \sum_{J, J' \subseteq [k']} (-2)^{|J| + |J'|} Q_1 Q_2 Q_3.
    $$
    Then we make use of the guarantee from $\mathbf{Thick}_{d-1}$, with choices of $\gamma', w'$ that $\max\{u, w\} \leq w' \leq 2\gamma' - 1 \leq 2 \gamma - 1$ in between. We then set $r_j = r + \frac{2}{9} m^{\gamma} \cdot j$ for $j \in \{0, 1, 2, 3\}$. Then
    $$
    \begin{aligned}
    \left\| \left[ O \geq r + \frac{2}{3} m^{\gamma} \right] UAU^\dagger \left[ O \leq r\right] \right\|_{\infty} &= \left\| \left[ O \geq r_3 \right] UAU^\dagger \left[ O \leq r_0\right] \right\|_{\infty} \\
    &=   \left\|\sum_{J, J' \subseteq [k']} \left[ O \geq r_3 \right] (-2)^{|J| + |J'|}  Q_1 Q_2 Q_3 \left[ O \leq r_0\right] \right\|_{\infty} \\
    &\leq \sum_{J, J' \subseteq [k']} 2^{|J| + |J'|}\left\| \left[ O \geq r_3 \right]   Q_1 Q_2 Q_3 \left[ O \leq r_0\right] \right\|_{\infty} \\
    &\leq 9^{k'} \max_{J, J' \subseteq [k']} \left\| \left[ O \geq r_3 \right]   Q_1 Q_2 Q_3 \left[ O \leq r_0\right] \right\|_{\infty}.
    \end{aligned}
    $$
    We by step insert the identity $[O > r_j] + [O \leq r_j] = \id$ and using $r_{j+1} - r_j = \frac{2}{9} m^{\gamma} \geq m^{\gamma'}$ for sufficiently large $m$ to obtain
    $$
    \begin{aligned}
        \left\| \left[ O \geq r_3 \right]   Q_1 Q_2 Q_3 \left[ O \leq r_0\right] \right\|_{\infty} &= \left\| \left[ O \geq r_3 \right]   Q_1 \left( [O \leq r_2] + [O > r_2] \right) Q_2 Q_3 \left[ O \leq r_0\right] \right\|_{\infty} \\
        &\leq \left\|[O \geq r_3] Q_1 [O \leq r_2] Q_2 Q_3 [O \leq r_0] \right\|_{\infty} \\
        &\quad + \left\| [O \geq r_3] Q_1 [O > r_2] Q_2 Q_3 [O \leq r_0] \right\|_{\infty} \\
        &\leq \left\| [O \geq r_3] Q_1 [O \leq r_2] \right\|_{\infty} \\
        &\quad + \left\|[O > r_2] Q_2 \left([O > r_1] + [O \leq r_1] \right) Q_3 [O \leq r_0]  \right\|_{\infty} \\
        &\leq \left\| [O \geq r_3] Q_1 [O \leq r_2] \right\|_{\infty} + \left\| [O > r_2] Q_2 [O > r_1]  Q_3 [O \leq r_0] \right\|_{\infty} \\
        &\quad + \left\| [O > r_2] Q_2 [O \leq r_1]  Q_3 [O \leq r_0] \right\|_{\infty} \\
        &\leq \left\| [O \geq r_3] Q_1 [O \leq r_2] \right\|_{\infty} + \left\|[O > r_1]  Q_3 [O \leq r_0]  \right\|_{\infty} + \left\| [O > r_2] Q_2 [O \leq r_1] \right\|_{\infty} \\
        &\leq \left\| [O \geq r_2 + m^{\gamma'}] Q_1 [O \leq r_2] \right\|_{\infty} + \left\|[O > r_0 + m^{\gamma'}]  Q_3 [O \leq r_0]  \right\|_{\infty} \\
        &\quad + \left\| [O > r_1 + m^{\gamma'}] Q_2 [O \leq r_1] \right\|_{\infty} \\
        &\leq e^{-w'} + e^{-w'} + e^{-w'} = 3e^{-w'}.
    \end{aligned}
    $$
    Therefore, since $k' \leq m^{u}$, the coupling is bounded via
    $$
    \left\| \left[ O \geq r + \frac{2}{3} m^{\gamma} \right] UAU^\dagger \left[ O \leq r\right] \right\|_{\infty} \leq 9^{k'} \cdot 3e^{-w'} = \exp\left( \log 9 \cdot m^u + \log 3 - m^{w'} \right) \leq e^{-m^w},
    $$
   for sufficiently large $m$ since $w' > \max\{u, w\}$. This completes the proof.
\end{proof}

\prepheading{Boostrapping via polynomial approximation}
Recall that in~\cref{sec:boostrapping_parameters} we push forward the thresholds of the parameters down by applying a composite of Chebyshev polynomial constructed in~\cref{lemma:approximate_integer_spectrum} and the indicator function presented in~\cref{lemma:threshold_polynomial}.

\begin{lemma}[Boostrapping the thresholds]
\label{lemma:boostrapping_thresholds}
    Fix any $d \geq 1$. Suppose $(\mathbf{T}_{d-1})$ holds, then for $1/2 < \gamma \leq \beta \leq 1$, assume that $\mathbf{Thick}_{d}(\beta, \theta)$ holds for some $\theta > 0$, then $\mathbf{Thick}_{d}(\gamma, s)$ holds for every $s$ with
    $$
    0 < s < 2 \gamma - 1 - (\beta - \gamma), \quad s + 2(\beta - \gamma) < \theta.
    $$
\end{lemma}

\begin{proof}[Proof of~\cref{lemma:boostrapping_thresholds}]
    Still we fix $m \leq n < m^{c}$ and $U \in \U_d(n)$, and a product projection $A = [D = 0]$ with a weighted count $O$ on at most $m$ qubits. To prove $\mathbf{Thick}_{d}(\gamma, s)$ we aim to prove that
    $$
    \left\| \left[ O \geq r + m^{\gamma} \right] U A U^\dagger \left[ O \leq r \right] \right\|_{\infty} \leq e^{-m^s}.
    $$
    Since $0 \preceq O \preceq m \id$ it suffices to take $0 \leq r \leq m - m^{\gamma}$. Recall~\cref{lemma:rescaling_bounds}, we take exponents such that
    $$
    s < a, \quad \frac{a + b}{2} < u < w < 2 \gamma -1, \quad (\beta - \gamma) + w < \ell < t < b, \quad \ell < \theta.
    $$
    Specifically, this can be achieved by taking some sufficiently small $h > 0$ and make these parameters ``gently separated'':
    $$
    a = s + h, \quad u = s + (\beta - \gamma) + 6h, \quad w = u + h, \quad \ell = w + (\beta - \gamma) + h, \quad t = \ell + h, \quad b = t + h.
    $$
    Then we consider the approximation of the weighted count's behavior over the interval $I = [r - 2m^{\beta}, r + m^{\gamma} + 2m^{\beta}]$ (recall~\cref{fig:threshold_polynomial_as_filter}) and the half integral $I' = [r + m^{\gamma}, r + m^{\gamma} + m^{\beta}]$ with $I' \subset I$. Applying $\mathbf{Thick}_d(\beta, \theta)$ yields
    $$
    \begin{aligned}
        &\left\| \left[ O > r + m^{\gamma} + m^{\beta} \right]  UAU^\dagger \left[ O \leq r\right] \right\|_{\infty} \leq e^{-m^\theta}, \\
        &\left\| \left[ O < r - 2m^{\beta} \right] UAU^\dagger \left[r + m^{\gamma} \leq O \leq r + m^{\gamma} + m^{\beta} \right] \right\|_{\infty} \\
        &\qquad \leq \left\| \left[ O < r - 2m^{\beta} \right] UAU^\dagger \left[r + m^{\gamma} \leq O \right] \right\|_{\infty} \leq e^{-m^{\theta}}, \\
        &\left\| \left[ O > r + m^{\gamma} + 2m^{\beta} \right] UAU^\dagger \left[r + m^{\gamma} \leq O \leq r + m^{\gamma} + m^{\beta} \right] \right\|_{\infty} \\
        &\qquad \leq \left\| \left[ O > r + m^{\gamma} + 2m^{\beta} \right] UAU^\dagger \left[O \leq r + m^{\gamma} + m^{\beta} \right] \right\|_{\infty} \leq e^{-m^{\theta}}.
    \end{aligned}
    $$
    Therefore, the target coupling can be bounded by
    $$
    \begin{aligned}
        \left\| \left[ O \geq r + m^{\gamma} \right] U A U^\dagger \left[ O \leq r \right] \right\|_{\infty} &= \bigg\|\left(\left[ r + m^{\gamma} \leq O \leq r + m^{\gamma} + m^{\beta}  \right] + \left[ O > r + m^{\gamma} + m^{\beta}    \right] \right) \\
        &\qquad U A U^\dagger \left(\left[r - 2m^{\beta} \leq O \leq r \right] + \left[ O < r - 2m^{\beta} \right]  \right)  \bigg\|_{\infty} \\
        &\le \left\|
[r+m^\gamma\le O\le r+m^\gamma+m^\beta]
UAU^\dagger [r-2m^\beta\le O\le r]
\right\|_{\infty}\\
&\quad+
\left\|
[r+m^\gamma\le O\le r+m^\gamma+m^\beta]
UAU^\dagger [O<r-2m^\beta]
\right\|_{\infty}\\
&\quad+
\left\|
[O>r+m^\gamma+m^\beta] UAU^\dagger[O\le r]
\right\|_{\infty} \\
&\leq \left\|
[r+m^\gamma\le O\le r+m^\gamma+m^\beta]
UAU^\dagger [r-2m^\beta\le O\le r]
\right\|_{\infty} + e^{-m^{\theta}} + e^{-m^{\theta}} \\
&= \left\|
[r+m^\gamma\le O\le r+m^\gamma+m^\beta]
UAU^\dagger [r-2m^\beta\le O\le r]
\right\|_{\infty} + 2e^{-m^{\theta}}.
    \end{aligned}
    $$
    Recall that $\gamma \leq \beta$, it suffices to control the first term that involves two separated bands with gap $m^{\gamma}$. Take $f$ from~\cref{lemma:threshold_polynomial} and recall that over $\left[r + \frac{1}{3} m^{\gamma}, r + m^{\gamma} + 2m^{\beta}\right]$ we have $|f|^2 \leq e^{-2m^{w}}$ and on $[r - 2m^{\beta}, r]$ we have $1 - e^{-m^w} \leq f \leq 1$. Then we have
    \begin{equation}
    \label{eqn:matrix_inequalities_on_interval}
    \begin{aligned}
        (1 - e^{-m^w})^2 \left[r - 2m^{\beta} \leq O \leq r \right] &\preceq f(O)^2 \left[ r - 2m^{\beta} \leq O \leq r  \right] \\
        &\preceq f(O)^2 \left[ r - 2m^{\beta} \leq O \leq r + m^{\gamma} + 2m^{\beta} \right] \preceq \id, \\
        f(O)^2 \left[ r + \frac{1}{3} m^{\gamma} \leq O \leq r + m^{\gamma} + 2 m^{\beta} \right] &\preceq e^{-2m^{w}} \id.
    \end{aligned}
    \end{equation}
    Analogous to the trick in the proof of~\cref{lemma:removing_small_support_assumption}, still write $UAU^\dagger = [C=0]$, squaring gives
    \begingroup\medmuskip=3mu\thickmuskip=4mu
    $$
    \begin{aligned}
    &(1 - e^{-m^w})^2\left\| [r+m^\gamma\le O\le r+m^\gamma+m^\beta]  [C=0] [r-2m^\beta\le O\le r] \right\|_{\infty}^2 \\
    &= (1 - e^{-m^w})^2\left\| [r+m^\gamma\le O\le r+m^\gamma+m^\beta]  [C=0] [r-2m^\beta\le O\le r] [C=0] [r+m^\gamma\le O\le r+m^\gamma+m^\beta] \right\|_{\infty} \\
    &\leq \left\| [r+m^\gamma\le O\le r+m^\gamma+m^\beta]  [C=0] f(O)^2[r-2m^\beta\le O\le r + m^{\gamma} + 2m^{\beta}] [C=0] [r+m^\gamma\le O\le r+m^\gamma+m^\beta] \right\|_{\infty} \\
    &= \bigg\| [r+m^\gamma\le O\le r+m^\gamma+m^\beta]  \left(p(C) + ([C=0] - p(C)) \right) \\
    &\qquad f(O)^2[r-2m^\beta\le O\le r + m^{\gamma} + 2m^{\beta}] [C=0] [r+m^\gamma\le O\le r+m^\gamma+m^\beta] \bigg\|_{\infty} \\
    &\leq \left\| [r+m^\gamma\le O\le r+m^\gamma+m^\beta]  p(C) f(O)^2[r-2m^\beta\le O\le r + m^{\gamma} + 2m^{\beta}]  \right\|_{\infty} \\
    & \qquad + \left\|([C=0] - p(C)) f(O)^2[r-2m^\beta\le O\le r + m^{\gamma} + 2m^{\beta}] [C=0] [r+m^\gamma\le O\le r+m^\gamma+m^\beta] \right\|_{\infty}.
    \end{aligned}
    $$
    \endgroup
    We then use~\cref{eqn:matrix_inequalities_on_interval} to prove bounds for both terms. First we have
    $$
    \begin{aligned}
        &\left\| [r+m^\gamma\le O\le r+m^\gamma+m^\beta]  p(C) f(O)^2[r-2m^\beta\le O\le r + m^{\gamma} + 2m^{\beta}]  \right\|_{\infty} \\
        &\quad \leq \left\| [O \geq r + m^{\gamma}]  p(C) f(O)^2\left[r-2m^\beta\le O\le r + m^{\gamma} + 2m^{\beta} \right]  \right\|_{\infty} \\
        &\quad \leq \left\|  [O \geq r + m^{\gamma}]  p(C) f(O)^2 \left[r + \frac{1}{3} m^\gamma\le O\le r + m^{\gamma} + 2m^{\beta} \right]\right\|_{\infty} \\
        &\qquad + \left\|[O \geq r + m^{\gamma}]  p(C) f(O)^2 \left[r-2m^\beta\le O < r + \frac{1}{3} m^{\gamma} \right]  \right\|_{\infty} \\
        &\leq \left\| p(C) \right\|_{\infty} \cdot e^{-2m^w} + \left\| [O \geq r + m^{\gamma}]  p(C) \left[O < r + \frac{1}{3} m^{\gamma} \right]\right\|_{\infty},
    \end{aligned}
    $$
    where the last inequality is due to $f(O)^2 [a \leq O \leq b] \preceq [a \leq O \leq b]$ for the weighted count $O$. For the second term, we use the small-support expansion in~\cref{lemma:concentration_over_small_support} with shifted cutoff, and $D^k$ consists of at most $n^k$ projection terms with $|\supp(D^k)| \leq k \leq m^u$ (cf.~\cref{lemma:rescaling_bounds}), recall
    $$
    \begin{aligned}
        \left\| [O \geq r + m^{\gamma}]  p(C) \left[O < r + \frac{1}{3} m^{\gamma} \right]\right\|_{\infty} &= \left\|[O \geq r + m^{\gamma}] U p(D) U^\dagger \left[O < r + \frac{1}{3} m^{\gamma} \right]  \right\|_{\infty} \\
        &= \left\|\sum_{k} c_k [O \geq r + m^{\gamma}]  U D^k U^\dagger \left[O < r + \frac{1}{3} m^{\gamma} \right]  \right\|_{\infty} \\
        &\leq \sum_{k} |c_k| \left\|[O \geq r + m^{\gamma}] U D^k U^\dagger \left[O < r + \frac{1}{3} m^{\gamma} \right]\right\|_{\infty} \\
        &\leq \sum_{k} |c_k| n^{k} \cdot e^{-m^{w}} = W_n(p) e^{-m^w}.
    \end{aligned}
    $$
    Similarly, we have $\|p(D)\|_{\infty} \leq \sum_{k} |c_k| n^k = W_n(p)$. These inequalities combine to give
    $$
    \begin{aligned}
        \left\| [r+m^\gamma\le O\le r+m^\gamma+m^\beta]  p(C) f(O)^2[r-2m^\beta\le O\le r + m^{\gamma} + 2m^{\beta}]  \right\|_{\infty} &\leq W_n(p) \left(e^{-m^w} + e^{-2m^w} \right) \\
        &\leq 2e^{m^u - m^w}.
    \end{aligned}
    $$
    Write $f(x)^2 = \sum_k h_k x^k$, expanding $f(O)^2$ gives
    $$
    \begin{aligned}
        f(O)^2 = \sum_{k} h_k O^k = \sum_k h_k \left( \sum_{i \in S} \lambda_i q_i \right)^k &= \sum_k h_k \sum_{i_1, i_2, \dots, i_k \in S} \lambda_{i_1} \lambda_{i_2} \cdots \lambda_{i_k} \underbrace{q_{i_1} q_{i_2} \cdots q_{i_k}}_{|\supp(\cdot)| \leq k}  \\
        &= \sum_{j = (k, i_1, \dots, i_k) } \underbrace{h_k \lambda_{i_1} \lambda_{i_2} \cdots \lambda_{i_k}}_{=: \phi_j} \cdot \underbrace{q_{i_1} q_{i_2} \cdots q_{i_k}}_{=: A_j} = \sum_{j} \phi_j A_j.
    \end{aligned}
    $$
    with each $A_j$ being a product projection. Therefore,
    $$
    \left\| f(O)^2 \right\|_{\infty} = \left\| \sum_{j} \phi_j A_j \right\|_{\infty} \leq \sum_{j} |\phi_j| \|A_j\|_{\infty} \leq \sum_{k} |h_k|\left( \sum_{i \in S} \lambda_i \right)^k \leq \sum_{k} |h_k| m^k = W_m(f^2) \leq e^{m^{\ell}}.
    $$
    To track the behavior of $[C = 0] - p(C)$ on the target interval, we inherit the proof of~\cref{lemma:boostrapping_thresholds} to insert $[C \geq m^b] + [C < m^b] = \id$, note that the endpoints $(r - 2m^{\beta}, r + m^{\gamma})$ and $(r + m^{\gamma} + 2m^{\beta}, r + m^{\gamma} + m^{\beta})$ are separated by at least $m^{\beta}$, and as per~\cref{lemma:threshold_polynomial}, $\|f(O)^2\|_{\infty} \leq W_m(f^2) \leq e^{m^{\ell}}$, therefore
$$
\begin{aligned}
    &\left\|([C=0] - p(C)) f(O)^2[r-2m^\beta\le O\le r + m^{\gamma} + 2m^{\beta}] [C=0] [r+m^\gamma\le O\le r+m^\gamma+m^\beta] \right\|_{\infty} \\
    &\leq \left\|([C=0] - p(C)) \left[C < m^b \right] \right\|_{\infty} + \left\| \left([C = 0] - p(C) \right)[C \geq m^b] \right\|_{\infty} \\
    &\quad \times \left(\left\| [C \geq m^b] f(O)^2 \left( \id - [O < r - 2m^{\beta}] - [O > r + m^{\gamma} + 2m^{\beta}] \right) [C = 0][r + m^{\gamma} \leq O \leq r + m^{\gamma} + m^{\beta}] \right\|_{\infty} \right) \\
    &\leq \left\|([C=0] - p(C)) \left[C < m^b \right] \right\|_{\infty} + \left\|\left([C = 0] - p(C) \right)[C \geq m^b] \right\|_{\infty} \\
    &\quad \times \bigg( \left\| [C \geq m^b] f(O)^2 [C = 0] \right\|_{\infty} + \left\| f(O)^2 \right\|_{\infty}\left\| [O < r - 2m^{\beta}] [C = 0] [r + m^{\gamma} \leq O \leq r + m^{\gamma} + m^{\beta}] \right\|_{\infty} \\
    &\qquad + \left\| f(O)^2 \right\|_{\infty}\left\|[O > r + m^{\gamma} + 2m^{\beta}] [C = 0] [r + m^{\gamma} \leq O \leq r + m^{\gamma} + m^{\beta}] \right\|_{\infty} \bigg) \\
    &\leq \left\|([C=0] - p(C)) \left[C < m^b \right] \right\|_{\infty} + \left\|\left([C = 0] - p(C) \right)[C \geq m^b] \right\|_{\infty} \\
    &\quad \times \bigg( \left\| [C \geq m^b] f(O)^2 [C = 0] \right\|_{\infty} + \left\| f(O)^2 \right\|_{\infty}\left\| [O < r - 2m^{\beta}] [C = 0] [ O \geq r + m^{\gamma}] \right\|_{\infty} \\
    &\qquad + \left\| f(O)^2 \right\|_{\infty}\left\|[O > r + m^{\gamma} + 2m^{\beta}] [C = 0] [O \leq r + m^{\gamma} + m^{\beta}] \right\|_{\infty} \bigg) \\
    &\leq \left\|([C=0] - p(C)) \left[C < m^b \right] \right\|_{\infty} + e^{m^u} \cdot \left( \left\| \left[ C \geq m^b \right] f(O)^2 \left[ C = 0 \right] \right\|_{\infty} + e^{m^{\ell}} \cdot e^{-m^{\theta}} + e^{m^{\ell}} \cdot e^{-m^{\theta}} \right),
\end{aligned}
$$
where the last inequality is due to
$$
\begin{aligned}
    \left\| \left([C = 0] - p(C) \right)[C \geq m^b] \right\|_{\infty} = \left\| p(C) [C \geq m^b] \right\|_{\infty} \leq \|p(C)\|_{\infty} \leq W_n(p) \leq e^{m^u}.
\end{aligned}
$$
   On the low-energy spectra, the first term by definition yields
    $$
    \begin{aligned}
        \left\|([C=0] - p(C)) \left[C < m^b \right] \right\|_{\infty}  = \max_{\lambda \in \spec(C): \lambda < m^b} \left| \mathbf{1}\{\lambda = 0\} - p(\lambda) \right| \leq e^{-m^a}.
    \end{aligned}
    $$
    For the first term in the parentheses, expanding $f(O)$ with the coupling concentration for small-support product projections (cf.~\cref{lemma:concentration_over_small_support}) gives
    $$
    \begin{aligned}
        \left\| [C \geq m^b] f(O)^2 [C = 0] \right\|_{\infty} &= \left\| U [D \geq m^b] U^\dagger f(O)^2 U[D = 0] U^\dagger  \right\|_{\infty} \\
        &= \left\| [D \geq m^b] U^\dagger f(O)^2 U[D = 0] \right\|_{\infty} \\
        &= \left\| [D \geq m^b] U^\dagger \left( \sum_{j} \phi_j A_j \right)  U[D = 0] \right\|_{\infty} \\
        &\leq \sum_{j} |\phi_j| \left\| [D \geq m^b] U^\dagger A_j  U[D = 0] \right\|_{\infty} \\
        &\leq \sum_{j} |\phi_j| \cdot e^{-m^{t}} = W_m(f^2) \cdot e^{-m^{t}} = e^{m^{\ell} - m^{t}}.
    \end{aligned}
    $$
    Combining everything, recall in the setup of parameters that
    $$
    s<a<u<w<\ell<\min\{t,\theta\}.
    $$
    Then for sufficiently large choice of $m$, it holds that
    $$
    m^w - m^u \geq m^a, \quad m^\theta - m^\ell -m^u \geq m^a,\quad m^t - m^\ell- m^u \geq m^a.
    $$
    So the overall coupling bound reads
    \begin{equation}
    \label{eqn:deriving_the_new_thick_bound}
    \begin{aligned}
        \left\| \left[ O \geq r + m^{\gamma} \right] U A U^\dagger \left[ O \leq r \right] \right\|_{\infty} &\leq 2 e^{-m^{\theta}} + \frac{1}{(1 - e^{-m^w})} \sqrt{ 2e^{m^u - m^w} + e^{-m^a} + e^{m^u} \left( 2e^{m^{\ell} - m^{\theta}} + e^{m^{\ell} - m^{t}} \right) } \\
        &\leq 2{e^{-m^\theta}} + 2 \sqrt{2e^{m^u-m^w}+e^{-m^a}
+2e^{m^u+m^\ell-m^\theta}+e^{m^u+m^\ell-m^t}} \\
&\leq 2e^{-m^{a}} + 2\sqrt{6 e^{-m^a}} < (2 + 2 \sqrt{6}) e^{-\frac{1}{2}m^{a}} < e^{-m^s}.
    \end{aligned}
    \end{equation}
    This completes the derivation of $\mathbf{Thick}_d(\gamma, s)$, as desired.
\end{proof}

\prepheading{Extending to all parameters}
Similar to the arguments in~\cref{sec:covering_all_parameters_via_boostrapped_params}, we conclude the proof via a chain of arguments that extends to all choices of $(\gamma, s)$ in the coupling bound. We start by constructing the recursion.

\begin{proof}[Proof of~\cref{thm:fat_localization_lemma}]
Recall by~\cref{lemma:based_case_for_weighted_count} that $(\mathbf{T}_0)$ holds. Then we assume $(\mathbf{T}_{d-1})$ holds and fix $1/2 < \gamma \leq 1$, $0 < s < 2 \gamma - 1$. When $\beta = 1$ the hypothesis of~\cref{lemma:boostrapping_thresholds} holds for all $\theta > 0$ since $0 \preceq O \preceq m \id$. For $r < 0$, $[O \leq r] = 0$ and for $r \geq 0$ we have $[O > r + m] = 0$. As for the boundary \(\gamma=1\), we apply~\cref{lemma:boostrapping_thresholds} with \(\beta=\theta=1\): since \(\beta-\gamma=0\), its exponent conditions reduce to \(0<s<1\). Hence, for all sufficiently large \(m\) and every \(r\in\mathbb R\),
$$
\left\|[O\ge r+m]\,UAU^\dagger[O\le r] \right\|_\infty
\le e^{-m^s}.
$$
In particular, at \(r=0\), the left-hand side is exactly \(\|[O=m]\,UAU^\dagger[O=0]\|_\infty\) as \(0\preceq O\preceq m \id\). This therefore proves \(\mathbf{Thick}_d(1,s)\). It suffices to consider $\gamma < 1$, and we take $N \geq 1$ large with $\kappa > 0$ sufficiently small so that
\begin{equation}
\label{eqn:choice_of_sequence_params}
\frac{1 - \gamma}{N + 1} + N \kappa < 2 \gamma - 1 - s.
\end{equation}
And we set the sequences $(\gamma_j, s_j)$ so that
$$
\forall j \in [N], \quad \gamma_j = 1 - \frac{1 - \gamma}{N + 1} (j + 1), \quad s_j = s + (N - j) \left( \kappa + \frac{2(1 - \gamma)}{N + 1} \right).
$$
Then we have
$$
2 \gamma_j - 1 - s_j = (2 \gamma - 1 - s) - (N - j)\kappa  > \frac{1 - \gamma}{N + 1}, \quad \gamma_{j-1} - \gamma_j = \frac{1-\gamma}{N + 1}, \quad s_{j-1} - 2(\gamma_{j-1} - \gamma_j) = \kappa + s_j > s_j.
$$
When $j = 0$ we have $s_0 < 2 \gamma_0 - 1-(1 - \gamma_0)$. Take $\beta = 1$ and $\theta > s_0 + 2(1 - \gamma_0)$ in~\cref{lemma:boostrapping_thresholds} therefore gives $\mathbf{Thick}_d(\gamma_0, s_0)$. For $1 \leq j \leq N$ we have
$$
s_j < \min\left\{ 2 \gamma_j - 1 - (\gamma_{j-1} - \gamma_j), s_{j-1} - 2(\gamma_{j-1} - \gamma_j) \right\}.
$$
As $[O > r + m^{\beta}] \preceq [O \geq r + m^{\beta}]$, $\mathbf{Thick}_d(\beta, \theta)$ implies the setup in~\cref{lemma:boostrapping_thresholds}, so setting $(\beta, \theta) = (\gamma_{j-1}, s_{j-1})$ implies $\mathbf{Thick}_d(\gamma_j, s_j)$. Note that by our choice, $(\gamma_N, s_N) = (\gamma, s)$, the proof is completed by noting that under $(\mathbf{T}_{d-1})$, $\mathbf{Thick}_d(\gamma, s)$ is implied recursively by $\mathbf{Thick}_d(\gamma_0, s_0)$. This then yields $(\mathbf{T}_d)$, thus completing the proof.
\end{proof}

\begin{remark}[Applicability of the concentration bound]
\label{remark:threshold_recursion}
    We herein make the ``sufficiently large'' choice of $m$ explicit. For a fixed depth, the existence of a finite threshold should be enough. The depth lower bound in \cref{corollary:no_large_QFI_state_on_QAC}, however, allows $d$ to grow with $m$ and therefore prevents an explicit threshold depending on $d$. This dependence follows from two recursions in the depth, one for the thin localization $\Loc_d$ of \cref{thm:main_coupling_localization_theorem} and one for $\mathbf{Thick}_d$. Below, we set $K_0 \geq 3200$ as a universal constant and $C_c, K_c \geq 1$ depend only on the exponent constant $c$.
    \normalfont
    \paragraph{Setting up the recursions.} For $0 < \Delta \leq 1$ and $0 < \mu \leq 1/2$, set $\kappa(\mu) \coloneqq \mu/(512(\lceil 16/\mu \rceil + 1))$ and define, for $d \geq 1$,
    \begin{align}
        \Lambda^{\mathrm{thin}}_0(\Delta) &\coloneqq \frac{2}{\Delta}, &
        \Lambda^{\mathrm{thin}}_d(\Delta) &\coloneqq \max\left\{ \Lambda^{\mathrm{thin}}_{d-1}\left( \frac{\Delta^2}{K_0} \right), \ \left( \frac{K_0}{\Delta} \right)^{4} \right\},
        \label{eqn:thin_threshold_recursion} \\
        \Lambda^{\mathrm{thick}}_0(\mu) &\coloneqq \frac{1}{\mu}, &
        \Lambda^{\mathrm{thick}}_d(\mu) &\coloneqq \max\left\{ \Lambda^{\mathrm{thick}}_{d-1}\left( \frac{\mu}{2} \right), \ \Lambda^{\mathrm{thin}}_d\left( \frac{\kappa(\mu)}{2c} \right), \ \frac{C_c}{\kappa(\mu)^2} \right\}.
        \label{eqn:thick_threshold_recursion}
    \end{align}
    All of these are non-increasing in their argument. We would show by induction on $d$ that they are valid thresholds, in the sense that
    \begin{itemize}
        \item[(i)] the bound of $\Loc_d(s, t)$ holds whenever $t - s \geq \Delta$ and $\log n \geq \Lambda^{\mathrm{thin}}_d(\Delta)$;
        \item[(ii)] the bound of $\mathbf{Thick}_d(\gamma, s)$ holds whenever $\min\{s, 2\gamma - 1 - s\} \geq \mu$ and $\log m \geq \Lambda^{\mathrm{thick}}_d(\mu)$.
    \end{itemize}

    \paragraph{Thin localization.} At depth zero, \cref{lemma:reduction_base_case} bounds the coupling by $2^{-n^t/2}$, which is at most $e^{-n^s}$ once $n^{\Delta} \geq 2/\log 2$, so $\log n \geq 2/\Delta$ suffices. Now let $d \geq 1$ and suppose that (i) holds at depth $d-1$. There is nothing to prove if $t > 1$, and raising $s$ only strengthens the claim, so let $t \leq 1$ and $t - s = \Delta$. The chain in \cref{remark:pusing_up_the_range_of_applicability} consists of at most $\lceil 2/\Delta \rceil$ applications of \cref{lemma:removing_small_support_assumption}, each to a triple $(s_i, t_i, b)$ with $b = t_{i+1}$ and
    $$
    2t_i - s_i - b = \eta, \quad \eta \coloneqq \frac{3\Delta^2}{100}.
    $$
    We choose the exponents in \cref{fact:intermediate_parameters} as
    $$
    a = s_i + \frac{\eta}{4}, \quad u = t_i - \frac{\eta}{4}, \quad w = t_i - \frac{\eta}{8},
    $$
    so that $u - \frac{a+b}{2} = w - u = t_i - w = \frac{\eta}{8}$. The depth-$(d-1)$ hypothesis enters \cref{lemma:removing_small_support_assumption} only through the small-support bound of \cref{lemma:small_support_reduction}, in whose proof we take
    $$
    w' = w + \frac{\eta}{32}, \quad \tau_1 = w + \frac{\eta}{16}, \quad \tau_2 = w + \frac{3\eta}{32}.
    $$
    That proof uses $\Loc_{d-1}(w', \tau_1)$, whose gap is $\eta/32$, and \cref{lemma:low_count_propagation} across the intervals $[\tau_1, \tau_2]$ and $[\tau_2, t_i]$. Splitting each interval into three equal parts, \cref{lemma:low_count_propagation} in turn uses $\Loc_{d-1}$ at gap
    $$
    \frac{\eta}{96} = \frac{\Delta^2}{3200} \geq \frac{\Delta^2}{K_0}.
    $$
    All uses of the hypothesis are therefore covered by $\log n \geq \Lambda^{\mathrm{thin}}_{d-1}(\Delta^2/K_0)$. The remaining requirements in \cref{lemma:approximate_integer_spectrum,lemma:low_count_propagation,lemma:small_support_reduction,lemma:removing_small_support_assumption} compare two powers of $n$ whose exponents differ by at least $\eta/96$, up to a factor $\bigo(\log^2 n)$. Since $\log n \geq (K_0/\Delta)^4$ implies $\Delta^2 \geq K_0^2/\sqrt{\log n}$, we have
    $$
    n^{\frac{\eta}{96}} = \exp\left( \frac{\Delta^2}{3200} \log n \right) \geq \exp\left( \frac{K_0^2}{3200} \sqrt{\log n} \right),
    $$
    which exceeds any such factor once the universal constant $K_0$ is large enough. All steps of the chain are run at the same $n$, each returns exactly the bound that the following one needs, so no loss accumulates and (i) holds at depth $d$.

    The recursion in \cref{eqn:thin_threshold_recursion} is solved by
    \begin{equation}
    \label{eqn:thin_threshold}
        \Lambda^{\mathrm{thin}}_d(\Delta) \leq \left( \frac{K_0}{\Delta} \right)^{2^{d+1}}.
    \end{equation}
    This is clear for $d = 0$, and for $d \geq 1$ the two entries of the maximum satisfy
    $$
    \Lambda^{\mathrm{thin}}_{d-1}\left( \frac{\Delta^2}{K_0} \right) \leq \left( \frac{K_0^2}{\Delta^2} \right)^{2^d} = \left( \frac{K_0}{\Delta} \right)^{2^{d+1}}, \quad \left( \frac{K_0}{\Delta} \right)^{4} \leq \left( \frac{K_0}{\Delta} \right)^{2^{d+1}}.
    $$

    \paragraph{The thick localization.} At depth zero, \cref{lemma:based_case_for_weighted_count} bounds the coupling by $e^{-m^{2\gamma-1}/2}$, which is at most $e^{-m^s}$ once $m^{\mu} \geq 2$, so $\log m \geq 1/\mu$ suffices. Now let $d \geq 1$ and suppose that (ii) holds at depth $d-1$. By monotonicity we may take $\mu = \min\{s, 2\gamma - 1 - s\} \leq 1/2$. In the parameter settings in the recursion chain (\cref{eqn:choice_of_sequence_params}), we take $N = \lceil 16/\mu \rceil$ and $\kappa = \kappa(\mu) = \mu/(512(N + 1))$. Then $\gamma_{j-1} - \gamma_j = \frac{1 - \gamma}{N + 1} < \frac{1}{2N} \leq \frac{\mu}{32}$ and, since $16/\mu \leq N + 1 \leq 17/\mu$,
    $$
    \frac{\mu^2}{8704} \leq \kappa \leq \frac{\mu^2}{8192}.
    $$
    Taking a slack of $16\kappa$ at each step, we obtain
    $$
    s_j = s + 2(\gamma_j - \gamma) + 16(N - j)\kappa.
    $$
    Consequently, the margin $2\gamma_j - 1 - s_j$ incurs a total loss of at most $16N\kappa \leq \mu/32$ over the entire chain, and hence
    $$
    2\gamma_j - 1 - s_j = 2\gamma - 1 - s - 16(N - j)\kappa \geq \frac{31}{32}\mu.
    $$
    When $\gamma = 1$, we use the single step $(\gamma_0, s_0) = (1, s)$, for which the same lower bound holds immediately. At step $j$ we apply \cref{lemma:boostrapping_thresholds} to $(\gamma_j, s_j)$ with $(\beta, \theta) = (\gamma_{j-1}, s_{j-1})$, or with $\beta = 1$ at the first step, and take $h = \kappa$ in its proof. Then $w = s_j + (\beta - \gamma_j) + 7\kappa$ and $\ell = s_j + 2(\beta - \gamma_j) + 8\kappa$, so that the slack of $16\kappa$ ensures $\ell < \theta$. Three conditions on $m$ arise.

    For the depth-$(d-1)$ concentration estimate, we apply the small-support argument of \cref{lemma:concentration_over_small_support} with
    $$
    \gamma' = \gamma_j - \frac{\kappa}{4}, \quad w' = w + \kappa = s_j + (\beta - \gamma_j) + 8\kappa.
    $$
    Note that $w' \geq s_j \geq s \geq \mu$. For the margin at the other endpoint, the bound $\beta - \gamma_j \leq \mu/32$ gives
    $$
    2\gamma' - 1 - w' = (2\gamma_j - 1 - s_j) - (\beta - \gamma_j) - \frac{17}{2}\kappa \geq \frac{31}{32}\mu - \frac{1}{32}\mu - \frac{17}{2}\kappa > \frac{\mu}{2}.
    $$
    Hence the induction hypothesis applies with margin $\min\{w', 2\gamma' - 1 - w'\} \geq \mu/2$, that is, once $\log m \geq \Lambda^{\mathrm{thick}}_{d-1}(\mu/2)$.

    For the depth-$d$ thin-localization estimate, the exponents in the window argument satisfy $b - t = \kappa$. After padding to $M = \lceil m^c \rceil$ qubits as in \cref{lemma:rescaling_bounds}, we then choose
    $$
    s' = \frac{t}{c} + \frac{\kappa}{4c}, \quad t' = \frac{b}{c} - \frac{\kappa}{4c}.
    $$
    These choices guarantee that $M^{s'} \geq m^t$ and, once $m^{\kappa/4} \geq 4$ as ensured by the third condition below, that $M^{t'} \leq m^b$. The exponent gap available for thin localization is therefore
    $$
    t' - s' = \frac{b - t}{c} - \frac{\kappa}{2c} = \frac{\kappa}{2c}.
    $$
    Since $\log M \geq \log m$, (i) applies once $\log m \geq \Lambda^{\mathrm{thin}}_d(\kappa/(2c))$.

    The remaining exponential comparisons in the proof all have exponent gap of at least $\kappa/4$, up to factors $\bigo_c(\log^2 m)$. Since $\log m \geq C_c/\kappa^2$ gives $m^{\kappa/4} \geq \exp\left( \frac{1}{4}\sqrt{C_c \log m} \right)$, which holds for sufficiently large $C_c$. Again, all steps of the chain are run at the same $m$, so (ii) holds at depth $d$ with the threshold in \cref{eqn:thick_threshold_recursion}.

    It remains to solve this recursion. Since $\kappa \geq \mu^2/8704$, we may fix $K_c \geq 1$, depending only on $c$, such that $2cK_0/\kappa \leq (K_c/\mu)^2$ and $C_c/\kappa^2 \leq (K_c/\mu)^4$ for all $0 < \mu \leq 1/2$. We claim that $\Lambda^{\mathrm{thick}}_d(\mu) \leq (K_c/\mu)^{2^{d+4}}$ for every $d \geq 0$. This is clear for $d = 0$. For $d \geq 1$, the claim at depth $d-1$ with margin $\mu/2$ and \cref{eqn:thin_threshold} with gap $\kappa/(2c)$ give
    $$
    \begin{aligned}
        \Lambda^{\mathrm{thick}}_d(\mu) &\leq \max\left\{ \left( \frac{2K_c}{\mu} \right)^{2^{d+3}}, \ \left( \frac{2cK_0}{\kappa} \right)^{2^{d+1}}, \ \frac{C_c}{\kappa^2} \right\} \\
        &\leq \max\left\{ \left( \frac{K_c}{\mu} \right)^{2^{d+4}}, \ \left( \frac{K_c}{\mu} \right)^{2^{d+2}}, \ \left( \frac{K_c}{\mu} \right)^{4} \right\} = \left( \frac{K_c}{\mu} \right)^{2^{d+4}},
    \end{aligned}
    $$
    where the first entry uses $2K_c/\mu \leq (K_c/\mu)^2$, valid since $K_c/\mu \geq 2$. Therefore $\log m \geq (K_c/\mu)^{2^{d+4}}$ suffices. Exponentiating then yields the sufficient condition stated in \cref{eqn:threshold_of_qubit_num},
    $$
    m \geq \exp\left( \left( \frac{K_c}{\min\{s, 2\gamma - 1 - s\}} \right)^{2^{d+4}} \right).
    $$
\end{remark}

\subsubsection{A bound for variance of states prepared by $\mathsf{QAC}$ circuits}
\paragraph{A bound for variance on weighted count.} We now prove a general bound for the variance of states produced by $\mathsf{QAC}$ circuits on a weighted count operator (cf.~\cref{def:weighted_count}).

\begin{lemma}
\label{lemma:weighted_count_variance_bound}
    Take the weighted count $O$ as in~\cref{eqn:weighted_count_canonical_form}, and $\ket{\phi} = V \ket{0^n}$ with $V \in \U_D(n)$, it holds that
    $$
    \Var_{\ket{\phi}}(O) \leq \frac{1}{2} m^{2 \gamma} + 2 m^2 e^{-2 m^s}.
    $$
\end{lemma}

\begin{proof}[Proof of~\cref{lemma:weighted_count_variance_bound}]
    Using the bound in~\cref{thm:fat_localization_lemma}, and taking $A = \ps{0^n}$, let $X$ be the r.v. that denotes the measurement in the $O$ basis of the produced state $\ket{\phi}$, and since each truncated operator is a projection, we have
    $$
    \begin{aligned}
        \left\| \left[O \geq r + m^{\gamma} \right] V \ps{0^n} V^\dagger [O \leq r]  \right\|_{\infty}^2 &= \left\| \left[O \geq r + m^{\gamma} \right] \ps{\phi} [O \leq r]  \right\|_{\infty}^2 \\
        &= \left\| \left[O \geq r + m^{\gamma} \right] \ket{\phi} \right\|_2^2 \left\| [O \leq r] \ket{\phi} \right\|_2^2 \\
        &= \Pr\left[ X \geq r + m^{\gamma} \right] \Pr\left[ X \leq r \right] \leq e^{-2m^s}.
    \end{aligned}
    $$
    Let $Y$ be an independent and identically distributed r.v. to $X$, and denote the distance $Z = |X - Y|$. Since the spectrum $\spec(O) \subseteq [0, m]$, we have $0 \leq Z \leq m$, and $\Var[X] = \E[X^2] - \E[X]^2 = \frac{1}{2}\E[X^2 + Y^2] - \E[X] \E[Y] = \frac{1}{2} \E[Z^2]$. Note that for each $0 < w \leq m$, we have
    \begin{equation}
    \label{eqn:upper_bound_diff}
    Z^2 \leq w^2 + 2m(Z - w)_+.
    \end{equation}
    The proof is immediate when $Z \leq w$. As for $Z > w$, we have
    $$
    Z^2 - w^2 = (Z - w)(Z + w) \leq 2m (Z - w) \leq 2m(Z - w)_+.
    $$
    Besides, since for each $x, y \in [0, m]$, we have
    $$
    (y - x - w)_{+} = \int^{m - w}_0 \mathbf{1}_{ \{ x \leq r\} } \mathbf{1}_{y \geq r + w } \dd r.
    $$
    Taking expectation on both sides and utilizing the symmetry between $X$ and $Y$, we have
    \begin{equation}
    \label{eqn:integral_form_exp}
    \E\left[ (Z - w)_{+} \right] = 2 \int^{m - w}_0 \Pr\left[ X \leq r\right] \Pr\left[ X \geq r + w \right] \dd r.
    \end{equation}
    Combining~\cref{eqn:upper_bound_diff,eqn:integral_form_exp} and taking the value $w = m^{\gamma}$, we have
    $$
    \begin{aligned}
    \Var[X] = \Var_{\ket{\phi}}(O) = \frac{1}{2} \E[Z^2] &\leq \frac{1}{2} \E\left[ m^{2 \gamma} + 2 m (Z - w)_+ \right] \\
    &= \frac{1}{2} m^{2 \gamma} + 2m \int^{m - m^{\gamma}}_0 \Pr\left[X \leq r \right] \Pr\left[ X \geq r + m^{\gamma} \right] \dd r \\
    &\leq \frac{1}{2} m^{2 \gamma} + 2m \int^{m - m^\gamma}_0 e^{-2m^s} \dd r \leq \frac{1}{2} m^{2 \gamma} + 2m^2 e^{-2m^s},
    \end{aligned}
    $$
    yielding the desired inequality. This finishes the proof.
\end{proof}

\subsubsection{Proof of~\cref{corollary:no_large_QFI_state_on_QAC}}

\paragraph{From local Hamiltonian to weighted counts.} We now relate the variance of the local Hamiltonian in~\cref{eqn:local_Hamiltonian_expression} to that of a weighted count.
The difficulty is that $H$ consists of many (possibly overlapping) terms
that are hard to track individually. Following Kuwahara~\cite[Lemma 2]{Kuwahara_2016}, we instead regroup these terms so that those within each group have non-overlapping supports. We then pick a representative group and use $\qac$ gates to reduce it to a weighted count as in~\cref{eqn:weighted_count_canonical_form}, to which~\cref{lemma:weighted_count_variance_bound} applies. See~\cref{fig:hamiltonian_grouping} for an illustration.

\begin{figure}[htp!]
    \centering
    \includegraphics[width=\linewidth]{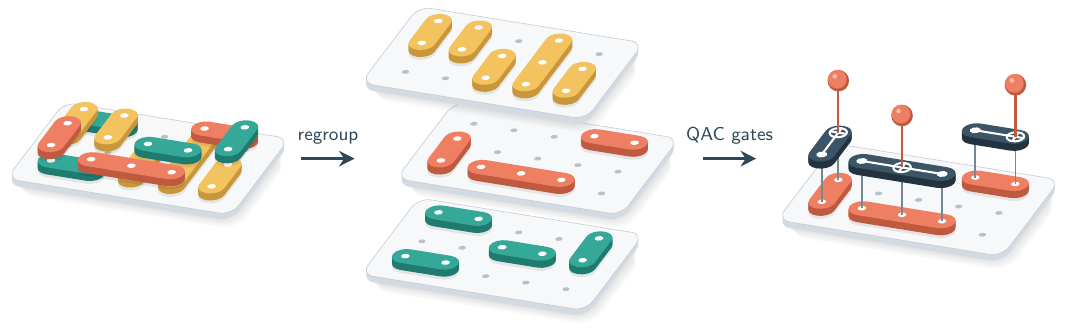}
    \caption{\textbf{Regrouping of the terms in $H$, with each of which mapped to a single-qubit Pauli $Z$ via $\qac$ gates.}}
    \label{fig:hamiltonian_grouping}
\end{figure}

\begin{definition}
    For a fixed pure state $\ket{\psi}$ and a Hermitian $B$, define $v_{\ket{\psi}}(B) \coloneqq \|(B - \braket{\psi | B | \psi} \id )\ket{\psi} \|_2$. Then
    $$
    v_{\ket{\psi}}(B)^2 = \|(B - \braket{\psi | B | \psi} \id )\ket{\psi} \|_2^2 = \braket{\psi | B^2 | \psi} - \braket{\psi | B | \psi}^2 = \Var_{\ket{\psi}}(B).
    $$
    And the triangular inequality gives the subadditivity $v_{\ket{\psi}}(B + C) \leq v_{\ket{\psi}}(B) + v_{\ket{\psi}}(C)$ for any Hermitian $B, C$.
\end{definition}
If we expand each $h_a$ in its Pauli basis:
$$
h_a = \sum_{P} \alpha_{a, P} P, \quad \alpha_{a, P} = \frac{\Tr[P h_a]}{2^{|\supp(h_a)|}} \quad \implies \quad  |\alpha_{a, P}| \leq \frac{\|P\|_{1} \|h_a\|_{\infty}}{2^{|\supp(h_a)|}} \leq \|h_a\|_{\infty}.
$$
Then we decompose $H$ accordingly and absorb the signs in the Pauli coefficients into the Pauli basis operators:
$$
H = \sum_{a} h_a = \frac{\Tr[H]}{2^n} \id +  \sum_{b} w_b P_b : \quad w_b > 0, ~|\supp(P_b)| \leq k.
$$
The total amount of coefficients involved in the terms on each qubit satisfies
$$
\max_{i \in [n]} \sum_{b: i \in \supp(P_b) } w_b = \max_{i \in [n]} \sum_{a: i \in \supp(h_a)} \sum_{P: i \in \supp(P)} |\alpha_{a, P}| \leq \max_{i \in [n]} \sum_{a: i \in \supp(h_a)} 4^{|\supp(h_a)|} \|h_a\|_{\infty} \leq 4^k g.
$$
Then we define $B_k \coloneqq k \cdot 4^k g$. For each term $b$, we assign it with a set $I_b \subseteq [0, B_k)$, such that
\begin{itemize} \item $|I_k| = w_b$. \item  For any $b, b'$, $\supp(P_b) \cap \supp(P_{b'}) \neq \varnothing$ implies $I_b \cap I_{b'} = \varnothing$.
\end{itemize}

Such an assignment can be conducted term-wise. For a current focus $b$, those terms already assigned with an interval take length at most
$$
\sum_{i \in \supp(P_b) } \sum_{b' \neq b \land i \in \supp(P_{b'})} w_{b'} \leq |\supp(P_b)| (4^k g - w_b) \leq k (4^k g - w_b).
$$
The remaining length is at most $k w_b \geq w_b$, so each $I_b$ can be taken as a union of finite intervals. Then we define the regrouped Hamiltonian for each $x \in [0, B_k)$:
$$
H_x \coloneqq \sum_{b: x \in I_b} P_b.
$$
For each $x$, the terms involved do not intersect, as $x \in I_b \cap I_{b'}$ implies $\supp(P_b) \cap \supp(P_{b'}) = \varnothing$ by construction. Moreover, the detraced Hamiltonian can be written as
$$
H - \frac{\Tr[H]}{2^n} \id = \int^{B_k}_0 H_x \dd x.
$$
By subadditivity, we have
$$
v_{\ket{\psi}}(H) = v_{\ket{\psi}}\left(H - \frac{\Tr[H]}{2^n} \id\right) \leq \int^{B_k}_0 v_{\ket{\psi}}(H_x) \dd x \leq B_k \max_{x \in [0, B_k) } v_{\ket{\psi}}(H_x).
$$
Therefore, there exists some $x^* \in [0, B_k)$ such that $\Var_{\ket{\psi}}(H) \leq B_k^2 \Var_{\ket{\psi}}(H_{x^*})$. Fix this term $H_{x^*}$, suppose it yields decomposition $H_{x^*} = P_1 + P_2 + \cdots + P_q$ with each 
$$
P_b = s_b \prod_{i \in S_b} \sigma_i^{(b)}, \quad s_b \in \{-1, 1\}, \quad \sigma_i^{(b)} \in \{X_i, Y_i, Z_i\}.
$$
We first use single-qubit gates to turn it into
$$
R_b P_b R_b^\dagger = \prod_{i \in S_b} Z_i.
$$
And we use the Toffoli gate to bring down the locality:
$$
C_b \coloneqq \prod_{j \in S_b \setminus \{i_b\} } \mathsf{CNOT}_{j \to i_b} \quad \implies \quad C_b \left(\prod_{i \in S_b} Z_i \right)C_b^\dagger = Z_{i_b}.
$$
Since the blocks are non-intersecting, apply $W = \prod_{b \in [q]} C_b R_b$, we can turn $H_{x^*}$ into
$$
W H_{x^*} W^\dagger = \sum_{b \in [q]} Z_{i_b} = \sum_{b \in [q]} \left( \id - 2\ps{1}_{i_b} \right) = q \id - 2 O, \quad O = \sum_{b \in [q]} \ps{1}_{i_b}.
$$
If we set $\ket{\phi} = W \ket{\psi}$, the depth of the system is bounded by $D = d + k - 1$ since the circuit of $W$ involves $\max_b |S_b \setminus \{i_b\}| \leq k - 1$ Toffoli gates. And we have 
$$
\Var_{\ket{\psi}}(H) \leq B_k^2 \Var_{\ket{\psi}}(H_{x^*}) = B_k^2 \Var_{\ket{\psi}}( -2 W^\dagger O W ) = 4 B_k^2 \Var_{\ket{\phi}}(O).
$$
Using~\cref{lemma:weighted_count_variance_bound}, it then follows that
\begin{equation}
\label{eqn:upper_bound_on_QFI}
\cF_Q(\ket{\psi}, H) = 4\Var_{\ket{\psi}}(H) \leq 16 B_k^2 \Var_{\ket{\phi}}(O) \leq 8(k 4^k g)^2 \left(  m^{2 \gamma} + 4 m^2 e^{-2m^s} \right).
\end{equation}

\paragraph{Ruling out Heisenberg-limited metrology for $\mathsf{QAC}^0$-preparable states.} Recall that~\cref{eqn:upper_bound_on_QFI} would hold for any $1/2 < \gamma \leq 1$ and $0 < s < 2 \gamma - 1$. Then we can take 
$$
\gamma = \frac{1}{2} + \frac{\alpha}{4}, \quad s = \frac{\alpha}{4}.
$$
Then~\cref{eqn:upper_bound_on_QFI} reads
$$
\frac{\cF_Q(\ket{\psi}, H)}{m^{1 + \alpha}} \leq 8(k 4^k g)^2 \left(  m^{-\frac{\alpha}{2}} + 4 m^{1 - \alpha} e^{-2m^{\frac{\alpha}{4}}} \right) \xrightarrow{m \uparrow \infty} 0.
$$
And therefore, for any $0 < \alpha \leq 1$, $\cF_Q(\ket{\psi}, H) = o(m^{1 + \alpha})$.

\paragraph{Circuit lower bound by forcing high QFI scaling.} Suppose we are to enforce $\cF_Q(\ket{\psi}, H) = \Omega(m^{1 + \alpha})$, the condition~\cref{eqn:threshold_of_qubit_num} must be violated, so that
$$
\begin{aligned}
&m < \exp\left( \left( \frac{K_c}{\min\{s, 2 \gamma - 1 - s \} } \right)^{2^{d + k + 3}} \right) = \exp\left( \left( \frac{4K_c}{\alpha } \right)^{2^{d + k + 3}} \right) \\
&\qquad \implies d \gtrsim \log \log \log m - \log \log \left( \frac{4K_c}{\alpha}\right) - \bigo(k).
\end{aligned}
$$

\subsection{Probe preparation with unbounded fanout}
\label{app:fanout-preparation}
\newcommand{\qacf}{\mathsf{QAC}^0_f}

The preceding lower bound raises a natural question. How much must
we add to $\qac^0$ to prepare a probe with polynomially enhanced QFI?
We study the boundary between $\qac^0$ and $\qacf$ to test how
tightly the lower bound depends on the choice of gate set.

An unbounded fanout gate applies a controlled bit flip to arbitrarily
many targets using a single control. On computational basis states,
it acts as
\[
  \ket{b}\ket{y_1,\ldots,y_r}
  \longmapsto
  \ket{b}\ket{y_1\oplus b,\ldots,y_r\oplus b}.
\]
We write $\qacf$ for the nonuniform polynomial-size, constant-depth
circuits obtained by adding this gate to $\qac^0$
\cite{moore1999QuantumCircuitsFanoutParityCounting, Takahashi2016Collapse}. Specifically, by \cite{Takahashi2016Collapse}, $\mathsf{QNC}_f^0 = \mathsf{QAC}_f^0 = \mathsf{QTC}_f^0$.
Starting from all zeros, a Hadamard on the control followed by
fanout prepares a GHZ state on the control and its targets.

For a known generator $H$ on $m$ sensors, an optimal probe is an
equal superposition of two eigenstates at opposite ends of the
spectrum. Preparing even one of them may be difficult. We show
that for fixed locality, two strings in a common Pauli product
basis suffice to attain a constant fraction of the optimal QFI.
Thus whenever the target scaling is attainable at all, a single
fanout gate and two layers of local Clifford gates suffice.

\begin{theorem}[Spectral-width criterion for probe preparation]
\label{thm:fanout_spectral_width}
Let $H$ be a $k$-local qubit Hamiltonian and write
$W(H)=\lambda_{\max}(H)-\lambda_{\min}(H)$.
An ancilla-free circuit with at most one fanout gate and
$\bigo(m)$ single-qubit Clifford gates in two parallel layers,
one before and one after fanout, prepares a probe satisfying
\begin{equation}
\label{eqn:fanout_width_QFI}
  \cF_Q(\ket{\psi},H)\geq \frac{W(H)^2}{T_k(3)^2}
  =\frac{\max_\rho\cF_Q(\rho,H)}{T_k(3)^2},
\end{equation}
where $T_k(\cos\theta)=\cos(k\theta)$.
For a family of generators obeying~\cref{eqn:local_Hamiltonian_expression}
with fixed $k,g$, and any fixed $0<\alpha\leq1$,
\begin{equation}
\label{eqn:fanout_width_iff}
  \mathtt{StatePrep}_{\alpha,H}\in\qacf\setminus\qac^0
  \quad\Longleftrightarrow\quad
  W(H)=\Omega\bigl(m^{(1+\alpha)/2}\bigr).
\end{equation}
\end{theorem}

\begin{proof}
Let $c$ be the midpoint of the spectrum. Every probe satisfies
$\cF_Q(\rho,H)\leq4\Var_\rho(H)\leq4\|H-c\id\|_\infty^2=W(H)^2$,
with equality for the balanced superposition of extremal eigenstates.
Adding an idle ancilla leaves the spectral endpoints unchanged.
If $H$ is scalar, any product probe attains the optimum. Otherwise
$k\geq1$.

\paragraph{Which energy difference can a fanout gate exploit?}
Choose an axis $B_i\in\{X,Y,Z\}$ at each site. Write
$\ket{x_B}=V_B\ket{x}$, where the local Clifford factors of $V_B$
map the computational basis to the eigenbasis of $B_i$ in order
of decreasing eigenvalue. Set
\[
 E_B(x)=\braket{x_B|H|x_B},\qquad
 D=\max_{B,x,y}\bigl[E_B(x)-E_B(y)\bigr].
\]
For any distinct $x,y$, let $S$ be the sites where they differ.
Apply a Hadamard to one site in $S$ and fan out to the others,
skipping fanout for a singleton. The two strings are now $0^m$
and the indicator of $S$. Flipping the sites where $x_i=1$
turns them into $x$ and $y$. Combining these flips with $V_B$
in one layer gives $\ket{C_+}$, where
$\ket{C_\pm}=(\ket{x_B}\pm\ket{y_B})/\sqrt2$.

The energy difference determines the real part of the transition
amplitude from $\ket{C_+}$ to $\ket{C_-}$. Indeed, the cross terms
in $2\braket{C_-|H|C_+}$ are a matrix element and the negative
of its complex conjugate. Projecting onto $\ket{C_-}$ therefore gives
\begin{align}
 \cF_Q(\ket{C_+},H)
 &=4\bigl\|(H-\braket{C_+|H|C_+}\id)\ket{C_+}\bigr\|_2^2 \nonumber\\
 &\geq 4\bigl(\Re\braket{C_-|H|C_+}\bigr)^2
 = [E_B(x)-E_B(y)]^2 .
 \label{eqn:fanout_two_branch_QFI}
\end{align}
This holds even when $H$ couples the two strings directly,
\IfFileExists{figs/fanout-basis.pdf}{as in~\cref{fig:fanout_basis}}{as can occur for nearby strings}.

\IfFileExists{figs/fanout-basis.pdf}{%
\begin{figure}[tbp!]
\centering
\includegraphics[width=.88\linewidth]{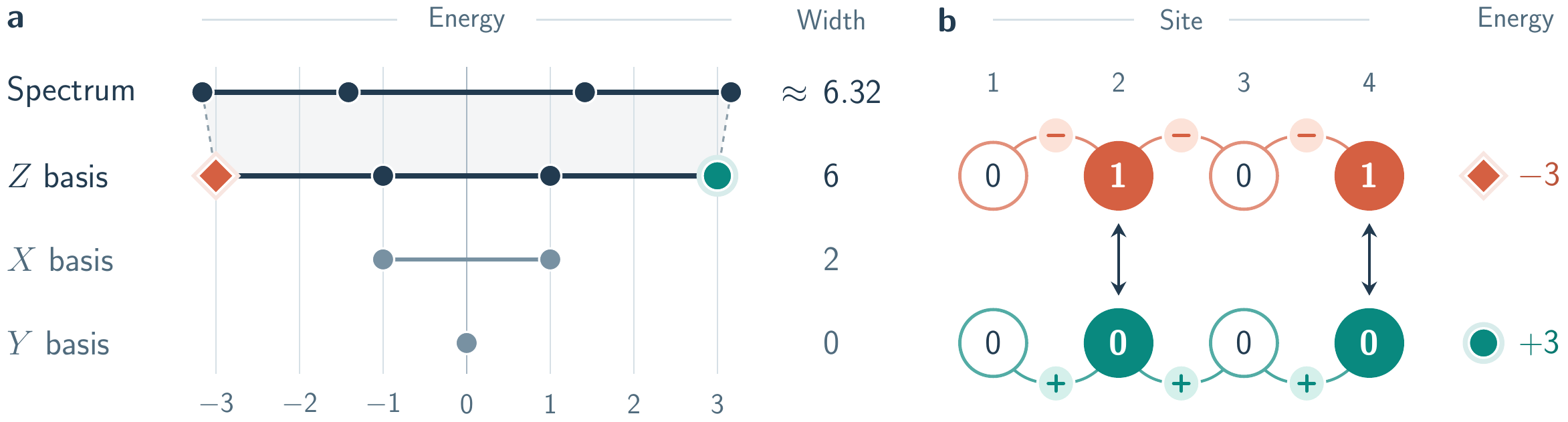}
\caption{\textbf{From a diagonal energy gap to a sensitive probe.}
\textbf{a}, For $H=Z_1Z_2+Z_2Z_3+Z_3Z_4+X_2X_4$, the top row
shows the eigenvalues of $H$ and the remaining rows show its distinct
diagonal entries in three product bases. The $Z$ basis retains a gap
of $6$, about $95\%$ of the spectral width $2\sqrt{10}$.
\textbf{b}, The diamond and circle identify the two strings at the
ends of this gap. Starting from $\ket{0000}$, a Hadamard on site~2
followed by fanout from site~2 to site~4 prepares their equal
superposition. The signs on the arcs indicate the eigenvalues of the
corresponding $ZZ$ terms. The arrows mark the sites flipped by $X_2X_4$, which
exchanges the strings and leaves the superposition invariant.
The three $ZZ$ terms therefore account for the entire variance of
$9$, giving a QFI of $36$, or $90\%$ of the optimum.}
\label{fig:fanout_basis}
\end{figure}
}{}

\paragraph{How large a gap survives in a common basis?}
We compare the two extremal eigenstates using the same random
basis. The difficulty is that averaging over bases attenuates
terms of different weights by different amounts. Introducing
a tunable probability of reversing each measurement outcome
lets us recover the original energy difference by polynomial
interpolation. We give a direct spectral-width version of the
operator-norm argument of Becker, Slote, Volberg, and Zhang~\cite{becker2025ApproximatingOperatorNorm}.

Write $H=\sum_{w=0}^k H_w$, grouping Pauli strings by weight,
and let $\rho_+$ and $\rho_-$ be states at the upper and lower
spectral endpoints. Consider the polynomial
\[
 p(t)=\sum_{w=0}^k\left(\frac{t}{3}\right)^w\Tr[(\rho_+-\rho_-)H_w],
 \qquad p(3)=W(H).
\]
We claim that $|p(t)|\leq D$ throughout $[-1,1]$.
To see this, choose the axes independently and uniformly.
For either input, measure in basis $B$, independently flip
each outcome bit with probability $(1-t)/2$, and prepare
the resulting basis string. For fixed $B$, both output energies
are averages of the same list $\{E_B(x)\}_x$. Their difference
is bounded in magnitude by $D$.

On a single site, the expectation of a nonidentity Pauli vanishes
unless the chosen axis matches it, which occurs with probability
$1/3$. Conditional on a match, the random flip multiplies its
expectation by $t$. The averaged channel thus acts in the
Heisenberg picture by multiplying each weight-$w$ string by
$(t/3)^w$, even for entangled inputs. Hence the average output
energy difference is precisely $p(t)$, proving the claim.
This comparison only serves to establish existence. The preparation
circuit never needs the extremal eigenstates.

To extrapolate to $t=3$, use the Chebyshev nodes
$t_j=\cos(j\pi/k)$ for $0\leq j\leq k$. The interpolation
weights $\ell_j(3)=\prod_{i\ne j}(3-t_i)/(t_j-t_i)$ have
sign $(-1)^j$, since exactly $j$ nodes exceed $t_j$.
These signs coincide with $T_k(t_j)$. Interpolating first
$p$ and then $T_k$ gives
\[
 W(H)=\left|\sum_{j=0}^k\ell_j(3)p(t_j)\right|
 \leq D\sum_{j=0}^k|\ell_j(3)|
 =D\sum_{j=0}^k\ell_j(3)T_k(t_j)
 =D\,T_k(3).
\]
Thus $D>0$. Choosing a maximizing basis and pair of strings
in~\cref{eqn:fanout_two_branch_QFI} proves~\cref{eqn:fanout_width_QFI}.

\paragraph{The asymptotic criterion.}
The upper bound $W(H)^2$ makes the width condition necessary.
Conversely, $T_k(3)$ is constant for fixed $k$, so the construction
achieves $\Omega(m^{1+\alpha})$ QFI under that condition.
The basis and strings require only $\bigo(m)$ bits of circuit
description, although finding them from $H$ may be costly.
Finally, the interaction-strength bound allows us to apply
\cref{corollary:no_large_QFI_state_on_QAC} with exponent $\alpha/2$,
since the target QFI eventually exceeds $m^{1+\alpha/2}$.
This excludes constant-depth preparation in $\qac^0$ even with
polynomially many ancillas, completing~\cref{eqn:fanout_width_iff}.
\end{proof}

\section{The complexity of quantum measurement}
\label{app:readout}
\suppressfloats[t]

As shown in~\cref{fig:app-iqp-post-processing}, we separate the two contributions to \(C_{\mathrm{meas}}\) at the point where readout produces a classical record.
The dilation cost \(C_{\mathrm{dila}}\) counts the coherent operations that implement the POVM, while the post-processing cost \(C_{\text{p-p}}\) counts the operations of a classical or quantum circuit that maps the record to an estimate.
In principle, one can defer readout and implement the processing coherently~\cite{nielsen2000QuantumComputationQuantumInformation}.
We track the costs separately because even a simple POVM can produce a highly informative record from which an accurate estimate is computationally hard to obtain.
Once recorded, outcomes from many shots can be stored and processed jointly on a separate device without maintaining coherence with the probe.

\begin{figure}[!htbp]
\centering
\includegraphics[width=0.6\linewidth]{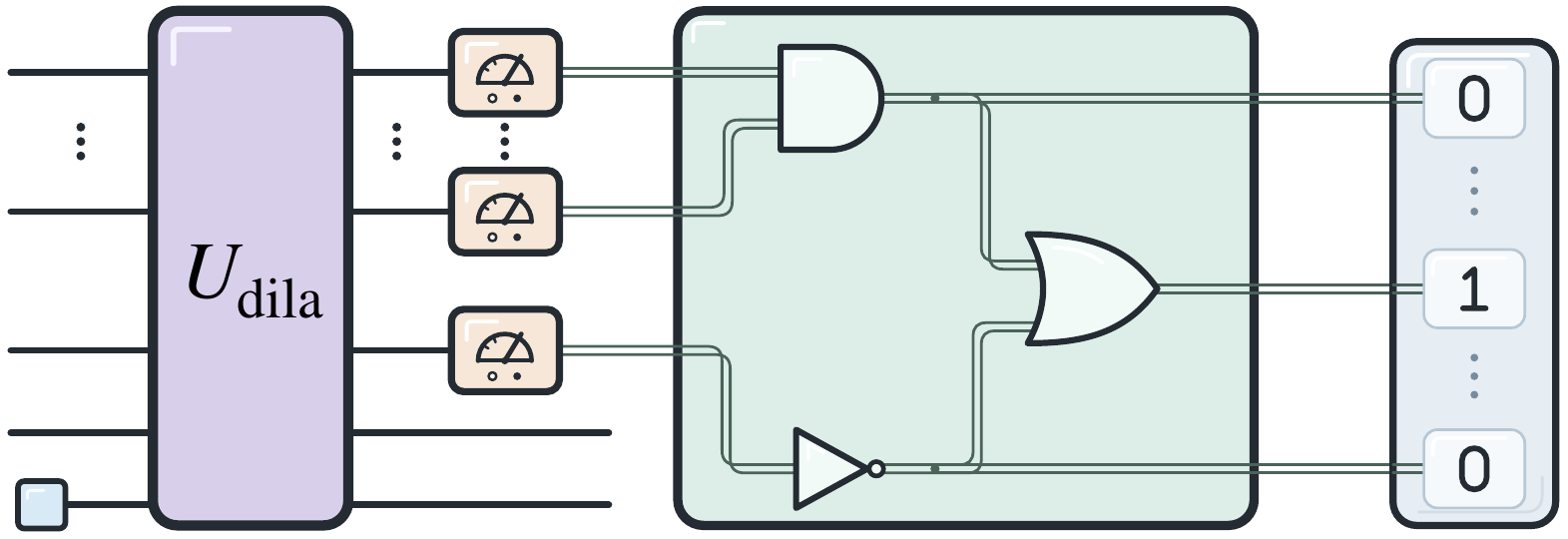}
\caption{\textbf{Two contributions to the measurement cost.}
Implementing \(U_{\mathrm{dila}}\) costs \(C_{\mathrm{dila}}\) and may use extra workspace (bottom wire,~\cref{app:preliminaries}).
Computational-basis measurements produce a classical record.
A classical (as shown) or quantum circuit processes this record to obtain the estimate at cost \(C_{\text{p-p}}\).}
\label{fig:app-iqp-post-processing}
\end{figure}

Another important motivation for treating these two components separately comes from the ``measure then ask'' paradigm, exemplified by classical shadows and shadow tomography~\cite{huang2020PredictingManyPropertiesQuantumSystemVery,Aaronson2018ShadowTomography,Elben2023RandomizedMeasurementToolbox}, as well as the classical deployment of quantum machine learning models~\cite{Schreiber2023ClassicalSurrogates,Jerbi2024ShadowsQML}.
In these examples, the recorded data are processed classically. The same cost decomposition applies when a quantum circuit processes the data.

We now examine these two components in turn.
The information-theoretic study of pure-state estimation dates back at least to the seminal work of Hayashi~\cite{Hayashi1998AsymptoticEstimationTheoryFiniteDimensional}.
A recurring observation is that relatively simple measurements can already extract substantial information about quantum states for suitable estimation tasks.
This perspective was further developed in subsequent studies, including those by Li, Ferrie, Gross, Kalev, and Caves~\cite{Li2016FisherSymmetricInformationallyComplete} and by Nolan, Szigeti, and Haine~\cite{Nolan2017optimalRobustQuantumMetrologyInteraction}.
More recently, Zhou and Chen~\cite{zhou2026randomizedmeasurementsmultiparameterquantummetrology} and Du, Cheng, Ye, Chen, Yuan, and Ma~\cite{du2026complexitydriventransitionsquantumobservation} have provided further evidence using modern quantum information techniques, particularly randomized measurements.
These results suggest that the quantum implementation of an information-theoretically efficient measurement can be remarkably simple.
Nevertheless, the computational cost of extracting the relevant information from the resulting classical data remains a separate question.

Several recent works have begun to investigate computational constraints on quantum measurement.
Meyer, Raza, Rizzo, Leone, Jerbi, and Eisert~\cite{meyer2026ComputationalRelativeEntropy} introduced computational relative entropy to characterize quantum hypothesis testing under computational constraints, particularly in relation to the achievable type-II error.
Meanwhile, Y\'ang\"uez, Hahn, and Kochanowski~\cite{Yanguez2026efficientquantummeasurements} introduced complexity-bounded distinguishability measures, including trace distance and R\'enyi divergences.
These developments highlight the importance of distinguishing information-theoretic accessibility from computationally efficient information extraction.

A measurement can preserve the local sensitivity of a quantum state while making its parameter computationally difficult to recover.
We establish this separation for the complete all-\(X\) output of a bipartite instantaneous quantum polynomial-time (IQP) circuit.
Under a specified Learning with Errors (LWE) assumption, identifying one of two values of a single scalar parameter is hard even from polynomially many measurement records.
The records contain enough information for an unrestricted decoder to succeed from one shot.
The proof controls the entire measured record, and removes the auxiliary error introduced by the LWE reduction through a signed cancellation on one challenged shot.

\subsection{IQP model and hardness statement}
\label{app:iqp-model}
\begin{figure}[t]
    \centering
    \includegraphics[width=\linewidth]{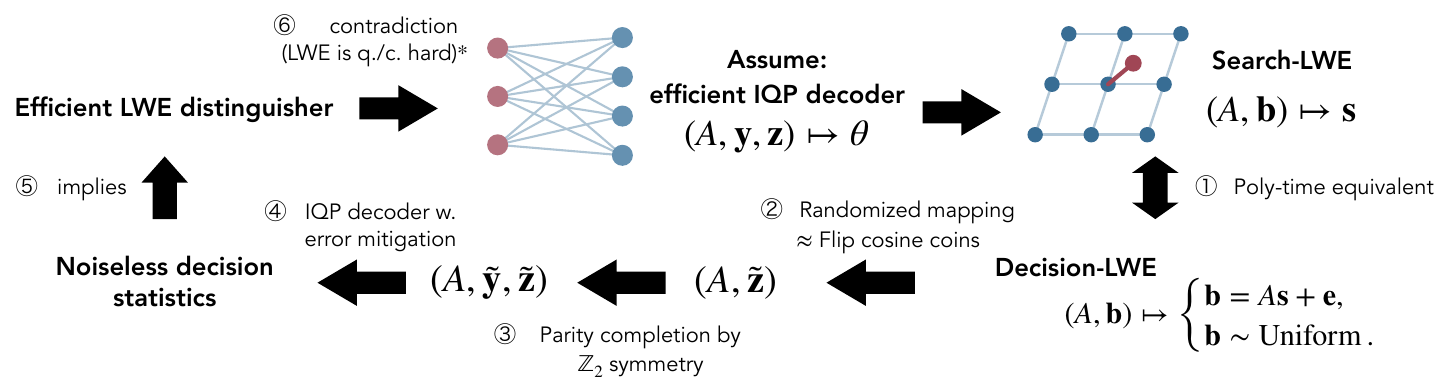}
    \caption{
    \textbf{Proof roadmap for the LWE-to-IQP reduction.}
    An efficient IQP decoder would yield an efficient LWE distinguisher
    through randomized sampling, parity completion, and auxiliary noise
    cancellation within a hybrid argument.
    The IQP circuit consists of a secret register and a data register.
    Each measurement shot produces a pair of classical bit strings
    \((\mathbf{y},\mathbf{z})\), where \(\mathbf{y}\in\{0,1\}^k\)
    and \(\mathbf{z}\in\{0,1\}^m\) denote the \(X\)-basis measurement
    outcomes of the secret and data registers, respectively.
    In steps 2--4, \((\tilde{\mathbf{y}},\tilde{\mathbf{z}})\) denotes
    the noisy measurement record generated by the reduction.
    \(^{*}\)The contradiction relies on the quantum or classical
    hardness of decisional LWE for quantum or classical decoders,
    respectively.
    }
    \label{fig:iqp-lwe-roadmap}
\end{figure}

We use a contradiction argument to prove the hardness of learning from the IQP output.As illustrated in~\cref{fig:iqp-lwe-roadmap}, we establish the computational hardness of IQP decoding by showing that an efficient IQP decoder would yield an efficient LWE distinguisher.

Let \(k\) be a positive integer, set \(m=128k\), and let \(q=q(k)\geq5\) be an odd prime bounded by a polynomial in \(k\).
Draw a public matrix \(A\) uniformly from \(\mathbb F_q^{m\times k}\), and write \(\bar A_{ij}\in[-(q-1)/2,(q-1)/2]\) for its centered integer lift.
On registers \(S\) and \(D\) of \(k\) and \(m\) qubits, respectively, define
\begin{equation}
\label{eq:app-iqp-model}
H_A=\frac{\pi}{q}\sum_{i=1}^m\sum_{j=1}^k\bar A_{ij}Z_{D_i}Z_{S_j},
\qquad
|\psi_{A,\theta}\rangle=e^{-\I\theta H_A}|+\rangle^{\otimes(k+m)}.
\end{equation}
This is a commuting two-local Hamiltonian on a bipartite graph;~\cref{fig:app-iqp-readout} shows the probe, evolution, and readout defining the estimation problem.
The matrix and lift convention are known; only \(\theta\in[1,2]\) is unknown.
Each shot prepares a fresh copy with the same \(A,\theta\) and measures every qubit in the \(X\) basis, producing \(\mathbf{y}\in\{0,1\}^k\) and \(\mathbf{z}\in\{0,1\}^m\).
Write \(P_{A,\theta}(\mathbf{y},\mathbf{z})\) for the resulting measurement law.
The two alternatives used in the reduction are \(r=\theta\in\{1,2\}\).
The public description has \(\bigo(mk\log q)\) bits and every coupling has magnitude below \(\pi/2\).

\begin{figure}[htbp]
\centering
\includegraphics[width=0.68\linewidth]{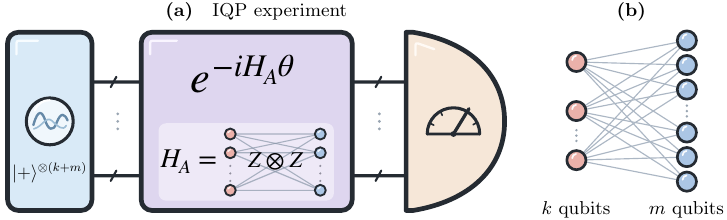}
\caption{\textbf{IQP setup and parameter-estimation problem.}
(a) A product probe evolves under the public Hamiltonian \(H_A\), with unknown scalar \(\theta\), and is measured locally.
Every qubit is measured in \(X\), and the complete outcome is \((\mathbf{y},\mathbf{z})\).
The task is to identify \(\theta\in\{1,2\}\) from repeated records with the same public \(A\).
(b) Red vertices form \(S\), blue vertices form \(D\), and each edge carries a commuting interaction \(\pi\bar A_{ij}Z_{D_i}Z_{S_j}/q\).
The graph inside the evolution block in (a) is a schematic of this weighted sum.}
\label{fig:app-iqp-readout}
\end{figure}

\noindent\textit{Cryptographic assumption.}
We consider the family of finite instances indexed by \(k\); all polynomial running times, negligible advantages, and asymptotic bounds below are defined with respect to this size parameter.
Let \(\chi=\chi_k\) be a known symmetric error distribution modulo \(q\), efficiently samplable to arbitrary polynomial bit precision.
Signed-binary decisional LWE assumes
\begin{equation}
\label{eq:app-iqp-lwe}
(A,A\boldsymbol{\Sigma}+\mathbf{e}\bmod q)\simeq_{\mathrm{comp}}(A,\mathbf{u}),
\quad
\boldsymbol{\Sigma}\sim\Unif(\{\pm1\}^k),\quad
\mathbf{e}\sim\chi^{\otimes m},\quad
\mathbf{u}\sim\Unif(\mathbb F_q^m),
\end{equation}
where all displayed random choices are independent.
Computational indistinguishability means that every polynomial-time algorithm has negligible acceptance-probability gap between the two ensembles.
The algorithm class is classical or quantum according to the assumed LWE security.
This is a binary-secret version of the decision problem in~\cref{def:app-lwe};~\cref{app:iqp-parameters} gives one fixed sequence obtained from~\cref{ass:app-lwe} through the reduction of Micciancio~\cite{micciancio2018HardnessLearningErrorsBinarySecrets}.

Define the Fourier factors \(\mu_r=\E_{e\sim\chi}\cos(2\pi r e/q)\), for \(r=1,2\), and assume that they are computable to \(\ell\) bits in time polynomial in \(k,\ell\).
We require an efficiently computable auxiliary rate \(p\in[0,1/4]\) such that
\begin{equation}
\label{eq:app-iqp-calibration}
\rho:=1-2p\leq\min(\mu_1,\mu_2),
\qquad
\Gamma:=\rho^{-m}\leq\operatorname{poly}(k).
\end{equation}
The first condition lets one reduction accommodate both Fourier factors; the second bounds the loss when its error is cancelled.
The rate \(p\) specifies the auxiliary bit flips used by the reduction.

\begin{theorem}[LWE-hard estimation from IQP readout]
\label{thm:app-iqp-noiseless}
For any fixed parameter sequence satisfying~\cref{eq:app-iqp-lwe,eq:app-iqp-calibration}, the complete all-\(X\) readout has the following properties.
\begin{enumerate}
\item \emph{Computational hardness.} For every polynomially bounded number of shots \(T=T(k)\), the complete-record ensembles satisfy
\begin{equation}
\label{eq:app-iqp-hardness}
\bigl(A,P_{A,1}^{\otimes T}\bigr)
\simeq_{\mathrm{comp}}
\bigl(A,P_{A,2}^{\otimes T}\bigr).
\end{equation}
All products are conditional on one sampled public \(A\).
Thus no decoder in the assumed algorithm class identifies a uniform \(r\in\{1,2\}\) with non-negligible advantage over \(1/2\).
\item \emph{One-shot statistical identifiability.} Except for an \(\exp[-\Omega(k)]\) fraction of matrices \(A\), an unrestricted decoder identifies \(r\) from one data record \(\mathbf{z}\) with average error \(e^{-\Omega(k)}\).
Consequently \(\dist_{\mathrm{TV}}(P_{A,1},P_{A,2})\geq1-\exp[-\Omega(k)]\) on these instances.
\item \emph{QFI preservation.} At regular parameter values, the all-\(X\) readout attains the probe's quantum Fisher information, \(\cF_C(P_{A,\theta})=\cF_Q(|\psi_{A,\theta}\rangle)=\cF_0(A)\), where
\begin{equation}
\label{eq:app-iqp-qfi}
\cF_0(A)=4\Var_{\ket{+}^{\otimes(k+m)}}(H_A)
=\frac{4\pi^2}{q^2}\|\bar A\|_F^2.
\end{equation}
This identity holds for every real bipartite coupling matrix, with \(\pi\bar A_{ij}/q\) replaced by its coupling strengths.
For the random ensemble, \(\cF_0(A)=\Theta(mk)\) with high probability.
\end{enumerate}
\end{theorem}

Here a regular value is one at which every outcome amplitude that is not identically zero is nonzero; these values have full measure.
The hardness is a statement about the random-instance ensemble, with the family fixed before the decoder and its polynomial shot budget are chosen.
In particular, an estimator with \(|\widehat\theta-r|<1/2\) and success at least \(2/3\) at both alternatives would yield a forbidden decoder by thresholding at \(3/2\).
This includes the uniform accuracy requirement \(\epsilon=1/3\) on \([1,2]\) from~\cref{eq:app-success}.
Part I~(\cref{app:iqp-part-I-lwe-map}) constructs the sampled records and proves that parity completion has negligible error.
Part II~(\cref{app:iqp-part-II-noiseless-reduction}) establishes compatibility with the auxiliary flips and uses error mitigation to prove the hardness statement.
The statistical and Fisher-information assertions are then proved separately.

\subsection{Part I: From LWE samples to complete IQP records}
\label{app:iqp-part-I-lwe-map}

The sampling construction has three steps: generate the data marginal, complete the record by fixing its parity, and bound the completion error.
We keep the attenuation inherited from the LWE errors explicit throughout this construction.

\subsubsection{Step 1: Sampling the data marginal}
\label{app:iqp-marginal}

For \(\boldsymbol{\sigma}\in\{\pm1\}^k\), let \(s_j(\boldsymbol{\sigma})=(1-\sigma_j)/2\) and \(h_i(\boldsymbol{\sigma})=(\pi/q)\sum_j\bar A_{ij}\sigma_j\).
Expanding the \(S\) register in the computational basis gives
\begin{equation}
\label{eq:app-iqp-conditional-state}
|\psi_{A,\theta}\rangle
=2^{-\frac{k}{2}}\sum_{\boldsymbol{\sigma}}|\mathbf{s}(\boldsymbol{\sigma})\rangle
\bigotimes_{i=1}^m e^{-\I\theta h_i(\boldsymbol{\sigma})Z}|+\rangle.
\end{equation}
Tracing out \(S\) leaves a uniform mixture over \(\boldsymbol{\sigma}\).
Within each term, the data qubits are independent and have \(X\)-basis amplitudes \(\cos(\theta h_i(\boldsymbol{\sigma}))\) and \(-\I\sin(\theta h_i(\boldsymbol{\sigma}))\).
Thus the marginal can be sampled by choosing a uniform sign vector and then independent bits with probabilities \(\sin^2(\theta h_i(\boldsymbol{\sigma}))\).
For later comparison with the LWE sampler, include a scalar attenuation \(\lambda\in[0,1]\) in the same product law:
\begin{equation}
\label{eq:app-iqp-data-law}
\begin{aligned}
D^\lambda_{A,\theta,\boldsymbol{\sigma}}(\mathbf{z})
&=\prod_{i=1}^m\frac{1+(-1)^{z_i}\lambda\cos(2\theta h_i(\boldsymbol{\sigma}))}{2},\\
D^\lambda_{A,\theta}(\mathbf{z})
&=2^{-k}\sum_{\boldsymbol{\sigma}} D^\lambda_{A,\theta,\boldsymbol{\sigma}}(\mathbf{z}),
\qquad
D^1_{A,\theta}(\mathbf{z})=\sum_{\mathbf{y}}P_{A,\theta}(\mathbf{y},\mathbf{z}).
\end{aligned}
\end{equation}
The last identity is the marginal just derived.
Flipping each sampled bit independently with probability \((1-\lambda)/2\) multiplies its signed mean by \(\lambda\), giving \(D^\lambda_{A,\theta}\).

Now fix a branch label \(r\in\{1,2\}\), known to the reduction, and take a decisional LWE instance \((A,\mathbf{b})\).
For every coordinate \(i\), independently perform two elementary sampling operations:
\begin{enumerate}
\item Draw \(B_i\sim\operatorname{Bern}(\sin^2(\pi r b_i/q))\).
\item Draw \(C_i\sim\operatorname{Bern}((1-\rho/\mu_r)/2)\), independently of \(B_i\), and set \(Z_i=B_i\oplus C_i\).
\end{enumerate}
The second coin has a valid probability because \(0<\rho\leq\mu_r\).
On the LWE branch, \(\mathbf{b}=A\boldsymbol{\Sigma}+\mathbf{e}\bmod q\).
Conditioning on \(A,\boldsymbol{\Sigma}=\boldsymbol{\sigma}\) and averaging over its error and the two coins gives the chain
\begin{equation}
\label{eq:app-iqp-cosine-map}
\begin{aligned}
\E\left[(-1)^{Z_i}\mid A,\boldsymbol{\Sigma}=\boldsymbol{\sigma} \right]
&\overset{Z_i=B_i\oplus C_i}{=}
\frac{\rho}{\mu_r}\E \left[(-1)^{B_i}\mid A,\boldsymbol{\Sigma}=\boldsymbol{\sigma} \right]\\
&=
\frac{\rho}{\mu_r}\E_{e_i}\left[\cos\!\left(\frac{2\pi r}{q}
\left[\sum_j\bar A_{ij}\sigma_j+e_i\right]\right) \right]\\
&\overset{\chi\text{ symmetric}}{=}
\frac{\rho}{\mu_r} \cdot \mu_r\cos(2r h_i(\boldsymbol{\sigma}))
=\rho\cos(2r h_i(\boldsymbol{\sigma})).
\end{aligned}
\end{equation}
The first equality uses independence and \(\E(-1)^{C_i}=\rho/\mu_r\).
The second uses the definition of the first coin; the integer \(r\) makes the cosine unchanged by reduction modulo \(q\).
For the third, expand the cosine of a sum and use \(\E\sin(2\pi r e_i/q)=0\) and \(\E\cos(2\pi r e_i/q)=\mu_r\).
For any bit \(Z_i\), its signed mean determines its two probabilities through \(\Pr(Z_i=z_i)=[1+(-1)^{z_i}\E(-1)^{Z_i}]/2\).
The errors and coins are independent across coordinates conditional on \(\boldsymbol{\sigma}\); averaging the resulting product over the uniform secret therefore gives
\begin{equation}
\label{eq:app-iqp-sampled-marginal}
\begin{aligned}
\Pr_{\LWE}(\mathbf{Z}=\mathbf{z}\mid A)
&=2^{-k}\sum_{\boldsymbol{\sigma}}\prod_{i=1}^m
\frac{1+(-1)^{z_i}\rho\cos(2r h_i(\boldsymbol{\sigma}))}{2}\\
&=D^\rho_{A,r}(\mathbf{z}).
\end{aligned}
\end{equation}
This identifies the entire marginal produced by the LWE instance, including the common attenuation \(\rho\) for both choices of \(r\).
On the uniform branch, the residues \(rb_i\) are independent and uniform because \(r\neq0\bmod q\).
The average of \(\cos(2\pi r b_i/q)\) is zero, so each \(B_i\), and hence each \(Z_i\), is fair; independence gives \(\Pr_{\Unif}(\mathbf{Z}=\mathbf{z}\mid A)=2^{-m}\).
The sampler only needs the public instance and the chosen \(r\).

\subsubsection{Step 2: Completing the measured record by parity}
\label{app:iqp-completion}

The complete record also includes \(k\) bits from measuring \(S\).
Every edge term \(Z_{D_i}Z_{S_j}\) flips two \(X\)-basis bits, so evolution from \(|+\rangle^{\otimes(k+m)}\) preserves even total parity.
Consequently the measured outcomes obey \(\parity(\mathbf{y})=\parity(\mathbf{z})\), where \(\parity(x)=|x|\bmod2\).
To impose this constraint on a sampled \(\mathbf{z}\), draw \(Y_1,\ldots,Y_{k-1}\) as independent fair bits and set \(Y_k=\parity(\mathbf{z})\oplus Y_1\oplus\cdots\oplus Y_{k-1}\).
This chooses uniformly among the \(K:=2^{k-1}\) allowed values of \(\mathbf{y}\).
Applied to the data law from Step 1, it gives the explicit joint distribution
\begin{equation}
\label{eq:app-iqp-completion}
Q^\lambda_{A,\theta}(\mathbf{y},\mathbf{z})
=\frac{\mathbf1\{\parity(\mathbf{y})=\parity(\mathbf{z})\}}{K}\,D^\lambda_{A,\theta}(\mathbf{z}).
\end{equation}
The indicator enforces the exact constraint, and the factor \(1/K\) is the probability of each allowed completion.
In particular, the LWE branch produces \(Q^\rho_{A,r}\).
The uniform branch produces the reference distribution
\begin{equation}
\label{eq:app-iqp-reference}
V(\mathbf{y},\mathbf{z})=2^{-(k+m-1)}\mathbf1\{\parity(\mathbf{y})=\parity(\mathbf{z})\}.
\end{equation}
This follows by substituting the uniform marginal \(2^{-m}\) into the same completion rule.
Thus \(V\) is uniform on the even-total-parity outcomes and independent of \(A,r\).
For known \(A,r\), \(Q^1_{A,r}\) also has a direct classical sampler: draw a fresh uniform \(\boldsymbol{\sigma}\), sample the marginal bits with \(\lambda=1\), and complete their parity.

\subsubsection{Step 3: Proving that the completion error is negligible}
\label{app:iqp-completion-error}

We now compare the completed law \(Q^1_{A,r}\) with the complete IQP law \(P_{A,r}\).
This comparison measures the error of parity completion; the attenuation \(\rho\) in the LWE sampler will be handled in Part II.
To evaluate the complete law, put
\(f_{\mathbf{z}}(\boldsymbol{\sigma};\theta)=\prod_i\cos(\theta h_i(\boldsymbol{\sigma}))^{1-z_i}\sin(\theta h_i(\boldsymbol{\sigma}))^{z_i}\).
Taking the \(X\)-basis overlap on \(S\) in~\cref{eq:app-iqp-conditional-state} gives
\begin{equation}
\label{eq:app-iqp-real-amplitudes}
\langle \mathbf{y}_X,\mathbf{z}_X|\psi_{A,\theta}\rangle
=(-\I)^{|\mathbf{z}|}R_{\mathbf{y},\mathbf{z}}(\theta),
\qquad
R_{\mathbf{y},\mathbf{z}}(\theta)=2^{-k}\sum_{\boldsymbol{\sigma}}(-1)^{\mathbf{y}\cdot \mathbf{s}(\boldsymbol{\sigma})}f_{\mathbf{z}}(\boldsymbol{\sigma};\theta)\in\mathbb R.
\end{equation}
The character \((-1)^{\mathbf{y}\cdot \mathbf{s}(\boldsymbol{\sigma})}\) comes from the \(S\)-register Hadamard transform, and \((-\I)^{|\mathbf{z}|}\) collects the phases of the data amplitudes.
Pair each \(\boldsymbol{\sigma}\) with \(-\boldsymbol{\sigma}\), and index the \(K\) pairs by \(c=1,\ldots,K\), choosing the representative \(\boldsymbol{\sigma}_c\) with first coordinate \(+1\).
Write \(f_{\mathbf{z}}(c;\theta)=f_{\mathbf{z}}(\boldsymbol{\sigma}_c;\theta)\), \(D^1_{A,\theta,c}=D^1_{A,\theta,\boldsymbol{\sigma}_c}\), and \(\xi_{\mathbf{y}}(c)=(-1)^{\mathbf{y}\cdot \mathbf{s}(\boldsymbol{\sigma}_c)}\).
Negating \(\boldsymbol{\sigma}\) multiplies \(f_{\mathbf{z}}\) by \((-1)^{|\mathbf{z}|}\) and the character by \((-1)^{|\mathbf{y}|}\), so the two terms cancel on odd total parity and add on even total parity.
On the allowed sector this gives
\begin{equation}
\label{eq:app-iqp-cross-terms}
P_{A,\theta}(\mathbf{y},\mathbf{z})=K^{-2}\left|\sum_{c=1}^K\xi_{\mathbf{y}}(c)f_{\mathbf{z}}(c;\theta)\right|^2,
\qquad
Q^1_{A,\theta}(\mathbf{y},\mathbf{z})=K^{-2}\sum_{c=1}^K f_{\mathbf{z}}(c;\theta)^2.
\end{equation}
The second equality uses \(f_{\mathbf{z}}(c;\theta)^2=D^1_{A,\theta,c}(\mathbf{z})\) and the fact that the two representatives have the same conditional data law.
Both distributions vanish on the forbidden sector.
Their difference consists precisely of interference terms between distinct pairs.

For probability distributions \(P,Q\) over the same measure space, we write \(\operatorname{BC}(P,Q)=\sum_{\mathbf{z}}\sqrt{P(\mathbf{z})Q(\mathbf{z})}\) for their Bhattacharyya distance~\cite{BhattacharyyaMeasureOfDivergence1946}.
The preceding expansion bounds the completion error by these overlaps.
\begin{lemma}[Full-record parity completion]
\label{lem:app-iqp-completion}
For every \(A,\theta\),
\begin{equation}
\label{eq:app-iqp-completion-bound}
\dist_{\mathrm{TV}}(P_{A,\theta},Q^1_{A,\theta})
\leq\frac1{2K}\sum_{c\neq c'}\operatorname{BC}(D^1_{A,\theta,c},D^1_{A,\theta,c'}).
\end{equation}
Thus, small overlaps between conditional data laws control the interference omitted by parity completion.
\end{lemma}
\begin{proof}
Subtract the two expressions in~\cref{eq:app-iqp-cross-terms}; their diagonal terms cancel.
The triangle inequality, followed by summation over the \(K\) allowed values of \(\mathbf{y}\) for each \(\mathbf{z}\), gives
\begin{equation}
\begin{aligned}
\dist_{\mathrm{TV}}(P_{A,\theta},Q^1_{A,\theta})
&=\frac1{2K^2}\sum_{\mathbf{z}}\sum_{\mathbf{y}:\,\parity(\mathbf{y})=\parity(\mathbf{z})}
\left|\sum_{c\neq c'}\xi_{\mathbf{y}}(c)\xi_{\mathbf{y}}(c')f_{\mathbf{z}}(c;\theta)f_{\mathbf{z}}(c';\theta)\right|\\
&\leq\frac1{2K}\sum_{c\neq c'}\sum_{\mathbf{z}}|f_{\mathbf{z}}(c;\theta)f_{\mathbf{z}}(c';\theta)|\\
&=\frac1{2K}\sum_{c\neq c'}\operatorname{BC}(D^1_{A,\theta,c},D^1_{A,\theta,c'}).
\end{aligned}
\end{equation}
The last equality follows by replacing each squared amplitude by its conditional probability.
This proves the bound for every fixed matrix.
\end{proof}

To bound its expectation over \(A\), each independent row supplies a constant contraction of the overlap.
We establish the estimate also for distinct parameter labels, which will later give one-shot statistical identification.
\begin{lemma}[Separation of parameter and sign labels]
\label{lem:app-iqp-overlap}
For distinct \((r,c)\neq(r',c')\), with \(r,r'\in\{1,2\}\),
\begin{equation}
\label{eq:app-iqp-overlap}
\E_A\operatorname{BC}(D^1_{A,r,c},D^1_{A,r',c'})\leq\left(\frac{7}{8}\right)^m.
\end{equation}
Each row contracts the expected overlap by at least \(1/8\); independence multiplies these contractions across the \(m\) data bits.
\end{lemma}
\begin{proof}
For Bernoulli probabilities \(a,b\), Cauchy-Schwarz applied to their square-root probability vectors gives \(|a-b|\leq\sqrt{1-\operatorname{BC}^2}\).
Hence \(\operatorname{BC}\leq\sqrt{1-(a-b)^2}\leq1-(a-b)^2/2\).
For one row, take \(a=[1+\cos(2r h_i(\boldsymbol{\sigma}_c))]/2\) and \(b=[1+\cos(2r'h_i(\boldsymbol{\sigma}_{c'}))]/2\).
If \(c\neq c'\), the vectors \(r\boldsymbol{\sigma}_c,r'\boldsymbol{\sigma}_{c'}\) are linearly independent over \(\mathbb F_q\): proportional sign vectors must agree up to an overall sign, and would belong to the same pair.
Their inner products with a uniform row are therefore independent uniform residues.
Each corresponding cosine has mean zero and second moment \(1/2\), so the squared difference of the cosines has expectation one.
If \(c=c'\), distinct labels require \(r\neq r'\); the common row inner product is uniform, and orthogonality of the characters at frequencies \(1,-1,2,-2\) gives the same expectation because \(q\geq5\).
In either case \(\E(a-b)^2=1/4\), so the expected row overlap is at most \(1-(1/2)(1/4)=7/8\).
Bhattacharyya overlaps multiply for product laws, and the rows of \(A\) are independent, proving~\cref{eq:app-iqp-overlap}.
\end{proof}

There are \(K(K-1)\) ordered pairs with \(c\neq c'\).
Combining the two lemmas and substituting \(K=2^{k-1}\), \(m=128k\) yields
\begin{equation}
\label{eq:app-iqp-negligible-error}
\begin{aligned}
\E_A\dist_{\mathrm{TV}}(P_{A,r},Q^1_{A,r})
&\leq\frac{K(K-1)}{2K}\left(\frac{7}{8}\right)^m
=:\Delta_k\\
&=\frac{2^{k-1}-1}{2}\left(\frac{7}{8}\right)^{128k}
\leq e^{-\left[128\log\left(\frac{8}{7}\right)-\log2\right]k}
=\operatorname{negl}(k).
\end{aligned}
\end{equation}
The exponent has a positive constant coefficient, so for every constant \(a>0\) the bound is at most \(k^{-a}\) for all sufficiently large \(k\).
Because both joint ensembles have the same public-matrix marginal, their total variation distance equals this conditional distance averaged over \(A\).
Markov's inequality also gives exponentially small completion error for all but an exponentially small fraction of matrices.
This completes the sampling and approximation argument: parity completion of the exact marginal reproduces the complete IQP record to negligible error, while completion of the LWE-sampled marginal produces the explicit law \(Q^\rho_{A,r}\).

\subsection{Part II: Compatibility, error mitigation, and hardness}
\label{app:iqp-part-II-noiseless-reduction}

We now relate the sampled law \(Q^\rho_{A,r}\) to \(Q^1_{A,r}\), and use a decoder for complete IQP records to distinguish the two LWE branches.
For brevity write \(Q_{A,r}=Q^1_{A,r}\) in this part.

\subsubsection{Compatibility of bit flips with parity completion}

Let \(F_i\) flip both \(z_i\) and \(y_{j(i)}\), where \(j(i)=1+((i-1)\bmod k)\).
These permutations commute, satisfy \(F_i^2=\id\), and preserve total parity.
Applying each paired flip independently with probability \(p\) defines
\begin{equation}
\label{eq:app-iqp-paired-channel}
\mathcal E_p=\prod_{i=1}^m[(1-p)\id+pF_i],
\qquad
\mathcal E_pQ^\lambda_{A,\theta}=Q^{\rho\lambda}_{A,\theta},
\qquad
\mathcal E_pV=V.
\end{equation}
The middle identity expresses the compatibility of bit flips and completion.
For each fixed flip pattern, the flips on \(\mathbf{y}\) bijectively map its old parity class to the parity class of the new \(\mathbf{z}\).
Thus \(\mathbf{y}\) remains uniform conditional on the new data record, exactly as in Step 2.
Meanwhile the independent flips on \(z_i\) multiply their signed means by \(1-2p=\rho\), changing \(D^\lambda_{A,\theta}\) into \(D^{\rho\lambda}_{A,\theta}\).
These two observations prove the identity; the last equality follows because every \(F_i\) permutes the uniform even-parity sector.

At \(\lambda=1\), the identity rewrites the two sampled laws from Part I as
\begin{equation}
\label{eq:app-iqp-challenge-laws}
\mathbf{b}=A\boldsymbol{\Sigma}+\mathbf{e}\pmod q\ \Longrightarrow\ W\sim Q^\rho_{A,r}=\mathcal E_pQ_{A,r},
\qquad
\mathbf{b}\text{ uniform}\ \Longrightarrow\ W\sim V=\mathcal E_pV.
\end{equation}
Both laws are conditional on the same public \(A\).
The paired-flip representation in~\cref{fig:app-iqp-reduction} accounts for the attenuation already present in the sampler's output.
Since total variation contracts under a stochastic channel, it also gives
\(\E_A\dist_{\mathrm{TV}}(Q^\rho_{A,r},\mathcal E_pP_{A,r})\leq\Delta_k\).
Thus the same negligible completion error remains after the auxiliary flips.
We next cancel their effect on a decoder's decision expectation.

\begin{figure}[htbp]
\centering
\begin{tikzpicture}[x=1cm,y=1cm,>=stealth,font=\small,
  heading/.style={anchor=west,inner xsep=0pt,font=\small\bfseries},
  rowlabel/.style={anchor=west,inner xsep=0pt},
  bit/.style={draw=black!50,minimum size=0.44cm,inner sep=0pt,font=\small\ttfamily}]
\node[heading] at (0,1.98) {(a) Action of \(F_1\) on \(y_1y_2\)};
\node at (1.05,1.34) {Even data parity};
\node at (3.85,1.34) {Odd data parity};
\draw[black!35] (0,1.07) -- (4.90,1.07);
\foreach \rowY/\beforeBit/\afterBit in {0.65/0/1,-0.10/1/0}{
  \node[bit,fill=blue!12] at (0.83,\rowY) {\beforeBit};
  \node[bit]              at (1.27,\rowY) {\beforeBit};
  \draw[->,semithick] (1.70,\rowY) -- (3.20,\rowY);
  \node[bit,fill=blue!12] at (3.63,\rowY) {\afterBit};
  \node[bit]              at (4.07,\rowY) {\beforeBit};
}
\node[heading] at (5.55,1.98) {(b) Independent paired flips with probability \(p\)};
\node[rowlabel] at (5.55,1.34) {Branch};
\node at (9.45,1.34) {Signed mean of a data bit};
\node at (14.25,1.34) {Full-record law};
\draw[black!35] (5.55,1.07) -- (15.90,1.07);
\node[rowlabel] at (5.55,0.65) {LWE};
\node at (9.45,0.65) {\(\cos(2r h_i(\boldsymbol{\sigma})) \longmapsto \rho\cos(2r h_i(\boldsymbol{\sigma}))\)};
\node at (14.25,0.65) {\(Q_{A,r}\xrightarrow{\;\mathcal E_p\;}Q^\rho_{A,r}\)};
\node[rowlabel] at (5.55,-0.10) {Uniform};
\node at (9.45,-0.10) {\(0 \longmapsto 0\)};
\node at (14.25,-0.10) {\(V\xrightarrow{\;\mathcal E_p\;}V\)};
\end{tikzpicture}
\caption{\textbf{Paired-flip representation of the two challenge laws in~\cref{eq:app-iqp-challenge-laws} at fixed \(A,r\).}
(a) For \(k=2\), flipping \(z_1\) changes the required parity of \(y_1y_2\). Flipping \(y_1\) (shaded) pairs the allowed completions one to one, so they remain equiprobable.
(b) A flip reverses the sign of \((-1)^{Z_i}\), multiplying its mean by \((1-p)-p=\rho\) after averaging over the flip.
On the LWE branch the bits are independent conditional on \(\boldsymbol{\Sigma}=\boldsymbol{\sigma}\), so their new biases give \(D^\rho_{A,r,\boldsymbol{\sigma}}\). Averaging over \(\boldsymbol{\sigma}\) and completing parity gives \(Q^\rho_{A,r}\).
On the uniform branch each \(F_i\) permutes the even-parity records and hence preserves their uniform law \(V\).}
\label{fig:app-iqp-reduction}
\end{figure}

\subsubsection{Signed cancellation on one record}

The cancellation preserves a bounded decision output.
It is a signed inverse-channel construction of the kind used in measurement-error mitigation~\cite{bravyi2021MitigatingMeasurementErrors}.

\begin{lemma}[Signed cancellation on one record]
\label{lem:app-iqp-cancellation}
For any distribution \(P\) on full records and any randomized sign-valued test \(f(A,x)\in\{-1,+1\}\), draw independent \(s_i\sim\operatorname{Bern}(p)\), put \(F_s=\prod_iF_i^{s_i}\), and output \(g(A,W)=(-1)^{|s|}f(A,F_sW)\).
Then, at every fixed \(A\),
\begin{equation}
\label{eq:app-iqp-cancellation}
\E_{W\sim\mathcal E_pP}g(A,W)
=\rho^m\E_{X\sim P}f(A,X)
=\Gamma^{-1}\E_{X\sim P}f(A,X).
\end{equation}
Thus one call to the test, \(m\) extra coins, and \(\bigo(m)\) bit flips recover the expectation under \(P\), scaled by \(\Gamma^{-1}\).
\end{lemma}
\begin{proof}
Averaging the signed output over \(s\) applies \(\mathcal R_p=\prod_i[(1-p)\id-pF_i]\) to the input law.
For each factor,
\begin{equation}
\label{eq:app-iqp-inverse-identity}
[(1-p)\id-pF_i][(1-p)\id+pF_i]
=[(1-p)^2-p^2]\id=\rho \id,
\qquad
\mathcal R_p\mathcal E_p=\rho^m \id.
\end{equation}
The mixed terms cancel and \(F_i^2=\id\) removes the quadratic permutation; commutativity lets us multiply these identities over all \(m\) factors.
Integrating \(f\) against the resulting signed measure proves~\cref{eq:app-iqp-cancellation}.
Linearity also averages over the test's randomness or a quantum test's final measurement, so the statement includes quantum processing of classical records.
\end{proof}

\subsubsection{From a many-shot IQP decoder to an LWE distinguisher}

For repeated records, couple each pair of single-record laws conditional on the same public \(A\).
The chance that any of the \(T\) pairs differs is bounded by the sum of their mismatch probabilities, giving
\begin{equation}
\label{eq:app-iqp-product-approximation}
\E_A\dist_{\mathrm{TV}}\!\left(P_{A,r}^{\otimes T},Q_{A,r}^{\otimes T}\right)
\leq T\E_A\dist_{\mathrm{TV}}(P_{A,r},Q_{A,r})
\leq T\Delta_k.
\end{equation}
The bound is negligible for every polynomial \(T\).
It permits replacing the decoder's measurement records by the efficiently sampled completed records while controlling its success probability.

We next isolate one challenged position in a decoder using \(T\) records.
Let \(\mathcal D_T\) output one when it guesses \(r=2\), and let its success advantage over \(1/2\) on measurement records, averaged over \(A\) and a uniform \(r\), be \(\epsilon_P\).
For each fixed \(r\), introduce the conditional product laws
\begin{equation}
\label{eq:app-iqp-hybrids}
\mathsf H_j^{(r)}=\bigl(A,Q_{A,r}^{\otimes j}\otimes V^{\otimes(T-j)}\bigr),
\qquad
h_j^{(r)}=\Pr[\mathcal D_T(\mathsf H_j^{(r)})=1],
\quad 0\leq j\leq T.
\end{equation}
Each adjacent pair replaces one record.
Both sequences start with the same law, so \(h_0^{(1)}=h_0^{(2)}=:h_0\).
Their endpoints give surrogate success advantage \(\epsilon_Q=(h_T^{(2)}-h_T^{(1)})/2\).
Equation~\eqref{eq:app-iqp-product-approximation} bounds the change of each success event and hence gives \(|\epsilon_P-\epsilon_Q|\leq T\Delta_k\).

For an adjacent comparison at position \(j\), independently generate \(B_i\sim Q_{A,r}\) for \(i<j\) and \(B_i\sim V\) for \(i>j\), and use the sign test
\begin{equation}
\label{eq:app-iqp-one-position-test}
f_{r,j}(A,x)=2\mathcal D_T(A,B_1,\ldots,B_{j-1},x,B_{j+1},\ldots,B_T)-1.
\end{equation}
Its expectations on \(x\sim Q_{A,r}\) and \(x\sim V\), averaged over \(A\) and the background records, are \(2h_j^{(r)}-1\) and \(2h_{j-1}^{(r)}-1\).
Apply~\cref{lem:app-iqp-cancellation} to this test and the challenge laws in~\cref{eq:app-iqp-challenge-laws}.
Because \(\mathcal E_pV=V\), both branch expectations acquire the same multiplier \(\Gamma^{-1}\); their difference is
\(2\Gamma^{-1}(h_j^{(r)}-h_{j-1}^{(r)})\).
Accepting when the signed output is \(+1\) divides this gap by two.

An explicit LWE distinguisher \(\mathcal B\) now chooses \(r\) uniformly from \(\{1,2\}\) and \(J\) uniformly from \(\{1,\ldots,T\}\), constructs \(W\) from its challenge, and accepts when
\(a_r(-1)^{|s|}f_{r,J}(A,F_sW)=+1\), where \(a_1=-1\), \(a_2=1\).
This uses one challenge and one invocation of \(\mathcal D_T\).
Averaging the oriented acceptance gaps gives
\begin{equation}
\label{eq:app-iqp-direct-reduction}
\begin{aligned}
\Pr_{\LWE}[\mathcal B=1]-\Pr_{\Unif}[\mathcal B=1]
&=\frac1{2T\Gamma}\sum_{r=1}^2a_r\sum_{j=1}^T(h_j^{(r)}-h_{j-1}^{(r)})\\
&=\frac{(h_T^{(2)}-h_0)-(h_T^{(1)}-h_0)}{2T\Gamma}
=\frac{\epsilon_Q}{T\Gamma}
\geq\frac{\epsilon_P-T\Delta_k}{T\Gamma}.
\end{aligned}
\end{equation}
The inner sums telescope because each intermediate acceptance probability appears once with each sign.
The common reference contribution \(h_0\) then cancels, and the surrogate approximation supplies the final inequality.
Only the challenged position needs cancellation: the other \(T-1\) records already have the prescribed surrogate or reference laws.
The resulting loss is linear in \(T\) and polynomial in the one-record cancellation factor \(\Gamma\).

For a finite implementation, approximate every coin probability to \(2^{-k^2}\) absolute accuracy and clip it to \([0,1]\).
Cosines and the Fourier factors are computable at this precision, and \(\mu_r\geq\rho\geq1/2\) controls the division in the cosine map.
A coupling of exact and approximate coins changes the acceptance gap by at most \(\eta_k=\operatorname{poly}(T,m,k)2^{-k^2}\).
Uniformly sampling \(J\) by rejection with at most \(k^2\) trials adds at most \(2^{-k^2}\), since each trial succeeds with probability at least \(1/2\).
Thus the implemented version of~\cref{eq:app-iqp-direct-reduction} has only an additional negligible subtraction \(\eta_k\) and runs in worst-case polynomial time.
For any polynomial \(T\), the quantities \(T\Delta_k\) and \(\eta_k\) are negligible and \(T\Gamma\) is polynomial.
A non-negligible \(\epsilon_P\) would therefore contradict~\cref{eq:app-iqp-lwe}.
This proves the hardness assertion of~\cref{thm:app-iqp-noiseless};~\cref{app:iqp-information} proves its statistical and Fisher assertions.
The same proof covers quantum decoders, since all auxiliary processing is classical and the cancellation identity is linear in the decoder's output probabilities.

\subsection{Fisher information and one-shot identification}
\label{app:iqp-information}

The remaining assertions of~\cref{thm:app-iqp-noiseless} follow from the amplitudes and overlap estimates established in Part I.

\subsubsection{Fisher information of the all-\(X\) readout}

Equation~\eqref{eq:app-iqp-real-amplitudes} writes every all-\(X\) outcome amplitude as a real function times a parameter-independent phase.
For an outcome \(\mathbf{x}=(\mathbf{y},\mathbf{z})\), differentiation gives \(\partial_\theta P_{\mathbf{x}}=2R_{\mathbf{x}}R'_{\mathbf{x}}\), while the normalization gives \(\sum_{\mathbf{x}}R_{\mathbf{x}}R'_{\mathbf{x}}=0\).
In the Fisher sums below, identically zero amplitudes are omitted.
At regular values, substitution into the classical and pure-state quantum Fisher formulas therefore gives
\begin{equation}
\label{eq:app-iqp-fisher-saturation}
\cF_C(P_{A,\theta})
=\sum_{\mathbf{x}}\frac{(2R_{\mathbf{x}}R'_{\mathbf{x}})^2}{R_{\mathbf{x}}^2}
=4\sum_{\mathbf{x}}(R'_{\mathbf{x}})^2
=4\left[\sum_{\mathbf{x}}(R'_{\mathbf{x}})^2-\left|\sum_{\mathbf{x}}R_{\mathbf{x}}R'_{\mathbf{x}}\right|^2\right]
=\cF_Q(|\psi_{A,\theta}\rangle).
\end{equation}
The subtracted term vanishes by normalization; this is the fixed-phase mechanism underlying Fisher-optimal real models~\cite{miyazaki2022ImaginarityFree}.
Also \(\langle H_A\rangle_+=0\), and the product of any two distinct edge Pauli strings contains an uncancelled \(Z\), with zero expectation in the product probe.
Hence \(\langle H_A^2\rangle_+=(\pi^2/q^2)\sum_{ij}\bar A_{ij}^2\), proving~\cref{eq:app-iqp-qfi}.
The same reasoning works for arbitrary real couplings.
Each nonzero analytic amplitude has isolated zeros, establishing the full-measure regular set.
At a zero-probability outcome, the score definition from~\cref{app:preliminaries} can differ from its continuous extension, which is why the Fisher identity is stated at regular values.
Finally, \(\E[\bar A_{ij}^2/q^2]=(q^2-1)/(12q^2)\); concentration of these independent bounded variables gives \(\cF_0(A)=\Theta(mk)\) except with probability \(\exp[-\Omega(mk)]\).

\subsubsection{Statistical identification from one record}

For equiprobable laws \(P_1,\ldots,P_L\), maximum-likelihood decoding has error at most \(L^{-1}\sum_a\sum_{b\neq a}\operatorname{BC}(P_a,P_b)\).
Indeed, an error under label \(a\) requires some \(P_b(\mathbf{z})\geq P_a(\mathbf{z})\), on which \(P_a(\mathbf{z})\leq\sqrt{P_a(\mathbf{z})P_b(\mathbf{z})}\); summing over outcomes and competing labels proves the bound.
Apply it to the \(2K\) labels \((r,c)\) and use~\cref{lem:app-iqp-overlap} to obtain
\begin{equation}
\label{eq:app-iqp-one-shot}
\E_A \left[P_{\mathrm{err}}^{\mathrm{ML}}(A) \right]
\leq(2K-1)\left(\frac{7}{8}\right)^m=e^{-\Omega(k)}.
\end{equation}
Here \(m=128k\) makes \(k\log2+128k\log(7/8)\) negative with magnitude proportional to \(k\).
Markov's inequality with the square root of this upper bound gives exponentially small error for all but exponentially few matrices.
Discarding the decoded class can only reduce the parameter error.
The optimal binary error is \((1-\dist_{\mathrm{TV}})/2\), and retaining \(\mathbf{y}\) cannot decrease distinguishability, proving the one-shot assertion.

\subsection{A fixed standard-LWE sequence and computational cost}
\label{app:iqp-parameters}

We finally give parameters satisfying the assumptions for every polynomial shot budget on one family.
For each integer \(d\geq2\), choose \(q\) as the least prime at least \(d^4\), and set
\begin{equation}
\label{eq:app-iqp-fixed-parameters}
k=\left\lceil2(d+1)(\log_2q+1)\right\rceil,
\qquad m=128k,
\qquad s_0=d,
\qquad s_b=2s_0\sqrt{k+1}.
\end{equation}
Bertrand's bound gives \(d^4\leq q\leq2d^4\) for large \(d\), hence \(k=\Theta(d\log d)\) and every parameter has polynomial size.
We invoke~\cref{ass:app-lwe} for standard decisional LWE with secret dimension \(d\), modulus \(q\), \(k+1\) samples, and integer discrete-Gaussian errors of parameter \(s_0\).
Micciancio's result ~\cite[Corollary 3.4]{micciancio2018HardnessLearningErrorsBinarySecrets} transfers this assumption to signed-binary LWE of dimension \(k\), polynomially many samples, and Gaussian parameter \(s_b\): its conditions hold because \(k+1\geq(d+1)(\log_2q+1)\), \(d=\omega(\log k)\), \(s_0=\omega(\sqrt{\log k})\), and \(q\leq2^{\operatorname{poly}(k)}\).
Take \(\chi\) to be the reduction modulo \(q\) of the integer law proportional to \(\exp(-\pi e^2/s_b^2)\).
The usual \(\{0,1\}\)-secret convention is equivalent: from \(\mathbf{b}=A_0\mathbf{s}+\mathbf{e}\), set \(A=2^{-1}A_0\) and \(\mathbf{b}'=\mathbf{b}-A\mathbf1=A(2\mathbf{s}-\mathbf1)+\mathbf{e}\); the map preserves the uniform branch.

The Gaussian moment satisfies \(\E e^2=\bigo(s_b^2)=\bigo(d^2k)\), by bounding its second-moment sum by \(\bigo(s_b^3)\) and its normalizing sum below by \(\Omega(s_b)\).
Since \(1-\cos x\leq x^2/2\), its two Fourier factors obey
\begin{equation}
\label{eq:app-iqp-small-rate}
p_{\LWE}:=\frac{1-\min(\mu_1,\mu_2)}2
=\frac{1}{2}\max_{r=1,2}\E\left[1-\cos\left(\frac{2\pi r e}{q}\right)\right]
\leq\frac{4\pi^2\E e^2}{q^2}
=\bigo\left(\frac{d^2k}{q^2}\right).
\end{equation}
Reduction modulo \(q\) leaves these cosines unchanged, so the integer moment bounds the modular error as well.
Choose \(p=\max\{p_{\LWE},k^{-4}\}\), which ensures \(\rho\leq\min(\mu_1,\mu_2)\).
Using \(k=\Theta(d\log d)\) and \(q=\Theta(d^4)\), the ratio \(p_{\LWE}/k^{-4}=\bigo(d^2k^5/q^2)=\bigo((\log d)^5/d)\) tends to zero.
Thus eventually \(p=k^{-4}\), and
\begin{equation}
\label{eq:app-iqp-fixed-overhead}
\log\Gamma=-128k\log(1-2k^{-4})=\bigo(k^{-3}),
\quad
\Gamma=1+\bigo(k^{-3}).
\end{equation}
The estimate follows from \(-\log(1-x)=x+\bigo(x^2)\) near zero.
It verifies~\cref{eq:app-iqp-calibration} with a bounded cancellation factor independent of \(T\).
The family, error distribution, and auxiliary rate have all been fixed before choosing a decoder.

These parameters also meet the numerical-efficiency assumptions.
The prime can be found by deterministic search and primality testing in time polynomial in \(d\).
For \(\ell\)-bit precision, truncating the Gaussian to \(|e|\leq C s_b\sqrt{\ell+\log k}\) leaves mass at most \(2^{-\ell}\), for sufficiently large constant \(C\).
The remaining polynomially many terms allow evaluation of its probabilities and Fourier factors, and approximate sampling, in polynomial time.
Since \(k=\Theta(d\log d)\), polynomial running time and negligible advantage are equivalent along this sequence whether indexed by \(d\) or \(k\).

The construction places the computational obstruction in \(C_{\text{p-p}}\) from~\cref{eq:app-total-cost}, illustrated in~\cref{fig:app-iqp-post-processing}.
The probe needs \(\bigo(k+m)\) one-qubit gates, the public Hamiltonian has \(mk\) explicitly specified commuting interactions, and the all-\(X\) readout applies one Hadamard per qubit for a cost of \(\bigo(k+m)\) gates per shot.
Let \(a_{\LWE}(B)\) be the largest absolute LWE acceptance gap achievable by a circuit of at most \(B\) arbitrary two-qubit gates, with advice independent of the sampled \(A\).
For a decoder of cost \(G\) in the same gate model,~\cref{eq:app-iqp-direct-reduction} gives
\begin{equation}
\label{eq:app-iqp-gate-bound}
\Pr[\widehat r=r]-\frac{1}{2}
\leq T\Gamma\,a_{\LWE}\!\left(G+\operatorname{poly}(T,m,k,\log q)\right)
+T\Delta_k+\operatorname{negl}(k).
\end{equation}
The added circuit cost generates the background records, computes the coin probabilities, and applies the paired flips and final sign.
This gives the conditional exclusion of polynomial decoding cost, including quantum post-processing when LWE is secure against quantum circuits.
Nonuniform LWE security over a fixed finite universal gate set makes \(a_{\LWE}(B)\) negligible for polynomial \(B\) in this model as well.
Indeed, approximate each gate to error \(\delta/B\):~\cref{lem:app-hybrid} bounds the change in each branch's acceptance probability by \(\delta\), and hence the acceptance-gap change by \(2\delta\).
Taking \(\delta=2^{-k^2}\) gives polynomial synthesis overhead and negligible error.
The approximating circuits supply polynomial-size nonuniform advice independent of the sampled \(A\); in the uniform-time version, gate approximations are generated in polynomial time.
Efficient preprocessing of \(A\) is included in \(G\) and can be reproduced by the reduction.
The resulting gate bound applies to decoding the complete classical all-\(X\) records of the prescribed IQP experiment.

\begin{remark}[Efficient decoding with a different local readout]
Replacing the all-\(X\) measurement by \(Z_S\otimes X_D\) on the same probe reveals the latent sign vector \(\boldsymbol{\sigma}\) and preserves the probe's QFI at the regular parameter values of this readout.
For all but an \(\exp[-\Omega(k)]\) fraction of matrices \(A\), a polynomial-time decoder then identifies a uniformly random \(r\in\{1,2\}\) from a single record with error \(\exp[-\Omega(k)]\).
Both local readouts require \(\bigo(k+m)\) gates to produce a record, while their decoding costs differ.
\end{remark}

\begin{proof}
Equation~\eqref{eq:app-iqp-conditional-state} shows that measuring \(S\) in \(Z\) reveals a uniformly random \(\boldsymbol{\sigma}\in\{\pm1\}^k\), giving the joint law \(\widetilde P_{A,\theta}(\boldsymbol{\sigma},\mathbf{z})=2^{-k}D^1_{A,\theta,\boldsymbol{\sigma}}(\mathbf{z})\).
The vector \(\boldsymbol{\sigma}\) is resampled independently for every shot.
At regular values each conditional Bernoulli factor has Fisher information \(4h_i(\boldsymbol{\sigma})^2\).
The uniform weight is parameter independent, and the data bits are independent conditional on \(\boldsymbol{\sigma}\), so their Fisher informations add and average to
\begin{equation}
\label{eq:app-iqp-alternative-fisher}
\cF_C(\widetilde P_{A,\theta})
=4\E_{\boldsymbol{\sigma}} \left[\sum_i h_i(\boldsymbol{\sigma})^2 \right]
=\frac{4\pi^2}{q^2}\sum_{i,j}\bar A_{ij}^2
=\cF_0(A).
\end{equation}
The second equality follows by expanding \(h_i(\boldsymbol{\sigma})^2\) and using \(\E_{\boldsymbol{\sigma}}[\sigma_j\sigma_{j'}]  =\delta_{jj'}\);~\cref{eq:app-iqp-qfi} identifies the last expression with the probe's QFI.

For decoding, the observed \(\boldsymbol{\sigma}\) leaves only the two likelihoods \(D^1_{A,r,\boldsymbol{\sigma}}(\mathbf{z})\), with \(r\in\{1,2\}\), to compare.
The two-label version of the overlap argument in~\cref{app:iqp-information} gives expected error over \(A\) at most \((7/8)^m\).
Since \(m=128k\), Markov's inequality at threshold \((7/8)^{m/2}\) gives error \(\exp[-\Omega(k)]\) outside an \(\exp[-\Omega(k)]\) fraction of matrices.
This comparison takes polynomial time: at integer \(r\), zero factors are detected exactly from residues modulo \(q\), and each nonzero factor is \(\Omega(q^{-2})\).
Polynomially many bits therefore suffice to compute positive products to fixed relative accuracy.
If each product is approximated within relative error \(\varepsilon<1\), a wrong decision implies that the competing true likelihood is at least \((1-\varepsilon)/(1+\varepsilon)\) times the true-label likelihood.
The overlap argument then increases the error bound by at most \(\sqrt{(1+\varepsilon)/(1-\varepsilon)}\), preserving the exponential estimate.
\end{proof}

\section{The complexity of inter-query processing}
\label{app:intermediate-control}

One of the central questions in quantum learning and metrology theory is, how to make the information accumulate among queries. 
This is also the secret key of obtaining the super classical precision limit.
Many state-of-the-art methods rely on the same spirit, such as Heisenberg-limited Hamiltonian learning and unitary tomography.
Therefore, the information accumulation is rather than a purely technical concept at the methodology level, it appears more frequently and plays a fundamental role among different tasks.
The question we are trying to answer in this section is how costy it is to make the information accumulate among queries.

\subsection{Signal cleaning and the gate--query trade-off}
\label{app:single-parameter-cleaning}

Signal cleaning expresses a change of the unknown parameter as a change of basis whose generator avoids the sensing qubits touched by a control block.
The change of basis then commutes through every control in that block, confining its first-order contribution to the two endpoints.
The endpoint cancellation is illustrated in~\cref{fig:app-signal-cleaning}, and~\cref{fig:app-query-blocks} shows how gate cost limits the number of cleanable blocks.
We work on the full sensing Hilbert space and use the fixed-register coherent model of~\cref{app:preliminaries}.
Each counted control is an arbitrary two-qubit gate in the convention of~\cref{def:app-gate-complexity}.
The bounds use only its support size, so they apply directly after any allowed gate merging.
Preparation and final readout may be arbitrary and free in this section, so the resulting lower bounds apply to intermediate control alone.
The reference value \(\theta_0\) is arbitrary, and the prior contains \([\theta_0,\theta_0+\delta]\).

\begin{definition}[First-order signal cleaning]
\label{def:app-cleaning}
Let \(r\geq1\) be an integer and \(\kappa,\beta\geq0\).
A unitary family \(U_\theta\) satisfies \((r,\kappa,\beta)\)-cleaning at \(\theta_0\) over \([0,\delta]\) if, for every set \(A\) of sensing qubits with \(|A|<r\), there is a Hermitian operator \(h_A\) supported on \(S\setminus A\) such that
\begin{equation}
\label{eq:app-cleaning}
\|h_A\|_\infty\leq\kappa,
\qquad
\left\|U_{\theta_0+t}-e^{-\I t h_A}U_{\theta_0}e^{\I t h_A}\right\|_\infty
\leq\beta t^2
\qquad(0\leq t\leq\delta).
\end{equation}
The same generator supplies the approximation throughout the interval, and the bounds are uniform over all allowed sets \(A\).
The constant \(\kappa\) controls the endpoint rotations, while \(\beta\) controls the quadratic remainder per query.
\end{definition}

For a differentiable family, dividing the remainder in~\cref{eq:app-cleaning} by \(t\) and taking \(t\to0^+\) gives \(\partial_\theta U_\theta|_{\theta_0}=-\I[h_A,U_{\theta_0}]\).
The following certificate turns this tangent identity into a uniform quadratic estimate.

\begin{lemma}[Quadratic-remainder certificate]
\label{lem:app-cleaning-certificate}
Suppose \(U_\theta\) is twice continuously differentiable on the prior interval and, for every \(|A|<r\), a Hermitian \(h_A\) supported on \(S\setminus A\) satisfies the preceding tangent identity and \(\|h_A\|_\infty\leq\kappa\).
Write \(U'_0=\partial_\theta U_\theta|_{\theta_0}\) and \(L_2=\sup_{0\leq t\leq\delta}\|\partial_\theta^2U_{\theta_0+t}\|_\infty\).
Then~\cref{def:app-cleaning} holds with
\begin{equation}
\label{eq:app-cleaning-certificate}
\beta=\frac{L_2}{2}+\kappa\|U'_0\|_\infty
\leq\frac{L_2}{2}+2\kappa^2.
\end{equation}
This supplies a common remainder bound using the curvature of the original family and the norm of its tangent.
\end{lemma}
\begin{proof}
For a fixed \(A\), define \(R_A(t)=U_{\theta_0+t}-e^{-\I t h_A}U_{\theta_0}e^{\I t h_A}\).
The tangent identity gives \(R_A(0)=R_A'(0)=0\).
Differentiating the conjugation twice yields
\begin{equation}
\label{eq:app-cleaning-second-derivative}
R_A''(t)=\partial_\theta^2U_{\theta_0+t}
+e^{-\I t h_A}[h_A,[h_A,U_{\theta_0}]]e^{\I t h_A},
\qquad
\|R_A''(t)\|_\infty\leq L_2+2\kappa\|U'_0\|_\infty.
\end{equation}
The norm estimate uses unitary invariance, \(\|[h_A,X]\|_\infty\leq2\|h_A\|_\infty\|X\|_\infty\), and \(\|[h_A,U_{\theta_0}]\|_\infty=\|U'_0\|_\infty\).
Integrating twice gives \(R_A(t)=\int_0^t(t-u)R_A''(u)\,du\), hence \(\|R_A(t)\|_\infty\leq(L_2/2+\kappa\|U'_0\|_\infty)t^2\).
Finally, the tangent identity and \(\|U_{\theta_0}\|_\infty=1\) imply \(\|U'_0\|_\infty\leq2\kappa\), proving~\cref{eq:app-cleaning-certificate}.
\end{proof}

Exact conjugacy satisfies~\cref{def:app-cleaning} with \(\beta=0\).
Whenever a sharper remainder estimate is available, it can be used directly in the bounds below.

\begin{figure}[tbp]
\centering
\includegraphics[width=0.60\linewidth]{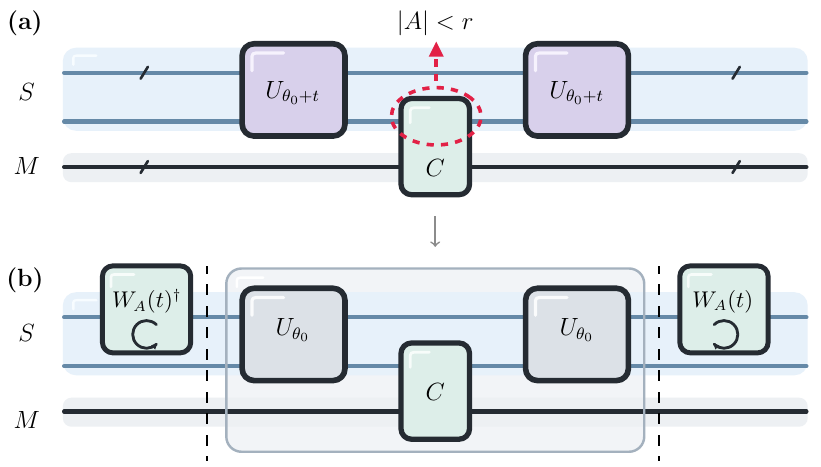}
\caption{\textbf{Signal cleaning within one query block.}
(a) Two queries interleaved with a known control \(C\); the bands denote the sensing register \(S\) and memory \(M\).
The circled sensing support \(A\) satisfies \(|A|<r\).
(b) The rotation \(W_A(t)=e^{-\I t h_A}\), supported on \(A^c\), commutes through \(C\), leaving the central circuit \(U_{\theta_0}CU_{\theta_0}\) and two endpoint rotations.
Time runs from left to right, so \(W_A(t)^\dagger\) acts first.
For a block of \(q\) queries, the endpoints contribute at most \(2\kappa t\) to the operator-norm difference, while the query remainders contribute at most \(q\beta t^2\), as in~\cref{lem:app-clean-block}.}
\label{fig:app-signal-cleaning}
\end{figure}

\begin{lemma}[Cleaning one block]
\label{lem:app-clean-block}
Consider a block \(B_\theta\) containing \(q\geq1\) ordinary oracle calls and known controls whose combined sensing support is a set \(A\) with \(|A|<r\).
The controls may also act on arbitrary ancillary memory.
Then
\begin{equation}
\label{eq:app-block-bound}
\|B_{\theta_0+t}-B_{\theta_0}\|_\infty
\leq2\kappa t+q\beta t^2.
\end{equation}
The linear contribution is independent of the number of calls within the block.
\end{lemma}
\begin{proof}
Set \(W_A(t)=e^{-\I t h_A}\), tensored with the identity on memory.
Each query differs from \(W_A(t)U_{\theta_0}W_A(t)^\dagger\) by at most \(\beta t^2\) in operator norm.
Every known control commutes with \(W_A(t)\), since its sensing support lies in \(A\).
The passage from panel (a) to panel (b) of~\cref{fig:app-signal-cleaning} shows the resulting cancellation for two queries.
Replacing all queries, moving the rotations through the controls, and cancelling adjacent \(W_A(t)^\dagger W_A(t)\) factors therefore gives
\begin{equation}
\label{eq:app-block-conjugation}
B_{\theta_0+t}=W_A(t)B_{\theta_0}W_A(t)^\dagger+E_A(t),
\qquad \|E_A(t)\|_\infty\leq q\beta t^2.
\end{equation}
The error estimate follows by replacing the \(q\) queries one at a time and applying~\cref{lem:app-hybrid}.
Integrating the derivative of \(e^{-\I t h_A}\) gives \(\|W_A(t)-\id\|_\infty\leq t\|h_A\|_\infty\leq\kappa t\).
The two endpoint rotations thus contribute at most \(2\kappa t\), proving~\cref{eq:app-block-bound}.
\end{proof}

The relevant support is the union of the sensing supports of all controls in a block.
This union must contain at most \(r-1\) qubits, so that a single cleaning generator commutes with every control.
For \(r=1\), the only allowed set is \(A=\varnothing\): a block may contain consecutive queries and memory-only operations, and each control acting on \(S\) creates a boundary.

\begin{lemma}[Counting cleanable query blocks]
\label{lem:app-count-blocks}
A circuit with \(Q\geq1\) calls and \(G\) intermediate arbitrary two-qubit gates can be partitioned into \(B\) query blocks, separated by known control circuits, such that the combined sensing support of the controls within each block contains fewer than \(r\) qubits and
\begin{equation}
\label{eq:app-block-count}
B\leq\min\left\{Q,1+\left\lfloor\frac{2G}{r}\right\rfloor\right\}.
\end{equation}
The factor two is the maximum number of sensing qubits touched by one elementary gate.
\end{lemma}
\begin{proof}
Group the known gates between consecutive queries into gaps.
Starting at the first query, extend the current block across successive gaps while the union of their sensing supports has size less than \(r\).
If adding the next gap would make that union have size at least \(r\), end the block before this gap, retain the gap as a boundary control circuit, and start the next block at the following query.
\cref{fig:app-query-blocks} illustrates these boundary gaps as \(D_j\), separating the cleanable blocks \(\mathcal B_j\).
Each completed block is cleanable by construction.

Charge each cut to the internal gates of its completed block together with the gates of the following boundary gap.
Their combined sensing support contains at least \(r\) qubits, so this collection contains at least \(r/2\) elementary gates.
The collections charged to different cuts are disjoint, giving \((B-1)r\leq2G\).
Since \(B-1\) is an integer, \(B\leq1+\lfloor2G/r\rfloor\).
Every block contains at least one query, which also gives \(B\leq Q\).
This argument applies to the circuit after any exact gate merging: each remaining gate still touches at most two sensing qubits.
\end{proof}

\begin{figure}[tbp]
\centering
\includegraphics[width=0.85\linewidth]{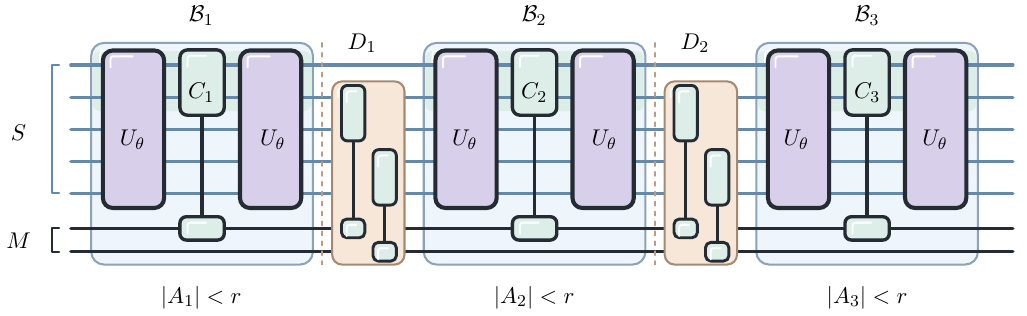}
\caption{\textbf{Greedy partition into cleanable query blocks.}
Each blue region \(\mathcal B_j\) contains queries and internal controls, represented schematically by \(C_j\), whose combined sensing support \(A_j\) satisfies \(|A_j|<r\).
The orange boundary gap \(D_j\) triggers a cut when \(|A_j\cup\operatorname{supp}_S(D_j)|\geq r\).
The internal gates of \(\mathcal B_j\) together with \(D_j\) then contain at least \(r/2\) elementary gates.
These collections are disjoint for different cuts, giving \((B-1)r\leq2G\), the counting step in~\cref{lem:app-count-blocks}.
The registers \(S\) and \(M\) are the sensors and memory.}
\label{fig:app-query-blocks}
\end{figure}

\begin{theorem}[Gate-query trade-off]
\label{thm:app-gate-query}
Suppose~\cref{def:app-cleaning} holds.
Every protocol in the fixed-register coherent model of~\cref{app:preliminaries}, with \(Q\geq1\) calls and \(G\) intermediate arbitrary two-qubit gates, satisfies
\begin{equation}
\label{eq:app-output-tradeoff}
\dist_{\mathrm{tr}}(\rho^{\mathrm{out}}_{\theta_0+t},\rho^{\mathrm{out}}_{\theta_0})
\leq\min\left\{1,
2\kappa t\min\left\{Q,1+\left\lfloor\frac{2G}{r}\right\rfloor\right\}
+Q\beta t^2\right\}.
\end{equation}
Here \(0\leq t\leq\delta\), and the initial state and final measurement may be arbitrary and free.
If estimation to error \(\epsilon>0\) succeeds with probability at least \(2/3\) throughout the prior and \(3\epsilon\leq\delta\), then
\begin{equation}
\label{eq:app-estimation-tradeoff}
6\kappa\epsilon\min\left\{Q,1+\left\lfloor\frac{2G}{r}\right\rfloor\right\}
+9Q\beta\epsilon^2\geq\frac{1}{3}.
\end{equation}
This finite-error inequality implies \(\kappa\epsilon\min\{Q,1+G/r\}+Q\beta\epsilon^2=\Omega(1)\), with universal constants.
\end{theorem}
\begin{proof}
Use the partition of~\cref{lem:app-count-blocks} and replace each query block at \(\theta_0+t\) by its value at \(\theta_0\).
\cref{lem:app-clean-block} contributes \(2\kappa t\) for each block and \(\beta t^2\) for each call.
The boundary control circuits are parameter independent, so the product inequality in~\cref{lem:app-hybrid} gives \(\|V_{\theta_0+t}-V_{\theta_0}\|_\infty\leq2\kappa tB+Q\beta t^2\).
The same lemma bounds the output trace distance for every common input state, including arbitrary entanglement with memory.
Substituting~\cref{eq:app-block-count} and the universal bound \(\dist_{\mathrm{tr}}\leq1\) proves~\cref{eq:app-output-tradeoff}.

The success intervals at \(\theta_0\) and \(\theta_0+3\epsilon\) are disjoint.
\cref{lem:app-two-point} therefore gives output trace distance at least \(1/3\).
Setting \(t=3\epsilon\) in~\cref{eq:app-output-tradeoff} proves~\cref{eq:app-estimation-tradeoff}.
Finally, \(\min\{Q,1+\lfloor2G/r\rfloor\}\leq2\min\{Q,1+G/r\}\), so the displayed asymptotic expression is at least \(1/36\).
\end{proof}

For \(Q=0\), the output is parameter independent and its trace distance is zero.
The gate lower bound applies to intermediate control alone; charging preparation, readout, and decoding increases the total cost and preserves the bound.
For elementary gates acting on at most \(b\) qubits, the same disjoint charging argument replaces \(2G\) by \(bG\).

For \(\kappa>0\), \(\kappa\epsilon=o(1)\), and \(\beta>0\), the condition \(G=o(r/(\kappa\epsilon))\) makes the linear term in~\cref{eq:app-estimation-tradeoff} vanish.
The quadratic term must then stay bounded below, giving \(Q=\Omega(1/(\beta\epsilon^2))\).
Conversely, if \(Q\beta\epsilon^2=o(1)\), the linear term forces both \(Q=\Omega(1/(\kappa\epsilon))\) and \(G=\Omega(r/(\kappa\epsilon))\).
In particular, for bounded \(\kappa\) and \(\beta\), a protocol with \(Q=\Theta(\epsilon^{-1})\) requires \(G=\Omega(r/\epsilon)\), hence \(G/Q=\Omega(r)\).
For exact cleaning, \(\beta=0\), the same query and gate requirements hold for any query budget when \(\kappa>0\) and \(\kappa\epsilon=o(1)\).
When \(\kappa=0\),~\cref{eq:app-estimation-tradeoff} reduces to \(9Q\beta\epsilon^2\geq1/3\).

A uniform root-mean-square guarantee gives the same scaling.
If \(\sup_\theta\E_\theta[(\widehat\theta-\theta)^2]\leq\epsilon^2\), Markov's inequality gives \(\Pr_\theta\{|\widehat\theta-\theta|>2\epsilon\}\leq1/4\).
When \(6\epsilon\leq\delta\), the intervals of radius \(2\epsilon\) around \(\theta_0\) and \(\theta_0+6\epsilon\) are disjoint, so the two output distributions have total variation distance at least \(3/4-1/4=1/2\).
Applying~\cref{eq:app-output-tradeoff} at \(t=6\epsilon\) yields \(12\kappa\epsilon\min\{Q,1+\lfloor2G/r\rfloor\}+36Q\beta\epsilon^2\geq1/2\).

\subsection{Generalization to multiparameters}
\label{app:multiparameter-cleaning}

The two-point argument in~\cref{thm:app-gate-query} tests a displacement in one parameter.
For \(p\) parameters, we test the \(2^p\) possible signs of a displacement about \(\bthe_0\).
Estimating all coordinates then requires distinguishing neighbors along all \(p\) axes of the same cube.
To bound the information acquired in one query block, we use a single change of basis whose generator depends linearly on the displacement.
This structure arises when several perturbations of a quantum evolution, or several logical generators of an encoded oracle, can all be represented outside the support of the controls.

We use the fixed sensing register \(S\) and ancillary memory of~\cref{app:preliminaries}.
The protocol makes \(Q\) ordinary calls to \(U_\bthe\), with \(G\) intermediate two-qubit gates and free preparation and final readout.
Write \(\mathcal X=\{-1,+1\}^p\) and \(U_0=U_{\bthe_0}\).
We use \(\|\cdot\|_\infty\) for the maximum-coordinate norm of a vector and the operator norm of a matrix.

\begin{definition}[Joint analytic signal cleaning]
\label{def:app-multi-cleaning}
Let \(r\geq1\) be an integer, \(\kappa,\beta\geq0\), and \(\rho>0\).
The family has \((r,\kappa,\beta,\rho)\) joint analytic cleaning at \(\bthe_0\) if \(\mathbf{u}\mapsto U_{\bthe_0+\mathbf{u}}\) extends jointly holomorphically to \(\{\mathbf{u}\in\CC^p:\|\mathbf{u}\|_\infty<\rho\}\), is unitary for real \(\mathbf{u}\) there, and obeys the following condition.
For every sensing set \(A\) with \(|A|<r\), there are fixed Hermitian \(h_{A,1},\ldots,h_{A,p}\) supported on \(S\setminus A\) such that, with \(h_A(\mathbf{v})=\sum_{j=1}^p v_jh_{A,j}\),
$$
 \max_{\mathbf{x}\in\mathcal X}\|h_A(\mathbf{x})\|_\infty\leq\kappa,
 \qquad
 \|F_A(z,\mathbf{x})-U_0\|_\infty\leq\beta|z|^2
 \quad (\mathbf{x}\in\mathcal X,\ |z|<\rho),
$$
where \(F_A(z,\mathbf{x})=e^{\I z h_A(\mathbf{x})}U_{\bthe_0+z\mathbf{x}}e^{-\I z h_A(\mathbf{x})}\).
The first bound is the induced norm bound of \(h_A\) on the real unit cube, since that cube is the convex hull of \(\mathcal X\).
The second bounds the remainder after conjugating by the cleaner and its analytic inverse.
\end{definition}

For real \(z=t\), unitary invariance gives the scalar cleaning estimate of~\cref{def:app-cleaning} along each sign direction.
Differentiating \(F_A(z,\mathbf{x})-U_0=\bigo(z^2)\) at zero gives \(\sum_j x_j(\partial_jU_{\bthe_0}+\I[h_{A,j},U_0])=0\).
Multiplying by \(x_k\) and averaging over the signs isolates \(\partial_kU_{\bthe_0}=-\I[h_{A,k},U_0]\).
The common linear map controls the size of a simultaneous displacement.
Joint holomorphy and the uniform complex bound will control the dependence of its remainder on all \(p\) signs.

\begin{theorem}[Finite-error multiparameter gate-query trade-off]
\label{thm:app-multi-tradeoff}
Suppose~\cref{def:app-multi-cleaning} holds, \(Q\geq1\), \(0<\epsilon\leq\rho/4\), and the prior \(\Theta\) contains \(\bthe_0+2\epsilon\mathcal X\).
If \(\Pr_\bthe[\|\widehat{\bthe}-\bthe\|_\infty\leq\epsilon]\geq1-\eta\) for every \(\bthe\in\Theta\), where \(0\leq\eta<1/2\), then
$$
 8\kappa\epsilon B_*+48\beta Q\epsilon^2\geq c_\eta p,
 \qquad
 B_*=\min\!\left\{Q,1+\left\lfloor\frac{2G}{r}\right\rfloor\right\},
 \qquad c_\eta=1-2\sqrt{\eta(1-\eta)} .
$$
Here \(B_*\) is the block count from~\cref{lem:app-count-blocks}.
At success probability \(2/3\), \(c_\eta=1-2\sqrt{2}/3>0\).
Since \(B_*\leq2\min\{Q,1+G/r\}\), the bound gives \(\kappa\epsilon\min\{Q,1+G/r\}+\beta Q\epsilon^2=\Omega(p)\) with a universal implicit constant.
A uniform \(\ell_2\)-error guarantee gives the same conclusion via the standard norm inequality \(\|\mathbf{v}\|_\infty\leq\|\mathbf{v}\|_2\).
\end{theorem}

The result applies to biased estimators as well.
The numerical constants are independent of \(p\) and the memory dimension, while the cleaning parameters depend on the family and the choice of coordinates.

To track how a circuit distinguishes the signs, introduce a label register with basis \(\{\ket{\mathbf{x}}:\mathbf{x}\in\mathcal X\}\) in the analysis.
Let \(Z_j\ket{\mathbf{x}}=x_j\ket{\mathbf{x}}\), let \(X_j\) flip \(x_j\), and set \(K=\sum_{j=1}^p X_j\), tensored with the identity on the circuit.
Thus \(K\) connects pairs of labels differing in one sign.
For an operator-valued function \(P(\mathbf{x})\), write \(\mathbb P=\sum_{\mathbf{x}}\ket{\mathbf{x}}\!\bra{\mathbf{x}}\otimes P(\mathbf{x})\), so \(\|\mathbb P\|_\infty=\max_{\mathbf{x}}\|P(\mathbf{x})\|_\infty\).

\begin{lemma}[Boolean degree and the commutator with \(K\)]
\label{lem:app-multi-degree}
If \(P(\mathbf{x})\) is a multilinear polynomial in the signs of degree at most \(m\), then \(\|[K,\mathbb P]\|_\infty\leq2m\|\mathbb P\|_\infty\).
\end{lemma}
\begin{proof}
Each monomial \(\prod_{j\in T}x_j\) lifts to \(Z_T=\prod_{j\in T}Z_j\) with \(|T|\leq m\).
Conjugation by \(e^{\I sK}\) sends \(Z_j\) to \(Z_j\cos(2s)+Y_j\sin(2s)\), where \(Y_j\) is the label Pauli \(Y\).
For unit vectors \(\mathbf{v},\mathbf{w}\), it follows that \(f(s)=\langle \mathbf{v}|e^{\I sK}\mathbb P e^{-\I sK}|\mathbf{w}\rangle\) is a trigonometric polynomial of degree at most \(2m\).
Unitarity bounds \(\sup_s|f(s)|\) by \(\|\mathbb P\|_\infty\).
Bernstein's inequality for trigonometric polynomials~\cite{queffelec2019Bernstein} gives \(|f'(0)|\leq2m\sup_s|f(s)|\).
Since \(f'(0)=\I\langle \mathbf{v}|[K,\mathbb P]|\mathbf{w}\rangle\), taking the supremum over \(\mathbf{v},\mathbf{w}\) proves the lemma.
\end{proof}

For real \(t\), let \(\mathbb U(t)\) denote the lift of \(U_{\bthe_0+t\mathbf{x}}\).
The lift of \(h_A(\mathbf{x})\) is \(\boldsymbol h_A=\sum_j Z_j\otimes h_{A,j}\).
Set \(\mathbb W_A(t)=e^{-\I t\boldsymbol h_A}\) and \(\mathbb V_A(t)=\mathbb W_A(t)^\dagger\mathbb U(t)\mathbb W_A(t)\), the lift of the cleaned query \(F_A(t,\mathbf{x})\).

\begin{lemma}[Progress on the sign cube]
\label{lem:app-multi-progress}
Let \(Q\geq1\), \(t=2\epsilon\), and assume the cube and estimation hypotheses of~\cref{thm:app-multi-tradeoff}.
Given supported linear cleaners satisfying the signed norm bound in~\cref{def:app-multi-cleaning}, define \(\Gamma(t)=\max_{|A|<r}\|[K,\mathbb V_A(t)]\|_\infty\).
Then
$$
 c_\eta p\leq4\kappa t B_*+Q\Gamma(t).
$$
The first term bounds the change in progress at block endpoints.
The second sums the changes due to the cleaned queries.
\end{lemma}
\begin{proof}
Purify the common input into memory.
If the circuit state after step \(s\) on label \(\mathbf{x}\) is \(\ket{\psi_{\mathbf{x}}^s}\), the joint state used in the adversary argument~\cite{ambainis2002QuantumArguments,lee2011QuantumQueryStateConversion} is \(\ket{\Psi_s}=2^{-p/2}\sum_{\mathbf{x}}\ket{\mathbf{x}}\ket{\psi_{\mathbf{x}}^s}\).
Its progress \(P_s=\langle\Psi_s|K|\Psi_s\rangle\) is \(2^{-p}\sum_{\mathbf{x},j}\operatorname{Re}\langle\psi_{\mathbf{x}}^s|\psi_{\mathbf{x}^{(j)}}^s\rangle\), where \(\mathbf{x}^{(j)}\) flips bit \(j\) of \(\mathbf{x}\).
Initially the circuit states coincide, so \(P_0=p\).

Whenever estimation succeeds at \(\bthe_0+2\epsilon \mathbf{x}\), the coordinate signs of \(\widehat{\bthe}-\bthe_0\) recover \(\mathbf{x}\).
For \(\mathbf{y}=\mathbf{x}^{(j)}\), the event of decoding \(\mathbf{x}\) has probability at least \(1-\eta\) on \(\mathbf{x}\) and at most \(\eta\) on \(\mathbf{y}\).
Thus the trace distance of the two final pure states is at least \(1-2\eta\), by measurement contraction as in~\cref{lem:app-two-point}.
The pure-state trace-distance formula gives \(|\langle\psi_{\mathbf{x}}^{\rm fin}|\psi_{\mathbf{y}}^{\rm fin}\rangle|\leq\sqrt{1-(1-2\eta)^2}=2\sqrt{\eta(1-\eta)}\).
Substituting this bound for each of the \(p2^p\) directed edges yields \(P_0-P_{\rm fin}\geq c_\eta p\).

Within a block with sensing support \(A\), use the observable \(K_A(t)=\mathbb W_A(t)K\mathbb W_A(t)^\dagger\).
The degree-one case of~\cref{lem:app-multi-degree} gives \(\|[K,\boldsymbol h_A]\|_\infty\leq2\kappa\).
Integrating the derivative of \(K_A(s)\) from \(0\) to \(t\) therefore gives \(\|K_A(t)-K\|_\infty\leq2\kappa t\).
Every internal control acts trivially on the label and avoids the sensing support of \(h_A\), so it commutes with both \(K\) and \(\mathbb W_A(t)\).
A query can change the expectation of \(K_A(t)\) by at most
$$
 \|\mathbb U(t)^\dagger K_A(t)\mathbb U(t)-K_A(t)\|_\infty
 =\|\mathbb V_A(t)^\dagger K\mathbb V_A(t)-K\|_\infty
 =\|[K,\mathbb V_A(t)]\|_\infty .
$$
The first equality conjugates by \(\mathbb W_A(t)\), and the second uses unitarity at real \(t\).
Switching from \(K\) to \(K_A(t)\) and back costs at most \(2\kappa t\) at each endpoint.
A block of \(q\) queries therefore changes \(K\)-progress by at most \(4\kappa t+q\Gamma(t)\).
The known controls between blocks preserve \(K\).
Summing over the at most \(B_*\) blocks of~\cref{lem:app-count-blocks} and the \(Q\) queries proves the inequality.
\end{proof}

\begin{proof}[Proof of~\cref{thm:app-multi-tradeoff}]
It remains to bound \(\Gamma(t)\) from above.
The map \(u\mapsto e^{\I h_A(u)}U_{\bthe_0+u}e^{-\I h_A(u)}\) is jointly holomorphic.
Its Taylor terms of total degree \(m\), evaluated at \(u=z\mathbf{x}\), give \(z^m P_{A,m}(\mathbf{x})\).
On the sign cube \(x_j^2=1\), so each \(P_{A,m}\) has multilinear degree at most \(m\).
Cleaning sets the constant term to \(U_0\) and the linear term to zero.
The quotient \((F_A(z,\mathbf{x})-U_0)/z^2\) thus extends holomorphically to zero and has norm at most \(\beta\).
Cauchy's coefficient estimate on a circle of radius \(s<\rho\) gives \(\|P_{A,m}(\mathbf{x})\|_\infty\leq\beta s^{2-m}\) for \(m\geq2\).
Taking \(s\uparrow\rho\) yields \(\max_{A,\mathbf{x}}\|P_{A,m}(\mathbf{x})\|_\infty\leq\beta\rho^{2-m}\).

The constant lift \(\id \otimes U_0\) commutes with \(K\).
Applying~\cref{lem:app-multi-degree} to every remaining coefficient in \(\mathbb V_A(t)\), and writing \(u=t/\rho\), gives
$$
 \Gamma(t)\leq 2\beta t^2\sum_{m=2}^\infty m u^{m-2}
 =2\beta t^2\frac{2-u}{(1-u)^2}\leq12\beta t^2
 \qquad \left(0\leq t\leq\frac{\rho}{2}\right).
$$
The series is obtained by differentiating \(u^2/(1-u)=\sum_{m\geq2}u^m\) and dividing by \(u\), with the value at zero given by continuity.
Its positive coefficients make its maximum on \([0,1/2]\) equal to \(6\).
This bounds the full query remainder independently of the number of signs.
At \(t=2\epsilon\), the hypothesis \(\epsilon\leq\rho/4\) permits substitution into~\cref{lem:app-multi-progress}, giving the claimed coefficients \(8\) and \(48\).
\end{proof}

\subsubsection{Certificates for the cleaned remainder}

The complex bound in~\cref{def:app-multi-cleaning} can be checked from curvature.
Suppose \(\mathbf{u}\mapsto U_{\bthe_0+\mathbf{u}}\) is jointly holomorphic on the stated polydisk, \(F_A(0,\mathbf{x})=U_0\), \(\partial_zF_A(0,\mathbf{x})=0\), and \(\|\partial_z^2F_A(z,\mathbf{x})\|_\infty\leq2\beta\) uniformly for \(|z|<\rho\).
Integrating twice along the segment from \(0\) to \(z\) gives \(F_A(z,\mathbf{x})-U_0=z^2\int_0^1(1-s)\partial_z^2F_A(sz,\mathbf{x})\,ds\).
The integral of \(1-s\) is \(1/2\), giving the required \(\beta|z|^2\) estimate.

A second certificate uses the Taylor coefficients directly.
Retain the supported linear cleaners and their signed norm bound.
Suppose that on \(0\leq t\leq\delta\) the cleaned query has the convergent expansion \(F_A(t,\mathbf{x})=U_0+\sum_{m\geq2}t^mP_{A,m}(\mathbf{x})\), with each coefficient of Boolean degree at most \(m\), and that
$$
 \sup_{|A|<r}\sum_{m=2}^\infty m\delta^{m-2}
       \max_{\mathbf{x}\in\mathcal X}\|P_{A,m}(\mathbf{x})\|_\infty\leq\beta_{\rm w}.
$$
The weight \(m\) accounts for the commutator bound in~\cref{lem:app-multi-degree}.
Multiplying the sum by \(2t^2\) and using \(t^{m-2}\leq\delta^{m-2}\) gives \(\Gamma(t)\leq2\beta_{\rm w}t^2\).
When \(2\epsilon\leq\delta\),~\cref{lem:app-multi-progress} thus gives \(8\kappa\epsilon B_*+8\beta_{\rm w}Q\epsilon^2\geq c_\eta p\).

For example, consider a product of affine Hamiltonian evolutions \(U_{\bthe_0+\mathbf{v}}=\prod_{a=1}^s e^{-\I\tau_a(H_{a0}+\sum_j v_j L_{aj})}\), with Hermitian \(H_{a0},L_{aj}\), real \(\tau_a\), and the first-order cleaning identity at \(\bthe_0\).
Put \(J_a=\max_{\mathbf{x}\in\mathcal X}\|\sum_j x_j L_{aj}\|_\infty\) and \(\Lambda=2\kappa+\sum_a|\tau_a|J_a\).
Along \(\mathbf{v}=t\mathbf{x}\), the order-\(m\) interaction-picture coefficient of factor \(a\) integrates \(m\) unitarily conjugated perturbations over an ordered time simplex.
Their product has norm at most \(J_a^m\), and the simplex has volume \(|\tau_a|^m/m!\).
Each of the two cleaner exponentials has order-\(m\) coefficient norm at most \(\kappa^m/m!\).
Multiplying these bounds and summing over all ways to distribute \(m\) powers among the factors gives \(\Lambda^m/m!\) by the multinomial theorem.
The tangent identity cancels the linear coefficient, given that $\Lambda\delta\leq1$, the weighted sum is at most
$$
 \sum_{m=2}^{\infty}\frac{m\delta^{m-2}\Lambda^m}{m!}
 =\Lambda^2\frac{e^{\Lambda\delta}-1}{\Lambda\delta}
 \leq(e-1)\Lambda^2.
$$
The equality sums the exponential series, with the quotient defined by continuity at zero.
Its nonnegative coefficients give the last bound by evaluation at \(\Lambda\delta=1\).
Thus the certificate is uniform in \(p\) whenever \(\Lambda\) is.

A third certificate applies entirely on the real sign cube.
Suppose the full residual \(\mathbf{x}\mapsto F_A(t,\mathbf{x})-U_0\) has Boolean degree at most \(D\) and norm at most \(\beta t^2\), uniformly in \(A,\mathbf{x}\) for \(0\leq t\leq\delta\).
Its commutator then has norm at most \(2D\beta t^2\) by~\cref{lem:app-multi-degree}.
Substitution in~\cref{lem:app-multi-progress} gives \(8\kappa\epsilon B_*+8D\beta Q\epsilon^2\geq c_\eta p\) for \(2\epsilon\leq\delta\).

\subsubsection{Affine Hamiltonians}

For a single affine Hamiltonian \(H_\bthe=H_0+\sum_j\theta_jL_j\), one can bound the change of the cleaned query directly in terms of its interrogation time.
Take \(\bthe_0=0\), with \(H_0,L_j\) Hermitian and \(U_\bthe=e^{-\I\tau H_\bthe}\) for known real \(\tau\).

\begin{proposition}[Affine-Hamiltonian trade-off]
\label{prop:app-multi-affine}
Suppose that for every \(|A|<r\) there are Hermitian \(h_{A,j}\) supported on \(S\setminus A\) with \(L_j=-\I[h_{A,j},H_0]\).
Suppose also that \(\max_{\mathbf{x}\in\mathcal X}\|h_A(\mathbf{x})\|_\infty\leq\kappa\) and \(\max_{\mathbf{x}\in\mathcal X}\|\sum_j x_jL_j\|_\infty\leq J\).
Under the cube and estimation hypotheses of~\cref{lem:app-multi-progress},
$$
 8\kappa\epsilon B_*+
 |\tau|\kappa JQ\left(16\epsilon^2+\frac{64}{3}\kappa\epsilon^3\right)
 \geq c_\eta p .
$$
In particular, for \(2\kappa\epsilon\leq1\) the expression in parentheses is at most \(\frac{80}{3}\epsilon^2\), giving a quadratic contribution of at most \(\frac{80}{3}|\tau|\kappa JQ\epsilon^2\) to the progress bound.
\end{proposition}
\begin{proof}
Fix \(A\), write \(\boldsymbol h=\boldsymbol h_A\), and set \(\mathbb H_0=\id \otimes H_0\) and \(\mathbb L=\sum_jZ_j\otimes L_j\).
The tangent identity gives \(\mathbb L=-\I[\boldsymbol h,\mathbb H_0]\).
The signed bounds give \(\|\boldsymbol h\|_\infty\leq\kappa\) and \(\|\mathbb L\|_\infty\leq J\).
By~\cref{lem:app-multi-degree}, their commutators with \(K\) have norms at most \(2\kappa\) and \(2J\).

Define \(\widetilde{\mathbb H}(t)=e^{\I t\boldsymbol h}(\mathbb H_0+t\mathbb L)e^{-\I t\boldsymbol h}\) and \(C=[\boldsymbol h,\mathbb L]\).
Differentiating the conjugation gives the sum \(\mathbb L+\I[\boldsymbol h,\mathbb H_0]+\I tC\) between the two exponentials.
The first two terms cancel by the tangent identity.
Integrating from zero therefore gives
$$
 \widetilde{\mathbb H}(t)-\mathbb H_0
 =\I\int_0^t s\,e^{\I s\boldsymbol h}C e^{-\I s\boldsymbol h}\,ds .
$$
The commutator \(C\) has norm at most \(2\kappa J\).
The identity \([K,C]=[[K,\boldsymbol h],\mathbb L]+[\boldsymbol h,[K,\mathbb L]]\) bounds its commutator norm by \(2(2\kappa)J+2\kappa(2J)=8\kappa J\).
Integrating the derivative of \(e^{\I s\boldsymbol h}K e^{-\I s\boldsymbol h}\) also gives \(\|[K,e^{\pm \I s\boldsymbol h}]\|_\infty\leq2s\kappa\) for \(s\geq0\).
Expanding the commutator through the three factors of \(e^{\I s\boldsymbol h}C e^{-\I s\boldsymbol h}\) thus bounds its norm by \(8\kappa J+2(2s\kappa)(2\kappa J)\).
Since \([K,\mathbb H_0]=0\), integration with weight \(s\) yields
$$
 \|[K,\widetilde{\mathbb H}(t)]\|_\infty
 \leq 4\kappa Jt^2+\frac{8}{3}\kappa^2Jt^3 .
$$
The cleaned query is \(e^{-\I\tau\widetilde{\mathbb H}(t)}\).
Integrating the conjugation of \(K\) by this evolution from time zero to \(\tau\) bounds its commutator norm by \(|\tau|\,\|[K,\widetilde{\mathbb H}(t)]\|_\infty\).
Using the resulting bound on \(\Gamma(t)\) in~\cref{lem:app-multi-progress} at \(t=2\epsilon\) proves the proposition.
\end{proof}

One may take \(J=\max_{\mathbf{x}}\|\sum_jx_jL_j\|_\infty\leq2\kappa\inf_{a\in\RR}\|H_0-a\id\|_\infty\), since adding a scalar to \(H_0\) leaves its commutators unchanged.
For a fixed schedule of known durations \(\tau_\ell\), summing the individual query bounds replaces \(Q|\tau|\) by \(\sum_{\ell=1}^Q|\tau_\ell|\) in~\cref{prop:app-multi-affine}, with the same block count.
For example, \(H_\bthe=\bigoplus_{j=1}^p(Z+\theta_jX)\) admits the cleaners \(h_j=\ket{j}\!\bra{j}\otimes Y/2\) at \(r=1\).
The identity \(-\I[Y/2,Z]=X\) gives the tangent, and the orthogonal address sectors give \(\kappa=1/2\) and \(J=1\) for every \(p\).
On each sign cube the sector eigenvalues are \(\pm\sqrt{1+t^2}\), so the spectrum there is independent of the label.

\subsubsection{Encoded families and diamond distance}

A stabilizer code transfers a logical example to the full sensing space.
Let \(E\) be the encoding isometry of a distance-\(\dcode\) code, \(P=EE^\dagger\), and \(U_\bthe=\id-P+EM_\bthe E^\dagger\) for the logical oracle \(M_\bthe\), as in~\cref{eq:app-encoded-oracle}.
For every \(|A|<\dcode\),~\cref{lem:app-logical-cleaning} supplies a norm-preserving algebra representation \(\pi_A\) supported on \(S\setminus A\).
Given logical cleaners \(h_j\), write \(h(\mathbf{x})=\sum_jx_jh_j\) and take \(h_{A,j}=\pi_A(h_j)\).
The intertwining relation \(\pi_A(h)E=Eh\) extends to exponentials by their power series.
Since \(\pi_A(h)\) also commutes with \(P\), conjugating the physical query gives
$$
 e^{\I z\pi_A(h(\mathbf{x}))}U_{\bthe_0+z\mathbf{x}}e^{-\I z\pi_A(h(\mathbf{x}))}
 =\id-P+E\!\left(e^{\I z h(\mathbf{x})}M_{\bthe_0+z\mathbf{x}}e^{-\I z h(\mathbf{x})}\right)E^\dagger .
$$
Subtracting \(U_0\) removes the identity on the complement of the code.
The isometry preserves the residual norm and \(\pi_A\) preserves the signed generator norm.
Thus the physical family inherits \(\kappa,\beta,\rho\) with cleaning scale \(r=\dcode\), even when intermediate states can leave the code.

For an exactly cleanable family, identify the logical space with \(\CC^p\otimes\CC^2\), and write \(P_j=\ket{j}\!\bra{j}\) for the address projectors.
Take \(h_j=P_j\otimes Y/2\), \(M_0=\id_p\otimes Z\), and \(\bthe\in[-a,a]^p\) with \(0<a<\pi/8\).
With \(W_\bthe=e^{-\I\sum_j\theta_jh_j}\), define
$$
 M_\bthe=W_\bthe M_0W_\bthe^{-1}
 =\bigoplus_{j=1}^p e^{-\I\frac{\theta_jY}{2}}Ze^{\I\frac{\theta_jY}{2}}.
$$
At the origin, cleaning returns \(M_0\) for every complex displacement, so \(\beta=0\).
The direct sum gives \(\|h(\mathbf{x})\|_\infty=1/2\) for every \(\mathbf{x}\).
For rotations on \(p\) distinct tensor factors, the signed norm would be \(\|\sum_j x_jY_j/2\|_\infty=p/2\), since all extremal eigenvalues can be attained simultaneously.
With \(k\) encoded qubits take \(2p=2^k\).
For \(2\epsilon\leq a\) and fixed \(\eta<1/2\),~\cref{thm:app-multi-tradeoff} gives \(4\epsilon B_*\geq c_\eta p\).
The two inequalities \(B_*\leq Q\) and \(B_*\leq1+2G/\dcode\) give \(Q\geq c_\eta p/(4\epsilon)\) and \(G\geq(\dcode/2)(c_\eta p/(4\epsilon)-1)\).
Thus \(Q=\Omega(p/\epsilon)\) and \(G=\Omega(\dcode p/\epsilon)\) in the small-error regime at any query budget.

The coordinate accuracy here has a channel interpretation.
Let \(\mathcal M_\bthe\) denote conjugation by \(M_\bthe\) and put \(\Delta=\|\bthe-\boldsymbol\phi\|_\infty\).
On address \(j\), the two reflections have relative eigenvalues \(e^{\pm \I(\theta_j-\phi_j)}\), as follows from \(ZYZ=-Y\).
Every eigenvalue has real part at least \(\cos\Delta>0\), and the midpoint of the conjugate pair at an address attaining \(\Delta\) equals \(\cos\Delta\).
Thus the minimum modulus in their convex hull is \(\cos\Delta\).
For a pure input with reference, the two output states have overlap \(\Tr(\sigma M_\bthe^\dagger M_{\boldsymbol\phi})\), where \(\sigma\) is the reduced input.
All convex combinations of the relative eigenvalues occur by choosing \(\sigma\) diagonal in their eigenbasis.
Maximizing pure-state trace distance over these inputs therefore gives
$$
 \dist_\diamond(\mathcal M_\bthe,\mathcal M_{\boldsymbol\phi})
 =\sqrt{1-\cos^2\Delta}=\sin\Delta .
$$
This is the normalized distance of~\cref{def:app-diamond-distance}, since every mixed input is a mixture of pure inputs and trace distance is convex.

To obtain a nonzero quadratic residual, keep \(p\geq2\) and add address-dependent phases.
For real \(\lambda\ne0\), set
$$
 D_\bthe=\lambda\sum_{j=1}^{p-1}\theta_j\theta_{j+1}P_j\otimes \id_2,
 \qquad M^{(\lambda)}_\bthe=e^{-\I D_\bthe}W_\bthe M_0W_\bthe^{-1}.
$$
The last address retains zero phase.
Since \(D_\bthe\) commutes with \(W_\bthe\), cleaning leaves \(e^{-\I D_\bthe}M_0\), which depends on the products of adjacent signs.
On a complex sign ray, \(|e^{-\I w}-1|\leq |w|e^{|w|}\) with \(|w|\leq|\lambda||z|^2\) gives \(\beta=|\lambda|e^{|\lambda|\rho^2}\) for any finite \(\rho\).

On the real cube, the lifted phase generator is \(\mathbb D(t)=\lambda t^2\sum_{j<p}Z_jZ_{j+1}\otimes P_j\otimes \id_2\).
Orthogonality of the address sectors reduces its commutator norm to the largest sector norm.
In sector \(j<p\), only \(X_j+X_{j+1}\) contributes.
This sum anticommutes with \(Z_jZ_{j+1}\) and has norm \(2\), so its commutator with \(Z_jZ_{j+1}\) has norm \(4\).
Consequently \(\|[K,\mathbb D(t)]\|_\infty=4|\lambda|t^2\).
Integrating the unitary phase evolution gives \(\|[K,e^{-\I\mathbb D(t)}]\|_\infty\leq4|\lambda|t^2\).
The lift of \(M_0\) commutes with \(K\), and the code embedding acts trivially on the labels, so the same bound applies to \(\Gamma(t)\) after encoding.
At \(t=2\epsilon\),~\cref{lem:app-multi-progress} yields
$$
 4\epsilon B_*+16|\lambda|Q\epsilon^2\geq c_\eta p
 \qquad(r=\dcode,\ 2\epsilon\leq a).
$$
The endpoint term uses the same \(\kappa=1/2\) as for exact cleaning.
The second term bounds the progress that each query can make through the surviving relative phases, summed over all \(Q\) calls.

For this family the corresponding channel distance lies between \(\sin\Delta\) and \((1+2|\lambda|a)\Delta\).
Restricting the input to an address attaining \(\Delta\) cancels its scalar phase and gives the reflection distance \(\sin\Delta\).
For the upper bound, each block reflection changes in operator norm by \(2|\sin((\theta_j-\phi_j)/2)|\leq\Delta\).
Each product \(\theta_j\theta_{j+1}\) changes by at most \(2a\Delta\), so the diagonal phase unitary changes by at most \(2|\lambda|a\Delta\).
The product bound and channel bound of~\cref{lem:app-hybrid} give the stated sum.

For either family an arbitrary channel estimate can be converted to coordinates without further queries.
Given normalized diamond error \(\epsilon\), choose the member of a finite \(\epsilon\)-net of model channels nearest the estimate.
A net point within \(\epsilon\) of the true channel lies within \(2\epsilon\) of the estimate, so the chosen model is within \(3\epsilon\) of the truth.
Since \(\sin\Delta\geq2\Delta/\pi\) on this parameter domain, the resulting coordinate error is at most \(3\pi\epsilon/2\).
For a physical channel estimate, first compose with the known encoding and a trace-preserving decoder that inverts \(E\) on the code.
Diamond-distance contractivity preserves the accuracy before rounding.
These examples resolve \(p=2^{k-1}\) independent coordinates.
The full logical-unitary result in~\cref{thm:app-logical-learning} obtains the \(4^k\) scaling by a separate reduction to unitary tomography.

\subsection{Application 1: Hamiltonian learning and the advantage of control}
\label{app:hamiltonian-control}

The spectral-invariance lower bound of Dutkiewicz, O'Brien, and Schuster~\cite[Theorem~2 and Appendix~C, Theorem~18]{dutkiewicz2023AdvantageQuantumControlManybodyHamiltonianLearning} follows from signal cleaning with \(r=1\).
The underlying fact is that changing the eigenbasis of a Hamiltonian produces an endpoint response, even when its evolution time is long.
We first express this fact in the continuous-time resource model, and then account for the fresh endpoints available in repeated experiments.

Suppose that, for every \(|A|<r\), there is a Hermitian \(h_A\) supported on \(S\setminus A\), independent of interrogation duration and satisfying \(\|h_A\|_\infty\leq\kappa\), for which
\begin{equation}
\label{eq:app-hamiltonian-cleaning}
\left\|e^{\I t h_A}H_{\theta_0+t}e^{-\I t h_A}-H_{\theta_0}\right\|_\infty
\leq\frac{\gamma t^2}{2}
\qquad(0\leq t\leq\delta).
\end{equation}
This is a quadratic bound on the Hamiltonian after its first-order basis change has been removed.
For a twice differentiable family, the tangent identity \(H'_{\theta_0}=-\I[h_A,H_{\theta_0}]\), together with a uniform bound on the second derivative of the conjugated Hamiltonian, supplies~\cref{eq:app-hamiltonian-cleaning} by integrating twice.
To pass to evolution operators, integrate the derivative of \(e^{-\I(\tau-u)K}e^{-\I uK'}\), for Hermitian \(K,K'\); the product rule and unitary invariance give \(\|e^{-\I\tau K}-e^{-\I\tau K'}\|_\infty\leq|\tau|\|K-K'\|_\infty\).
Applying this estimate to the two Hamiltonians in~\cref{eq:app-hamiltonian-cleaning} gives cleaning error at most \(|\tau_j|\gamma t^2/2\) for an interrogation of duration \(\tau_j\).
The proof of~\cref{thm:app-gate-query}, now summed over these possibly different durations, therefore gives
\begin{equation}
\label{eq:app-time-tradeoff}
\dist_{\mathrm{tr}}(\rho^{\mathrm{out}}_{\theta_0+t},\rho^{\mathrm{out}}_{\theta_0})
\leq2\kappa t\min\left\{Q,1+\left\lfloor\frac{2G}{r}\right\rfloor\right\}
+\frac{\gamma Tt^2}{2},
\qquad T=\sum_{j=1}^{Q}|\tau_j|.
\end{equation}
Each cleanable block contributes two endpoint rotations, and the remainders add in total interrogation time.
For a uniform success guarantee at error \(\epsilon\), evaluating at \(t=3\epsilon\) makes the right-hand side at least \(1/3\).
Thus, for fixed positive \(\kappa,\gamma\), \(T=o(\epsilon^{-2})\) requires \(G=\Omega(r/\epsilon)\), while \(G=o(r/\epsilon)\) requires \(T=\Omega(\epsilon^{-2})\).
For an exact Hamiltonian conjugacy, one may take \(\gamma=0\), and the gate requirement holds at every interrogation time.
These conclusions concern one coherent protocol with its intermediate controls counted.

For the repeated-experiment model, let experiment \(x\) have interrogation time \(t_x\), and let \(L\) bound its number of interleaved control operations.
It therefore contains at most \(L+1\) intervals of evolution; \(L=0\) is the uncontrolled case.
Preparation and readout are free in each experiment.
Conditional on the preceding classical record, the experiment starts from a parameter-independent joint state of the sensors and arbitrary ancillary memory and ends with a measurement.
The next experiment may be chosen from that record.
All coherent uses of a parameter-dependent quantum memory belong to the same experiment, with each intervening operation included in its control budget.
The total interrogation budget \(T=\sum_x t_x\) is imposed on every record branch.

\begin{corollary}[Hamiltonian control advantage from signal cleaning]
\label{cor:app-hamiltonian-control}
At a reference parameter \(\theta_0\), suppose
\begin{equation}
\label{eq:app-hamiltonian-tangent}
H'_{\theta_0}=-\I[h,H_{\theta_0}],
\qquad \|h\|_\infty\leq\kappa,
\qquad \|H'_{\theta_0}\|_\infty\leq J.
\end{equation}
The commutator is the \(r=1\) cleaning tangent: \(h\) can act on the full sensing register.
In the repeated-experiment model just specified, the Fisher information of the complete classical record obeys
\begin{equation}
\label{eq:app-spectral-sql}
\cF_C^{\mathrm{record}}(\theta_0)
\leq8\kappa J(L+1)T.
\end{equation}
Consequently every regular locally unbiased estimator with root-mean-square error at most \(\epsilon\) at \(\theta_0\) satisfies \(T\geq[8\kappa J(L+1)\epsilon^2]^{-1}\), for positive \(\kappa,J\).
If~\cref{eq:app-hamiltonian-tangent} holds at every \(\theta\) in an interval of width independent of \(\epsilon\), with possibly different \(h=h_\theta\) and uniform \(\kappa,J\), then every uniformly successful finite-error estimator on that interval satisfies \(T=\Omega([\kappa J(L+1)\epsilon^2]^{-1})\).
The latter conclusion also holds for a uniform root-mean-square guarantee, allowing biased estimators.
\end{corollary}

\begin{proof}
Write \(U_\theta(\tau)=e^{-\I\tau H_\theta}\).
Differentiating the exponential by the integral product rule gives
\begin{equation}
\label{eq:app-hamiltonian-evolution-tangent}
\left.\partial_\theta U_\theta(\tau)\right|_{\theta_0}
=-\I\int_0^\tau e^{-\I(\tau-s)H_{\theta_0}}H'_{\theta_0}e^{-\I sH_{\theta_0}}\,ds
=-\I[h,U_{\theta_0}(\tau)].
\end{equation}
The last equality follows either by substituting the commutator and integrating its integrand as a total derivative, or by differentiating \(e^{-\I u h}e^{-\I\tau H_{\theta_0}}e^{\I u h}\) at \(u=0\).
Thus an interval contributes at most \(2\kappa\) to the derivative norm, independently of its duration; the integral expression also gives the bound \(J|\tau|\).
The controls in a fixed experiment are parameter independent, conditional on its preceding record.
Applying the product rule to the experiment unitary \(V_{x,\theta}\), and summing either of these two interval bounds, gives
\begin{equation}
\label{eq:app-controlled-experiment-qfi}
\|\partial_\theta V_{x,\theta_0}\|_\infty
\leq\min\{Jt_x,2\kappa(L+1)\},
\qquad
\cF_{Q,x}(\theta_0)
\leq4\min\{J^2t_x^2,4\kappa^2(L+1)^2\}
\leq8\kappa J(L+1)t_x.
\end{equation}
The Fisher-information inequality follows by purifying the chosen input, applying~\cref{eq:app-pure-qfi}, and discarding its nonnegative subtraction term.
Tracing out the purification and measuring cannot increase Fisher information.
The final inequality uses \(\min\{a^2,b^2\}\leq ab\) for nonnegative \(a,b\).
This combines the short-time response with the bounded endpoint response supplied by cleaning.

For classical adaptation, factor the record likelihood into its conditional experiment likelihoods.
Its score is the sum \(S=\sum_x S_x\) of their scores.
Normalization of each conditional distribution implies \(\E[S_x\mid\text{preceding record}]=0\).
For \(x<y\), condition on the record before experiment \(y\) to obtain \(\E[S_xS_y]=0\).
Consequently \(\cF_C^{\mathrm{record}}=\E[S^2]=\sum_x\E[S_x^2]\).
Applying~\cref{eq:app-controlled-experiment-qfi} on each branch, and then using \(\sum_x t_x\leq T\), proves~\cref{eq:app-spectral-sql}.
For a locally unbiased estimator, \(\E[(\widehat\theta-\theta_0)S]=1\); Cauchy-Schwarz gives \(1\leq\Var(\widehat\theta)\cF_C^{\mathrm{record}}\), which proves the local risk bound.

For the uniform statement, apply~\cref{eq:app-spectral-sql} at every parameter between two hypotheses.
Let \(p_\theta\) be the complete classical record distribution, and regard \(\sqrt{p_\theta}\) as a unit vector in the real outcome space.
At regular parameter values, its derivative has squared norm \(\cF_C^{\mathrm{record}}(\theta)/4\); the resulting path-length inequality also holds by integration across isolated zero probabilities.
Cauchy-Schwarz applied to \(|p-q|=|\sqrt p-\sqrt q|(\sqrt p+\sqrt q)\) gives \(\dist_{\mathrm{TV}}(p,q)\leq\|\sqrt p-\sqrt q\|_2\).
Integrating the derivative of the square-root likelihood along an interval of length \(\Delta\) therefore yields
\begin{equation}
\label{eq:app-hamiltonian-finite-error}
\dist_{\mathrm{TV}}(p_{\theta_0+\Delta},p_{\theta_0})
\leq\frac{1}{2}\int_{\theta_0}^{\theta_0+\Delta}
\sqrt{\cF_C^{\mathrm{record}}(u)}\,du
\leq\Delta\sqrt{2\kappa J(L+1)T}.
\end{equation}
This relates an interval-wide cleaning assumption to distinguishability at a finite parameter separation.
Uniform error \(\epsilon\) and success probability \(2/3\), at hypotheses separated by \(3\epsilon\), give total variation distance at least \(1/3\).
Substituting \(\Delta=3\epsilon\) in~\cref{eq:app-hamiltonian-finite-error} gives \(T\geq[162\kappa J(L+1)\epsilon^2]^{-1}\).
For uniform mean-square error at most \(\epsilon^2\), use hypotheses separated by \(4\epsilon\) and decide by thresholding the estimate at their midpoint.
An incorrect decision requires estimation error at least \(2\epsilon\), so Markov's inequality bounds each decision error by \(1/4\), and the total variation distance is at least \(1/2\).
The same substitution gives \(T\geq[128\kappa J(L+1)\epsilon^2]^{-1}\).
\end{proof}

To express spectral invariance in Hamiltonian coordinates, set \(H(\mathbf u)=\sum_{a=1}^{p}u_aP_a\).
Take a differentiable diagonalization \(H(\mathbf u)=W(\mathbf u)^\dagger D(\mathbf u)W(\mathbf u)\) near the reference point.
Let \(\mathbf v\) be a real unit vector such that \(\partial_{\mathbf v}D=0\), and consider the line \(\mathbf u=\mathbf u_0+\theta\mathbf v\).
Differentiating \(W^\dagger W=\id\) shows that \(W^\dagger\partial_{\mathbf v}W\) is anti-Hermitian.
Set \(h=-\I W^\dagger\partial_{\mathbf v}W\), which is Hermitian and has norm \(\|\partial_{\mathbf v}W\|_\infty\).
The product rule for derivatives gives
\begin{equation}
\label{eq:app-isospectral-cleaning}
\partial_{\mathbf v}H
=(\partial_{\mathbf v}W^\dagger)DW+W^\dagger D(\partial_{\mathbf v}W)
=[H,W^\dagger\partial_{\mathbf v}W]
=-\I[h,H].
\end{equation}
The term \(W^\dagger(\partial_{\mathbf v}D)W\) vanishes by the spectral-invariance hypothesis; the remaining terms give precisely the cleaning tangent.
\cref{cor:app-hamiltonian-control} therefore applies with \(\kappa=\|\partial_{\mathbf v}W\|_\infty\) and \(J=\|\partial_{\mathbf v}H\|_\infty\).
An estimator locally unbiased for \(\mathbf u\cdot\mathbf v\) is locally unbiased for \(\theta\) on this line, because \(\|\mathbf v\|_2=1\).
For fixed positive \(\kappa,J\), its error and resource budgets consequently obey
\begin{equation}
\label{eq:app-hamiltonian-control-scaling}
\epsilon^2\geq\frac{1}{8\kappa J(L+1)T},
\qquad
L=\bigo(T^\alpha)\ \Longrightarrow\quad
T=\Omega\!\left(\epsilon^{-\frac{2}{1+\alpha}}\right)
\quad(\alpha\geq0).
\end{equation}
The second expression follows by substituting \(L+1\leq C T^\alpha\) for \(T\geq1\), obtaining \(T^{1+\alpha}\geq(8\kappa JC\epsilon^2)^{-1}\), and taking its \((1+\alpha)\)-th root.
At constant \(L\), this is the standard-quantum-limit lower bound \(T=\Omega(\epsilon^{-2})\).
At Heisenberg scaling \(T=\bigo(\epsilon^{-1})\), the first inequality requires \(L+1=\Omega(\epsilon^{-1})\), hence \(L=\Omega(T)\) as the target error tends to zero.
These are the spectral-invariance control bounds of Ref.~\cite{dutkiewicz2023AdvantageQuantumControlManybodyHamiltonianLearning}, with an explicit convention that counts only operations between evolution intervals in \(L\).
When the commutator tangent and its norm bounds hold uniformly along an admissible parameter interval, the same scaling follows for the finite-error guarantees in~\cref{cor:app-hamiltonian-control}.

For a vector estimator with maximum coordinate root-mean-square error \(\epsilon\), Minkowski's inequality gives \(\{\E|\mathbf v\cdot(\widehat{\mathbf u}-\mathbf u)|^2\}^{1/2}\leq\|\mathbf v\|_1\epsilon\leq\sqrt p\,\epsilon\).
Thus a directional lower bound transfers to coordinate learning with this explicit normalization factor.
If the allowed path instead has one coordinate \(u_j(\theta)=\theta\), its coordinate risk directly supplies the scalar guarantee used above.

The same argument also resolves the cost of elementary local control within each experiment.
If the tangent can be cleaned from every sensing set of size less than \(r\), the derivative version of~\cref{lem:app-clean-block} and~\cref{lem:app-count-blocks} replace \(L+1\) in~\cref{eq:app-controlled-experiment-qfi} by \(B_x\leq\min\{Q_x,1+\lfloor2G_x/r\rfloor\}\).
Writing \(B_{\max}\) for a uniform bound on these block counts gives \(\cF_C^{\mathrm{record}}\leq8\kappa J B_{\max}T\).
Fresh preparation contributes one endpoint pair per experiment; internal local gates determine the additional cleanable blocks.
This accounts for repeated experiments while retaining the spatial control cost that enters the encoded-unitary application next.

\subsection{Application 2: Encoded logical-unitary learning}
\label{app:logical-learning}

We now establish the distance and parameter-count factors for learning an arbitrary logical unitary channel.
The physical action outside the code is part of the oracle specification and is fixed throughout the argument.
Let \(\mathcal S\) be a stabilizer group generated by \(n-k\) independent commuting Hermitian Pauli operators, with \(-\id\notin\mathcal S\).
Its common \(+1\) eigenspace \(\mathcal C\) has projector \(P=2^{-(n-k)}\sum_{g\in\mathcal S}g\) and dimension \(R=2^k\), because only the identity Pauli has nonzero trace.
Fix a known encoding isometry \(E:\mathbb C^R\to\mathcal C\), so that \(E^\dagger E=\id\) and \(EE^\dagger=P\).
The code distance \(\dcode\) is the minimum support size of a Pauli commuting with \(\mathcal S\) that is not a scalar multiple of a stabilizer.
For an unknown \(M\in \mathsf{U}(R)\), define the physical oracle by
\begin{equation}
\label{eq:app-encoded-oracle}
U_M=\id-P+EME^\dagger.
\end{equation}
This unitary implements \(M\) on the code and the identity on its orthogonal complement.
Allowing intermediate states to leave the code therefore remains compatible with an explicitly specified oracle.
Every query acts on the same physical sensing register, and all intermediate arbitrary two-qubit gates, including routing and a coherent implementation of feedback, contribute to \(G\).
The initial joint state and final measurement can be arbitrary and free for the lower bound.

\begin{figure}[tbp]
\centering
\includegraphics[width=0.64\linewidth]{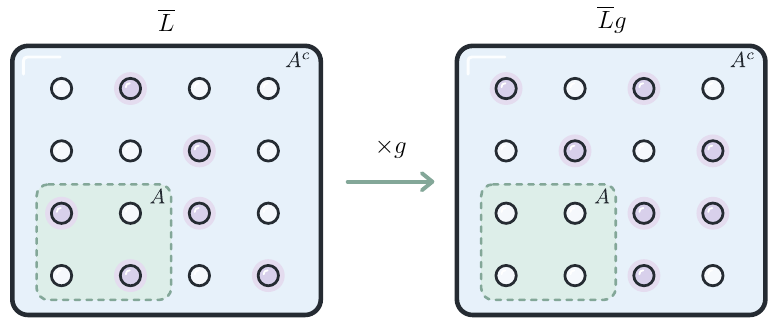}
\caption{\textbf{Cleaning a logical Pauli away from the control support.}
Purple rings mark the support of a logical Pauli representative \(\overline L\), and the dashed green region is a set \(A\) with \(|A|<\dcode\).
Multiplication by a suitable stabilizer \(g\in\mathcal S\) removes its support on \(A\).
Since \(gP=P\), the cleaned representative has the same code-space action: \(\overline LgP=\overline LP\).
Applying this construction to logical Pauli generators supplies the representatives on \(A^c\) used to build the algebra \(\pi_A\) in~\cref{lem:app-logical-cleaning}.}
\label{fig:app-logical-cleaning}
\end{figure}

\begin{lemma}[Cleaning the logical matrix algebra]
\label{lem:app-logical-cleaning}
For every set \(A\) of fewer than \(\dcode\) physical qubits, there exists a unital, adjoint-preserving algebra homomorphism \(\pi_A:M_R(\mathbb C)\to\mathcal B((\mathbb C^2)^{\otimes n})\), supported on \(A^c\), such that
\begin{equation}
\label{eq:app-cleaned-algebra}
\pi_A(M)E=EM,
\qquad
[\pi_A(M),P]=0,
\qquad
\|\pi_A(M)\|_\infty=\|M\|_\infty.
\end{equation}
These identities preserve the entire logical algebra, including its noncommuting operators and operator norms.
There is consequently a known tensor decomposition \(\mathcal H_S\simeq\mathbb C^R\otimes\mathcal K_A\) in which \(\pi_A(M)=M\otimes \id\) and \(P=\id \otimes p_A\), with \(p_A\) a rank-one projector.
\end{lemma}

\begin{proof}
We first prove the stabilizer cleaning statement~\cite{bravyi2009cleaning}.
Represent a Pauli, up to its overall phase, by \((x,z)\in\mathbb F_2^{2n}\), with multiplication given by addition and commutation given by the symplectic form \([(x,z),(x',z')]=x\cdot z'+z\cdot x'\).
This form is nondegenerate, since pairing with single-qubit \(X\) and \(Z\) labels detects every coordinate.
Let \(W\subseteq\mathbb F_2^{2|A|}\) be the restrictions to \(A\) of stabilizer labels.
If \(v\in W^\perp\), its extension by zero to \(A^c\) commutes with every stabilizer and has weight below \(\dcode\), so its full label belongs to the stabilizer subspace.
The restriction to \(A\) of any logical Pauli label must therefore pair to zero with every \(v\in W^\perp\).
Nondegeneracy gives \(\dim W^\perp=2|A|-\dim W\), hence \((W^\perp)^\perp=W\).
Thus a stabilizer has the same restriction to \(A\) as the logical Pauli, and multiplying by it removes that restriction without changing the action on \(\mathcal C\).
This support removal is illustrated in~\cref{fig:app-logical-cleaning}.
The resulting Pauli is Hermitian when the original one is Hermitian, because it commutes with the multiplying stabilizer.

Choose \(k\) logical Pauli pairs and clean each of their representatives in this manner.
Such pairs exist because the stabilizer-label subspace is isotropic of dimension \(n-k\), and its symplectic orthogonal modulo that subspace is a nondegenerate space of dimension \(2k\).
A symplectic basis is obtained by choosing a nonzero vector, choosing a second vector pairing to one with it, and repeating in the orthogonal complement of this pair.
Multiplication by stabilizers preserves all commutation relations, so the cleaned representatives \(X_j^A,Z_j^A\) anticommute within a pair and commute between distinct pairs.
The joint eigenspaces of the \(Z_j^A\) have equal dimension: multiplication by \(X_j^A\) flips exactly the \(j\)th eigenvalue and is a bijection between the corresponding eigenspaces.
Choose a basis of their common \(+1\) eigenspace and transport it with products of the \(X_j^A\).
In the resulting tensor basis, these operators are the standard \(k\)-qubit Paulis tensored with an identity of dimension \(2^{n-k}\).
Extending their action linearly gives a norm-preserving unital algebra representation \(\pi_A^0\), supported on \(A^c\), that commutes with \(P\).
If \(E_0\) is its Pauli-aligned encoding and \(T=E_0^\dagger E\), then \(T\) is unitary and \(E=E_0T\).
Defining \(\pi_A(M)=\pi_A^0(TMT^\dagger)\) proves all three identities in~\cref{eq:app-cleaned-algebra} for the specified encoding \(E\).
Finally, an operator commuting with every \(M\otimes \id\) has the form \(\id \otimes B\), as can be checked by commuting with each matrix unit.
This applies to \(P\), and \(\operatorname{rank}P=R\) forces the complementary projector \(p_A\) to have rank one.
\end{proof}

This representation supplies a direct instance of signal cleaning.
For a known logical Hermitian \(K\), let \(M_\theta=e^{-\I\theta K}M_0e^{\I\theta K}\) and take \(h_A=\pi_A(K)\).
The intertwining identities and \([h_A,P]=0\) give \(U_{M_\theta}=e^{-\I\theta h_A}U_{M_0}e^{\I\theta h_A}\), while \(\|h_A\|_\infty=\|K\|_\infty\).
Thus~\cref{def:app-cleaning} holds with \(r=\dcode\), \(\kappa=\|K\|_\infty\), and \(\beta=0\).
For full logical-unitary learning, we strengthen this one-parameter observation to an exact compression of an entire reflection block and then invoke a joint unitary-learning lower bound.

\begin{lemma}[Reflection sectors on the full physical space]
\label{lem:app-reflection-sectors}
Let \(L=L^\dagger\), \(L^2=\id\), and consider a block \(B_L\) of queries to \(U_L\) and known gates whose combined sensing support lies in a set \(A\) with \(|A|<\dcode\).
Define \(\widetilde L=\pi_A(L)\), \(\Pi_\pm=(\id\pm\widetilde L)/2\), and \(J=\id-2P\), extending all operators by the identity on ancillary memory.
Then
\begin{equation}
\label{eq:app-reflection-block}
B_L=B_+\Pi_++B_-\Pi_-.
\end{equation}
Here \(B_+\) is the known unitary obtained by replacing every physical query in the block by \(\id\), and \(B_-\) is obtained by replacing every such query by \(J\).
The identity holds on the entire sensing and memory space.
\end{lemma}
\begin{proof}
The algebra representation in~\cref{lem:app-logical-cleaning} gives \(\widetilde L^\dagger=\widetilde L\), \(\widetilde L^2=\id\), and \([\widetilde L,P]=0\).
It also gives \(\widetilde L P=\widetilde L EE^\dagger=ELE^\dagger\).
Consequently the physical oracle has the sector decomposition
\begin{equation}
\label{eq:app-reflection-oracle-sectors}
U_L=\id-P+P\widetilde L
=\frac{\id+\widetilde L}{2}+(\id-2P)\frac{\id-\widetilde L}{2}
=\Pi_++J\Pi_-.
\end{equation}
This identity separates the unknown eigenspaces, carried by \(\Pi_\pm\), from the known action \(J\) on the minus sector.
The projectors \(\Pi_\pm\) are orthogonal and commute with \(J\).
Each control also commutes with them because \(\widetilde L\) is supported on \(A^c\), disjoint from the control support \(A\) as illustrated in~\cref{fig:app-logical-cleaning}.
Substituting~\cref{eq:app-reflection-oracle-sectors} into every query and moving the sector projectors through the controls eliminates all mixed terms by \(\Pi_+\Pi_-=0\).
The surviving plus term contains an identity at each query, and the surviving minus term contains \(J\) at each query.
They are exactly the two terms of~\cref{eq:app-reflection-block}.
Both \(B_+\) and \(B_-\) are products of known unitaries, and each commutes with \(\widetilde L\).
\end{proof}

The known controls can transfer amplitude between \(\mathcal C\) and \(\mathcal C^\perp\); those transitions remain in \(B_\pm\).
For example, a block with one control \(C\) satisfies \(U_LCU_L=C\Pi_++(JCJ)\Pi_-\), so the minus sector retains the effect of leaving and re-entering the code.

\begin{lemma}[Compression of an inexpensive reflection block]
\label{lem:app-reflection-compression}
Under the assumptions of~\cref{lem:app-reflection-sectors}, the entire block can be simulated exactly with two controlled queries to the logical reflection \(L\) and otherwise known operations.
All known operations are free in the auxiliary query model used for this simulation.
\end{lemma}
\begin{proof}
On an extra qubit initialized to zero, a Hadamard, a controlled \(\widetilde L\), and a Hadamard implement the isometry \(|\psi\rangle\mapsto|0\rangle\Pi_+|\psi\rangle+|1\rangle\Pi_-|\psi\rangle\).
Apply \(B_+\) or \(B_-\) conditioned on that bit.
Since both operators commute with \(\widetilde L\), they preserve its eigenspaces.
Reversing the recording circuit therefore resets the extra qubit and produces \((B_+\Pi_++B_-\Pi_-)|\psi\rangle=B_L|\psi\rangle\).
Recording and unrecording each use one controlled \(\widetilde L\) query.

The known tensor decomposition of~\cref{lem:app-logical-cleaning} identifies \(\widetilde L\) with \(L\otimes \id\).
Changing to this basis, applying a controlled \(L\) to the logical factor, and changing back implements one controlled \(\widetilde L\).
The basis changes act as the identity on any external memory and cost no unknown queries.
Thus two controlled logical queries simulate the block on every input, including arbitrary entanglement with memory.
The known operations in this reduction can have arbitrary physical gate cost; only their oracle queries are used to derive the lower bound.
\end{proof}

\begin{theorem}[Gate complexity of encoded unitary learning]
\label{thm:app-logical-learning}
Let \(k\geq2\), \(\dcode\geq3\), and \(R=2^k\), and supply the oracle in~\cref{eq:app-encoded-oracle} for every \(M\in \mathsf{U}(R)\).
Suppose a protocol outputs a classical description of a channel \(\widehat\Phi\) satisfying \(\frac12\|\widehat\Phi-\mathcal U_M\|_\diamond\leq\epsilon\) with probability at least \(2/3\), uniformly in \(M\), where \(\mathcal U_M(\rho)=M\rho M^\dagger\).
There is a universal \(\epsilon_0>0\) such that, for every \(0<\epsilon\leq\epsilon_0\), its query and intermediate-gate costs satisfy
\begin{equation}
\label{eq:app-logical-resources}
Q=\Omega\!\left(\frac{R^2}{\epsilon}\right),
\qquad
G=\Omega\!\left(\frac{\dcode R^2}{\epsilon}\right)
=\Omega\!\left(\frac{\dcode(4^k-1)}{\epsilon}\right).
\end{equation}
The last form expresses the result in terms of the \(4^k-1\) real parameters of a logical unitary channel.
The constants are independent of \(n,k,\dcode,\epsilon\), and the conclusion also applies when the required output estimates the full physical channel of \(U_M\).
\end{theorem}

\begin{proof}
Put \(m=R/2\geq2\) and identify the logical register with \(\mathbb C^2\otimes\mathbb C^m\).
Restrict the unknown logical unitary to the family
\begin{equation}
\label{eq:app-logical-reflection-embedding}
L_V=\begin{pmatrix}0&V\\ V^\dagger&0\end{pmatrix},
\qquad V\in \mathsf{U}(m).
\end{equation}
These operators are Hermitian involutions, as follows by taking the adjoint and multiplying the block matrices.
Their eigenvalues are fixed, while the arbitrary \(m\)-dimensional unitary \(V\) is encoded in their eigenspaces.
Because \(L_V(|1\rangle\otimes|\psi\rangle)=|0\rangle\otimes V|\psi\rangle\), inserting a fixed input flag and discarding the output flag converts the channel of \(L_V\) into the channel of \(V\).
Applying the same fixed input and output channels to \(\widehat\Phi\) preserves its error bound by diamond-norm contractivity.
For an estimate of the physical channel, first encode the input and use a fixed trace-preserving decoding channel at the output; this gives the same conclusion.
These transformations act on the classical channel description and require no physical gates in the original protocol.

The query lower bound of Haah, Kothari, O'Donnell, and Tang~\cite[Theorem~1.2]{haah2023unitary} states that estimating an arbitrary \(m\)-dimensional unitary channel to small diamond error with success probability \(2/3\) requires \(\Omega(m^2/\epsilon)\) queries, even with inverse and controlled access.
Its unitary-output requirement can be met by rounding our channel estimate to the nearest member of a fixed finite \(\epsilon\)-net of unitary channels.
On a successful run, a net point lies within \(\epsilon\) of the true channel, hence within \(2\epsilon\) of our estimate.
The selected nearest point is therefore within \(3\epsilon\) of the truth, by the triangle inequality.
This classical rounding costs no oracle queries and changes only the universal error constant.

To simulate the physical experiment using queries to \(V\), observe that
\begin{equation}
\label{eq:app-reflection-query-decomposition}
L_V=\left(|0\rangle\langle0|\otimes V
+|1\rangle\langle1|\otimes V^\dagger\right)(X\otimes \id).
\end{equation}
The rightmost \(X\) exchanges the two flag values, and the conditional operations then give exactly the off-diagonal blocks in~\cref{eq:app-logical-reflection-embedding}.
Thus each query to \(L_V\), including a controlled query, uses at most two controlled queries of the types \(V\) and \(V^\dagger\).
An additional outer control is implemented by computing its conjunction with the flag into an ancillary bit, applying the corresponding controlled oracle, and uncomputing that bit.
For a direct simulation of the physical oracle, use the known tensor decomposition of~\cref{lem:app-logical-cleaning} with \(A=\varnothing\).
In this basis the oracle is \(\id \otimes(\id-p_\varnothing)+L_V\otimes p_\varnothing\), so condition the implementation of \(L_V\) on the known code-syndrome projector \(p_\varnothing\) and return to the physical basis afterwards.
This gives the identity on the entire off-code subspace and uses at most two controlled \(V\) or \(V^\dagger\) queries per physical call, hence at most \(2Q\) in total.

For a second simulation, set \(s=\lfloor(\dcode-1)/2\rfloor\) and partition the ordered known gates into consecutive blocks of at most \(s\) gates, assigning every intervening query to one of the adjoining blocks.
For \(G=0\), take a single block containing all queries.
The number of blocks is \(b=\max\{1,\lceil G/s\rceil\}\leq1+G/s\), and the known gates in each block touch at most \(2s<\dcode\) sensing qubits.
\cref{lem:app-reflection-compression} replaces each block by two controlled \(L_V\) queries, hence at most four queries to \(V\) and its allowed variants.
The known change of tensor decomposition can be reversed at every boundary, so this simulation is exact on the same evolving quantum memory.
It therefore uses at most \(4b\) queries while preserving the output distribution.
Applying the cited query lower bound to both simulations yields
\begin{equation}
\label{eq:app-logical-reduction-count}
2Q\geq c\frac{m^2}{\epsilon},
\qquad
4b\geq c\frac{m^2}{\epsilon},
\qquad
G\geq s\left(\frac{c m^2}{4\epsilon}-1\right),
\end{equation}
for a universal constant \(c>0\), after accounting for normalized diamond distance and the rounding factor.
The third inequality follows from the second and \(b\leq1+G/s\).
For sufficiently small universal \(\epsilon\), the parenthetical expression is at least \(c m^2/(8\epsilon)\), since \(m\geq2\).
Finally, \(s\geq \dcode/4\) for \(\dcode\geq3\) and \(m^2=R^2/4\), proving~\cref{eq:app-logical-resources}.
\end{proof}

The factor \(R^2/\epsilon\) comes from joint unitary-channel tomography, and the factor \(\dcode\) comes from the number of local gates required to separate cleanable blocks.
The reflection subfamily witnesses the worst-case cost of learning all \(p=R^2-1=4^k-1\) logical channel parameters.
The gate bound holds for arbitrary \(Q\), because any number of physical reflection queries within a block has the same two-query simulation.
The full-space sector decomposition retains every excursion outside the code under the specified identity action on \(\mathcal C^\perp\).

\begin{proposition}[Control overhead at near-optimal query count]
\label{prop:app-logical-overhead}
Let \(Q^\star(\epsilon)\) be the minimum worst-case number of physical queries required for the logical-learning task of~\cref{thm:app-logical-learning}, allowing unrestricted known control cost.
Then \(Q^\star(\epsilon)=\Theta(R^2/\epsilon)\).
For every fixed \(K\geq1\), a successful protocol with \(Q\leq KQ^\star(\epsilon)\) obeys
\begin{equation}
\label{eq:app-logical-overhead}
\frac{G}{Q}=\Omega_K(\dcode).
\end{equation}
This is the average intermediate-control cost per physical query at a query count within a constant factor of optimal.
\end{proposition}
\begin{proof}
The query lower bound is~\cref{thm:app-logical-learning}.
For the matching upper bound, encode a logical register using the known isometry \(E\), apply \(U_M\), and decode; the identity \(U_ME=EM\) implements one ordinary logical query to \(M\) per physical call.
The forward-query estimation algorithm of Ref.~\cite[Theorem~1.1]{haah2023unitary} uses \(\bigo(R^2/\epsilon)\) such calls.
Its known controls, intermediate measurements, and feedback can be implemented coherently, with their gate cost unrestricted in the definition of \(Q^\star\).
Since a full-space code has distance one, \(\dcode\geq3\) implies \(n>k\); a state with a nontrivial stabilizer syndrome therefore supplies a known state in \(\mathcal C^\perp\).
To maintain a fixed query schedule on branches that have finished, swap a known state in \(\mathcal C^\perp\) into the sensing register for each unused call and swap it back afterwards.
The oracle acts as the identity on this state; the controlled routing is known and contributes only to the unrestricted gate cost.
In the arbitrary two-qubit gate model, the known finite-dimensional unitaries admit exact decompositions, with unrestricted gate cost here.
The same query upper bound also holds after compilation into a fixed finite universal gate set: repeat the ideal algorithm a constant number of times at precision \(\epsilon/3\), so that a strict majority of its estimates are accurate with probability at least \(5/6\).
Select an estimate whose ball of normalized diamond radius \(2\epsilon/3\) contains a strict majority of the outputs.
On the majority-success event such a ball exists, and any selected ball contains an accurate output; the triangle inequality places its center within \(\epsilon\) of the true channel.
The finitely many known operations, including encoding and controlled routing, can then be approximated to total output trace-distance error at most \(1/12\), uniformly over the oracle, by assigning a sufficiently small operator-norm error to every operation and applying the hybrid bound.
The query count is unchanged by this compilation, and success remains at least \(5/6-1/12=3/4\).
Thus the physical query upper bound holds in the stated model.

Choose universal constants \(c,C>0\) such that \(G\geq c \dcode R^2/\epsilon\) and \(Q^\star(\epsilon)\leq C R^2/\epsilon\) for the stated error range.
Then \(Q\leq KC R^2/\epsilon\), and division gives \(G/Q\geq c \dcode/(KC)\), proving~\cref{eq:app-logical-overhead}.
\end{proof}

The near-optimal query condition specifies the resource regime for this ratio; the absolute gate lower bound in~\cref{eq:app-logical-resources} holds at every query count.

\subsection{Joint tightness in the number of parameters and the cleaning scale}
\label{app:joint-tightness}

We show that the dependence on $p$ and $r$ in~\cref{thm:tradeoff-informal} can be attained simultaneously under exact cleaning. Throughout this subsection, the sensing register is fixed, preparation and final readout are unrestricted, and $G$ counts all intermediate gates acting on at most two qubits.

\begin{proposition}[Joint tightness under exact cleaning]
\label{prop:joint-tightness}
For every pair of integers $p,r\geq 1$, there exists a family of encoded reflections $U_{\bthe}$, independent of the target accuracy, with joint analytic cleaning parameters $(r,1/2,0)$ and maximal cleaning scale $r$.
Let $\epsilon_\star(Q,G)$ be the infimum of the maximum-coordinate errors achievable with probability at least $2/3$ uniformly over $\bthe\in[-\pi/4,\pi/4]^p$, using at most $Q\geq 1$ queries and $G\geq 0$ intermediate gates. Then
\begin{equation}
\label{eq:joint-tightness}
\epsilon_\star(Q,G)=
\Theta\!\left(\min\!\left\{1,\frac{p}{\min\left\{Q,1+\frac{G}{r}\right\}}\right\}\right),
\end{equation}
with universal implicit constants.
\end{proposition}

\begin{proof}
The construction has two ingredients. The oracle allows a protocol to distribute a fixed number of queries coherently among the parameters at a control cost of at most $2r$ gates per query. A Fourier argument then shows that this shared budget suffices for simultaneous estimation without a factor of $\log p$.

\paragraph{An encoded reflection.}
Let $D=2^{\lceil\log_2(p+1)\rceil}$.
Use a logical address $j\in\{0,\ldots,D-1\}$ and two logical bits $b,s$.
Set $\theta_j=0$ outside $1\leq j\leq p$.
With address arithmetic modulo $D$, define
\begin{align}
M_{\bthe}|j,0,s\rangle
  &=e^{\I(-1)^s\theta_j}|j,0,1-s\rangle, \label{eq:joint-signal}\\
M_{\bthe}|j,1,s\rangle
  &=|j+(-1)^s,1,1-s\rangle. \label{eq:joint-move}
\end{align}
Each rule squares to the identity, so $M_{\bthe}$ is a Hermitian unitary for real parameters. The first rule imprints a signed phase. The second moves the address by one site. This fixed permutation is part of the specified oracle. Both rules act coherently in every call to the same oracle.

Encode each of the $\log_2D+2$ logical qubits in a separate copy of a distance-$r$ stabilizer code with a weight-$r$ representative of logical $X$. Such codes exist for every $r$. For example, arrange $r^2$ qubits in $r$ rows and take the stabilizers to be adjacent $ZZ$ pairs within each row and products of full-row $X$ strings on adjacent rows. These $r^2-1$ independent checks encode one qubit. A Pauli of weight below $r$ commuting with all checks must contain only $Z$ and identity factors, since any $X$ or $Y$ would require an entire row of such factors. The $Z$ parity must be equal in every row and is therefore even, making the Pauli a stabilizer up to phase. A full-row $X$ string is a nontrivial logical Pauli, as it anticommutes with a column of $Z$ operators that commutes with all checks. We choose this row operator as logical $X$. The tensor product code still has distance $r$, since a nontrivial logical Pauli must act nontrivially on at least one block.

Write $E$ for the encoding isometry and $P=EE^\dagger$. On the entire physical register take
\begin{equation}
U_{\bthe}=\id-P+E M_{\bthe}E^\dagger .
\end{equation}
The number of physical sensing qubits in this realization is $r^2(\log_2D+2)$.

\paragraph{Joint cleaning and the lower bound.}
On the logical space define
\begin{equation}
H_j=\frac{1}{2} |j,0\rangle\langle j,0|\otimes Z_s,\qquad
H(\mathbf{v})=\sum_{j=1}^p v_j H_j ,
\end{equation}
where $Z_s$ acts on the sign bit. The address projections are mutually orthogonal, giving $\|H(\mathbf{v})\|_\infty=\|\mathbf{v}\|_\infty/2$.
Moreover,
$M_{z\mathbf{v}}=e^{-\I zH(\mathbf{v})}M_{\mathbf{0}}e^{\I zH(\mathbf{v})}$
for every complex $z$.
For each set $A$ of fewer than $r$ physical qubits, apply the same cleaned logical representation $\pi_A$ from Lemma~\ref{lem:app-logical-cleaning} to all $H_j$.
The resulting $h_A(\mathbf{v})=\pi_A(H(\mathbf{v}))$ is linear in $\mathbf{v}$, supported outside $A$, and satisfies
\begin{equation}
\max_{\mathbf{v}\in\{-1,1\}^p}\|h_A(\mathbf{v})\|_\infty=\frac{1}{2},\qquad
e^{\I z h_A(\mathbf{v})}U_{z\mathbf{v}}e^{-\I z h_A(\mathbf{v})}=U_{\mathbf{0}}.
\end{equation}
The second identity holds on the full space because $\pi_A$ preserves the code space and realizes the prescribed logical action there. The family is entire, so the analytic radius may be fixed independently of $p$ and $r$.

To see that $r$ is maximal, take $A$ to be the support of the weight-$r$ logical flip of the sign bit. Let $R_j$ project onto the encoded span of $|j,0,0\rangle$ and $|j,0,1\rangle$ for any $1\leq j\leq p$. Both the physical flip and $U_{\mathbf{0}}$ preserve this subspace and restrict to the same Pauli $X$ there. Any $h$ supported outside $A$ commutes with the physical flip, so $R_j h R_j$ commutes with this $X$. Hence $R_j[h,U_{\mathbf{0}}]R_j=0$, whereas $R_j(\partial_j U_{\bthe}|_{\mathbf{0}})R_j\neq 0$. Even first-order cleaning fails on this set.

The finite-error multiparameter bound underlying~\cref{thm:tradeoff-informal}, applied at the origin with failure probability $1/3$, gives
\begin{equation}
4\epsilon\min\left\{Q,1+\left\lfloor \frac{2G}{r}\right\rfloor\right\}
\geq \left(1-\frac{2\sqrt{2}}{3}\right)p
\end{equation}
for $0<\epsilon\leq\pi/8$, taking the analytic radius to be at least $\pi/2$. This proves the lower bound in~\cref{eq:joint-tightness}, including the constant-error regime.

\paragraph{Implementing a shared frequency budget.}
For an integer $L\geq 1$, write
$\mathcal B_L=\{\mathbf{n}\in\mathbb Z^p:\|\mathbf{n}\|_1\leq L\}$.
We can prepare any phase state
\begin{equation}
\label{eq:joint-frequency-state}
|\psi_{\bthe}\rangle
=\sum_{\mathbf{n}\in\mathcal B_L}a_{\mathbf{n}} e^{\I \mathbf{n}\cdot\bthe}|\mathbf{n}\rangle,
\qquad \sum_{\mathbf{n}}|a_{\mathbf{n}}|^2=1,
\end{equation}
using exactly $L+p$ ordinary queries and at most $2r(L+p-1)$ intermediate gates.

For each branch $\mathbf{n}$, start at address zero and spend $L-\|\mathbf{n}\|_1$ phase queries there, acquiring zero phase. Visit addresses $1,\ldots,p$ in order, spending one query per advance according to~\cref{eq:joint-move} with input $s=0$. At address $j$, use~\cref{eq:joint-signal} exactly $|n_j|$ times, setting the input sign bit to $0$ for positive $n_j$ and $1$ for negative $n_j$. This accumulates $\mathbf{n}\cdot\bthe$ in exactly the same number of time slots on every branch.

All changes of $b$ and $s$ are predetermined functions of $\mathbf{n}$ and the time slot. During preparation, compute the two required flip flags for every gap into separate memory bits, coherently alongside $|\mathbf{n}\rangle$ with amplitude $a_{\mathbf{n}}$, and initialize the sensing register for the first query. In each gap apply the two logical flips controlled by their respective flags. Each controlled flip factors into $r$ two-qubit gates. No address-dependent gate or lookup is needed between queries. The schedule and the final sensing basis state depend only on $\mathbf{n}$ and can be erased coherently during readout. This gives~\cref{eq:joint-frequency-state} with the stated worst-case budgets.

\paragraph{Simultaneous estimation with constant success probability.}
It remains to choose the amplitudes. Use normalized Haar measure $d\mu(x)=dx/(2\pi)$ on the torus $\mathbb T=(-\pi,\pi]$ and its product measure on $\mathbb T^p$. Set $u=\epsilon/2$ for $0<\epsilon\leq\pi/8$ and define
\begin{equation}
f_u(x)=\sqrt{\frac{2\pi}{u}}\,
\cos\!\left(\frac{\pi x}{2u}\right)\mathbf 1_{\{|x|\leq u\}},
\qquad
F(\mathbf{x})=\prod_{j=1}^p f_u(x_j).
\end{equation}
Then $\|F\|_2=1$ and $F$ is supported in the target cube $C_u=[-u,u]^p$. The one-dimensional function vanishes at the endpoints of its support and has square-integrable weak derivative with $\|f_u'\|_2^2=\pi^2/(4u^2)$. Write
$F(\mathbf{x})=\sum_{\mathbf{n}\in\mathbb Z^p}c_{\mathbf{n}} e^{-\I \mathbf{n}\cdot \mathbf{x}}$.
Parseval's identity and $\|\mathbf{n}\|_1^2\leq p\|\mathbf{n}\|_2^2$ give
\begin{equation}
\sum_{\mathbf{n}}\|\mathbf{n}\|_1^2 |c_{\mathbf{n}}|^2
\leq p\sum_{j=1}^p\|\partial_j F\|_2^2
=\frac{\pi^2 p^2}{4u^2}.
\end{equation}
Thus for $L=\lceil\pi p/u\rceil$ the retained Fourier weight
$w=\sum_{\mathbf{n}\in\mathcal B_L}|c_{\mathbf{n}}|^2$
is at least $3/4$.
Choose $a_{\mathbf{n}}=c_{\mathbf{n}}/\sqrt w$ on $\mathcal B_L$ and let
$F_L(\mathbf{x})=\sum_{\mathbf{n}\in\mathcal B_L}a_{\mathbf{n}} e^{-\I \mathbf{n}\cdot \mathbf{x}}$.
Since $F$ is supported in $C_u$, Cauchy--Schwarz yields
\begin{equation}
\label{eq:joint-cube-mass}
\int_{C_u}|F_L(\mathbf{x})|^2\,d\mu^{\otimes p}(\mathbf{x})
\geq |\langle F,F_L\rangle|^2=w\geq \frac{3}{4} .
\end{equation}

On the span of the frequency labels use the covariant POVM
\begin{equation}
|e_{\mathbf{x}}\rangle\langle e_{\mathbf{x}}|\,d\mu^{\otimes p}(\mathbf{x}),
\qquad
|e_{\mathbf{x}}\rangle=\sum_{\mathbf{n}\in\mathcal B_L}e^{\I \mathbf{n}\cdot \mathbf{x}}|\mathbf{n}\rangle .
\end{equation}
Fourier orthogonality gives normalization. For the state in~\cref{eq:joint-frequency-state}, the outcome density is $|F_L(\mathbf{x}-\bthe)|^2$ relative to Haar measure. By~\cref{eq:joint-cube-mass}, all coordinates are simultaneously within circular distance $u$ of their true values with probability at least $3/4$, uniformly in $\bthe$.

A finite output suffices. Integrate the POVM over grid cells of side at most $\epsilon$, report their centers in $(-\pi,\pi]^p$, and clip each coordinate to $[-\pi/4,\pi/4]$. Rounding adds at most $\epsilon/2$ per coordinate. On the success event there is no wraparound across the principal cut, so the ordinary maximum-coordinate error is at most $\epsilon$. The binned POVM has a finite-dimensional dilation and is allowed by the readout model.

The protocol uses $L+p=\bigo(p/\epsilon)$ queries and $\bigo(rp/\epsilon)$ intermediate gates, with universal constants. To express this in terms of budgets, let $B=\min\{Q,1+\lfloor G/(2r)\rfloor\}$. Whenever $B/p$ exceeds a sufficiently large absolute constant, one can take $\epsilon=Cp/B$ for a universal $C$ so that $L+p\leq B$ and $\epsilon\leq\pi/8$. Otherwise the zero estimate gives constant error. This proves~\cref{eq:joint-tightness}.
\end{proof}

The oracle is fixed once $p$ and $r$ are chosen. Its known address permutation is essential to the gate count of this protocol. Preparing the coherent schedule and implementing the joint measurement may incur additional endpoint costs. Consequently the dependence on $p$ and $r$ cannot be strengthened uniformly over all exactly cleanable families with fixed $\kappa$. The full logical tomography problem in~\cref{thm:app-logical-learning} has a different parameter space and error metric.

\section{The computational cost of parallelization}
\label{app:parallelization}

Signal cleaning identifies a spatial computational cost that persists when all queries are applied in parallel.
A parameter rotation can be moved away from the sensing qubits touched by both preparation and readout.
For each query register where this is possible, the rotation moves to the independent product inputs; the remaining registers must each be charged at least the cleaning scale in touched qubits.
This yields a joint preparation--readout lower bound with a spatial factor \(r\).
We first establish this parallel cleaning theorem and then apply stabilizer cleaning to logical unitary tomography, where code structure also forces a preparation-only overhead.
The signal-subspace and elementary circuit estimates used for comparison and specialization are collected at the end of the section.

\subsection{Parallel signal cleaning and endpoint cost}
\label{app:parallel-model}
\label{app:parallel-cleaning}

A parallel experiment prepares a state on disjoint sensing registers \(S_1,\ldots,S_Q\) and arbitrary memory, applies \(U_\theta\) once to each register, and then measures.
Write its coherent circuit as \(D U_\theta^{\otimes Q}V\), with preparation circuit \(V\) and readout circuit \(D\).
All inputs are parameter-independent product states; arbitrary pure single-qubit inputs may be supplied for free.
Oracle access is confined to the parallel layer.
The quantities \(G_{\mathrm{prep}}\) and \(G_{\mathrm{meas}}\) count arbitrary gates supported on at most two qubits in \(V\) and \(D\), including any coherent implementation of decoding.
Thus \(G_{\parallel}=G_{\mathrm{prep}}+G_{\mathrm{meas}}\), with no intermediate-control term.
The endpoint bound concerns a bit computed by \(D\) and read from a designated memory qubit; preparation-only bounds below allow unrestricted collective readout.
For scalar estimation the prior contains \([\theta_0,\theta_0+3\epsilon]\), and success is uniform with probability at least \(2/3\).

Assume \((r,\kappa,\beta)\)-cleaning at \(\theta_0\) over \([0,\delta]\), as in~\cref{def:app-cleaning}.
Explicitly, for every sensing-qubit set \(A\) with \(|A|<r\), a Hermitian \(h_A\) supported outside \(A\) satisfies
\begin{equation}
\label{eq:app-parallel-cleaning-assumption}
\|h_A\|_\infty\leq\kappa,
\qquad
\left\|U_{\theta_0+t}-e^{-\I th_A}U_{\theta_0}e^{\I th_A}\right\|_\infty
\leq\beta t^2
\quad(0\leq t\leq\delta).
\end{equation}
The same constants apply to every query slot, and each chosen generator is independent of \(t\).
In a parallel circuit, we choose \(A\) to include the sensing support of both endpoint circuits on one query register.
The cleaned rotation then commutes with both circuits; this is the mechanism behind the following bound.

\begin{theorem}[Joint preparation--readout cost from parallel cleaning]
\label{thm:app-parallel-endpoints}
Suppose the output is a bit obtained by measuring a designated memory qubit after \(D\), and write \(g=G_{\mathrm{prep}}\), \(m=G_{\mathrm{meas}}\).
Retain only the readout gates in the backward causal cone of that bit, and let \(q\) count the query registers intersecting this cone.
For each such register, let \(A_j\) be the set of its sensing qubits touched by preparation or by the retained readout gates, and put \(b=|\{j\text{ relevant}:|A_j|\geq r\}|\).
Then \(q\leq\min\{Q,m\}\), \(br\leq2g+m\), and
\begin{equation}
\label{eq:app-parallel-endpoints}
|p_{\theta_0+t}-p_{\theta_0}|
\leq\kappa t\sqrt{q-b+4\min\{b^2,\ b+g(g+1)\}}
+\beta qt^2,
\qquad 0\leq t\leq\delta.
\end{equation}
The first contribution inside the square root comes from cleaned rotations on untouched input qubits; the second bounds the correlations that preparation can establish among the remaining queries.
\end{theorem}
\begin{proof}
Propagate the terminal answer projector backwards through the readout gates.
A gate disjoint from the current support cancels from this observable and may be omitted.
Retain all other gates, keeping a conservative support containing every wire encountered.
Each retained two-qubit gate adds at most one wire to this support.
There are at most \(m\) retained gates, so their union, together with the answer wire, contains at most \(m+1\) wires.
The answer wire belongs to memory; hence this union contains at most \(m\) sensing qubits and intersects at most \(m\) query registers.
This proves \(q\leq\min\{Q,m\}\).
The pruning preserves the answer observable on every input, including entangled inputs.
Every oracle outside the cone then cancels from the observable expectation and may be fixed at \(U_{\theta_0}\).

Preparation touches at most \(2g\) sensing qubits, while the retained readout circuit touches at most \(m\).
Thus \(\sum_{j\text{ relevant}}|A_j|\leq2g+m\), which implies \(br\leq2g+m\).
Call the \(q-b\) registers with \(|A_j|<r\) cleanable and the remaining \(b\) registers exceptional.
On each cleanable register choose the generator \(h_j\) outside \(A_j\); on each exceptional register choose a generator supplied by cleaning with \(A=\varnothing\).
Replace every relevant query by the exact surrogate
\(\widetilde U_j(t)=e^{-\I th_j}U_{\theta_0}e^{\I th_j}\).
Telescoping over these \(q\) replacements gives operator-norm error at most \(\beta qt^2\), and therefore at most that much error in any acceptance probability.
Each surrogate has input-side generator
\(\I\widetilde U_j(t)^\dagger\partial_t\widetilde U_j(t)=\widetilde U_j(t)^\dagger h_j\widetilde U_j(t)-h_j\), with norm at most \(2\kappa\).

Let \(H_{\rm cl}=\sum_{j\text{ cleanable}}h_j\), and let \(T\) be the union of these generators' supports.
The corresponding left endpoint rotations commute through the retained readout circuit and the answer projector, so they cancel from the acceptance probability.
Their right endpoint rotations commute through preparation, since \(T\) is untouched by every preparation gate.
After factoring out the parameter-independent reference queries on cleanable and irrelevant registers, the surrogate acceptance probability is that of a fixed measurement on the state
\begin{equation}
\label{eq:app-parallel-factorized-surrogate}
|\zeta_t\rangle
=e^{\I tH_{\rm cl}}|\omega_T\rangle
\otimes
\left[
\left(\bigotimes_{j\text{ exceptional}}\widetilde U_j(t)\right)
V_{T^c}|\omega_{T^c}\rangle
\right].
\end{equation}
Here \(|\omega\rangle\) is the initial pure product state, identities on unused registers are implicit, and \(V=\id_T\otimes V_{T^c}\).
This factorization is exact: exceptional queries act on registers disjoint from \(T\), and preparation acts trivially on \(T\).
The fixed measurement can rejoin the factors, but cannot increase their trace distance.

The first factor has QFI \(4\Var_{\ket{\omega_T}}(H_{\rm cl})\leq4\kappa^2(q-b)\), because its generators act on independent input registers.
To bound the second factor, form the preparation interaction graph, contracting each sensing register to a vertex and keeping memory qubits as vertices.
Let \(b_c\geq1\) count exceptional query slots in component \(c\).
A component joining \(b_c\) such slots needs at least \(b_c-1\) preparation gates, even if it also contains cleanable slots and memory.
Thus \(\sum_cb_c=b\) and \(\sum_c(b_c-1)\leq g\).
With \(a_c=b_c-1\),
\begin{equation}
\label{eq:app-parallel-exceptional-components}
\sum_cb_c^2
=b+\sum_ca_c(a_c+1)
\leq b+\left(\sum_ca_c\right)^2+\sum_ca_c
\leq b+g(g+1),
\qquad
\sum_cb_c^2\leq b^2.
\end{equation}
The first inequality drops nonnegative cross terms from the square, and the last uses \(\sum_ca_c\leq g\).
Components factor in the prepared state, while the generator within component \(c\) has norm at most \(2\kappa b_c\).
Its QFI is at most \(16\kappa^2b_c^2\); adding over components bounds the second factor's QFI by \(16\kappa^2\min\{b^2,b+g(g+1)\}\).
When \(b=0\), this contribution is zero.

QFI adds across the two factors in~\cref{eq:app-parallel-factorized-surrogate}, giving
\begin{equation}
\label{eq:app-parallel-joint-qfi}
\cF_Q(|\zeta_t\rangle)
\leq4\kappa^2\left[q-b+4\min\{b^2,b+g(g+1)\}\right].
\end{equation}
There is no cross covariance between cleaned input fluctuations and the exceptional-query response, because their state is a tensor product.
Choose a phase along the pure-state path so that its derivative is orthogonal to the state; its speed is then \(\sqrt{\cF_Q}/2\).
Integrating this speed bounds the angle between endpoint rays, and their trace distance is no larger than that angle.
The resulting surrogate trace-distance bound is the square-root term in~\cref{eq:app-parallel-endpoints}.
Applying the fixed measurement and adding the replacement error proves that equation.
Mixed product inputs follow by decomposition into a parameter-independent mixture of pure product inputs and convexity of trace distance.
\end{proof}

\begin{corollary}[Joint gate--query trade-off for parallel estimation]
\label{cor:app-parallel-cleaning-cost}
For uniform scalar estimation with error \(\epsilon\), success probability at least \(2/3\), and \(3\epsilon\leq\delta\), include in \(m\) the cost of computing the binary comparison with \(\theta_0+3\epsilon/2\).
Define the budget bounds
\begin{equation}
\label{eq:app-parallel-effective-budgets}
N=\min\{Q,m\},
\qquad
b_* =\min\!\left\{N,\left\lfloor\frac{2g+m}{r}\right\rfloor\right\}.
\end{equation}
Here \(N\) bounds the number of queries that can affect the computed answer, and \(b_*\) bounds how many of them can escape endpoint cleaning.
Successful estimation requires
\begin{equation}
\label{eq:app-parallel-cleaning-cost}
3\kappa\epsilon
\sqrt{N-b_*+4\min\{b_*^2,\ b_*+g(g+1)\}}
+9\beta N\epsilon^2\geq\frac{1}{3}.
\end{equation}
This bound retains preparation, computed readout, query count, and cleaning scale as separate resources.
\end{corollary}
\begin{proof}
The two parameters \(\theta_0\) and \(\theta_0+3\epsilon\) have disjoint successful-estimate intervals.
Comparison with their midpoint therefore gives an acceptance-probability gap of at least \(1/3\).
Apply~\cref{eq:app-parallel-endpoints} with \(t=3\epsilon\).
For fixed integer \(b\), its radicand is nondecreasing in \(q\).
For fixed \(q\), increasing the integer \(b\) by one increases each of \(b^2\) and \(b+g(g+1)\) by at least one, so their minimum increases by at least one; the full radicand consequently increases by at least three.
Thus replacing \(q\leq N\) by \(N\), and then \(b\leq b_*\) by \(b_*\), gives~\cref{eq:app-parallel-cleaning-cost}.
The remainder also increases under \(q\leq N\).
\end{proof}

The readout budget limits the effective query count even when arbitrarily many parallel queries are available.
If \(m=0\), then \(N=b_*=0\), and the left-hand side of~\cref{eq:app-parallel-cleaning-cost} is zero for every \(Q\) and \(g\).
If \(g=0\), its radicand becomes \(N+3b_*\leq4N\).
For fixed \(\kappa>0,\beta\), successful estimation then requires \(N=\Omega(\epsilon^{-2})\), and hence both \(Q\) and \(G_{\mathrm{meas}}\) are \(\Omega(\epsilon^{-2})\).
Thus product-probe sensitivity must be accompanied by the computation needed to collect the SQL number of records into an answer.

For the general case, write \(R_*=N-b_*+4\min\{b_*^2,b_*+g(g+1)\}\).
The inequalities \(b_*\leq N\), together with the two branches of the minimum, give
\begin{equation}
\label{eq:app-parallel-joint-frontier-bounds}
R_*\leq4N^2,
\qquad R_*\leq4N+4g(g+1),
\qquad R_*\leq N+4b_*^2.
\end{equation}
The first follows by monotonicity in \(b_*\), setting \(b_*=N\); the second uses \(N+3b_*\leq4N\), and the third drops the nonpositive term \(-b_*\).
The first bound and~\cref{eq:app-parallel-cleaning-cost} force \(N=\Omega(\epsilon^{-1})\) at fixed \(\kappa>0,\beta\).
If \(N=o(\epsilon^{-2})\), the remainder and the terms linear in \(N\) vanish in the squared finite-error bound.
The second and third bounds then respectively force \(g=\Omega(\epsilon^{-1})\) and \(b_*=\Omega(\epsilon^{-1})\).
Since \(m\geq N\) and \(2g+m\geq rb_*\), this gives the simultaneous requirements
\begin{equation}
\label{eq:app-parallel-separate-costs}
G_{\mathrm{prep}}=\Omega(\epsilon^{-1}),
\qquad G_{\mathrm{meas}}=\Omega(\epsilon^{-1}),
\qquad 2G_{\mathrm{prep}}+G_{\mathrm{meas}}=\Omega\left(\frac{r}{\epsilon}\right).
\end{equation}
These follow whenever \(\min\{Q,G_{\mathrm{meas}}\}=o(\epsilon^{-2})\), including sub-SQL query budgets and protocols with a sub-SQL readout budget regardless of \(Q\).
At \(Q=\Theta(\epsilon^{-1})\), the last inequality implies \(G_{\parallel}=\Omega(rQ)\).
Conversely, if \(G_{\mathrm{prep}}=o(\epsilon^{-1})\), the second bound in~\cref{eq:app-parallel-joint-frontier-bounds} forces \(N=\Omega(\epsilon^{-2})\), so both query count and computed-readout cost must reach SQL order.

An arbitrary-budget total-cost consequence also follows by using \(R_*\leq N+4b_*^2\), \(N\leq G_{\parallel}\), and \(b_*\leq2G_{\parallel}/r\):
\begin{equation}
\label{eq:app-parallel-unrestricted-budget}
G_{\parallel}=\Omega\!\left(\min\left\{\epsilon^{-2},\frac{r}{\epsilon}\right\}\right).
\end{equation}
Indeed, if \(G_{\parallel}\) were a sufficiently small constant times both quantities, then the square-root contribution and the quadratic remainder in~\cref{eq:app-parallel-cleaning-cost} would be too small to permit a constant acceptance gap.
The joint bound retains additional constraints on how this total cost is divided between the endpoints.

This theorem charges the computation of the decision, including classical decoding.
For a scalar estimate in a \(B\)-bit fixed-point representation, a reversible comparison with the midpoint uses \(\bigo(B)\) additional two-qubit gates and a fresh answer qubit.
The joint bound applies with these gates included in \(m\); for \(B=\bigo(\log(1/\epsilon))\), this addition does not change the stated asymptotic lower bounds.
If the terminal bit is a sensing qubit, include that wire in the corresponding \(A_j\): the same argument gives \(q\leq\min\{Q,m+1\}\) and \(br\leq2g+m+1\).
Using these adjusted budgets retains all asymptotic conclusions.

\paragraph{Why the spatial factor can move to readout.}
The preparation bound and the total-cost bound capture different constraints.
To see this, let \(n\geq2\), and let \(U_0\) exchange \(|0^n\rangle\) and \(|1^n\rangle\) while acting as the identity on their orthogonal complement.
For every physical qubit \(j\), the family \(U_\theta=e^{-\I\theta Z_j}U_0e^{\I\theta Z_j}\) is the same: it sends \(|0^n\rangle\) to \(e^{2\I\theta}|1^n\rangle\) and \(|1^n\rangle\) to \(e^{-2\I\theta}|0^n\rangle\), and fixes the other computational basis vectors.
Given any \(|A|<n\), choosing \(j\notin A\) proves exact cleaning with \(r=n\) and \(\kappa=1\).
Prepare a GHZ state on the first qubit of each slot, leaving all other qubits zero.
It costs \(\bigo(Q)\) gates and produces the output
\begin{equation}
\label{eq:app-parallel-counterexample}
|\psi_\theta\rangle
=\frac{e^{2\I Q\theta}|1^n\rangle^{\otimes Q}
+|10^{n-1}\rangle^{\otimes Q}}{\sqrt2},
\qquad \cF_Q(|\psi_\theta\rangle)=4Q^2.
\end{equation}
Only the relative phase depends on the parameter; differentiating it in~\cref{eq:app-pure-qfi} gives the displayed QFI.
At a separation \(t=c/Q\), the two output states have trace distance \(|\sin c|\), independent of \(n\).
Thus conjugacy cleaning alone permits constant distinguishability with \(\bigo(Q)\) preparation gates even when \(r=n\) is arbitrarily large.
The differing branch bits occupy \((n-1)Q\) output qubits; measuring their phase and computing the parity can be implemented with \(\bigo(nQ)\) gates, consistent with the endpoint bound.
Conversely, prepare \((|1^n\rangle^{\otimes Q}+|10^{n-1}\rangle^{\otimes Q})/\sqrt2\) using \(\bigo(nQ)\) gates.
The same oracle layer maps it to \((e^{-2\I Q\theta}|0^n\rangle^{\otimes Q}+|10^{n-1}\rangle^{\otimes Q})/\sqrt2\), whose phase can be read out with \(\bigo(Q)\) gates acting on the first qubits.
Both allocations achieve constant testing advantage at separation \(\Theta(1/Q)\), demonstrating that neither stage separately must carry the spatial factor under conjugacy cleaning alone.
This example rules out a general \(r\)-enhanced preparation-only bound from the present cleaning assumption.
For the stabilizer-code oracle below, code-space overlap supplies the additional structure needed to place the distance factor in preparation itself.

\subsection{Application: logical unitary tomography}
\label{app:parallel-encoded}

We now apply cleaning to tomography of an unknown logical unitary.
Let \(E:\mathbb C^R\to(\mathbb C^2)^{\otimes n}\), with \(R=2^k\), encode a known \([[n,k,\dcode]]\) stabilizer code, and write \(P=EE^\dagger\).
The physical oracle is \(U_M=\id-P+EME^\dagger\), as in~\cref{eq:app-encoded-oracle}; each parallel slot acts on a separate code register.
Preparation starts from product states, and final collective measurement and decoding are unrestricted.
For conjugacy subfamilies \(M_\theta=e^{-\I\theta L}M_0e^{\I\theta L}\), the cleaned logical-algebra representation in~\cref{lem:app-logical-cleaning} supplies exact signal cleaning with \(r=\dcode\) and \(\kappa=\|L\|_\infty\).
The endpoint theorem therefore imposes the distance factor on the combined preparation and readout cost along these directions.
To locate that cost in preparation even with unrestricted readout, we use a second consequence of stabilizer cleaning: small product-state overlap with the code.
This gives the scalar preparation bounds below and, by deleting lightly prepared queries and invoking the unitary-learning query lower bound, the full tomography factor \(R^2\).
We use a stabilizer-code consequence of cleaning established by Bravyi, Lee, Li, and Yoshida~\cite[Theorem~2]{bravyi2025CodeEntanglement}: every normalized state \(|\psi\rangle\) in a distance-\(\dcode\) stabilizer code encoding at least one qubit satisfies
\begin{equation}
\label{eq:app-code-product-overlap}
\sup_{|\phi\rangle\,\mathrm{product}}
|\langle\phi|\psi\rangle|^2\leq2^{1-\dcode}.
\end{equation}
This estimate bounds the squared overlap with every pure product state; optimizing over code states also bounds the probability that a product state lies in the code.
The following extension allows the touched qubits to be arbitrarily entangled with other query registers and memory.

\begin{corollary}[Code overlap after limited preparation]
\label{lem:app-parallel-code-overlap}
For a stabilizer code encoding at least one qubit, preparation touching \(a\) qubits of a query register gives
\begin{equation}
\label{eq:app-partially-prepared-overlap}
p=\Tr\!\left[P\left(\rho_A\otimes|\phi_{A^c}\rangle\langle\phi_{A^c}|\right)\right]
\leq\min\{1,2^{a+1-\dcode}\}.
\end{equation}
The touched qubits may be entangled with other slots and memory.
\end{corollary}
\begin{proof}
For a product vector \(|\phi\rangle\), orthogonal projection gives
\(\langle\phi|P|\phi\rangle=\sup_{|\psi\rangle\in\mathcal C,\,\|\psi\|=1}|\langle\phi|\psi\rangle|^2\).
Equation~\eqref{eq:app-code-product-overlap} therefore implies~\cref{eq:app-signal-product-overlap} with \(m=\dcode-1\).
Apply~\cref{lem:app-signal-overlap}; for \(\dcode=1\), the claimed probability bound is simply one.
\end{proof}

Consider \(Q\) disjoint \(n\)-qubit registers queried once each in parallel, with joint pure input \(|\Psi\rangle=C_{\rm prep}|\phi\rangle\), where \(|\phi\rangle\) is any product state on the query registers and memory.
Purifying unused registers permits arbitrary discarding after preparation.
Let \(G_{\rm prep}\) count the arbitrary gates supported on at most two qubits in \(C_{\rm prep}\).
For slot \(j\), let \(a_j\) count the distinct sensing qubits touched by that circuit and set \(p_j=\langle\Psi|P_j|\Psi\rangle\).
Every gate touches at most two sensing qubits, so \(\sum_j a_j\leq2G_{\rm prep}\).
For an integer threshold \(1\leq s<\dcode\), call a slot heavy when \(a_j\geq s\), and let \(H\) be their number.
Writing \(\eta_s=2^{(s-\dcode)/2}\), the preceding lemma yields
\begin{equation}
\label{eq:app-parallel-heavy-count}
H\leq\min\left\{Q,\left\lfloor\frac{2G_{\rm prep}}{s}\right\rfloor\right\},
\qquad
\sqrt{p_j}\leq\eta_s\quad\text{for every light slot},
\qquad
\sum_{j=1}^{Q}\sqrt{p_j}\leq H+(Q-H)\eta_s.
\end{equation}
The first bound charges \(s\) touched qubits to every heavy slot; the second uses \(a_j\leq s-1\) on a light slot.
Their combination isolates the number of query registers that can carry substantial code amplitude.

\subsubsection{Scalar subfamilies and the distance overhead}

\begin{proposition}[Parallel encoded scalar estimation]
\label{prop:app-parallel-encoded-scalar}
Let \(M_\theta\) be a logical unitary family satisfying
\(\|M_{\theta_0+t}-M_{\theta_0}\|_\infty\leq Jt\) for \(0\leq t\leq\delta\).
For the encoded physical family \(U_\theta=\id-P+EM_\theta E^\dagger\), a parallel protocol in the preceding preparation model has output trace distance bounded by
\begin{equation}
\label{eq:app-parallel-encoded-distance}
\dist_{\mathrm{tr}}(\rho_{\theta_0+t},\rho_{\theta_0})
\leq Jt\,[H+(Q-H)\eta_s]
\leq Jt\,\left(\min\left\{Q,\frac{2G_{\rm prep}}{s}\right\}+Q\eta_s\right).
\end{equation}
Consequently, uniform scalar estimation with error \(\epsilon\), success probability at least \(2/3\), and \(3\epsilon\leq\delta\) requires
\begin{equation}
\label{eq:app-parallel-encoded-scalar-budget}
J\epsilon\,\left(\min\left\{Q,\frac{2G_{\rm prep}}{s}\right\}+Q\eta_s\right)\geq\frac{1}{9}.
\end{equation}
These inequalities hold for arbitrary joint final measurement and classical decoding.
For \(\dcode\geq2\), set \(\eta_0=2^{(1-\dcode)/2}\).
The following stronger bound eliminates the threshold:
\begin{equation}
\label{eq:app-parallel-encoded-scalar-sharp}
J\epsilon\min\!\left\{Q,\ Q\eta_0+\frac{2(1-\eta_0)G_{\rm prep}}{\dcode-1}\right\}\geq\frac{1}{9}.
\end{equation}
This directly quantifies the trade-off between increasing the number of inexpensive queries and preparing registers with substantial code overlap.
\end{proposition}
\begin{proof}
The local oracle difference annihilates the orthogonal complement of the code, so
\(\|(U_{\theta_0+t}-U_{\theta_0})_j|\Psi\rangle\|\leq Jt\sqrt{p_j}\).
Telescope the difference of the two parallel tensor-product unitaries, replacing one slot at a time.
The other factors are unitaries on disjoint registers, and commute with \(P_j\) and the \(j\)th oracle difference.
Each summand therefore has norm at most \(Jt\sqrt{p_j}\), irrespective of the cross-register entanglement in \(|\Psi\rangle\).
The triangle inequality gives a vector-norm bound \(Jt\sum_j\sqrt{p_j}\).
Trace distance between pure states is no greater than their vector distance, and subsequent operations contract trace distance.
Substitution of~\cref{eq:app-parallel-heavy-count} proves~\cref{eq:app-parallel-encoded-distance}.

For the two parameters \(\theta_0\) and \(\theta_0+3\epsilon\), their successful-estimate intervals are disjoint.
Thresholding the estimate at their midpoint therefore distinguishes them with success probability at least \(2/3\).
The output distributions must have total variation distance at least \(1/3\), which is bounded above by the quantum trace distance.
Set \(t=3\epsilon\) in~\cref{eq:app-parallel-encoded-distance} to obtain~\cref{eq:app-parallel-encoded-scalar-budget}.

To sharpen the sum of square roots, observe that \(a\mapsto\eta_0 2^{a/2}\) is convex on \([0,\dcode-1]\), with endpoint values \(\eta_0\) and one.
Its graph is below the chord joining those endpoints.
For \(a\geq \dcode-1\), the same chord is at least one.
Consequently~\cref{eq:app-partially-prepared-overlap} gives
\begin{equation}
\label{eq:app-parallel-overlap-chord}
\sqrt{p_j}\leq\min\left\{1,\eta_0 2^{\frac{a_j}{2}}\right\}
\leq\eta_0+\frac{(1-\eta_0)a_j}{\dcode-1},
\qquad
\sum_j\sqrt{p_j}\leq
\min\!\left\{Q,\ Q\eta_0+\frac{2(1-\eta_0)G_{\rm prep}}{\dcode-1}\right\}.
\end{equation}
The sum bound uses \(\sum_j a_j\leq2G_{\rm prep}\) and the elementary bound \(\sqrt{p_j}\leq1\).
Substituting it into the same two-point distinguishability argument proves~\cref{eq:app-parallel-encoded-scalar-sharp}.
\end{proof}

When \(J\epsilon Q\eta_0\leq1/18\),~\cref{eq:app-parallel-encoded-scalar-sharp} implies
\(G_{\rm prep}\geq(\dcode-1)/(36(1-\eta_0)J\epsilon)\).
Thus \(G_{\rm prep}=\Omega(\dcode/(J\epsilon))\) whenever \(J\epsilon Q2^{(1-\dcode)/2}\) is sufficiently small.
In particular, at \(Q=\bigo((J\epsilon)^{-1})\), a sufficiently large code distance enforces a preparation cost proportional to \(\dcode\) per query, independently of the final measurement cost.
The near-optimal-query condition here does not require \(\dcode\) to grow with \(\log(1/\epsilon)\): the small logical-oracle separation already supplies a factor \(\epsilon\).

For a differentiable family, the independence of all untouched qubits gives a stronger bound that retains the standard-quantum-limit contribution explicitly.

\begin{proposition}[Parallel encoded Fisher-information trade-off]
\label{prop:app-parallel-encoded-qfi}
Suppose \(M_\theta\) is continuously differentiable throughout the prior interval and \(\|\partial_\theta M_\theta\|_\infty\leq J\).
Let \(\alpha=2^{1-\dcode}\) and \(g=2G_{\rm prep}/(\dcode-1)\), with \(\dcode\geq2\).
For the same parallel preparation model, the quantum Fisher information before the final measurement satisfies
\begin{equation}
\label{eq:app-parallel-encoded-qfi}
\cF_Q(\theta)\leq4J^2[Q\alpha+g+g^2].
\end{equation}
Consequently, uniform scalar estimation with error \(\epsilon\), success probability at least \(2/3\), and a prior interval containing \([\theta_0,\theta_0+3\epsilon]\) requires
\begin{equation}
\label{eq:app-parallel-encoded-qfi-pac}
J^2\epsilon^2\left[Q2^{1-\dcode}
+\frac{2G_{\rm prep}}{\dcode-1}
+\left(\frac{2G_{\rm prep}}{\dcode-1}\right)^2\right]\geq\frac1{81}.
\end{equation}
The term proportional to \(Q\) describes independent sensitivity from lightly prepared registers, while the quadratic gate term bounds the correlations that preparation can create across query slots.
\end{proposition}
\begin{proof}
The product-overlap bound sets \(m=\dcode-1\) in~\cref{thm:app-signal-parallelization}.
Differentiating the encoded oracle gives
\(\I U_\theta^\dagger\partial_\theta U_\theta=E[\I M_\theta^\dagger\partial_\theta M_\theta]E^\dagger\).
This generator is supported on \(P\), and its norm is at most \(J\) because \(E\) is an isometry and \(M_\theta\) is unitary.
Thus all hypotheses of that theorem hold, and substituting \(m=\dcode-1\) gives both displayed bounds.
\end{proof}

In the regime \(J\epsilon\to0\),~\cref{eq:app-parallel-encoded-qfi-pac} forces
\(G_{\rm prep}=\Omega(\dcode/(J\epsilon))\) whenever
\(J^2\epsilon^2Q2^{1-\dcode}=o(1)\).
For fixed \(J\), this includes every query budget \(Q=o(\epsilon^{-2})\), and extends as far as \(Q=o(2^{\dcode}\epsilon^{-2})\).
Conversely, if \(G_{\rm prep}=o(\dcode/(J\epsilon))\), the same inequality requires
\(Q=\Omega(2^{\dcode}/(J^2\epsilon^2))\).
At \(G_{\rm prep}=0\), this exponential penalty is explicit:
\(Q\geq2^{\dcode-1}/(81J^2\epsilon^2)\).
These bounds establish a preparation cost even with arbitrary collective measurement, and quantify the query overhead required to avoid it.

\subsubsection{Full logical unitary tomography}

The overlap bound also gives a parameter-count factor for learning the entire logical channel.
This uses a stronger approximation that removes lightly prepared queries uniformly over all logical unitaries.

\begin{lemma}[Deleting lightly prepared parallel queries]
\label{lem:app-delete-light-queries}
For every \(M\in \mathsf{U}(R)\), replace the oracle by the identity on all light slots and retain it on the \(H\) heavy slots.
The resulting protocol uses \(H\) physical queries, and its final output distribution differs from the original one in total variation distance by at most
\begin{equation}
\label{eq:app-delete-light-error}
2(Q-H)\eta_s\leq2Q\eta_s.
\end{equation}
The bound is uniform in \(M\) and in the final measurement.
\end{lemma}
\begin{proof}
Since \(U_M-\id=E(M-\id)E^\dagger\), one has
\(\|(U_M-\id)_j|\Psi\rangle\|\leq2\sqrt{p_j}\).
Telescope over the deleted slots as in the proof of~\cref{prop:app-parallel-encoded-scalar}.
The vector distance is at most \(2\sum_{j\,\mathrm{light}}\sqrt{p_j}\leq2(Q-H)\eta_s\).
Passing to trace distance and then applying the final measurement proves~\cref{eq:app-delete-light-error}.
\end{proof}

\begin{theorem}[Parallelization cost of logical unitary tomography]
\label{thm:app-parallel-logical-learning}
Let \(k\geq1\), \(\dcode\geq2\), and \(R=2^k\).
Suppose a parallel protocol using the encoded oracle \(U_M=\id-P+EME^\dagger\) estimates the logical channel \(\mathcal U_M\) to normalized diamond error \(\epsilon\), with probability at least \(2/3\), uniformly in \(M\in \mathsf{U}(R)\).
The preparation starts from a product state, uses \(G_{\rm prep}\) arbitrary two-qubit gates, and may use arbitrary ancillary memory; the final joint measurement and decoding are unrestricted.
For any integer \(1\leq s<\dcode\) satisfying \(2Q2^{(s-\dcode)/2}\leq1/12\), and sufficiently small universal \(\epsilon>0\),
\begin{equation}
\label{eq:app-parallel-logical-resources}
Q=\Omega\left(\frac{R^2}{\epsilon}\right),
\qquad
G_{\rm prep}=\Omega\left(\frac{sR^2}{\epsilon}\right).
\end{equation}
The constants are independent of \(n,k,\dcode,Q,\epsilon\).
\end{theorem}
\begin{proof}
Delete the light queries using~\cref{lem:app-delete-light-queries}.
The total variation error is at most \(1/12\), so the modified protocol succeeds with probability at least \(7/12\) for every \(M\).
It contains at most \(H\leq2G_{\rm prep}/s\) physical oracle calls.

Each physical call can be simulated with one controlled query to the logical unitary \(M\) and known operations.
To see this, choose a known unitary extension of the encoding that identifies \(P\) with \(\id_R\otimes|0\rangle\langle0|\) on a logical factor and a syndrome factor.
In that basis the physical oracle is \(M\) conditioned on the syndrome being zero, and the identity on every other syndrome.
Computing this known syndrome predicate into a control bit, applying controlled \(M\), and uncomputing the bit implements the oracle on the full physical Hilbert space.
All known operations are free in the auxiliary query model.

A constant number of independent repetitions raises the success probability to at least \(2/3\), with at most a constant factor increase in the error.
For completeness, with probability at least \(2/3\) a strict majority of the repeated estimates are within \(\epsilon\) of the truth, by a fixed-size binomial concentration bound since \(7/12>1/2\).
Select an estimate having more than half of all estimates within distance \(2\epsilon\).
On the majority-success event such a candidate exists, because every accurate estimate has all the accurate estimates as neighbors.
The selected candidate has an accurate neighbor, because two strict-majority sets intersect, and hence lies within \(3\epsilon\) of the truth by the triangle inequality.
The selection is unrestricted classical computation in the auxiliary model.
As in the proof of~\cref{thm:app-logical-learning}, rounding the resulting channel estimate to a finite net of unitary channels changes only the universal accuracy factor.
The unitary-learning lower bound of Ref.~\cite[Theorem~1.2]{haah2023unitary}, which allows controlled oracle access, now gives \(H=\Omega(R^2/\epsilon)\).
Combining this with \(H\leq2G_{\rm prep}/s\) proves the preparation bound.
Applying the same one-query simulation directly to the original protocol proves the lower bound on \(Q\).
\end{proof}

Taking \(s=\lfloor \dcode/2\rfloor\) yields \(G_{\rm prep}=\Omega(\dcode R^2/\epsilon)\) whenever \(Q\leq2^{\dcode/4}/24\).
More generally, \(s=\lfloor \dcode-2\log_2(24Q)\rfloor\) is admissible whenever it is positive, and gives a bound proportional to \((\dcode-\bigo(\log Q))R^2/\epsilon\).
For example, \(\dcode\geq4\log_2(24Q)\) makes \(s\) a constant fraction of \(\dcode\).
These conclusions locate the distance overhead entirely in preparation while allowing arbitrarily complicated joint readout.
Their query-budget condition records the point at which the accumulated amplitude from many lightly prepared registers can no longer be discarded at constant error.

\subsection{Supporting estimates}
\label{app:parallel-supporting}

The following estimates isolate the signal-subspace mechanism used in logical tomography and record the elementary connectivity bounds for comparison.

\subsubsection{Signal-subspace estimates}
\label{app:parallel-subspace}

A stronger preparation obstruction arises when the input-side parameter generator acts only on a subspace with small product-state overlap.
Let \(P\) be a fixed projector on the sensing register and let \(m\geq1\) be an integer such that
\begin{equation}
\label{eq:app-signal-product-overlap}
\sup_{|\phi\rangle\,\mathrm{product}}\langle\phi|P|\phi\rangle\leq2^{-m}.
\end{equation}
This condition quantifies how much of the parameter-sensitive subspace an unprepared register can occupy.
It is an assumption about the subspace, independent of its realization as a code.
The following lemma shows how the accessible overlap grows when a preparation circuit touches a limited number of qubits.

\begin{lemma}[Signal-subspace overlap after limited preparation]
\label{lem:app-signal-overlap}
Let \(P\) be a projector on an \(n\)-qubit register satisfying~\cref{eq:app-signal-product-overlap}.
Suppose a register is in a state \(\rho_A\otimes|\phi_{A^c}\rangle\langle\phi_{A^c}|\), where \(|\phi_{A^c}\rangle\) is a product state and \(a=|A|\).
Then
\begin{equation}
\label{eq:app-signal-partial-overlap}
\Tr\!\left[P\left(\rho_A\otimes|\phi_{A^c}\rangle\langle\phi_{A^c}|\right)\right]
\leq\min\{1,2^{a-m}\}.
\end{equation}
In particular, this bound applies to the reduced state of a parallel query register when preparation has touched at most \(a\) of its qubits, starting from a product state on all registers and memory.
\end{lemma}
\begin{proof}
For every full-register product state \(|\phi\rangle\), the assumed overlap bound gives \(\langle\phi|P|\phi\rangle\leq2^{-m}\).
Define the positive operator \(B_A=\langle\phi_{A^c}|P|\phi_{A^c}\rangle\) on \(A\).
Choose a product orthonormal basis \(\{|x\rangle\}\) of \(A\).
Each vector \(|x\rangle|\phi_{A^c}\rangle\) is a product state, and hence
\begin{equation}
\label{eq:app-signal-overlap-trace}
\Tr(\rho_A B_A)
\leq\|B_A\|_\infty
\leq\Tr B_A
=\sum_{x\in\{0,1\}^{a}}
\langle x,\phi_{A^c}|P|x,\phi_{A^c}\rangle
\leq2^{a-m}.
\end{equation}
The first inequality uses that \(\rho_A\) is a density operator and the second uses positivity.
The probability is also at most one, proving~\cref{eq:app-signal-partial-overlap}.
An untouched qubit remains in its initial pure state and factors from the rest of the preparation circuit, which gives the claimed application even when \(A\) is entangled with arbitrary external memory.
\end{proof}

\begin{theorem}[Parallelization cost from signal-subspace overlap]
\label{thm:app-signal-parallelization}
Suppose \(U_\theta\) is continuously differentiable throughout the prior interval and its input-side generator \(K_\theta=\I U_\theta^\dagger\partial_\theta U_\theta\) satisfies \(K_\theta=PK_\theta P\) and \(\|K_\theta\|_\infty\leq J\), for a fixed projector obeying~\cref{eq:app-signal-product-overlap}.
Let \(\alpha=2^{-m}\) and \(g=2G_{\rm prep}/m\), with \(m\geq1\).
For the parallel model of~\cref{app:parallel-model}, the quantum Fisher information before the final measurement satisfies
\begin{equation}
\label{eq:app-signal-parallelization-qfi}
\cF_Q(\theta)\leq4J^2[Q\alpha+g+g^2].
\end{equation}
Consequently, uniform scalar estimation with error \(\epsilon\), success probability at least \(2/3\), and a prior interval containing \([\theta_0,\theta_0+3\epsilon]\) requires
\begin{equation}
\label{eq:app-signal-parallelization-pac}
J^2\epsilon^2\left[Q2^{-m}
+\frac{2G_{\rm prep}}{m}
+\left(\frac{2G_{\rm prep}}{m}\right)^2\right]\geq\frac1{81}.
\end{equation}
The term proportional to \(Q\) describes independent sensitivity from lightly prepared registers, while the quadratic gate term bounds the correlations that preparation can create across query slots.
\end{theorem}
\begin{proof}
Fix \(\theta\) and define the local input-side generator
\(K_j=\I(U_\theta^\dagger\partial_\theta U_\theta)_j\).
By the signal-support assumption, \(K_j\) is Hermitian, \(K_j=P_jK_jP_j\), \(\|K_j\|_\infty\leq J\), and \(K_j^2\preceq J^2P_j\).
Write \(|\Psi\rangle=V|\omega\rangle\) for the prepared probe, retaining all memory.
For \(K=\sum_jK_j\), the quantum Fisher information of the pure output is \(4\Var_{\ket{\Psi}}(K)\).
Tracing out registers and applying parameter-independent readout can only decrease it.

Let \(A_j\) be the touched qubits in slot \(j\), write \(a_j=|A_j|\), and let \(B_j=A_j^c\) be the untouched qubits.
Every counted preparation gate touches at most two sensing qubits, so \(\sum_j a_j\leq2G_{\rm prep}\).
The full prepared input factors as \(|\Psi\rangle=|\chi\rangle\otimes\bigotimes_j|\phi_{B_j}\rangle\), where \(|\chi\rangle\) may entangle all touched qubits with memory.
Define the compressed operators
\(k_j=\langle\phi_{B_j}|K_j|\phi_{B_j}\rangle\) and
\(b_j=\langle\phi_{B_j}|P_j|\phi_{B_j}\rangle\) on \(A_j\), extending them by identities on other touched qubits and memory.
The proof of~\cref{lem:app-signal-overlap} gives
\(\|b_j\|_\infty\leq c_j\), where \(c_j=\min\{1,2^{a_j-m}\}\).
Since \(-JP_j\preceq K_j\preceq JP_j\), compression preserves these operator inequalities and yields \(\|k_j\|_\infty\leq Jc_j\).
It likewise gives
\(\langle\phi_{B_j}|K_j^2|\phi_{B_j}\rangle\preceq J^2c_j \id\).

Different slots have independent untouched factors, so compression of \(K_jK_\ell\) equals \(k_jk_\ell\) whenever \(j\ne\ell\).
Expanding the variance therefore gives the exact identity
\begin{equation}
\label{eq:app-parallel-conditional-variance}
\Var_{\ket{\Psi}}(K)
=\Var_{\ket{\chi}}\!\left(\sum_j k_j\right)
+\sum_j\left\langle
\langle\phi_{B_j}|K_j^2|\phi_{B_j}\rangle-k_j^2
\right\rangle_{\chi}.
\end{equation}
The first term is the variance retained on the touched registers; the second sums the local fluctuations in the untouched factors.
Each summand in the second term is nonnegative by compression of a square and is at most \(J^2c_j\).
If \(a_j=0\), then \(k_j\) is a scalar, so it makes no contribution to the first variance.
For the remaining slots, the operator norm bound gives
\(\Var_{\ket{\chi}}(\sum_j k_j)\leq J^2(\sum_{j:a_j>0}c_j)^2\).

For every integer \(a\geq1\),
\(\min\{1,2^{a-m}\}\leq a/m\).
For \(1\leq a\leq m\), this follows from
\(2^{m-a}\geq1+(m-a)\geq m/a\); for \(a\geq m\), the right-hand side is at least one.
Consequently \(\sum_{j:a_j>0}c_j\leq\sum_ja_j/m\leq g\).
For the sum over all slots, convex interpolation of \(a\mapsto2^{a-m}\) between \(a=0\) and \(a=m\), followed by the bound one for larger \(a\), gives
\(\sum_jc_j\leq Q\alpha+(1-\alpha)g\leq Q\alpha+g\).
Substituting both estimates in~\cref{eq:app-parallel-conditional-variance} proves~\cref{eq:app-signal-parallelization-qfi}.

The bound holds at every point on the prior interval.
Choose a differentiable global phase of the pure output that removes its derivative component along the state itself.
The norm of the remaining derivative is \(\sqrt{\Var_{\ket{\Psi}}(K)}\), the Fubini--Study speed.
Integrating this norm and using trace-distance contractivity yields
\(\dist_{\mathrm{tr}}(\rho_{\theta_0+t},\rho_{\theta_0})\leq Jt\sqrt{Q\alpha+g+g^2}\).
The two-point PAC argument used above requires this distance to be at least \(1/3\) at \(t=3\epsilon\).
Squaring that inequality proves~\cref{eq:app-signal-parallelization-pac}.
For mixed product inputs, decompose each factor into pure states and apply the preceding bounds to their product ensemble with the same circuit and touched sets.
The ensemble weights are parameter independent; convexity of QFI and trace distance gives the same bounds for the mixture.
\end{proof}

For \(J\epsilon\to0\), the theorem forces \(G_{\mathrm{prep}}=\Omega(m/(J\epsilon))\) whenever \(J^2\epsilon^2Q2^{-m}=o(1)\).
Indeed, the remaining terms in~\cref{eq:app-signal-parallelization-pac} require \(g+g^2=\Omega((J\epsilon)^{-2})\), hence \(g=\Omega((J\epsilon)^{-1})\).
Conversely, \(G_{\mathrm{prep}}=o(m/(J\epsilon))\) makes both gate terms vanish after multiplication by \(J^2\epsilon^2\), forcing \(Q=\Omega(2^m/(J^2\epsilon^2))\).
These conclusions hold with unrestricted collective readout.
The general theorem needs only the support of \(\I U_\theta^\dagger\partial_\theta U_\theta\); it does not require \(U_\theta\) to preserve \(P\) or to be the identity outside it.
The logical-tomography application in~\cref{app:parallel-encoded} uses the exponent \(m=d-1\) supplied by stabilizer cleaning.

\subsubsection{Elementary connectivity and readout bounds}
\label{app:parallel-connectivity}

These bounds use only circuit connectivity and generator strength.
They provide a baseline without the spatial scale supplied by cleaning, and allow a separate preparation bound when final readout is unrestricted.

Let \(U_\theta\) be a continuously differentiable unitary family on an interval \(I\).
Its input generator is the Hermitian operator \(H_\theta=\I U_\theta^\dagger\partial_\theta U_\theta\).
We assume that its spectral half-width is uniformly bounded by \(J>0\):
\begin{equation}
\label{eq:app-parallel-generator-width}
\inf_{\lambda\in\mathbb R}\|H_\theta-\lambda \id\|_\infty\leq J
\qquad(\theta\in I).
\end{equation}
Subtracting a scalar changes only the global phase of a probe, so this is the generator strength relevant to distinguishability.
Use the circuit model above and write \(g=G_{\mathrm{prep}}\).
Define
\begin{equation}
\label{eq:app-parallel-correlation-budget}
\mathcal B(q,g)=\min\{q^2,\ q+g(g+1)\}.
\end{equation}
This quantity bounds the squared query counts summed over the groups of sensing registers that the preparation circuit can connect.
The quadratic contribution measures the potential coherent gain within each such group.

\begin{theorem}[Endpoint gate costs of parallel estimation]
\label{thm:app-parallel-universal}
Under~\cref{eq:app-parallel-generator-width}, the state \(\rho_\theta\) immediately after the parallel query layer satisfies
\begin{equation}
\label{eq:app-parallel-universal-qfi}
\cF_Q(\rho_\theta)\leq4J^2\mathcal B(Q,g),
\qquad
\dist_{\mathrm{tr}}(\rho_{\theta_0+t},\rho_{\theta_0})
\leq J|t|\sqrt{\mathcal B(Q,g)}
\end{equation}
whenever the segment between \(\theta_0\) and \(\theta_0+t\) lies in \(I\).
These bounds allow arbitrary final measurement.

Suppose instead that a readout circuit of \(G_{\mathrm{meas}}\) two-qubit gates computes a binary answer on one terminal wire, followed by its computational-basis measurement.
Let \(q\) be the number of query registers intersecting the backward causal cone of this wire at the output of the query layer.
Then
\begin{equation}
\label{eq:app-parallel-universal-readout}
q\leq\min\{Q,G_{\mathrm{meas}}+1\},
\qquad
\dist_{\mathrm{TV}}(p_{\theta_0+t},p_{\theta_0})
\leq J|t|\sqrt{\mathcal B(q,g)}.
\end{equation}
If the terminal answer wire is an ancilla outside the sensing registers, the first bound improves to \(q\leq\min\{Q,G_{\mathrm{meas}}\}\).
Consequently, uniform scalar estimation to error \(\epsilon\) and success probability \(2/3\), followed by a charged binary comparison separating \(\theta_0\) from \(\theta_0+3\epsilon\), requires
\begin{equation}
\label{eq:app-parallel-universal-pac}
J\epsilon\sqrt{\mathcal B(q,g)}\geq\frac{1}{9}.
\end{equation}
Here the two parameter values must lie in \(I\), and \(G_{\mathrm{meas}}\) includes the comparison circuit.
\end{theorem}

\begin{proof}
First consider pure product inputs, retaining every preparation ancilla in the state description.
Construct a graph with one vertex for each full sensing register and one vertex for each ancillary qubit.
Every preparation gate whose two wires belong to different vertices contributes an edge between them.
A gate internal to one sensing register contributes no edge.
The state prepared by \(V\) factors over the connected components of this graph, because the initial state is a product and no preparation gate connects distinct components.
The query layer also preserves this factorization.

Let component \(c\) contain \(q_c\geq1\) sensing registers, omitting components with no queries.
Connecting these vertices requires at least \(q_c-1\) graph edges, even if additional ancillary vertices are present.
Thus \(\sum_cq_c=Q\) and \(\sum_c(q_c-1)\leq g\).
Writing \(a_c=q_c-1\geq0\) gives
\begin{equation}
\label{eq:app-parallel-component-count}
\sum_cq_c^2
=Q+\sum_ca_c(a_c+1)
\leq Q+\left(\sum_ca_c\right)^2+\sum_ca_c
\leq Q+g(g+1).
\end{equation}
The first inequality uses \(\sum_ca_c^2\leq(\sum_ca_c)^2\); the nonnegative cross terms account for its direction.
Also \(\sum_cq_c^2\leq(\sum_cq_c)^2=Q^2\).
Together these inequalities give \(\sum_cq_c^2\leq\mathcal B(Q,g)\).

For each \(\theta\), choose a scalar \(\lambda_\theta\) attaining the infimum in~\cref{eq:app-parallel-generator-width}.
On a component containing \(q_c\) query slots, write \(\ket{\Psi_c}\) for the prepared pure state and \(H_{\theta,c}\) for the centered input generator, the sum of the \(q_c\) operators \(H_\theta-\lambda_\theta \id\), each acting on its own sensing register.
Its operator norm is at most \(Jq_c\), and its variance in the prepared component state is therefore at most \(J^2q_c^2\).
Different components have zero covariance because their states are product.
Each component contributes \(4\Var_{\ket{\Psi_c}}(H_{\theta,c})\) to the pure-state QFI, so summing over components gives
\begin{equation}
\label{eq:app-parallel-component-qfi}
\cF_Q(\rho_\theta)
\leq4J^2\sum_cq_c^2
\leq4J^2\mathcal B(Q,g).
\end{equation}
This establishes the sensitivity bound without any signal-cleaning assumption.
Choose a phase along the pure-state path so that its derivative is orthogonal to the state.
The derivative norm then equals \(\sqrt{\cF_Q}/2\) by~\cref{eq:app-pure-qfi}.
The angle between the endpoint rays is at most the integral of this speed; their trace distance is the sine of that angle and hence no larger than the path length.
Integrating the preceding bound along the parameter interval gives the second inequality in~\cref{eq:app-parallel-universal-qfi}.
Mixed product inputs obey the same bounds by locally purifying each input factor, retaining those purifying registers within the corresponding graph vertex, and finally tracing them out.
Both quantum Fisher information and trace distance decrease under this last operation.

For the readout refinement, start at its terminal answer wire and propagate its causal cone backwards through the known readout circuit.
Each two-qubit gate can add at most one new wire to the cone.
At the output of the oracle layer the cone therefore contains at most \(G_{\mathrm{meas}}+1\) wires, and hence intersects at most that many sensing registers.
If the answer wire is an ancillary wire, this wire itself is not sensing, yielding the sharper count \(q\leq G_{\mathrm{meas}}\).

The reduced answer state depends only on the reduced state of the wires in this cone.
Any oracle acting on a sensing register disjoint from the cone is a unitary on a system traced out of that reduced state, so replacing it by \(U_{\theta_0}\) leaves the answer distribution unchanged.
This statement also holds when preparation entangles that register with registers inside the cone: partial trace is invariant under a unitary on the discarded subsystem.
In the resulting circuit only \(q\) oracle slots depend on \(\theta\).
Keep the same preparation graph, but now let \(q_c\) count only these parameter-dependent slots in component \(c\).
Components can contain further reference queries and ancillary vertices; nevertheless, connecting their \(q_c\) relevant slots still requires at least \(q_c-1\) preparation edges.
The proof of~\cref{eq:app-parallel-component-count,eq:app-parallel-component-qfi} therefore applies with \(Q\) replaced by \(q\).
Finally, the fixed readout circuit, partial trace, and terminal measurement cannot increase trace distance, proving~\cref{eq:app-parallel-universal-readout}.

To obtain the PAC statement, compare the estimated scalar with the midpoint \(\theta_0+3\epsilon/2\).
At \(\theta_0\), an estimate within \(\epsilon\) lies below this threshold; at \(\theta_0+3\epsilon\), an estimate within \(\epsilon\) lies above it.
The two acceptance probabilities thus differ by at least \(2/3-1/3=1/3\).
Setting \(t=3\epsilon\) in~\cref{eq:app-parallel-universal-readout} gives~\cref{eq:app-parallel-universal-pac}.
\end{proof}

In the regime \(J\epsilon\to0\),~\cref{eq:app-parallel-universal-pac} first implies \(q\geq1/(9J\epsilon)\), because \(\mathcal B(q,g)\leq q^2\).
Together with the causal-cone count this gives
\begin{equation}
\label{eq:app-parallel-universal-measurement-cost}
G_{\mathrm{meas}}=\Omega\!\left(\frac{1}{J\epsilon}\right).
\end{equation}
Thus a computed binary answer must collect contributions from sufficiently many oracle slots, irrespective of the total query budget or the preparation cost.
If the number of relevant slots satisfies \(q=o((J\epsilon)^{-2})\), squaring~\cref{eq:app-parallel-universal-pac} and using \(\mathcal B(q,g)\leq q+g(g+1)\) gives \((J\epsilon)^2g(g+1)\geq1/81-o(1)\).
It follows that
\begin{equation}
\label{eq:app-parallel-universal-preparation-cost}
G_{\mathrm{prep}}=\Omega\!\left(\frac{1}{J\epsilon}\right).
\end{equation}
The condition holds in particular for sub-standard-quantum-limit query budgets \(Q=o((J\epsilon)^{-2})\).
When a task admits a parallel strategy with \(Q=\Theta((J\epsilon)^{-1})\), both preparation and computed readout therefore require \(\Omega(Q)\) gates.
The preparation bound remains valid with arbitrary free final measurement, by applying~\cref{eq:app-parallel-universal-qfi} directly with \(Q\) in place of \(q\).
For an estimator supplied in another output format, the same statements apply to the estimator together with its binary comparison circuit; an uncharged arbitrary coarse-graining of a measurement record is not a computed binary answer in this model.

\paragraph{A tight temporal-to-spatial overhead.}
The endpoint bounds can be attained when a sequential strategy is replaced by an equally query-efficient parallel strategy.
For each integer \(Q\geq2\), consider the two-point task of distinguishing \(\theta=0\) from \(\theta=t_Q=\pi/(2Q)\) for the single-qubit oracle \(U_\theta=e^{-\I\theta Z}\).
Here \(H_\theta=Z\) and \(J=1\).
A sequential circuit prepares \(|+\rangle\), applies the oracle \(Q\) times without intermediate control, and measures in the \(X\) basis.
Indeed,
\begin{equation}
\label{eq:app-parallelization-example-sequential}
U_0^Q|+\rangle=|+\rangle,
\qquad
U_{t_Q}^Q|+\rangle=-\I|-\rangle.
\end{equation}
The two outputs are orthogonal, so one preparation rotation and one readout rotation solve the task perfectly, with \(G_{\mathrm{prep}}+G_{\mathrm{meas}}=\bigo(1)\).
The query count is optimal up to constants: \(\|U_{t_Q}-U_0\|_\infty\leq t_Q\), so telescoping over \(m\) queries bounds the distinguishability of any \(m\)-query circuit by \(mt_Q\), forcing \(m=\Omega(Q)\) for constant distinguishing advantage.

A parallel realization instead prepares \(|\mathrm{GHZ}_Q^+\rangle=(|0^Q\rangle+|1^Q\rangle)/\sqrt2\).
The query layer produces
\begin{equation}
\label{eq:app-parallelization-example-parallel}
U_\theta^{\otimes Q}|\mathrm{GHZ}_Q^+\rangle
=\frac{e^{-\I Q\theta}|0^Q\rangle+e^{\I Q\theta}|1^Q\rangle}{\sqrt2}.
\end{equation}
At the two promised values this is respectively \(|\mathrm{GHZ}_Q^+\rangle\) and \(-\I|\mathrm{GHZ}_Q^-\rangle\).
A GHZ preparation circuit and its inverse as readout distinguish these states perfectly using \(\bigo(Q)\) gates at each endpoint.
Conversely, perfect discrimination requires unit trace distance, and~\cref{eq:app-parallel-universal-qfi} gives \(1\leq t_Q\sqrt{Q+g(g+1)}\), hence \(g=\Omega(Q)\).
For any computed binary readout,~\cref{eq:app-parallel-universal-readout} also gives \(1\leq t_Qq\), hence \(G_{\mathrm{meas}}=\Omega(Q)\).
Thus parallelization preserves the query scaling in this example while increasing each endpoint cost from \(\bigo(1)\) to \(\Theta(Q)\).
This is a sequence of two-point discrimination tasks; the chosen single GHZ probe is used only for its two promised values.

\paragraph{Preparation bound from pointwise cleaning.}
Assume~\cref{eq:app-parallel-cleaning-assumption} for the following consequence.

\begin{corollary}[Preparation bound from pointwise signal cleaning]
\label{thm:app-parallel-preparation}
Let \(g=G_{\mathrm{prep}}\), and define \(K_g=\min\{Q^2,Q+g(g+1)\}\).
Before any readout, the output states obey
\begin{equation}
\label{eq:app-parallel-preparation}
\dist_{\mathrm{tr}}(\rho_{\theta_0+t},\rho_{\theta_0})
\leq 2\kappa t\sqrt{K_g}+\beta Qt^2,
\qquad 0\leq t\leq\delta.
\end{equation}
For a differentiable family, their QFI at \(\theta_0\) is at most \(16\kappa^2 K_g\).
Consequently, uniform scalar estimation to error \(\epsilon\), with \(3\epsilon\leq\delta\), requires
\begin{equation}
\label{eq:app-parallel-preparation-pac}
6\kappa\epsilon\sqrt{K_g}+9\beta Q\epsilon^2\geq\frac{1}{3}.
\end{equation}
The readout in both statements can be an arbitrary collective measurement with unlimited computation.
\end{corollary}
\begin{proof}
Take the cleaning generator for \(A=\varnothing\) and define
\(\widetilde U(t)=e^{-\I th}U_{\theta_0}e^{\I th}\).
Differentiating gives
\(\I\widetilde U(t)^\dagger\partial_t\widetilde U(t)=\widetilde U(t)^\dagger h\widetilde U(t)-h\), whose norm is at most \(2\kappa\).
Apply~\cref{thm:app-parallel-universal} to this exact surrogate path with \(J=2\kappa\).
Its output trace distance is at most \(2\kappa t\sqrt{K_g}\), and its QFI at zero is at most \(16\kappa^2K_g\).
Replacing the surrogate queries by the true queries costs at most \(\beta Qt^2\) in operator norm by telescoping; on any input this also bounds the trace distance.
The triangle inequality proves~\cref{eq:app-parallel-preparation}.
For a differentiable family, cleaning gives the same tangent at zero for the true and surrogate paths, proving the QFI assertion.
Finally, two parameters separated by \(3\epsilon\) have disjoint success intervals; thresholding the estimate requires total variation distance at least \(1/3\).
Substituting \(t=3\epsilon\) gives~\cref{eq:app-parallel-preparation-pac}.
\end{proof}

For fixed \(\kappa>0\) and \(\beta\), a sub-SQL query budget \(Q=o(\epsilon^{-2})\) forces \(G_{\mathrm{prep}}=\Omega(\epsilon^{-1})\), as well as \(Q=\Omega(\epsilon^{-1})\).
The first conclusion follows because the terms proportional to \(Q\epsilon^2\) vanish; the second follows from \(K_g\leq Q^2\).
Thus even an unrestricted collective measurement cannot compensate for insufficient preparation.
The spatial factor \(r\) in~\cref{thm:app-parallel-endpoints} comes from cleaning away from both endpoint circuits.

\section{Numerical results}
\label{app:numerics}

The bounds in the preceding appendices are asymptotic, and several of them come with constructions whose
constants are not obvious from the proofs. Here we ask how they behave at concrete sizes.
We organize the experiments by the three costs studied in this work, namely the gates spent between queries,
the depth of probe preparation, and the computation needed to turn measurement records into an estimate.
\Cref{fig:numerics} devotes one column to each.
Everything except the complete-record Fisher information in panel~(c) and the shot counts in panel~(f) is an
exact or deterministic calculation. No noise is included.

\begin{figure}[t]
  \centering
  \includegraphics[width=\linewidth]{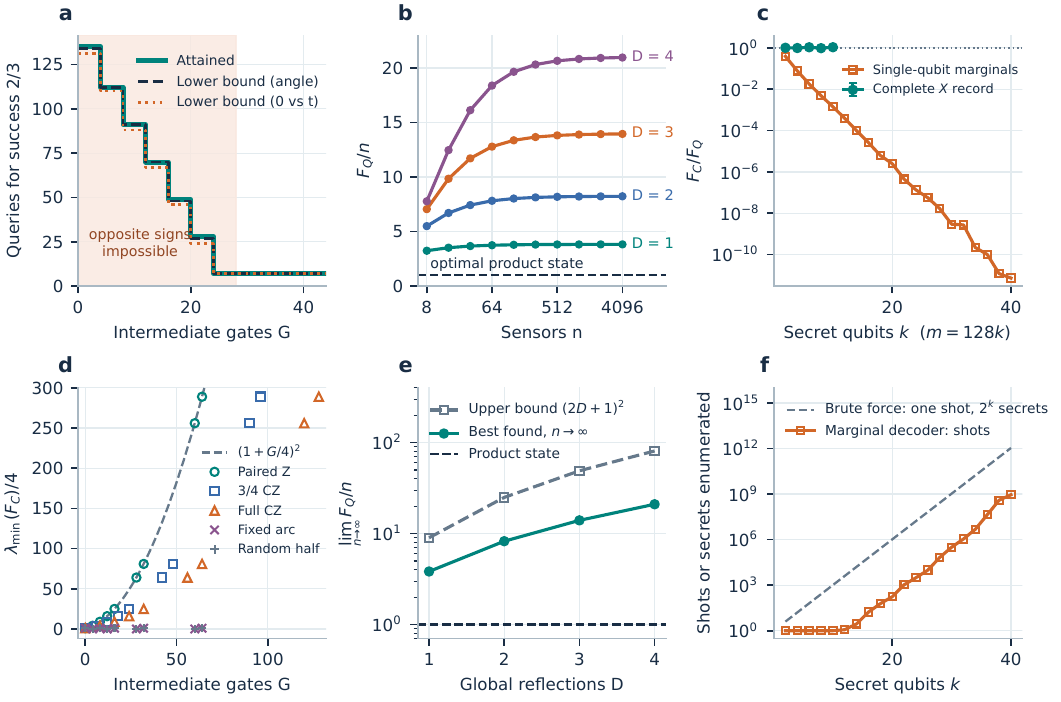}
  \caption{\textbf{Numerical illustrations of the three computational costs.}
  Left column, inter-query control; middle column, probe preparation; right column, measurement and decoding.
  (a)~Queries needed to distinguish \(\theta=0\) from \(\theta=3\epsilon\) with success \(2/3\), against the
  intermediate gate budget \(G\), for gate size \(r=8\) and \(\epsilon=1/64\). The attained protocol (solid) is
  compared with two lower bounds (dashed, dotted). In the shaded region the opposite-sign pair \(\pm3\epsilon/2\)
  cannot be distinguished with any number of queries.
  (b)~Quantum Fisher information per sensor of symmetric probes prepared from a product state by \(D\) global
  reflections.
  (c)~IQP readout with \(m=128k\) and \(q=31\): Fisher information of the complete \(X\) record and of the
  single-qubit marginals, relative to the quantum Fisher information.
  (d)~Eight-parameter CZ ring: smallest eigenvalue of the classical Fisher matrix at the origin for several control
  schedules, with the bound \((1+G/4)^2\).
  (e)~Large-\(n\) limit of the gain in (b), with the upper bound \((2D+1)^2\).
  (f)~Deciding \(\theta\in\{1,2\}\) in the IQP experiment: shots needed by a test built from single-qubit
  statistics, and the \(2^k\) secrets enumerated by the maximum-likelihood decoder, which succeeds from one shot.}
  \label{fig:numerics}
\end{figure}

\medskip
\textbf{Gates between queries.}
The gate--query trade-off says that \(G\) intermediate gates of size \(r\) leave room for at most
\(\min\{Q,1+\lfloor 2G/r\rfloor\}\) cleanable blocks, and that the useful signal grows with the number of blocks
rather than with the number of queries. Panel~(a) tests whether this counting is tight for a single parameter.
We take the query \(V_\theta=U_\theta\otimes e^{-\I\theta^2Z}\), where \(U_\theta\) exchanges \(\ket{0^r}\) and
\(\ket{1^r}\) with phases \(e^{\pm\I\theta}\). Without intermediate gates the linear part of the signal can be
cleaned away, and only the quadratic phase survives. Distinguishing \(\theta=0\) from \(\theta=t\) with \(t=3\epsilon\) and
\(\epsilon=1/64\) then takes \(135\) queries. Each block of queries separated by \(r/2\) paired flips restores a
linear contribution, and the required number of queries falls in steps of roughly twenty until it reaches \(7\) at
\(G=24\). The protocols we enumerate split the queries into blocks of odd length and end with the optimal two-point
measurement. Their query counts coincide with, or lie within three queries of, the block-counting lower bound
of~\cref{thm:app-gate-query} over the whole range. The shaded region shows a sharper consequence:
for the centred pair \(\pm t/2\) the quadratic phases are equal, so only the linear signal can separate the two
values. This requires at least eight blocks, and the task is impossible for every \(Q\) when \(G<28\).

Panel~(d) asks the same question with many parameters. We take \(U_{\bthe}=WU_0W^\dagger\), where \(U_0\) is a
ring of CZ gates on \(n=8\) qubits and \(W=\bigotimes_je^{-\I\theta_jY_j/2}\). For this model the multiparameter
bound of \cref{app:multiparameter-cleaning} reads \(\lambda_{\min}(F_C)\leq4\min\{Q,1+\lfloor G/4\rfloor\}^2\).
We compute the Fisher matrix at the origin exactly for \(Q\le17\) and five fixed schedules of intermediate gates,
starting from \(\ket{0011\cdots}\) and measuring every qubit in \(X\). Applying \(Z^{\otimes n}\) through four
disjoint pairs in every gap attains the bound with \(G=4(Q-1)\). Applying CZ to all edges, or to the three quarters
of the edges that touch a nonzero input bit, collects the same information only at a larger gate count. Applying CZ
to a fixed half of the ring, or to a random half in each gap, leaves some direction untouched, and the worst-case
information stays at zero however many queries are made. So what matters is not only how many gates are spent but
whether every parameter direction is reached by them.

\medskip
\textbf{Depth of probe preparation.}
\Cref{thm:main-qfi} states that constant-depth \(\mathsf{QAC}\) circuits cannot improve the quantum Fisher
information of a local Hamiltonian by any fixed power of \(n\). The middle column looks at the simplest circuits of
this kind and asks how large the remaining constant can be. The generator is \(H=\sum_iZ_i/2\), for which product
probes give at most \(F_Q=n\). Starting from \(\ket0^{\otimes n}\), we apply \(D\) reflections
\(I-2\ket{v}\!\bra{v}^{\otimes n}\) about product vectors \(\ket v=\cos(a/\sqrt n)\ket0+\sin(a/\sqrt n)\ket1\).
Each is a generalized Toffoli gate conjugated by single-qubit rotations, so the circuit has \(\mathsf{QAC}\) depth
of order \(D\). Since a reflection about a product vector changes \(H\) by an operator of norm at most \(\sqrt n\),
the standard deviation of \(H\) grows by at most \(\sqrt n\) per reflection, which gives
\(F_Q\leq(2D+1)^2n\).

We optimize the reflection angles and the final collective rotation in the symmetric subspace, using 32 starting
points for each \(n\) and \(D\) followed by a local refinement. Panel~(b) shows that the gain \(F_Q/n\) increases for
small \(n\) and then levels off. The large-\(n\) limit can be computed directly, because the overlaps of the reflected
product vectors tend to \(e^{-(a_i-a_j)^2/2}\) and the state is then described by at most \(D+1\) amplitudes. The best
sequences we found reach \(3.83\), \(8.25\), \(13.98\) and \(21.01\) for \(D=1\) to \(4\) (panel~e). Each additional
reflection therefore buys a constant factor, in agreement with the theorem, and the values remain well below the
\((2D+1)^2\) bound. Whether better sequences exist for a given depth is left open.

\medskip
\textbf{The computational costs of the measurement.}
The IQP experiment of \cref{app:iqp-model} separates two notions that usually go together: its complete \(X\) record
contains all of the probe's quantum Fisher information, yet under the LWE assumption no efficient algorithm can
extract the parameter. The right column illustrates both halves of this statement at sizes that can be simulated
exactly. We use \(m=128k\) data qubits as in the theorem, a fixed modulus \(q=31\), and a random public matrix.
Conditioned on the secret-register string \(\mathbf s\in\{\pm1\}^k\), the data qubits rotate independently by angles
\(\pi\theta(\bar A\mathbf s)_i/q\), so the amplitude of a record is a sum over the \(2^k\) strings \(\mathbf s\).
A fast Walsh--Hadamard transform evaluates it for all secret-register outcomes at once.

Panel~(c) confirms that the information is present. For \(k\le10\) the Fisher information of the complete record
agrees with \(\cF_Q=4\pi^2\|\bar A\|_F^2/q^2\) within the Monte Carlo error of about \(10\%\), and for \(k=3\) an
exact enumeration of all records reproduces it to machine precision. The information is not, however, visible in
simple statistics. The bias of a single qubit depends on \(\theta\) only through a product of \(k\) cosines, so the
fraction of \(\cF_Q\) carried by all single-qubit marginals together decays exponentially, reaching about
\(10^{-11}\) at \(k=40\).

Panel~(f) turns this into a decoding cost for the promise problem \(\theta\in\{1,2\}\). The maximum-likelihood decoder
sums over all secrets for each record and identified \(\theta\) from a single shot in every trial up to \(k=14\);
its cost per shot is proportional to \(2^k\). The alternative is a test that treats the qubits as independent and
thresholds the resulting log-likelihood ratio, at a cost linear in \(m\) per shot. It needs one shot for
\(k\le10\), but the number of shots for success \(2/3\) then grows exponentially, to about \(10^9\) at \(k=40\).
Both routes thus become exponentially expensive, one in computation and the other in data.

These simulations illustrate \cref{thm:app-iqp-noiseless} but do not prove it. We tested only one family of
efficient decoders, while the theorem rules out every polynomial-time decoder under the LWE assumption, and we
kept the modulus fixed rather than letting it grow with \(k\).

\endgroup
\end{document}